\documentclass[11pt,reqno,a4paper]{amsart}
\usepackage[margin=28mm]{geometry}
\usepackage{amssymb,mathtools,booktabs,enumitem}
\usepackage{microtype}
\usepackage[hidelinks,pdfencoding=auto]{hyperref}
\hypersetup{pdfauthor={Shi Zhenhua},
  pdftitle={From the three-soliton condition to the N-soliton conditions for irreducible symbols and selected reducible families}}
\newtheorem{theorem}{Theorem}[section]
\newtheorem{lemma}[theorem]{Lemma}
\newtheorem{proposition}[theorem]{Proposition}
\newtheorem{corollary}[theorem]{Corollary}
\newtheorem{conjecture}[theorem]{Conjecture}
\theoremstyle{definition}
\newtheorem{definition}[theorem]{Definition}
\newtheorem{example}[theorem]{Example}
\theoremstyle{remark}
\newtheorem{remark}[theorem]{Remark}
\numberwithin{equation}{section}
\providecommand{\C}{\mathbb{C}}
\providecommand{\GL}{\operatorname{GL}}
\providecommand{\N}{\mathbb{N}}

\providecommand{\PP}{\mathbb{P}}

\providecommand{\Z}{\mathbb{Z}}
\providecommand{\cA}{\mathcal{A}}
\providecommand{\cB}{\mathcal{B}}
\providecommand{\cG}{\mathcal{G}}
\providecommand{\cK}{\mathcal{K}}
\providecommand{\cO}{\mathcal{O}}

\providecommand{\cT}{\mathcal{T}}
\providecommand{\cU}{\mathcal{U}}
\providecommand{\cW}{\mathcal{W}}
\providecommand{\cZ}{\mathcal{Z}}
\providecommand{\eps}{\varepsilon}
\providecommand{\nt}{\mathrm{nt}}
\providecommand{\ord}{\operatorname{ord}}
\providecommand{\pr}{\operatorname{pr}}
\providecommand{\rank}{\operatorname{rank}}
\providecommand{\sg}{\sigma}
\providecommand{\sm}{\mathrm{sm}}
\setlist{leftmargin=2.4em,itemsep=.2em,topsep=.3em}
\allowdisplaybreaks[2]

\begin{document}
\title[From three solitons to $N$ solitons]{From the three-soliton condition to the $N$-soliton conditions
for irreducible symbols and selected reducible families}
\author{Shi Zhenhua}
\subjclass[]{}

\begin{abstract}
Let $P$ be a nonconstant even polynomial satisfying Hirota's three-soliton
condition on its entire dispersion variety $V(P)$. We prove that the
$N$-soliton condition holds on $V(P)$ for every $N\ge3$ in two cases. The first covers irreducible
polynomials in arbitrary dimension. The second covers polynomials in two
variables with no factor of total degree one. In this case the three-soliton condition
also forces $P$ to be squarefree and rules out nonzero translations and
dilations by a factor of two between components.

We also study the three-soliton condition on a single irreducible component
of multiplicity one. If this component passes through the origin, is not a
cone and has at least three essential variables, then it has exactly three.
Up to a linear change of variables and a scalar factor, $P$ is then the
Kadomtsev--Petviashvili polynomial or one of two polynomials of BKP type.
If $P$ is the product of a linear form and an irreducible nonlinear odd
polynomial, the condition on the nonlinear component implies all the
$N$-soliton conditions on the full variety.

The proofs combine a fusion identity with a count of zeros and poles on
curves in $V(P)$. An identity at resonant triples locates the zeros. For
plane curves we give a counting criterion that also covers double resonances.
\end{abstract}
\maketitle

\section{Introduction}\label{sec:intro}
\subsection{The three-soliton question}
Hirota's method gives one polynomial identity for each number of solitons.
The first two follow from the dispersion relation and symmetry. Does the
third imply all the others? On a reducible dispersion variety we can ask
this question on a single component or on the entire variety, including
triples that meet several components. Even on a single component, the
other factors of the symbol can affect every interaction.

Let $P\in\C[z_1,\ldots,z_s]$ be a nonzero even polynomial, so that
$P(-z)=P(z)$, and put $V(P)=\{z:P(z)=0\}$. Define
\begin{equation}\label{eq:SN-intro}
S_N[P](p_1,\dots,p_N):=\sum_{\sg\in\{\pm1\}^N}P\Bigl(\sum_{i=1}^N\sg_ip_i\Bigr)
\prod_{1\le i<j\le N}\sg_i\sg_j\,P(\sg_ip_i-\sg_jp_j).
\end{equation}
We say that $P$ satisfies the \emph{$N$-soliton condition} ($N$SC) on
$Y\subset V(P)$, or that $Y$ carries the $N$SC, if $S_N[P]$ vanishes on $Y^N$.
This definition includes coincident and resonant momenta. Since $S_1[P]=2P$
and $S_2[P]\equiv0$, the first restriction on $P$ is the three-soliton
condition (3SC).

To relate this definition to solutions, suppose for the moment that $P(0)=0$.
Take $p_i\in V(P)$ with $P(p_i\pm p_j)\ne0$ for $i<j$. For arbitrary phase
constants $\theta_i^0$ set $\theta_i=p_i\cdot t+\theta_i^0$. Following
Hirota's construction for the Korteweg--de Vries equation \cite{Hirota1971}, put
\[
 f_N(t)=\sum_{I\subseteq\{1,\ldots,N\}}
 \exp\Bigl(\sum_{i\in I}\theta_i\Bigr)
 \prod_{\substack{i<j\\i,j\in I}}\frac{-P(p_i-p_j)}{P(p_i+p_j)}.
\]
It solves $P(D)f_N\cdot f_N=0$ for all phase constants if and only if
\[
 S_{|I|}[P]\big((p_i)_{i\in I}\big)=0
 \quad\text{for every nonempty }I\subseteq\{1,\ldots,N\}.
\]
Indeed, expand the bilinear expression in the independent phase variables
$e^{\theta_j^0}$. In a given monomial let $I$ index the variables of
exponent one. The indices of exponent two contribute a common nonzero
factor. By the identity
$P(D)e^{p\cdot t}\cdot e^{q\cdot t}=P(p-q)e^{(p+q)\cdot t}$,
clearing the pair denominators for $I$ leaves the displayed condition
up to a nonzero factor. For $I=\varnothing$ the condition is $P(0)=0$.
See \cite[Sections~II--III]{HietarintaI}, \cite{NewellZeng1986}
and \cite[Section~2]{Ma2020}.

Hietarinta \cite{HietarintaI} systematically searched for equations
satisfying the 3SC. Ma \cite[Section~2]{Ma2020} described the implication
from three to arbitrarily many solitons as a widely held belief and
reported in \cite[Section~2]{Ma2022} that no counterexample was known at
the time. The componentwise formulation in \cite{I} specifies which
momenta enter the identities.

\begin{conjecture}[{\cite[Conjecture~1.1]{I}}]\label{conj:main}
Let $P$ be an even polynomial with $P(0)=0$, and let $V_0$ be an irreducible
component of $V(P)$ which is not a hyperplane and along which $P$ vanishes to
order one. If $P$ satisfies the \textup{3SC} on $V_0$, then it satisfies the
$N$\textup{SC} on $V_0$ for every $N\ge3$.
\end{conjecture}

Write $P=CK$, where $C$ is an irreducible equation of $V_0$. We call $K$
the \emph{cofactor}, and $V_0$ a \emph{simple component} when $C\nmid K$.
The componentwise implication can fail for a repeated factor
\cite[Theorem~6.18]{II}. For plane symbols without linear factors,
the 3SC on the whole variety forces every component to be simple.

\subsection{Irreducible symbols}
The first result settles Conjecture~\ref{conj:main} for constant cofactors.

\begin{theorem}[Theorem~\ref{b:thm:main}]\label{thm:intro-main}
Let $P$ be an irreducible even polynomial on $\C^s$, $s\ge2$. If $P$ satisfies
the \textup{3SC} on $V(P)$, then $P(0)=0$ and $P$ satisfies the $N$\textup{SC}
on $V(P)$ for every $N\ge3$.
\end{theorem}

There is no bound on the degree or genus in the hypotheses. More generally,
the 3SC on any nonempty full zero set forces $P(0)=0$
(Theorem~\ref{b:thm:constant}). Under the same hypothesis, if the zero set
contains an affine hyperplane, it also contains the parallel hyperplane
through the origin
(Corollary~\ref{b:cor:hyperplane}). The proof of the higher conditions has two parts.

\smallskip
\noindent\emph{Counting zeros and poles.}
In Section~\ref{a:sec:statements} we work with $P=CK$, where $V=V(C)=-V$
and $C$ is not a cylinder. Fix general $p_2,\ldots,p_N\in V$ and restrict
$F(q)=S_N[P](q,p_2,\ldots,p_N)$ to a curve $\Gamma\subset V$.
At a resonance $C(q-\varepsilon p_j)=0$, $\varepsilon=\pm1$, the fusion
identity of Lemma~\ref{p:lem:fusion} relates $F(q)$ to $S_{N-1}[P]$ with
the fused momentum $q-\varepsilon p_j$. If $P(q+\varepsilon p_j)=0$ also,
every term of $F(q)$ vanishes.

For $s\ge3$, take $\Gamma$ to be an irreducible component of a plane section
as in Theorem~\ref{a:thm:B}(a). Under conditions \textup{(R1)} and
\textup{(R2)} of Definition~\ref{a:def:triples}, the translated factors
$C(q-\varepsilon p_j)$ have simple, pairwise disjoint zeros for general data.
Fusion and induction give at least $2(N-1)\pi(\Gamma)$ zeros of $F$ if it is
nonzero, against at most $N(\pi(\Gamma)+\pi_K(\Gamma))$ poles. Here $\pi$ and
$\pi_K$ count the affine zeros of general translates of $C$ and $K$ on the
smooth model of $\Gamma$. Thus $\pi(\Gamma)>2\pi_K(\Gamma)$ suffices for the
induction. In the plane one must account separately for $q=0$ and
$q=\pm p_j$.

\smallskip
\noindent\emph{Resonant triples.}
For irreducible symbols we derive the required geometric conditions from
the 3SC after reducing the number of variables and treating cones separately.

\begin{theorem}[Theorem~\ref{b:thm:triples}]\label{thm:intro-triples}
Let $P$ be irreducible, even and nonhomogeneous, with $P(0)=0$, and suppose
that $P$ is not a cylinder. Assume the \textup{3SC} on $V=V(P)$ and write
$Q$ for the quadratic part of $P$. If $(a,b)$ lies on a principal component
of the variety of additive triples \textup{(}Definition~\textup{\ref{a:def:triples})}
and $b\in V_\sm$, then for every $v\in T_bV$,
\begin{equation}\label{eq:intro-id}
 P(a-b)P(a+2b)Q(v)=P(2b)\,DP(a)[v]\,DP(a+b)[v].
\end{equation}
On each principal component the tangent hyperplanes at a general triple
are pairwise nonparallel, and none of $P(a-b)$, $P(2a+b)$ and $P(a+2b)$
vanishes identically.
\end{theorem}

Equation~\eqref{eq:intro-id} comes from the quadratic term of an expansion
at a resonant triple. The cubic and quartic terms exclude parallel tangent
hyperplanes at general triples. A lattice argument excludes the case in
which all three differences vanish under $P$. The identity also bounds the
rank of $Q$ on a general tangent hyperplane (Corollary~\ref{b:cor:rank}).

\subsection{Components through the origin}
The number of \emph{essential variables} of $C$ is the least number of linear forms
in which $C$ can be expressed as a polynomial. Both parts of the following theorem
allow an arbitrary cofactor at the outset.
\begin{theorem}[Theorems~\ref{d:thm:essential} and~\ref{g:thm:class}]\label{thm:intro-origin}
Let $P$ be a nonzero even polynomial with $P(0)=0$. Let $C$ be a simple
irreducible factor of $P$ with $C(0)=0$, and suppose that $V_0=V(C)$
is neither a hyperplane nor a cone. Assume that $P$ satisfies the
\textup{3SC} on $V_0$.
\begin{enumerate}
\item[\textup{(a)}] If the origin is a smooth point of $V_0$, or a double point at which the
quadratic part of $C$ has rank at most two, then $C$ has exactly two essential variables.
\item[\textup{(b)}] If $C$ has at least three essential variables, then it has exactly three. After an invertible linear
change of the coordinates, $P$ and $C$ are constant multiples of one of the polynomials
\[
X^4-4XT+3Y^2,\qquad X^6-5X^3T-5T^2+9XZ,\qquad X^3T-3X^2-TY,
\]
and $P$ satisfies the $N$\textup{SC} on $V(P)$ for every $N\ge3$.
\end{enumerate}
\end{theorem}

The first model is the Kadomtsev--Petviashvili polynomial. The other two,
$\mathsf E_6$ and $\mathsf E_2$, are related to the BKP hierarchy
\cite[Section~9.6 and Remark~9.17(i)]{II}. After removing inessential
variables, the three zero sets are the difference surfaces
$\overline{\Gamma-\Gamma}$ of the curves
\[
 (t,t^2,t^3),\qquad (t,t^3,t^5),\qquad (t,t^{-1},t^3),
\]
in coordinates $(X,Y,T)$, $(X,T,Z)$ and $(X,T,Y)$, respectively.
The original component is the product of the corresponding surface with
$\C^{s-3}$. In part (b), applying a version of \eqref{eq:intro-id} at each
point of a zero-sum triple produces a curve with tangent directions on the
quadratic tangent cone. Multiplicativity of the phase factors along chains
of resonances forces the curve to be rational. The poles and residues of
its differential then leave precisely the three models above.

Together with the cone case \cite[Theorem~3.1]{II}, this settles the conjecture
for components through the origin with at least three essential variables.
For the remaining components, the form of the cofactor matters. The following
two results illustrate this dependence.
\begin{theorem}[Theorem~\ref{d:thm:reflection} and Corollary~\ref{g:cor:onevariable}]\phantomsection\label{thm:intro-D}
\begin{enumerate}
\item[\textup{(a)}] Let $C$ be irreducible with $C(0)=0$, and suppose that $V=V(C)$ is not a
hyperplane and that $V\neq-V$. If $P=C(x)\,C(-x)$ satisfies the \textup{3SC} on $V$, then it
satisfies the $N$\textup{SC} on $V\cup(-V)$ for every $N\ge3$.
\item[\textup{(b)}] Let $C$ be an irreducible even polynomial on $\C^s$, $s\ge2$,
with $C(0)=0$. Let $\ell$ be a nonzero linear form and $f$ a nonzero
polynomial in one variable such that $P=Cf(\ell)$ is even. If $P$ satisfies
the \textup{3SC} on $V(C)$, then $f$ is constant and $P$ satisfies the
$N$\textup{SC} on $V(P)$ for every $N\ge3$.
\end{enumerate}
\end{theorem}

In part (a) we count zeros on the smooth projective model of the plane curve
obtained from $V(C)$ after eliminating inessential variables. The two signs
give different contributions. Part (b) excludes a nonconstant cofactor
depending on one linear form, even when that form involves variables
absent from $C$. The plane case is Theorem~\ref{d:thm:onevariable}.

\subsection{Linear cofactors and unions of components}
When $C$ is odd, the even polynomials of least degree divisible by $C$ are
the products $\ell C$ with $\ell$ a nonzero linear form. They include
$u(u^3-v)$ and $v(u^3-v)$, the symbols of the Korteweg--de Vries and Ito
equations.

\begin{theorem}[Theorem~\ref{c:thm:general}]\label{thm:intro-linear}
Let $C$ be a nonlinear irreducible odd polynomial on $\C^s$, and let $\ell$
be a nonzero linear form. If $P=\ell C$ satisfies the \textup{3SC} on $V(C)$,
then $C$ has exactly two essential variables and $P$ satisfies the
$N$\textup{SC} on $V(P)$ for every $N\ge3$.
\end{theorem}

For a plane curve the proof treats two families of identities simultaneously,
one with all momenta on $V(C)$ and one with a single momentum in $\ker\ell$.
When a general line parallel to $\ker\ell$ meets the curve only once, a
direct sign sum reduces the second family to the first. If $\ell$ is
independent of the two linear forms defining $C$, the freedom to vary
$\ell$ forces $P=z(u^3-v)$ in suitable linear coordinates.

For a general cofactor we distinguish \emph{simple resonances},
$P(q-p)=0\ne P(q+p)$, and \emph{double resonances}, where both values vanish.
In the first case fusion can propagate the conditions to the closure of a
family of differences. In the second case every summand already vanishes.
In our lower bound, a double resonance contributes the smaller of the two
orders of vanishing.

\begin{theorem}[Theorems~\ref{e:thm:prop}, \ref{e:thm:plane} and
Corollary~\ref{f:cor:one}]\label{thm:intro-unions}
Let $P$ be a nonconstant even polynomial.
\begin{enumerate}
\item[\textup{(a)}] Let $\cW\subset V(P)$ be closed and carry all $N$\textup{SC}.
For a simple resonant set $E\subset\cW^2$ put
$V_E=\overline{\{q-p:(q,p)\in E\}}$. If $E$ is in general position with
respect to $V_E$ and every component of $\cW$ in the sense of
Definition~\ref{e:def:resonant}, then $\cW\cup V_E$ carries all $N$\textup{SC}.
\item[\textup{(b)}] Suppose $P$ is a polynomial in two variables without
linear factors and satisfies the \textup{3SC} on the whole of $V(P)$.
Then $P$ is squarefree, $\ord_0P=2$, and $P$ satisfies the $N$\textup{SC}
on $V(P)$ for every $N\ge3$.
\item[\textup{(c)}] Suppose $P$ is a plane symbol with $P(0)=0$. Let $V_0=-V_0$
be a simple nonlinear component carrying the \textup{3SC}. Assume that
neither $2V_0$ nor any nonzero translate of $V_0$ is a component of $V(P)$.
For general $p\in V_0$, consider only zeros $q\in V_0\setminus\{0,p\}$ of
$g_p=P(\cdot-p)|_{V_0}$, counted with their orders on the normalization.
Assume that every such zero with $q-p\notin V_0$ is a double resonance,
meaning that $P(q+p)=0$, and that $g_p$ and $g_{-p}$ have the same order
at each double resonance.
Let $s_0$ and $d_0$ count simple and double resonances, respectively, with
these multiplicities, and let $e_0$ be the multiplicity of the origin on
$V_0$ (zero if the origin is absent). If $4+2s_0>e_0+d_0$, then $V_0$
carries the $N$\textup{SC} for every $N\ge3$.
\end{enumerate}
\end{theorem}

Part (a) reaches a whole component $V'$ precisely when the differences in
the chosen family are dense in $V'$. In part (b) the 3SC on mixed triples
rules out translations and dilations by two between components. To exclude
repeated factors we derive an identity by colliding two momenta. At infinity
it constrains the projections of a putative repeated component so strongly
that only a hyperbola remains. A comparison of extremal weights excludes
this last case. Part (c) applies, for instance, to the family
$W[\alpha u+\beta v(uv+2)]$ with $W=u^2v+u+v$ from
\cite[Proposition~9.25]{II}. Theorem~\ref{f:thm:double} gives the more
general count for a union of components.

\subsection{Earlier work and scope}
Satsuma \cite{Satsuma1976} constructed the $N$-soliton solution of the
Kadomtsev--Petviashvili equation using Hirota's method. Newell and Zeng
\cite{NewellZeng1986} studied the conditions for general symbols.
Ma proved the $N$SC for the $(2+1)$-dimensional Korteweg--de Vries,
Kadomtsev--Petviashvili and Hirota--Satsuma--Ito equations
\cite[Section~3]{Ma2020} and for two classes of $(1+1)$-dimensional
equations \cite[Section~3.2]{Ma2022} by comparing degrees after accounting
for zeros at coincident momenta.

Ma \cite[(3.19) and (3.28)]{Ma2022} reported the 3SC for the two families
\[
 \begin{aligned}
 P_1(x,t)&=ax^4+bx^3t+cx^2+dxt+et^2,\qquad e\ne0,\\
 P_2(x,t)&=x^6+ax^4+5x^3t+bx^2+cxt-5t^2,
 \end{aligned}
\]
and left the higher conditions unresolved in that paper. Earlier results
now give all the $N$-soliton conditions for both families. For $P_1$ with
$b\ne0$, the coordinates $X=x$, $T=ax+bt$ give
\[
 X^3T+\left(c-\frac{ad}{b}+\frac{a^2e}{b^2}\right)X^2
 +\left(\frac d b-\frac{2ae}{b^2}\right)XT+\frac e{b^2}T^2.
\]
For $P_2$, setting $X=x$, $T=t+ax/5$ gives
\[
 X^6+5X^3T-5T^2+
 \left(b-\frac{ac+a^2}{5}\right)X^2+(c+2a)XT.
\]
These are members of the families $B$ and $D$, respectively, in
\cite[Section~9.5]{II}. Proposition~9.14 of \cite{II} applies for all
parameter values. If $b=0$ and $a\ne0$, then $P_1$ is a linear
substitution into the Kadomtsev--Petviashvili polynomial, up to scale.
Indeed, take $X=x$, $Y=\eta t$ and $T=-(cx+dt)/(4a)$, with
$\eta^2=e/(3a)$. Then $P_1=a(X^4-4XT+3Y^2)$, so
\cite[Theorem~9.18]{I} and \cite[Lemma~2.1]{II} apply.
If $a=b=0$, the zero set of $P_1$ consists of at most two lines through
the origin. Among any three momenta two lie on the same line, so every
summand vanishes for $N\ge3$.

For the irreducible members of both families, Theorem~\ref{thm:intro-main}
gives a uniform deduction of the higher conditions from the 3SC without
a parametrization. Our count uses resonant pairs on algebraic curves in
$V(P)$. The componentwise conjecture, earlier forms of the fusion identity
and results for polynomial graphs appear in \cite{I,II}.

The distinction between a component and the whole variety is essential.
The 3SC on a single plane curve with an arbitrary cofactor need not give
the mixed triples required in Theorem~\ref{thm:intro-unions}(b).
Conjecture~\ref{conj:main} remains open in this generality.

\subsection{Organization}
Section~\ref{p:sec:prelim} collects the algebraic identities and facts about
curves used below. Sections~\ref{a:sec:statements} and~\ref{b:sec:statements}
give the counting argument and the proof for irreducible symbols.
Sections~\ref{d:sec:statements} and~\ref{g:sec:class} treat components through
the origin. Sections~\ref{c:sec:statements} and~\ref{e:sec:statements}
deal with linear cofactors, unions of components and the full plane variety.
Section~\ref{sec:examples} gives examples and Section~\ref{sec:remains}
discusses open questions.

References to \cite{I} and \cite{II} use the numbering of
arXiv:2611.04953v1 and arXiv:2611.22194v1, respectively.

\section{Preliminaries}\label{p:sec:prelim}
\subsection{Notation}\label{p:subsec:notation}
We work over $\C$. An open set is Zariski open unless we specify the analytic topology.
A property holds at a \emph{general point} of a variety if it holds on a dense open subset.
We write $\N=\{0,1,\ldots\}$ and adopt the convention $\ord_\nu 0=+\infty$ for every order of vanishing.

For a nonzero polynomial $G$ on $\C^s$, let $V(G)$ be its zero set, $\ord_0G$ its order of
vanishing at the origin, and $G_{\min}$ its nonzero homogeneous part of lowest degree. We write
$DG(a)$ for the differential at $a$, $D_uG$ for the derivative in the direction $u$, and
$D^2G(a)[v,v']$ for the second differential. We call $G$ a \emph{cylinder} if $D_uG=0$ for some
$u\ne0$. The number of \emph{essential variables} of $G$ is $s-\dim\{u:D_uG=0\}$. This is
the least number of linear forms needed to express $G$ as a polynomial. We call $V(G)$ a
\emph{cone} if $G$ is homogeneous. A \emph{linear form} is homogeneous of
degree one. A \emph{linear factor} means any factor of total degree one,
including an affine linear factor with nonzero constant term.

Throughout, $P$ is a nonzero even polynomial, so $P(-x)=P(x)$ under simultaneous sign reversal.
We denote its homogeneous part of degree two by $Q$. The polynomials $S_N[P]$ are defined by
\eqref{eq:SN-intro}. In particular, $S_1[P]=2P$ and $S_2[P]\equiv0$. For $V\subseteq V(P)$, we say
that $P$ \emph{satisfies the $N$SC on} $V$ if $S_N[P]$ vanishes on $V^N$, including all diagonals.
For any linear map $A$ into $\C^s$, substitution in \eqref{eq:SN-intro} gives
\[
 S_N[P\circ A](z_1,\dots,z_N)=S_N[P](Az_1,\dots,Az_N)
\]
as in \cite[Lemma~2.1]{II}.

Two momenta $p,q\in V(P)$ are \emph{in resonance} if $P(q-p)=0$. We call the resonance
\emph{simple} if $P(q+p)\neq0$ and \emph{double} if $P(q+p)=0$. For a simple resonance, the
two-soliton phase factor $-P(q-p)/P(q+p)$ vanishes and $q-p$ is the fused momentum
\cite[Section~9.8]{II}. This terminology concerns the two signs and imposes no condition
on the orders of the zeros.

\begin{lemma}\label{p:lem:F}
Let $P$ be an even polynomial, $N\ge2$ and $p_2,\dots,p_N\in\C^s$, and put
$F(q):=S_N[P](q,p_2,\dots,p_N)$.
\begin{enumerate}
\item[\textup{(i)}] With $w_\sg:=\sum_{j\ge2}\sg_jp_j$ and numbers $c_\sg$ which do not depend on $q$,
\[
F(q)=\sum_{\sg\in\{\pm1\}^N}c_\sg\,P(q+\sg_1w_\sg)\prod_{j=2}^NP(q-\sg_1\sg_jp_j).
\]
Thus every summand is a constant multiple of a product of $N$ functions $q\mapsto P(q+w)$.
\item[\textup{(ii)}] $S_N[P]$ is symmetric in its arguments, and changing the sign of one argument
multiplies it by $(-1)^{N-1}$.
\end{enumerate}
\end{lemma}
\begin{proof}
(i) Since $P$ is even, $P(\sg_1q+w_\sg)=P(q+\sg_1w_\sg)$ and
$P(\sg_1q-\sg_jp_j)=P(q-\sg_1\sg_jp_j)$. The remaining factors
$\prod_{j\ge2}\sg_1\sg_j\prod_{2\le j<k}\sg_j\sg_kP(\sg_jp_j-\sg_kp_k)$ form $c_\sg$. (ii) The
symmetry is clear. Replacing $p_i$ by $-p_i$ and $\sg_i$ by $-\sg_i$ leaves the arguments of $P$
unchanged and changes the sign of the $N-1$ factors $\sg_i\sg_j$, $j\neq i$.
\end{proof}

For each $j\ge2$, the factor indexed by $(1,j)$ in a summand of $S_N[P](q,p_2,\dots,p_N)$
is, up to sign, either $P(q-p_j)$ or $P(q+p_j)$.

\subsection{Fusion}\label{p:subsec:fusion}
In this subsection $P$ is an arbitrary even polynomial on $\C^s$.
\begin{lemma}[Fusion]\label{p:lem:fusion}
Let $N\ge3$, $p_1,\dots,p_N\in\C^s$, $r:=p_1-p_2$, and for $q\in\C^s$ put
\begin{align*}
\beta(q)&:=P(r+q)\,P(p_1-q)\,P(p_2+q)+P(r-q)\,P(p_1+q)\,P(p_2-q),\\
\beta'(q)&:=P(p_1+p_2+q)\,P(p_1-q)\,P(p_2-q)+P(p_1+p_2-q)\,P(p_1+q)\,P(p_2+q).
\end{align*}
\begin{enumerate}
\item[\textup{(i)}] $S_3[P](p_1,p_2,q)=2\,P(p_1+p_2)\,\beta(q)+2\,P(p_1-p_2)\,\beta'(q)$.
\item[\textup{(ii)}] In the ring of polynomials in the coordinates of $p_1,\dots,p_N$ the difference
\begin{multline*}
\prod_{j=3}^NP(r-p_j)\cdot S_N[P](p_1,\dots,p_N)\\
-(-1)^{N-1}P(p_1+p_2)\prod_{j=3}^NP(p_1-p_j)\,P(p_2+p_j)\cdot S_{N-1}[P](r,p_3,\dots,p_N)
\end{multline*}
belongs to the ideal generated by $P(p_1-p_2)$, $\beta(p_3),\dots,\beta(p_N)$.
\item[\textup{(iii)}] \textup{(\cite[Lemma~9.21(iii)]{II})} If $P(0)=0$, then, with $S_1[P](p)=2P(p)$,
\[
S_N[P](p_1,p_1,p_3,\dots,p_N)=2(-1)^{N-1}P(2p_1)\prod_{j\ge3}P(p_1-p_j)\,P(p_1+p_j)\cdot
S_{N-2}[P](p_3,\dots,p_N).
\]
\end{enumerate}
\end{lemma}
Here $\beta=\beta_{(r,\,p_2,\,-p_1)}$ in the notation of Section~\ref{p:subsec:triples}.
The ideal membership in (ii) records the remainder before any specialization of the momenta.
When $P(p_1-p_2)=0$, part (i) reduces to \cite[Lemma~9.21(i)]{II}. If in addition
$\beta(p_j)=0$ for all $j\ge3$, the two products in (ii) agree, as in \cite[Lemma~9.21(ii)]{II}.
\begin{proof}
We follow the proof of \cite[Lemma~9.21]{II}. The summands of $S_N$ with $\sg_1=\sg_2$ contain the
factor $P(p_1-p_2)$. Let $\sg_1=\tau=-\sg_2$. The factor of the pair $(1,2)$ is $-P(p_1+p_2)$, and
for $j\ge3$ the product of the factors of the pairs $(1,j)$, $(2,j)$ is $g_j(\tau\sg_j)$ with
$g_j(\rho):=-P(p_1-\rho p_j)P(p_2+\rho p_j)$. By the definition of $\beta$,
$P(r+p_j)g_j(1)+P(r-p_j)g_j(-1)=-\beta(p_j)$, hence
\[
P(r-p_j)\,g_j(\rho)=g_j(1)\,\rho\,P(r-\rho p_j)-\tfrac{1-\rho}{2}\,\beta(p_j)\qquad(\rho=\pm1).
\]
For $\rho=\tau\sg_j$ the first term on the right is $g_j(1)$ times the factor $\tau\sg_jP(\tau
r-\sg_jp_j)$ of the pair formed by $r$ and $p_j$ in $S_{N-1}[P](r,p_3,\dots,p_N)$. Multiplying the
summand of $S_N$ for $(\tau,-\tau,\sg_3,\dots,\sg_N)$ by $\prod_{j\ge3}P(r-p_j)$ and expanding the
product over $j$, we obtain $-P(p_1+p_2)\prod_jg_j(1)$ times the summand of $S_{N-1}$ for
$(\tau,\sg_3,\dots,\sg_N)$, plus terms which contain some $\beta(p_j)$. Since
$\prod_{j\ge3}g_j(1)=(-1)^{N-2}\prod_{j\ge3}P(p_1-p_j)P(p_2+p_j)$, this proves (ii).

For (i), take $N=3$ and $p_3=q$. The two summands with $\sg_1=1=-\sg_2$ add up to
\[
 -P(p_1+p_2)\,[P(r+q)g_3(1)+P(r-q)g_3(-1)]=P(p_1+p_2)\beta(q).
\]
The summands for $\sg$ and $-\sg$ are equal. Replacing $p_2$ by $-p_2$ gives the contribution
from the terms with $\sg_1=\sg_2$.
For (iii), set $p_2=p_1$. Only the opposite signs can contribute, and then $r=0$ and
$g_j(1)=g_j(-1)=-P(p_1-p_j)P(p_1+p_j)$. Summing over $\tau$ gives the factor $2$,
and the sum over the remaining signs is $S_{N-2}[P]$.
\end{proof}

\begin{lemma}[Local fusion]\label{p:lem:local}
Let $\Gamma\subset\C^s$ be an irreducible affine curve, $X$ its normalization, $x_0\in X$, and
$p_2,\dots,p_N\in\C^s$ with $N\ge3$. Put $g(q):=P(q-p_2)$ for $q\in\Gamma$ and suppose that
\begin{enumerate}
\item[\textup{(a)}] $S_3[P](q,p_2,p_k)=0$ for all $q\in\Gamma$ and $k=3,\dots,N$,
\item[\textup{(b)}] The function $q\mapsto S_{N-1}[P](q-p_2,p_3,\dots,p_N)$ is divisible by $g$ in
the local ring $\cO_{X,x_0}$, and
\item[\textup{(c)}] $P(q+p_2)$ and $P(q-p_2-p_k)$, $k=3,\dots,N$, do not vanish at $x_0$.
\end{enumerate}
Then $q\mapsto S_N[P](q,p_2,\dots,p_N)$ is divisible by $g$ in $\cO_{X,x_0}$. In particular, its order
at $x_0$ is at least $\ord_{x_0}g$.
\end{lemma}
\begin{proof}
Apply Lemma~\ref{p:lem:fusion} with $p_1=q$. By (i) and (a), $2P(q+p_2)\beta(p_k)=-2g\,\beta'(p_k)$ on
$\Gamma$, so $\beta(p_k)\in g\,\cO_{X,x_0}$ by (c). By (ii) and (b),
$\prod_{k\ge3}P(q-p_2-p_k)\cdot S_N[P](q,p_2,\dots,p_N)\in g\,\cO_{X,x_0}$, and the product is a
unit by (c).
\end{proof}
Condition (b) holds, for instance, if the polynomial $x\mapsto S_{N-1}[P](x,p_3,\dots,p_N)$ is
divisible by a polynomial $G(x)$ such that $G(q-p_2)$ and $g$ generate the same ideal of
$\cO_{X,x_0}$. The local argument preserves the full order of a zero of $g$. This is useful when
the transversality condition \textup{(R1)} of Definition~\ref{a:def:triples}, used in
Lemma~\ref{a:lem:simple}, is unavailable.

\subsection{Zero-sum triples}\label{p:subsec:triples}
For $x\in(\C^s)^3$ and $q\in\C^s$ put
\[
\beta_x(q):=\prod_{m=1}^3P(q+x_m)+\prod_{m=1}^3P(q-x_m).
\]
\begin{lemma}\label{p:lem:beta}
Let $P$ be an even polynomial on $\C^s$, and let $x_1,x_2,x_3\in V(P)$ with $x_1+x_2+x_3=0$. Then for
$\{i,j,k\}=\{1,2,3\}$ and all $q$,
\[
S_3[P](-x_k,x_j,q)=2\,P(x_j-x_k)\,\beta_x(q).
\]
Consequently, if $P$ satisfies the \textup{3SC} on a set $V\subset V(P)$, $x_1,x_2,x_3\in V$ and
$x_1+x_2+x_3=0$, then $P(x_i-x_j)\,\beta_x=0$ on $V$ for all $i\neq j$. If $\cZ'$ is an irreducible
set of such triples on which the three functions $P(x_i-x_j)$ do not all vanish identically, then
$\beta_x$ vanishes on $V$ for every $x\in\cZ'$.
\end{lemma}
\begin{proof}
Apply Lemma~\ref{p:lem:fusion}(i) with $p_1=-x_k$, $p_2=x_j$. Then $r=x_i$, $P(r)=0$ and
$p_1+p_2=x_j-x_k$. Evenness gives $\beta(q)=\beta_x(q)$. For $x_1,x_2,x_3,q\in V$,
Lemma~\ref{p:lem:F}(ii) gives $S_3[P](-x_k,x_j,q)=S_3[P](x_k,x_j,q)=0$. Finally,
$\{x\in\cZ':\beta_x|_V=0\}$ is closed and contains the dense subset where at least one
$P(x_i-x_j)$ is nonzero.
\end{proof}

\begin{lemma}[Expansion at $-x_i$]\label{p:lem:expansion}
Let $P$ be an even polynomial on $\C^s$, let $x_1+x_2+x_3=0$, $\{i,j,k\}=\{1,2,3\}$,
$P(x_j)=P(x_k)=0$, and let $q(t)=-x_i+tv+O(t^2)$ be an analytic arc. Then
\[
\beta_x(q(t))=P(0)\,P(x_j-x_i)\,P(x_k-x_i)+O(t).
\]
If $P(0)=0$, then
\[
\beta_x(q(t))=t^2\Bigl[P(x_j-x_i)\,P(x_k-x_i)\,Q(v)+P(2x_i)\,DP(x_j)[v]\,DP(x_k)[v]\Bigr]+O(t^3).
\]
If $P(x_j-x_i)=0$, then
\[
\beta_x(q(t))=t\,P(0)\,P(x_k-x_i)\,DP(x_j-x_i)[v]+O(t^2).
\]
\end{lemma}
\begin{proof}
Put $\varepsilon:=q(t)+x_i=tv+O(t^2)$. Since $-x_i-x_j=x_k$ and $-x_i-x_k=x_j$,
\[
\beta_x(q)=P(\varepsilon)\,P(x_j-x_i+\varepsilon)\,P(x_k-x_i+\varepsilon)
+P(2x_i-\varepsilon)\,P(x_k+\varepsilon)\,P(x_j+\varepsilon),
\]
where we used that $P$ is even. Now $P(x_k+\varepsilon)=t\,DP(x_k)[v]+O(t^2)$ and
$P(x_j+\varepsilon)=t\,DP(x_j)[v]+O(t^2)$, so the second product is
$t^2P(2x_i)DP(x_k)[v]DP(x_j)[v]+O(t^3)$. In the first product, $P(\varepsilon)=P(0)+O(t^2)$ in
general and $P(\varepsilon)=t^2Q(v)+O(t^3)$ if $P(0)=0$, because an even polynomial has no linear
part. Also, $P(x_j-x_i+\varepsilon)=t\,DP(x_j-x_i)[v]+O(t^2)$ if $P(x_j-x_i)=0$.
\end{proof}

\begin{lemma}[Higher orders]\label{p:lem:higher}
Let $P$ be an even polynomial on $\C^s$ with $P(0)=0$, let $x_1+x_2+x_3=0$, $\{i,j,k\}=\{1,2,3\}$,
$P(x_j)=P(x_k)=0$, let $T\subset\C^s$ be a linear subspace on which $DP(x_j)$ and $DP(x_k)$ vanish,
and let $q(t)=-x_i+tv+t^2w+O(t^3)$ be an analytic arc with $v\in T$.
\begin{enumerate}
\item[\textup{(a)}] If $P(x_j-x_i)=0$, then
$\beta_x(q(t))=t^3\,P(x_k-x_i)\,Q(v)\,DP(x_j-x_i)[v]+O(t^4)$.
\item[\textup{(b)}] If $P(x_j-x_i)=P(x_k-x_i)=0$ and $DP(x_j-x_i)[v]=DP(x_k-x_i)[v]=0$, then
\[
\beta_x(q(t))=t^4\,P(2x_i)\,\kappa_j\,\kappa_k+O(t^5),\qquad
\kappa_m:=DP(x_m)[w]+\tfrac12D^2P(x_m)[v,v].
\]
\end{enumerate}
\end{lemma}
\begin{proof}
We use the formula for $\beta_x(q)$ in the proof of Lemma~\ref{p:lem:expansion}, with
$\varepsilon=tv+t^2w+O(t^3)$. Since $DP(x_m)[v]=0$, $P(x_m+\varepsilon)=t^2\kappa_m+O(t^3)$ for
$m=j,k$, so the second product is $t^4P(2x_i)\kappa_j\kappa_k+O(t^5)$. In the first product
$P(\varepsilon)=t^2Q(v)+O(t^3)$. (a) Here $P(x_j-x_i+\varepsilon)=t\,DP(x_j-x_i)[v]+O(t^2)$ and
$P(x_k-x_i+\varepsilon)=P(x_k-x_i)+O(t)$. (b) Here the last two factors of the first product are
$O(t^2)$, so the first product is $O(t^6)$.
\end{proof}

\subsection{Curves at infinity}\label{p:subsec:infinity}
Let $\Gamma\subset\C^s$ be an irreducible closed curve and $X$ its smooth projective model.
The \emph{places at infinity} form the finite nonempty set $X_\infty\subset X$ where at least one
coordinate function has a pole. For a nonzero regular function $f$ on $\Gamma$, let $Z(f)$ count
its zeros on $X\setminus X_\infty$ with multiplicity. The divisor of $f$ on $X$ has degree zero,
so
\begin{equation}\label{a:eq:Z}
Z(f)=-\sum_{\nu\in X_\infty}\ord_\nu f .
\end{equation}
A point of $\Gamma$ at which $f$ vanishes contributes at least one to $Z(f)$. Let $\cK:=\C((t))$ and
$\cO:=\C[[t]]$.

\begin{lemma}\label{p:lem:arcs}
Let $G$ be a polynomial on $\C^s$ which is not a cylinder. If $q\in\cK^s$ and $\partial^\alpha G(q)\in\cO$ for all $\alpha\in\N^s$ \textup{(}including
$\alpha=0$\textup{)}, then $q\in\cO^s$.
\end{lemma}
\begin{proof}
Let $G=\sum_{j=0}^dG_j$ with $G_j$ homogeneous of degree $j$, and for $j\ge1$ let
$\Lambda_j:=\{u\in\C^s:D_uG_j=0\}$. Then $G_j(x+u)=G_j(x)$ for $u\in\Lambda_j$, and
$\bigcap_{j\ge1}\Lambda_j=\{u:D_uG=0\}=0$. Put $M_k:=\bigcap_{j>k}\Lambda_j$ for $0\le k\le d$, so that
$M_d=\C^s$ and $M_0=0$. We show by descending induction that
\[
q\in M_k\otimes\cK+\cO^s\qquad(k=d,d-1,\dots,0).
\]
For $k=0$ this is the assertion. Let $k\ge1$ and $q=\lambda+\varepsilon$ with
$\lambda\in M_k\otimes\cK$, $\varepsilon\in\cO^s$, and let $|\alpha|=k-1$. The polynomial
$\partial^\alpha G_j$ is zero for $j<k-1$, a constant for $j=k-1$, a linear form
$\ell_\alpha:=\partial^\alpha G_k$ for $j=k$, and for $j>k$ it is invariant under the translations by
$M_k\subset\Lambda_j$, so that $\partial^\alpha G_j(\lambda+\varepsilon)=\partial^\alpha
G_j(\varepsilon)\in\cO$. Hence
\[
\ell_\alpha(\lambda)=\partial^\alpha G(q)-\ell_\alpha(\varepsilon)-\partial^\alpha G_{k-1}-\sum_{j>k}\partial^\alpha G_j(\varepsilon)\in\cO
\qquad\text{for all }|\alpha|=k-1 .
\]
The common kernel of the forms $\ell_\alpha$, $|\alpha|=k-1$, is $\Lambda_k$. Indeed,
$\ell_\alpha(u)=\partial^\alpha(D_uG_k)$, and the homogeneous polynomial $D_uG_k$ of degree $k-1$
vanishes if and only if all its derivatives of order $k-1$ vanish. Thus the linear map
$u\mapsto(\ell_\alpha(u))_\alpha$ on $M_k$ has the kernel $M_k\cap\Lambda_k=M_{k-1}$. Choose a
complement $M'$ of $M_{k-1}$ in $M_k$ and write $\lambda=\lambda_1+\lambda_2$ with
$\lambda_1\in M_{k-1}\otimes\cK$, $\lambda_2\in M'\otimes\cK$. The map is injective on $M'$ and
$(\ell_\alpha(\lambda_2))_\alpha=(\ell_\alpha(\lambda))_\alpha$ has entries in $\cO$, so
$\lambda_2\in M'\otimes\cO$, and $q=\lambda_1+(\lambda_2+\varepsilon)\in M_{k-1}\otimes\cK+\cO^s$.
\end{proof}

\begin{lemma}[Exceptional translations]\label{p:lem:exceptional}
Let $\cK:=\C((t))$, let $q\in\cK^s$ be of the form $q=t^{-k}\,(a+O(t))$ with $k\ge1$ and
$a\in\C^s\setminus\{0\}$, and let $G$ be a nonzero polynomial on $\C^s$. Write
\[
G(q+w)=\sum_{j\ge j_0}g_j(w)\,t^j
\]
with polynomials $g_j$ in $w\in\C^s$ and $g_{j_0}\neq0$. Then $D_ag_{j_0}=0$, that is,
$g_{j_0}(w+\tau a)=g_{j_0}(w)$ for all $\tau\in\C$. Consequently, an irreducible hypersurface
$Y\subset\C^s$ on which $g_{j_0}$ vanishes is a cylinder with $Y+\C a=Y$.
\end{lemma}
\begin{proof}
Choose linear coordinates with $a=e_s$. Then the components of $q$ satisfy
$\ord q_s=-k$ and $\ord q_i\ge-k+1$ for $i<s$. Hence $\ord q_s'=-k-1$ and $\ord q_i'\ge-k$ for
$i<s$, where the prime denotes $d/dt$. Put $g(t,w):=G(q+w)\in\cK[w]$. Then
$\partial g/\partial w_i=(\partial_iG)(q+w)$ and
\[
\frac{\partial g}{\partial t}=\sum_{i=1}^s(\partial_iG)(q+w)\,q_i'
=\frac{\partial g}{\partial w_s}\,q_s'+\sum_{i<s}\frac{\partial g}{\partial w_i}\,q_i' .
\]
All coefficients of $g$ and of its derivatives with respect to $w$, as polynomials in $w$, have order
at least $j_0$, and those of $\partial g/\partial t$ have order at least $j_0-1$. Hence the
coefficients of
\[
\frac{\partial g}{\partial w_s}=\frac1{q_s'}\Bigl(\frac{\partial g}{\partial t}-\sum_{i<s}\frac{\partial g}{\partial w_i}\,q_i'\Bigr)
\]
have order at least $\min(j_0-1,\,j_0-k)+k+1=j_0+1$, because $k\ge1$. The coefficient of $t^{j_0}$
on the left is $\partial g_{j_0}/\partial w_s$, so it vanishes. If $g_{j_0}$ vanishes on the
irreducible hypersurface $Y$, then $Y$ is an irreducible component of the hypersurface
$\{g_{j_0}=0\}$, which is invariant under the translations by $\tau a$, $\tau\in\C$. These
translations permute its finitely many components, and the group $(\C,+)$ has no proper subgroup
of finite index, so $Y+\tau a=Y$ for all $\tau$.
\end{proof}
Thus the translation vectors $w$ for which the order of $G(\cdot+w)$ at a place at infinity of a curve
is larger than for general $w$ form a set which is invariant under the translations in the
asymptotic direction $a$ of this place. In two variables it is a finite union of lines parallel to
$a$.

\section{A count at resonant points}\label{a:sec:statements}

\subsection{Setting}
We use the notation of Section~\ref{p:sec:prelim}. Throughout this section $s\ge2$ and
\begin{equation}\label{a:eq:setting}
\begin{gathered}
 C\ \text{is irreducible on }\C^s\ \text{and is not a cylinder},\\
 C(-x)=\pm C(x),\qquad V:=V(C),\qquad P=CK\ \text{even},\qquad K\not\equiv0,\\
 e_0:=\ord_0C,\qquad \eps_0:=\begin{cases}1 &\text{if }P(0)=0,\\0 &\text{otherwise}.\end{cases}
\end{gathered}
\end{equation}
In particular, $V=-V$. Taking $K=1$ gives the case of an irreducible even polynomial $P=C$.

\subsection{Additive triples}
\begin{definition}\label{a:def:triples}
The \emph{variety of additive triples} of $V$ is
\[
\cT:=\{(a,b)\in V\times V:\ a+b\in V\}.
\]
An irreducible component $\cT'$ of $\cT$ is \emph{principal} if its image under the first projection
is dense in $V$ and $\cT'$ is contained neither in $V\times\{0\}$ nor in $\{(a,-a):a\in V\}$.
We use the following two conditions on $V$.
\begin{itemize}
\item[\textup{(R1)}] For every principal component $\cT'$, the covectors $DC(a)$ and $DC(b)$
are linearly independent at a general point $(a,b)$ of $\cT'$.
\item[\textup{(R2)}] For every principal component $\cT'$, one has $C(a-b)\ne0$ at a general
point $(a,b)$ of $\cT'$.
\end{itemize}
\end{definition}
For $s\ge3$ every component of $\cT$ has dimension at least $2s-3>s-1$, so neither excluded
set can contain a component. See also \cite[Proposition~4.5]{II} for triples with independent normals.

For $(a,b)\in\cT$, the momenta $q=a+b$ and $p=a$ lie on $V$, as does $q-p=b$.
By Lemma~\ref{a:lem:triples}, (R2) is equivalent to $C(q+p)=C(2a+b)\ne0$ at a
general point of each principal component. This excludes a second resonance on $V(C)$.
The cofactor can still vanish at $q+p$, giving a double resonance for $P$. For instance,
take $C=uv-1$, $K=uv-3$, $a=(1,1)$ and $b=(\omega,\omega^2)$ with
$\omega^2+\omega+1=0$. Then $a,b,a+b\in V(C)$, whereas $C(2a+b)=2$ and $K(2a+b)=0$.
We use (R1) to prove simplicity of the zeros of $q\mapsto C(q-p)$ on suitable curves in $V$,
away from $0$ and $p$, for general $p\in V$ (Lemma~\ref{a:lem:simple}).

\subsection{The numbers \texorpdfstring{$\pi$}{pi} and \texorpdfstring{$\pi_K$}{pi K}}
Let $\Gamma\subset V$ be an irreducible closed curve. We write $\pi(\Gamma)$ and
$\pi_K(\Gamma)$ for the numbers of zeros of $C(\cdot+w)$ and $K(\cdot+w)$, respectively,
on the normalization of $\Gamma$, counted with multiplicity for general $w\in\C^s$.
Lemma~\ref{a:lem:orders} expresses both numbers in terms of orders at infinity and shows
that $\pi(\Gamma)\ge1$. If $K$ is constant on every translate of $\Gamma$, then
$\pi_K(\Gamma)=0$.

\subsection{Results}
\begin{theorem}\label{a:thm:A}
Let $s\ge2$, and let $P$ be an irreducible even polynomial on $\C^s$ which is not a cylinder and such
that $V=V(P)$ satisfies \textup{(R1)} and \textup{(R2)}. If $P$ satisfies the \textup{3SC} on $V$, then
$P$ satisfies the $N$\textup{SC} on $V$ for every $N\ge3$.
\end{theorem}

\begin{theorem}\label{a:thm:B}
Let $C$, $V$, $P=CK$, $e_0$, $\eps_0$ be as in \eqref{a:eq:setting}. Suppose that $V$ satisfies
\textup{(R1)} and \textup{(R2)} and that $P$ satisfies the \textup{3SC} on $V$.
\begin{enumerate}
\item[\textup{(a)}] Let $s\ge3$, and suppose that there is a two-dimensional linear subspace
$\Pi_0\subset\C^s$ such that, for all $x$ in a dense open subset of $\C^s$ and every irreducible
component $\Gamma$ of $V\cap(x+\Pi_0)$,
\begin{equation}\label{a:eq:hypB-a}
\pi(\Gamma)>2\,\pi_K(\Gamma).
\end{equation}
Then $P$ satisfies the $N$\textup{SC} on $V$ for every $N\ge3$. The hypothesis \eqref{a:eq:hypB-a} holds if
$K$ is constant on the planes $x+\Pi_0$, in particular if $K$ is a polynomial in at most $s-2$ linear
forms.
\item[\textup{(b)}] Let $s=2$, and suppose that
\begin{equation}\label{a:eq:hypB-b}
2\,\pi(V)+12\,\eps_0>9\,e_0+4\,\pi_K(V).
\end{equation}
Then $P$ satisfies the $N$\textup{SC} on $V$ for every $N\ge3$.
\end{enumerate}
\end{theorem}
Theorem~\ref{a:thm:A} follows from Theorem~\ref{a:thm:B} with $K=1$. In two variables
we also use \cite[Corollary~5.2]{II} to show that $e_0=2$ when $0\in V$.
The counts in Sections~\ref{a:sec:proof3} and~\ref{a:sec:proof2} require no assumption on $P(0)$.

\begin{proposition}[Criteria for (R1) and (R2)]\label{a:prop:gauss}
Let $s\ge3$.
\begin{enumerate}
\item[\textup{(a)}] Let $\cT'$ be a principal component of $\cT$ which contains a point $(a,b)$ at
which the three covectors $DC(a)$, $DC(b)$, $DC(a+b)$ are linearly independent. Then the conditions
in \textup{(R1)} and \textup{(R2)} hold for $\cT'$. In particular, $V$ satisfies \textup{(R1)} and
\textup{(R2)} if every principal component contains such a point.
\item[\textup{(b)}] If at some point $x$ of $V$ with $DC(x)\neq0$ the restriction of the quadratic
form $D^2C(x)$ to the tangent space $\ker DC(x)$ has rank at least two, then $V$ satisfies
\textup{(R1)}.
\end{enumerate}
\end{proposition}
Part (a) uses the hypothesis of \cite[Proposition~4.5]{II}, namely the existence of a triple
with independent normals. In the plane three covectors are always dependent, so a separate
argument is needed. In (b) the Gauss map of $V$ has rank at least two. When $s=3$ this
excludes precisely the developable surfaces. Equivalently, the bordered Hessian matrix
$\bigl(\begin{smallmatrix}D^2C(x)&DC(x)^{\mathsf T}\\ DC(x)&0\end{smallmatrix}\bigr)$
has rank at least four at $x$ (Section~\ref{a:sec:gauss}).

\begin{corollary}\label{a:cor:independent}
Let $s\ge3$, and let $P$ be an irreducible even polynomial on $\C^s$ which is not a cylinder. Suppose
that every principal component of the variety of additive triples of $V(P)$ contains a triple
$a,b,a+b$ at which the differentials of $P$ are linearly independent. If $P$ satisfies the
\textup{3SC} on $V(P)$, then it satisfies the $N$\textup{SC} on $V(P)$ for every $N\ge3$.
\end{corollary}

\begin{proposition}[Examples]\label{a:prop:examples}
The Kadomtsev--Petviashvili polynomial $X^4-4XT+3Y^2$ and the polynomials $X^3T+aX^2+TY$ $(a\neq0)$
and $X^6+5X^3T-5T^2+XY$ of Hietarinta's list are even, irreducible and not cylinders, and their
dispersion varieties satisfy \textup{(R1)} and \textup{(R2)}. For $P=u\,(u^3-v)$ and $P=u\,(u^5-v)$,
with $C$ the second factor, the curve $V(C)$ satisfies \textup{(R1)}, \textup{(R2)}, and the
inequality \eqref{a:eq:hypB-b} holds.
\end{proposition}
We prove the proposition in Sections~\ref{a:subsec:surfaces} and~\ref{a:subsec:cofactor-examples}.
The soliton conditions of every order are known for all five examples. See
\cite[Theorems~5.7 and~9.18]{I} for the two graphs and the Kadomtsev--Petviashvili polynomial,
and \cite[Proposition~9.14]{II} for the other two surfaces. Theorems~\ref{a:thm:A}
and~\ref{a:thm:B} give a uniform derivation of the higher conditions on these components from
the 3SC. For an irreducible $P$ in the present setting, the 3SC itself implies (R1) and (R2)
whenever $V$ is not a cone (Theorems~\ref{b:thm:triples} and~\ref{b:thm:constant}).

\begin{remark}[Scope]\label{a:rem:scope}
(i) \emph{Cylinders.} A nonconstant cylinder has the form $P=P'\circ\lambda$, where
$\lambda\colon\C^s\to\C^{s'}$ is a surjective linear map with $s'<s$ and $P'$ is not a cylinder.
Since $S_N[P]=S_N[P']\circ\lambda^{\times N}$ \cite[Lemma~2.1]{II}, the conditions for $P'$
pull back to the corresponding conditions for $P$.

(ii) \emph{Independence of the hypotheses.} For a nondegenerate quadratic form $P$ in three
variables all $N$SC hold on $V(P)$ \cite[Theorem~3.1]{II}, while
$\cT=\overline{\{(a,\lambda a):a\in V(P),\ \lambda\in\C\}}$ and both (R1) and (R2) fail
(Section~\ref{a:subsec:flat}). Conversely, (R1) and (R2) only concern $V$. The quintic graph
$V(u^5-v)$ satisfies both conditions (Section~\ref{a:subsec:cofactor-examples}), but
$v\,(u^5-v)$ fails the 3SC on it \cite[Theorem~7.3]{II}.

(iii) \emph{Cofactors.} The proof of Theorem~\ref{a:thm:B} bounds the poles contributed by
$K$ without counting the additional zeros arising from $K(q\mp p_j)$. This gives
\eqref{a:eq:hypB-a} and \eqref{a:eq:hypB-b}. The latter inequality restricts the size of
the cofactor on a plane curve (Section~\ref{a:subsec:cofactor-examples}).

(iv) \emph{Components with $V\neq-V$} are treated separately in Section~\ref{d:sec:reflection} for reflection pairs.
\end{remark}

\subsection{Translations and orders at infinity}\label{a:sec:prelim}
We first determine which translates of $V$ lie in $V(P)$. We then
bound the pole orders of the translated factors on curves in $V$.
\subsubsection{Translations}\label{a:subsec:translations}
\begin{lemma}\label{a:lem:translations}
Assume \eqref{a:eq:setting}.
\begin{enumerate}
\item[\textup{(i)}] If $u\neq0$, then $V+u\neq V$, and $V\cap(V+u)$ has dimension at most $s-2$.
\item[\textup{(ii)}] The set $R_0:=\{r\in\C^s:\ V+r\subset V(P)\}$ is finite, $R_0=-R_0$, and $0\in R_0$.
\item[\textup{(iii)}] If $s=2$, then $C(2p)\neq0$ for general $p\in V$.
\end{enumerate}
\end{lemma}
\begin{proof}
(i) If $V+u=V$, the polynomial $C(x-u)$ vanishes on $V$, so $C$ divides it, and $C(x-u)=C(x)$
because the two polynomials have the same top homogeneous part. Then $C(x-ku)=C(x)$ for all
$k\in\Z$, so for each $x$ the polynomial $t\mapsto C(x-tu)-C(x)$ has infinitely many zeros and
vanishes. Hence $C$ is a cylinder unless $u=0$. For $u\neq0$ the irreducible hypersurfaces $V$ and
$V+u$ are distinct. (ii) If $r\in R_0$, then $V+r$ is an irreducible component of $V(P)$. There are
finitely many components, and $V+r=V+r'$ implies $r=r'$ by (i). $R_0=-R_0$ because $V$ and $V(P)$
are symmetric. (iii) Otherwise $2V=V$, and $C$ is homogeneous \cite[Lemma~4.3]{II}. An irreducible
homogeneous polynomial in two variables is linear, hence a cylinder.
\end{proof}

\subsubsection{Orders at infinity}\label{a:subsec:orders}
Let $\Gamma\subset V$ be an irreducible closed curve, and let $X$, $X_\infty$ and $Z(f)$ be as in
Section~\ref{p:subsec:infinity}. The normalization of $\Gamma$ is $X\setminus X_\infty$. For
$\nu\in X_\infty$ put
\begin{align*}
m_\nu&:=\min_{\alpha\neq0}\ord_\nu\bigl(\partial^\alpha C|_\Gamma\bigr),&
m^K_\nu&:=\min_{\alpha}\ord_\nu\bigl(\partial^\alpha K|_\Gamma\bigr),\\
\pi(\Gamma)&:=-\sum_{\nu\in X_\infty}m_\nu,&\pi_K(\Gamma)&:=-\sum_{\nu\in X_\infty}m^K_\nu .
\end{align*}
Here $m_\nu\le0$ and $m^K_\nu\le0$, because the derivatives of order $\deg C$, respectively $\deg K$,
are constants, not all zero.

\begin{lemma}\label{a:lem:orders}
In the setting \eqref{a:eq:setting}, let $\Gamma\subset V$ be an irreducible closed curve and
$\nu\in X_\infty$.
\begin{enumerate}
\item[\textup{(i)}] $m_\nu<0$. In particular $\pi(\Gamma)\ge1$.
\item[\textup{(ii)}] For every $w\in\C^s$, $\ord_\nu\bigl(C(\cdot+w)|_\Gamma\bigr)\ge m_\nu$ and
$\ord_\nu\bigl(K(\cdot+w)|_\Gamma\bigr)\ge m^K_\nu$. There is a nonzero polynomial $L_\nu$ on $\C^s$ of
degree less than $\deg C$ such that equality holds in the first inequality if and only if
$L_\nu(w)\neq0$, and $L_\nu$ does not vanish identically on $V$.
\item[\textup{(iii)}] If $L_\nu(w)\neq0$ for all $\nu\in X_\infty$, then $C(\cdot+w)|_\Gamma\neq0$ and
$Z\bigl(C(\cdot+w)|_\Gamma\bigr)=\pi(\Gamma)$. The points $p\in V$ with $L_\nu(p)L_\nu(-p)\neq0$ for
all $\nu\in X_\infty$ form a dense open subset of $V$.
\item[\textup{(iv)}] If $F$ is a linear combination of products of $N$ functions $P(\cdot+w)|_\Gamma$,
$w\in\C^s$, and $F\neq0$, then $Z(F)\le N\bigl(\pi(\Gamma)+\pi_K(\Gamma)\bigr)$.
\end{enumerate}
\end{lemma}
\begin{proof}
Let $t$ be a local parameter at $\nu$, and let $q\in\cK^s$ be the vector of the expansions of the
coordinate functions, where $q\notin\cO^s$. (i) Since $C(q)=0\in\cO$, Lemma~\ref{p:lem:arcs} gives
$\alpha\neq0$ with $\partial^\alpha C(q)\notin\cO$. (ii) On $\Gamma$ we have
$C(q+w)=\sum_{\alpha\neq0}\frac1{\alpha!}\partial^\alpha C(q)\,w^\alpha$ and
$K(q+w)=\sum_{\alpha}\frac1{\alpha!}\partial^\alpha K(q)\,w^\alpha$, which gives the inequalities. Let
$L_\nu(w)$ be the coefficient of $t^{m_\nu}$ in the first sum. It is a nonzero polynomial in $w$
without constant term, and equality holds if and only if $L_\nu(w)\neq0$. The monomials $w^\alpha$
with $|\alpha|=\deg C$ do not occur in $L_\nu$, because their coefficients $\partial^\alpha C/\alpha!$
are constants and $m_\nu<0$. A nonzero polynomial of degree less than $\deg C$ is not divisible by
the irreducible polynomial $C$, so it does not vanish identically on $V$. (iii) follows from \eqref{a:eq:Z} and
(ii). Here we use $V=-V$. (iv) By (ii) each product has order at least $N(m_\nu+m^K_\nu)$ at $\nu$. Apply
\eqref{a:eq:Z}.
\end{proof}
By (ii) and (iii), $\pi(\Gamma)$ is the number of zeros of $C(\cdot+w)|_\Gamma$ for general
$w\in\C^s$, and in the same way $\pi_K(\Gamma)$ is the number of zeros of $K(\cdot+w)|_\Gamma$ for
general $w$. This is the description used in Section~\ref{a:sec:statements}.

\subsection{Additive triples}\label{a:sec:triples}
We keep the setting \eqref{a:eq:setting}. For $a\in V$ let $\cT_a:=\{b:(a,b)\in\cT\}=V\cap(V-a)$.

\begin{lemma}\phantomsection\label{a:lem:triples}
\begin{enumerate}
\item[\textup{(i)}] Every irreducible component of $\cT$ has dimension at least $2s-3$. For $a\neq0$
the fiber $\cT_a$ has dimension at most $s-2$. A principal component $\cT'$ has dimension $2s-3$, and
its fibers over the points of a dense open subset of $V$ have pure dimension $s-2$.
\item[\textup{(ii)}] The map $\theta(a,b):=(a,-a-b)$ is an involution of $\cT$ which commutes with the
first projection and permutes the principal components, and $C(a-b)\circ\theta=C(2a+b)$. Hence
\textup{(R2)} holds if and only if $C(2a+b)\neq0$ at a general point of every principal component.
\item[\textup{(iii)}] The second projection maps every principal component onto a dense subset of $V$.
\end{enumerate}
\end{lemma}
\begin{proof}
(i) $\cT$ is defined in $\C^{2s}$ by the three equations $C(a)=C(b)=C(a+b)=0$. The bound for $\cT_a$
is Lemma~\ref{a:lem:translations}(i). For a principal component the first projection is dominant, so
its nonempty fibers have dimension at least $\dim\cT'-(s-1)\ge s-2$, and at most $s-2$ over
$a\neq0$. (ii) If $(a,b)\in\cT$, then $-a-b\in V$ and $a+(-a-b)=-b\in V$, because $V=-V$. Clearly
$\theta^2=\mathrm{id}$, and $\theta$ exchanges $V\times\{0\}$ and $\{(a,-a)\}$. (iii) Let $\cT'$ be
principal and $B$ the closure of $\pr_2(\cT')$, an irreducible closed subset of $V$. Suppose
$B\neq V$. By (i), for $a$ in a dense subset of $V$ the fiber $\cT'_a\subset B$ has dimension
$s-2\ge\dim B$, hence $\cT'_a=B$, so that $B+a\subset V$. This is a closed condition on $a$, so
$B+V\subset V$, and for $\beta\in B$ we get $V+\beta=V$, that is, $\beta=0$ by
Lemma~\ref{a:lem:translations}(i). Thus $B=\{0\}$ and $\cT'\subset V\times\{0\}$, which is excluded.
\end{proof}

Let $\cB$ be the union, over the principal components $\cT'$, of the closed subsets
\[
\{(a,b)\in\cT':\ \rank(DC(a),DC(b))<2\ \text{ or }\ C(2a+b)=0\}.
\]
If $V$ satisfies (R1) and (R2), then $\dim\cB\le2s-4$ by Lemma~\ref{a:lem:triples}.

\begin{lemma}[Zeros of $C(\cdot-p)$ on a curve]\label{a:lem:simple}
Suppose that $V$ satisfies \textup{(R1)} and \textup{(R2)}. Let $\Gamma\subset V$ be an irreducible
closed curve such that
\begin{equation}\label{a:eq:star}
\text{the set }\{p\in V:\ (p,q-p)\in\cB\text{ for some }q\in\Gamma\}\text{ is not dense in }V.
\end{equation}
There is a dense open subset $U\subset V$ such that whenever $p\in U$ and
$q\in\Gamma\setminus\{0,p\}$ satisfy $C(q-p)=0$, the point $q$ is smooth on $\Gamma$,
the zero of $C(\cdot-p)|_\Gamma$ at $q$ is simple, and $C(q+p)\ne0$.
\end{lemma}
\begin{proof}
Let $V_\sm$ and $\Gamma_\sm$ be the sets of smooth points. We define $U$ by removing from $V_\sm$
finitely many proper closed subsets. First we remove the closure of the set in \eqref{a:eq:star}, the
closures of the images under $\pr_1$ of the components of $\cT$ whose image is not dense, and the
sets $V\cap(V+q_0)$ for the finitely many singular points $q_0\neq0$ of $\Gamma$
(Lemma~\ref{a:lem:translations}(i)). Let $p$ be in the remaining set and $q\in\Gamma\setminus\{0,p\}$
with $C(q-p)=0$. Then $q\in\Gamma_\sm$. The point $(a,b):=(p,q-p)$ lies on $\cT$, $b\neq0$,
$a+b\neq0$, every component of $\cT$ through $(a,b)$ is principal, and $(a,b)\notin\cB$. Hence
$\rank(DC(p),DC(q-p))=2$ and $C(q+p)=C(2a+b)\neq0$.

Consider the function $\Phi(q,p):=C(q-p)$ on the smooth variety $\Gamma_\sm\times V_\sm$ of dimension
$s$, and
\[
E^\circ:=\{(q,p)\in\Gamma_\sm\times V_\sm:\ \Phi(q,p)=0,\ \rank(DC(p),DC(q-p))=2\}.
\]
At a point of $E^\circ$ the differential of $\Phi$ in the direction $(0,v)$, $v\in\ker DC(p)$, is
$-DC(q-p)[v]$, which is not zero for a suitable $v$ because the two covectors are independent. Hence
$E^\circ$ is smooth of pure dimension $s-1$, with tangent spaces $\ker D\Phi$.
Consider the projection $\varpi\colon E^\circ\to V_\sm$, $(q,p)\mapsto p$.
Remove from $V_\sm$ the closures of the images of all components on which $\varpi$ is
not dominant. On each remaining component, generic smoothness
\cite[Corollary~III.10.7]{Hartshorne1977} gives a dense open subset of $V_\sm$ over
which $D\varpi$ is surjective. Intersect all these open subsets with the open set
already obtained to define $U$. The source and target have the same dimension, so
$D\varpi$ is an isomorphism over $U$. Its kernel at $(q,p)$ consists of the vectors
$(\tau,0)$ with $\tau\in T_q\Gamma$ and $DC(q-p)[\tau]=0$. Thus the derivative
of $C(\cdot-p)|_\Gamma$ at $q$ is nonzero, proving simplicity.
\end{proof}

\begin{lemma}[Two momenta]\label{a:lem:two}
Let $\Gamma\subset V$ be an irreducible closed curve. Both assertions below hold for all
$(p,p')$ in a dense open subset of $V\times V$.
\begin{enumerate}
\item[\textup{(i)}] There is no $q\in\Gamma\setminus\{0\}$ with $C(q-p)=0$ and $C(q-p')\,C(q+p')=0$.
\item[\textup{(ii)}] $P(q-p-p')\neq0$ for every $q\in\Gamma\setminus\{p\}$ with $C(q-p)=0$.
\end{enumerate}
\end{lemma}
\begin{proof}
It suffices to show that the triples $(q,p,p')\in\Gamma\times V\times V$ which violate (i) or (ii) form
a set of dimension less than $2s-2=\dim(V\times V)$. (i) For fixed $q\neq0$ the conditions
$C(q-p)=0$ and $C(q\mp p')=0$ say $p\in V\cap(V+q)$ and $p'\in V\cap(V\pm q)$, sets of dimension at
most $s-2$ by Lemma~\ref{a:lem:translations}(i). The total dimension is at most $1+2(s-2)$. (ii) Put
$r:=q-p\in V\setminus\{0\}$. The pairs $(q,p)$ with $C(q-p)=0$ form a set of dimension at most $s-1$, since
for $q\neq0$ the point $p$ lies in $V\cap(V+q)$, and for $q=0$ in $V$. If $r\notin R_0$, the points
$p'\in V$ with $P(r-p')=0$ form the proper closed subset $V\cap(V(P)+r)$ of $V$, of dimension at most
$s-2$. These triples form a set of dimension at most $2s-3$. If $r=r_0\in R_0\setminus\{0\}$, then
$p=q-r_0$ and $q\in\Gamma\cap(V+r_0)$, a set of dimension at most one, and a finite set if $s=2$,
where $\Gamma=V$. With $p'\in V$ arbitrary this gives dimension at most $s<2s-2$ for $s\ge3$ and at
most $1$ for $s=2$. $R_0$ is finite by Lemma~\ref{a:lem:translations}(ii).
\end{proof}

\subsection{Proof of Theorem~\ref{a:thm:B}(a) in three or more variables}\label{a:sec:proof3}
Let $s\ge3$, let $\Pi_0\subset\C^s$ be a two-dimensional linear subspace, $B_\Pi:=\C^s/\Pi_0$, and for
$\bar x\in B_\Pi$ let $\Pi_{\bar x}\subset\C^s$ be the corresponding plane and $\Gamma_{\bar x}:=V\cap\Pi_{\bar x}$.

\begin{lemma}[Sections]\phantomsection\label{a:lem:sections}
\begin{enumerate}
\item[\textup{(i)}] For $\bar x$ in a dense open subset of $B_\Pi$ the set $\Gamma_{\bar x}$ is a nonempty
curve \textup{(}of pure dimension one\textup{)} which does not contain the origin. For every dense
open subset $B_\Pi^\circ\subset B_\Pi$ the union of the curves $\Gamma_{\bar x}$, $\bar x\in B_\Pi^\circ$, is dense
in $V$.
\item[\textup{(ii)}] If $V$ satisfies \textup{(R1)} and \textup{(R2)}, then for $\bar x$ in a dense open
subset of $B_\Pi$ every irreducible component of $\Gamma_{\bar x}$ satisfies \eqref{a:eq:star}.
\end{enumerate}
\end{lemma}
\begin{proof}
(i) The fibers of the restriction $\varphi\colon V\to B_\Pi$ of the projection are the sets
$\Gamma_{\bar x}$, and every component of a nonempty fiber has dimension at least $(s-1)-(s-2)=1$. If
$\varphi$ were not dominant, all nonempty fibers would have dimension two, that is,
$\Gamma_{\bar x}=\Pi_{\bar x}$ whenever $\Gamma_{\bar x}\neq\emptyset$. Then $V+\Pi_0=V$, and $C$ would
be a cylinder by Lemma~\ref{a:lem:translations}(i). Thus $\varphi$ is dominant, its fibers over a dense
open subset of $B_\Pi$ have pure dimension one, and the preimage of a dense open subset of $B_\Pi$ is dense
in $V$. The origin lies on $\Pi_{\bar x}$ only for $\bar x=0$. (ii) Let $\psi\colon\cB\to B_\Pi$ map $(a,b)$ to
the class of $a+b$. Since $\dim\cB\le2s-4$, the fibers of $\psi$ over a dense open subset of $B_\Pi$ are
empty or of dimension at most $s-2$. If $\Gamma$ is a component of $\Gamma_{\bar x}$, the set in
\eqref{a:eq:star} is contained in $\pr_1(\psi^{-1}(\bar x))$, of dimension less than $\dim V$.
\end{proof}

\begin{proof}[Proof of Theorem~\textup{\ref{a:thm:B}(a)}]
We show by induction that $S_N[P]$ vanishes on $V^N$ for $N\ge3$. For $N=3$ this is the hypothesis. Let
$N\ge4$ and suppose that $S_{N-1}[P]$ vanishes on $V^{N-1}$. Fix $\bar x$ in the dense open subset of $B_\Pi$
for which the conclusions of Lemma~\ref{a:lem:sections} and the hypothesis \eqref{a:eq:hypB-a} hold, and
let $\Gamma$ be an irreducible component of $\Gamma_{\bar x}$. Let $U\subset V$ be the set of
Lemma~\ref{a:lem:simple} for $\Gamma$, and let $\cU\subset V^{N-1}$ be the set of all $(p_2,\dots,p_N)$
such that
\begin{enumerate}
\item[(1)] For all $j$, $p_j\in U\cap(-U)$, $\pm p_j\notin\Gamma_{\bar x}$, and
$L_\nu(p_j)L_\nu(-p_j)\neq0$ for all places $\nu$ of $\Gamma$ at infinity.
\item[(2)] For all $j\neq k$ and all signs $\eps,\eps'$, the pair $(\eps p_j,\eps'p_k)$ belongs to
the dense open subset of Lemma~\ref{a:lem:two}.
\end{enumerate}
By Lemmas~\ref{a:lem:orders}(iii), \ref{a:lem:simple} and~\ref{a:lem:two}, and because $\Gamma_{\bar x}$ is a
proper closed subset of $V$, the set $\cU$ contains a dense open subset of $V^{N-1}$. Fix $(p_2,\dots,p_N)\in\cU$ and let $F:=S_N[P](\cdot,p_2,\dots,p_N)|_\Gamma$. For
$2\le j\le N$ and $\eps=\pm1$ put
\[
Z_{j,\eps}:=\{q\in\Gamma:\ C(q-\eps p_j)=0\}.
\]

\emph{The sets $Z_{j,\eps}$.} By Lemma~\ref{a:lem:orders}(iii) the function $C(\cdot-\eps p_j)|_\Gamma$ has
$\pi(\Gamma)$ zeros, counted with multiplicities. By (1) and Lemma~\ref{a:lem:simple}, applied to
$p=\eps p_j$ (recall that $0\notin\Gamma$ and $\eps p_j\notin\Gamma$), these zeros are simple and lie
at smooth points of $\Gamma$. Hence $Z_{j,\eps}$ consists of exactly
$\pi(\Gamma)$ smooth points of $\Gamma$. The sets $Z_{j,+}$ and $Z_{j,-}$ are disjoint by the last
assertion of Lemma~\ref{a:lem:simple}, and $Z_{j,\eps}\cap Z_{k,\eps'}=\emptyset$ for $j\neq k$ by
Lemma~\ref{a:lem:two}(i). Thus the union of the $2(N-1)$ sets consists of $2(N-1)\pi(\Gamma)$ smooth points
of $\Gamma$.

\emph{$F$ vanishes on $Z_{j,\eps}$.} Let $q^*\in Z_{j,\eps}$, $p':=\eps p_j\in V$ and
$r:=q^*-p'$. Then $C(r)=0$, so $r\in V$ and $P(q^*-p')=0$. By Lemma~\ref{p:lem:F}(ii),
$F(q^*)=\pm S_N[P](q^*,p',(p_k)_{k\neq j})$. If $P(q^*+p')=0$, every summand of this value of $S_N[P]$
contains one of the factors $P(q^*-p')$, $P(q^*+p')$ and vanishes. Let $P(q^*+p')\neq0$. For
$k\neq j$ the points $q^*,p',p_k$ lie on $V$, so $S_3[P](q^*,p',p_k)=0$, and
Lemma~\ref{p:lem:fusion}(i), applied to $(p_1,p_2)=(q^*,p')$, gives $\beta(p_k)=0$. By
Lemma~\ref{p:lem:fusion}(ii),
\begin{multline*}
\prod_{k\neq j}P(r-p_k)\cdot S_N[P]\bigl(q^*,p',(p_k)_{k\neq j}\bigr)\\
=\pm P(q^*+p')\prod_{k\neq j}P(q^*-p_k)\,P(p'+p_k)\cdot S_{N-1}[P]\bigl(r,(p_k)_{k\neq j}\bigr)=0,
\end{multline*}
because $r$ and the $p_k$ lie on $V$ and $S_{N-1}[P]$ vanishes on $V^{N-1}$. By (2) and
Lemma~\ref{a:lem:two}(ii), $P(r-p_k)=P(q^*-p'-p_k)\neq0$ for $k\neq j$. Hence $F(q^*)=0$.

\emph{The count.} Suppose $F\neq0$. Then $Z(F)\ge2(N-1)\pi(\Gamma)$ by the two steps above, and
$Z(F)\le N(\pi(\Gamma)+\pi_K(\Gamma))$ by Lemmas~\ref{p:lem:F}(i) and~\ref{a:lem:orders}(iv). But, with
$\pi=\pi(\Gamma)\ge2\pi_K+1$ and $\pi_K=\pi_K(\Gamma)$,
\[
2(N-1)\pi-N(\pi+\pi_K)=(N-2)\pi-N\pi_K\ge(N-4)\pi_K+(N-2)>0 .
\]
This contradiction shows $F=0$.

\emph{Conclusion.} Thus $S_N[P]$ vanishes on $\Gamma\times\cU$, hence on $\Gamma\times V^{N-1}$,
for every irreducible component $\Gamma$ of $\Gamma_{\bar x}$ and all $\bar x$ in a dense open subset
of $B_\Pi$. By Lemma~\ref{a:lem:sections}(i) it vanishes on a dense subset of $V^N$, hence on $V^N$.

If $K$ is constant on the planes $x+\Pi_0$, then for every $w$ the function $K(\cdot+w)$ is constant on
$\Gamma\subset\Pi_{\bar x}$, so $\pi_K(\Gamma)=0<\pi(\Gamma)$ by Lemma~\ref{a:lem:orders}(i). A polynomial
in the linear forms $\ell_1,\dots,\ell_m$, $m\le s-2$, is constant on the translates of every plane
$\Pi_0\subset\bigcap_i\ker\ell_i$.
\end{proof}
For $K=1$ the count is $2(N-1)\pi(\Gamma)$ zeros against at most $N\pi(\Gamma)$ poles. Neither the
points $q=\pm p_j$ nor the origin lie on a general section, and no hypothesis on $P(0)$ or on
$\ord_0C$ is needed.

\subsection{Proof of Theorem~\ref{a:thm:B}(b) and of Theorem~\ref{a:thm:A}}\label{a:sec:proof2}
Let $s=2$, so that $V$ is an irreducible plane curve which is not a line. We use the notation of
Section~\ref{a:sec:prelim} for $\Gamma=V$.

\begin{lemma}[Trivial zeros]\label{a:lem:trivial}
Suppose $0\in V$, let $x_1,\dots,x_m$ be the points of the normalization of $V$ over the origin, and
let $\mu_i\ge1$ be the minimum of the orders at $x_i$ of the two coordinate functions. Then
$\sum_i\mu_i=e_0$, and the following assertions hold.
\begin{enumerate}
\item[\textup{(i)}] For every $p\in V$ and every $i$, $\ord_{x_i}C(\cdot-p)\ge\mu_i$.
\item[\textup{(ii)}] For general $p\in V$, the point $p$ is a smooth point of $V$, $p\neq0$,
the function $C(\cdot-p)|_V$ vanishes at $p$ to order exactly $e_0$, and $\ord_{x_i}C(\cdot-p)=\mu_i$
for all $i$.
\end{enumerate}
In particular $\pi(V)\ge2e_0$.
\end{lemma}
\begin{proof}
Intersect $V$ with a general line through the origin. The local intersection number at $0$
is $e_0$, and on each branch it is the order $\mu_i$ of a general linear form. Thus
$\sum_i\mu_i=e_0$. For (i), $C(q-p)=\pm C(p-q)$ vanishes at $q=0$, so its order on each
branch is at least $\mu_i$. For (ii), the expansion
$C(p-q)=-DC(p)[q]+O(|q|^2)$ gives equality unless $DC(p)$ annihilates the tangent direction
of the branch. The tangent direction varies along $V$, so this happens at only finitely many
$p$. Let $C_{e_0}$ be the lowest nonzero homogeneous part of $C$.
At a smooth point $p\ne0$ with nonzero tangent vector $\tau$ we have
$C(q-p)=C_{e_0}(\tau)\,z^{e_0}+O(z^{e_0+1})$ in a local coordinate $z$ with $q-p=z\tau+O(z^2)$, and
$C_{e_0}(\tau)\neq0$ for all but finitely many $p$, again because the tangent direction is not
constant. The last statement follows from Lemma~\ref{a:lem:orders}(iii).
\end{proof}

\begin{lemma}[Coincidences]\label{a:lem:coincidence}
Suppose $P(0)=0$, let $N\ge4$, and suppose that $S_{N-2}[P]$ vanishes on $V^{N-2}$. Let
$p_2,\dots,p_N\in V$ and let $p_j$ be a smooth point of $V$. Then $S_N[P](\cdot,p_2,\dots,p_N)|_V$
vanishes to order at least two at $p_j$ and at $-p_j$.
\end{lemma}
\begin{proof}
Let $j=2$ and $G(q,p):=S_N[P](q,p,p_3,\dots,p_N)$ for $q,p\in V$. Then $G$ is symmetric, and
$G(p,p)=0$ by Lemma~\ref{p:lem:fusion}(iii). In a local coordinate $z$ of $V$ at $p_2$ the function
$g(z_1,z_2):=G(q(z_1),q(z_2))$ is holomorphic, symmetric and vanishes on the diagonal, so
$g=(z_1-z_2)h$ with $h$ antisymmetric. Then $h$ vanishes on the diagonal, and $g$ is divisible by
$(z_1-z_2)^2$. The statement for $-p_2$ follows from Lemma~\ref{p:lem:F}(ii).
\end{proof}
For a rational parametrization, clearing denominators symmetrically gives
a polynomial divisible by the squares of the parameter differences. This
is the divisibility argument in Hirota's proof for the Korteweg--de Vries
equation \cite{Hirota1971}. See also \cite[Sections~1.2 and~6.3]{II}
and the proof of \cite[Theorem~9.7]{I}.

\begin{proof}[Proof of Theorem~\textup{\ref{a:thm:B}(b)}]
Let $N\ge4$ and suppose that $S_M[P]$ vanishes on $V^M$ for $3\le M<N$. Recall $S_2[P]=0$. Put
$\pi:=\pi(V)$, $\pi_K:=\pi_K(V)$ and $\rho:=\pi-2e_0$. The curve $\Gamma=V$ satisfies \eqref{a:eq:star},
because $\cB$ is a finite set. Let $U$ be the set of Lemma~\ref{a:lem:simple}, and let
$\cU\subset V^{N-1}$ be the set of all $(p_2,\dots,p_N)$ such that
\begin{enumerate}
\item[(1)] For all $j$, $p_j\in U\cap(-U)$ is a smooth point of $V$, $p_j\neq0$, $C(2p_j)\neq0$,
$L_\nu(p_j)L_\nu(-p_j)\neq0$ for all $\nu\in X_\infty$, and, if $0\in V$, the points $p_j$ and $-p_j$
belong to the dense open subset of Lemma~\ref{a:lem:trivial}(ii).
\item[(2)] For all $j\neq k$ and all signs $\eps,\eps'$, $p_j\neq\pm p_k$,
$C(p_j\pm p_k)\neq0$, and $(\eps p_j,\eps'p_k)$ belongs to the dense open subset of
Lemma~\ref{a:lem:two}.
\end{enumerate}
These conditions hold on a dense open subset of $V^{N-1}$. Indeed,
$C(2p_j)\ne0$ for general $p_j$ by Lemma~\ref{a:lem:translations}(iii), and $C(p\pm p')$
does not vanish identically on $V\times V$ by part (i) of that lemma.
Fix $(p_2,\dots,p_N)\in\cU$, let
$F:=S_N[P](\cdot,p_2,\dots,p_N)|_V$, and for $2\le j\le N$, $\eps=\pm1$ let
\[
Z_{j,\eps}:=\{q\in V\setminus\{0,\eps p_j\}:\ C(q-\eps p_j)=0\}.
\]
By Lemma~\ref{a:lem:orders}(iii), $C(\cdot-\eps p_j)|_V$ has $\pi$ zeros counted with
multiplicity. If $0\in V$, Lemma~\ref{a:lem:trivial}(ii) assigns multiplicity $e_0$ to
$\eps p_j$ and total multiplicity $e_0$ to the points above the origin. Otherwise $e_0=0$
and $\eps p_j$ is not a zero. In both cases the remaining zeros are simple and lie at smooth
points of $V$ by Lemma~\ref{a:lem:simple}. Thus $Z_{j,\eps}$ has $\rho$ elements.
As in Section~\ref{a:sec:proof3}, these sets are pairwise disjoint by
Lemmas~\ref{a:lem:simple} and~\ref{a:lem:two}(i). The fusion argument there gives $F=0$
on each of them by the induction hypothesis and Lemma~\ref{a:lem:two}(ii).
None of the points $\pm p_k$ belongs to $Z_{j,\eps}$. Indeed, $C(p_k\pm p_j)\ne0$ for
$k\ne j$, and $C(2p_j)\ne0$ excludes $-\eps p_j$.

If $0\in V$, every summand of $F$ contains the $N-1$ factors $C(\cdot-\sg_1\sg_jp_j)$,
$j\ge2$, by Lemma~\ref{p:lem:F}(i). Hence $\ord_{x_i}F\ge(N-1)\mu_i$ by
Lemma~\ref{a:lem:trivial}(i), giving a total contribution of at least $(N-1)e_0$.
If $P(0)=0$, Lemma~\ref{a:lem:coincidence} gives order at least two at the $2(N-1)$
distinct points $\pm p_j$.

Suppose $F\neq0$. Counting the zeros at the points $x_i$, at $\pm p_j$ and on the sets $Z_{j,\eps}$,
\[
Z(F)\ge(N-1)\bigl(e_0+4\eps_0+2\rho\bigr)=(N-1)A,\qquad A:=2\pi-3e_0+4\eps_0,
\]
while $Z(F)\le N(\pi+\pi_K)$ by Lemma~\ref{a:lem:orders}(iv). The hypothesis \eqref{a:eq:hypB-b} says
$3A>4(\pi+\pi_K)$. Hence $A>0$ and, for $N\ge4$, $(N-1)A\ge\frac34NA>N(\pi+\pi_K)$, a
contradiction. Thus $F=0$ for all $(p_2,\dots,p_N)\in\cU$, and $S_N[P]$ vanishes on $V^N$.
\end{proof}

Corollary~\ref{a:cor:independent} follows from Theorem~\ref{a:thm:A} and Proposition~\ref{a:prop:gauss}(a), which is
proved in Section~\ref{a:sec:gauss}.

\begin{proof}[Proof of Theorem~\textup{\ref{a:thm:A}}]
Take $P=C$, so $K=1$ and $\pi_K=0$. For $s\ge3$, \eqref{a:eq:hypB-a} holds for every
$\Pi_0$ by Lemma~\ref{a:lem:orders}(i). Thus Theorem~\ref{a:thm:B}(a) applies.
Now suppose $s=2$. If $P(0)\ne0$, then $e_0=\eps_0=0$ and \eqref{a:eq:hypB-b} reads
$2\pi(V)>0$. If $P(0)=0$, the order $e_0$ is positive and even. The irreducible plane curve $V$
is neither a line nor a cone, so the 3SC implies $e_0\in\{1,2\}$ by \cite[Corollary~5.2]{II}.
Hence $e_0=2$ and $2\pi(V)+12\ge20>18=9e_0$ by Lemma~\ref{a:lem:trivial}.
Theorem~\ref{a:thm:B}(b) applies in either case.
\end{proof}
For $s=2$, $K=1$ and $e_0=2$, the count gives at least $(N-1)(2\rho+6)$ zeros
against at most $N(\rho+4)$ poles, where $\rho=\pi(V)-4$ counts the nontrivial resonances
of a general point of $V$. The difference is $(N-2)\rho+2N-6>0$. For comparison, the
proof of \cite[Theorem~9.23]{II} for Hietarinta's equation uses the eight resonances of
\cite[Lemma~9.22]{II} and their negatives, together with one zero at each of $\pm p_j$.
This gives $18(N-1)$ zeros against an upper bound of $12N$.

\subsection{Independent normals and the Gauss map}\label{a:sec:gauss}
\begin{proof}[Proof of Proposition~\textup{\ref{a:prop:gauss}}]
(a) Let $W\subset\cT$ be the set of the points $(a,b)$ at which $DC(a)$, $DC(b)$, $DC(a+b)$ are
linearly independent. It is open in $\cT$. At a point of $W$ the differentials $(DC(a),0)$,
$(0,DC(b))$, $(DC(a+b),DC(a+b))$ of the three equations of $\cT$ are linearly independent, so that
near this point $\cT$ is a complex manifold of dimension $2s-3$ with the tangent space
$\{(\alpha,\beta):DC(a)[\alpha]=DC(b)[\beta]=DC(a+b)[\alpha+\beta]=0\}$. If $W$ meets the irreducible
set $\cT'$, then $W\cap\cT'$ is dense in $\cT'$, and $DC(a)$, $DC(b)$ are independent there. The map
$\delta\colon\cT\to\C^s$, $(a,b)\mapsto a-b$, is a submersion at the points of $W$, as in the proof of
\cite[Proposition~4.5]{II}. Indeed, if a covector $\lambda$ annihilates the image of its differential, then
$(\lambda,-\lambda)$ is a combination of the three differentials,
$\lambda=x\,DC(a)+z\,DC(a+b)$ and $-\lambda=y\,DC(b)+z\,DC(a+b)$. Adding the two equations gives
$x\,DC(a)+y\,DC(b)+2z\,DC(a+b)=0$, hence $x=y=z=0$ and $\lambda=0$. Therefore $\delta(W\cap\cT')$
contains a nonempty analytic open subset of $\C^s$, and $C(a-b)$ does not vanish identically on $\cT'$.

(b) Let $\gamma\colon V_\sm\to\PP^{s-1}$, $x\mapsto[DC(x)]$, be the Gauss map. For $v\in\ker DC(x)$ the
differential $D\gamma_x(v)$ is the class of the covector $D^2C(x)[v,\cdot]$ modulo $DC(x)$. It vanishes
if and only if $D^2C(x)[v,v']=0$ for all $v'\in\ker DC(x)$. Thus the rank of $D\gamma_x$ is the rank of
the restriction of $D^2C(x)$ to $\ker DC(x)$. A vector $(v,\lambda)$ lies in the kernel of the
bordered Hessian matrix if and only if $DC(x)[v]=0$ and $D^2C(x)[v,\cdot]=-\lambda DC(x)$. Hence the
rank of this matrix is $2$ plus the rank of the restriction.

If (R1) fails, some principal component $\cT'$ satisfies $\rank(DC(a),DC(b))<2$ everywhere.
By
Lemma~\ref{a:lem:triples} both projections of $\cT'$ are dominant, so the set $\cT''$ of the points
$(a,b)\in\cT'$ with $a,b\in V_\sm$ is dense and open in $\cT'$, and $\gamma(a)=\gamma(b)$ on $\cT''$.
For $a$ in a dense open subset of $V$ the fiber $\cT''_a$ has dimension $s-2$ and is contained in
$\gamma^{-1}(\gamma(a))$. Thus the fibers of $\gamma$ through general points have dimension at least
$s-2$, the image of $\gamma$ has dimension at most one, and the rank of $D\gamma$ is at most one at
every point of $V_\sm$.
\end{proof}

\subsection{Remarks}\label{a:sec:remarks}

\subsubsection{Parity}
The bound of Lemma~\ref{a:lem:orders}(iv) can be improved by one unit at many places. For an
irreducible closed curve $\Gamma\subset V$ and $\nu\in X_\infty$ let $a_\nu$ (respectively $b_\nu$) be
the minimum of $\ord_\nu(\partial^\alpha P|_\Gamma)$ over all $\alpha$ with $|\alpha|$ odd
(respectively even and positive).

\begin{lemma}[Parity]\label{a:lem:parity}
Let $p_2,\dots,p_N\in\C^s$ and $F:=S_N[P](\cdot,p_2,\dots,p_N)|_\Gamma$. Then
\[
\ord_\nu F\ \ge\ \min\{\,k\,b_\nu+(N-k)\,a_\nu:\ 1\le k\le N,\ k\text{ odd}\,\}.
\]
In particular $\ord_\nu F\ge(N-1)a_\nu+b_\nu$ if $b_\nu\ge a_\nu$.
\end{lemma}
\begin{proof}
On $\Gamma$ write $P(q+w)=\Phi^{\mathrm o}(w)+\Phi^{\mathrm e}(w)$ with $\Phi^{\mathrm o}$ odd and
$\Phi^{\mathrm e}$ even in $w$ (there is no constant term, because $P(q)=0$). The coefficients of
$\Phi^{\mathrm o}$, $\Phi^{\mathrm e}$ have order at least $a_\nu$, $b_\nu$ at $\nu$. Fix
$\sg'=(\sg_2,\dots,\sg_N)$, and let $A_0,E_0$ be the values of $\Phi^{\mathrm o},\Phi^{\mathrm e}$ at
$w_{\sg'}=\sum_{j\ge2}\sg_jp_j$ and $A_j,E_j$ their values at $p_j$. By Lemma~\ref{p:lem:F}(i) the two
summands of $F$ with $\sg_1=\pm1$ and the given $\sg'$ are a common constant times
\[
T_+:=(E_0+A_0)\prod_{j\ge2}\sg_j(E_j-\sg_jA_j),\qquad T_-:=(E_0-A_0)\prod_{j\ge2}(-\sg_j)(E_j+\sg_jA_j).
\]
The substitution $A\mapsto-A$ maps $T_+$ to $(-1)^{N-1}T_-$ and $T_-$ to $(-1)^{N-1}T_+$. So
$T_++T_-$, a form of degree $N$ in the variables $A,E$, is multiplied by $(-1)^{N-1}$, and a monomial
with $k$ factors $E$ and $N-k$ factors $A$ can occur in it only if $N-k\equiv N-1$ modulo $2$.
\end{proof}

\begin{remark}[The hyperbola]\label{a:rem:hyperbola}
Let $P=(uv-1)(au^2+buv+cv^2)$ with $ac\ne0$, and $V=\{uv=1\}$. Here $e_0=0$, $\eps_0=1$,
$\pi(V)=\rho=2$, and (R1) and (R2) hold (Section~\ref{a:subsec:cofactor-examples}). Assume the
3SC on $V$ and proceed by induction as in the proof of Theorem~\ref{a:thm:B}(b).
The lower bound for $Z(F)$ is then $8(N-1)$ if $F$ is nonzero. At each of the two places
at infinity one coordinate has a simple pole and the other a simple zero. The derivatives
of odd order have degree at most three and those of positive even order have degree at
most two. Thus $a_\nu\ge-3$ and $b_\nu\ge-2$, so Lemma~\ref{a:lem:parity} gives at most
$2(3N-1)$ poles. Since $8(N-1)>6N-2$ for $N\ge4$, we obtain all the higher conditions
on $V$. This recovers the argument in \cite[Theorem~9.7]{I}, where $S_N$ is a Laurent
polynomial of degree at most $3N-1$ in each momentum parameter.
\end{remark}

\subsubsection{Zeros of the phase factor on other components}
The next proposition is not used above. It follows from Lemma~\ref{p:lem:fusion} and shows what the
$N$-soliton conditions on $V$ imply at the resonances whose difference does not lie on $V$.

\begin{proposition}\label{a:prop:mixed}
In the setting \eqref{a:eq:setting}, let $N\ge4$ and suppose that $P$ satisfies the \textup{3SC} and the
$N$\textup{SC} on $V$. Let $q,p\in V\setminus R_0$ with $P(q-p)=0\neq P(q+p)$, and $r:=q-p$. Then
\[
S_{N-1}[P](r,p_3,\dots,p_N)=0\qquad\text{for all }p_3,\dots,p_N\in V .
\]
\end{proposition}
\begin{proof}
By Lemma~\ref{p:lem:fusion}(i) and the 3SC, $\beta(p_k)=0$ for all $p_k\in V$, and by
Lemma~\ref{p:lem:fusion}(ii) and the $N$SC,
\[
P(q+p)\prod_{k\ge3}P(q-p_k)\,P(p+p_k)\cdot S_{N-1}[P](r,p_3,\dots,p_N)=0 .
\]
Since $q,p\notin R_0=-R_0$,
the functions $P(q-\cdot)$ and $P(p+\cdot)$ do not vanish identically on $V$, so
$S_{N-1}[P](r,\cdot)$ vanishes on a dense open subset of $V^{N-2}$.
\end{proof}
The fused momentum $r$ need not lie on $V$. Thus, whenever Conjecture~\ref{conj:main}
applies to $V$ and holds there, the 3SC on $V$ also implies mixed conditions at the
momenta reached by the simple resonances in the proposition.

For example, $P=(u^3-v)(v-7u)$ satisfies all $N$SC on the cubic graph
\cite[Theorem~6.1]{II}. Here $R_0=\{0\}$, since no translate of the graph is a line.
For $q=(1,1)$ and $p=(2,8)$, we have $r=(-1,-7)$ on the line $v=7u$ and $P(q+p)=-216$.
Hence $S_3[P](r,p_3,p_4)=0$ for all $p_3,p_4$ on the graph, in agreement with
\cite[Theorem~7.8]{I}. In the family of \cite[Proposition~9.25, (9.15)--(9.16) and Remark~9.27(i)]{II},
every off-diagonal zero of the cofactor at $q-p$ is also a zero of $P(q+p)$, so the
proposition yields no information at these resonances.

\section{Resonant triples and irreducible symbols}\label{b:sec:statements}

\subsection{Setting}
We retain the notation of Sections~\ref{p:sec:prelim} and~\ref{a:sec:statements}
for the variety $\cT$ of additive triples, its principal components, and conditions (R1)
and (R2). Unless stated otherwise, we take $s\ge2$ and assume
\begin{equation}\label{b:eq:setting}
P\ \text{is an irreducible even polynomial on }\C^s\text{ which is not a cylinder},\qquad V:=V(P).
\end{equation}
This is the setting \eqref{a:eq:setting} with $C=P$ and $K=1$. In particular, $V=-V$, and $V$ is not
a hyperplane. We write $V_\sm$ for the set of smooth points of $V$ and $T_xV=\ker DP(x)$ for
$x\in V_\sm$. Since $DP(-x)=-DP(x)$, $T_{-x}V=T_xV$. Let $Q$ be the homogeneous part of degree two of
$P$ (possibly zero), and for a nondegenerate quadratic form $Q(x)=x^{\mathsf T}Ax$ let
$Q^*(\xi):=\xi A^{-1}\xi^{\mathsf T}$ be the dual form on covectors.

\subsection{Zero-sum triples and flat components}
It is convenient to write additive triples symmetrically. Let
\[
\cZ:=\{x=(x_1,x_2,x_3)\in V^3:\ x_1+x_2+x_3=0\}.
\]
The map $(a,b)\mapsto(a,b,-a-b)$ identifies $\cT$ with $\cZ$. The symmetric group $S_3$ acts on
$\cZ$ by permuting the entries. By Lemma~\ref{a:lem:triples} an irreducible component of $\cZ$ is
principal if and only if each of the three projections $x\mapsto x_i$ maps it onto a dense subset of
$V$. Hence $S_3$ permutes the principal components, and these have dimension $2s-3$. For
$x\in\cZ$ and $\{i,j,k\}=\{1,2,3\}$ put
\[
\delta_k(x):=P(x_i-x_j).
\]
With $(a,b)=(x_1,x_2)$ we have $\delta_3=P(a-b)$, $\delta_2=P(2a+b)$, $\delta_1=P(a+2b)$. By
Lemma~\ref{a:lem:triples}(ii) and the symmetry, (R2) holds if and only if none of the functions
$\delta_1,\delta_2,\delta_3$ vanishes identically on a principal component.

\begin{definition}\label{b:def:flat}
A principal component of $\cZ$ (or of $\cT$) is \emph{flat} if the matrix with rows
$DP(x_1)$, $DP(x_2)$ and $DP(x_3)$ has rank at most one everywhere on the component.
Equivalently, at a general triple, all three points are smooth on $V$ and their tangent
hyperplanes are parallel.
\end{definition}
If two of the three covectors are proportional at a general point of a principal component,
then the component is flat (Lemma~\ref{b:lem:parallel}). Thus (R1) holds exactly when
there is no flat principal component. For $s\ge3$, a flat component can occur only if the
Gauss map of $V$ has rank at most one (Proposition~\ref{a:prop:gauss}(b)).
Section~\ref{a:subsec:flat} gives two examples, the quadric cone in $\C^3$ and the
curve $X^6-T^6+1=0$ with triples $(a,\omega a,\omega^2a)$, where $\omega^2+\omega+1=0$.
The curve fails the 3SC by Theorem~\ref{b:thm:constant}, since $P(0)=1$.

\subsection{Results}
\begin{theorem}\label{b:thm:main}
Let $P$ be an irreducible even polynomial on $\C^s$ with $s\ge2$. If $P$ satisfies
the \textup{3SC} on $V(P)$, then $P(0)=0$ and $P$ satisfies the $N$\textup{SC} on
$V(P)$ for every $N\ge3$.
\end{theorem}
The theorem includes cylinders, by reduction to essential variables, and cones, by
\cite[Theorem~3.1]{II}. Examples include the Kadomtsev--Petviashvili polynomial, the
irreducible polynomials $X^4+Q(X,T)$ with $Q$ a quadratic form, and the irreducible
members of Hietarinta's families and their extensions to three variables.
The $N$-soliton conditions were already known for these examples \cite{I,II}.

\begin{theorem}[Resonant triples]\label{b:thm:triples}
Let $P$ be as in \eqref{b:eq:setting}. Suppose that $V$ is not a cone, that $P(0)=0$, and that $P$
satisfies the \textup{3SC} on $V$.
\begin{enumerate}
\item[\textup{(a)}] No principal component of $\cZ$ is flat, and none of the functions
$\delta_1,\delta_2,\delta_3$ vanishes identically on a principal component. That is, $V$ satisfies
\textup{(R1)} and \textup{(R2)}.
\item[\textup{(b)}] For every $x$ in a principal component of $\cZ$, every $i\in\{1,2,3\}$ with
$x_i\in V_\sm$, $\{i,j,k\}=\{1,2,3\}$, and every $v\in T_{x_i}V$,
\begin{equation}\label{b:eq:identity}
P(x_j-x_i)\,P(x_k-x_i)\,Q(v)+P(2x_i)\,DP(x_j)[v]\,DP(x_k)[v]=0 .
\end{equation}
For $x=(a,b,-a-b)$ with $b\in V_\sm$, the case $i=2$ reads
\begin{equation}\label{b:eq:identity-ab}
P(a-b)\,P(a+2b)\,Q(v)=P(2b)\,DP(a)[v]\,DP(a+b)[v]\qquad\text{for all }v\in T_bV .
\end{equation}
\item[\textup{(c)}] $Q\neq0$, and for a general point $x$ of a principal component the restriction
of $Q$ to $T_{x_2}V$ is a nonzero scalar multiple of the product of the two linear forms
$DP(x_1)|_{T_{x_2}V}$ and $DP(x_3)|_{T_{x_2}V}$.
\end{enumerate}
\end{theorem}
Part (a) supplies both hypotheses needed in the count of Theorem~\ref{a:thm:A}.
The assumption on the constant term follows from the next result, which applies also
to reducible polynomials.

\begin{theorem}[The constant term]\label{b:thm:constant}
Let $P$ be an even polynomial on $\C^s$ and suppose that $W=V(P)$ is nonempty.
If $P$ satisfies the \textup{3SC} on $W$, then $P(0)=0$.
\end{theorem}
\begin{proof}
Fix $p\in W$ and take all three momenta equal to $p$ in \eqref{eq:SN-intro}.
For each of the six sign patterns containing both signs, the first factor is
$P(p)$ or $P(-p)$ and vanishes. The two remaining summands give
\[
 0=S_3[P](p,p,p)=2P(3p)P(0)^3.
\]
If $P(0)\ne0$, we obtain $3W\subseteq W$. Iteration gives $P(3^kp)=0$ for every
integer $k\ge0$. Thus the polynomial $t\mapsto P(tp)$ has infinitely many distinct
roots and vanishes identically. Setting $t=0$ contradicts $P(0)\ne0$.
\end{proof}

The same iteration applies to parallel hyperplanes when the 3SC holds
on the entire dispersion variety.

\begin{corollary}[Parallel hyperplanes]\label{b:cor:hyperplane}
Let $P$ be a nonzero even polynomial on $\C^s$ satisfying the \textup{3SC}
on $W=V(P)$. For a nonzero linear form $\ell$, put
$H_c=\{x\in\C^s:\ell(x)=c\}$. If $H_c\subseteq W$ for some $c\ne0$,
then $H_0\subseteq W$.
\end{corollary}
\begin{proof}
Suppose $H_0\not\subseteq W$. For $p_1,p_2,p_3\in H_c$, each signed sum
involving both signs lies in $H_c$ or $H_{-c}$, both contained in $W$ by
evenness. The two remaining terms give
\[
 0=S_3[P](p_1,p_2,p_3)
 =2P(p_1+p_2+p_3)\prod_{1\le i<j\le3}P(p_i-p_j).
\]
Each difference map $(p_1,p_2,p_3)\mapsto p_i-p_j$ maps $H_c^3$ onto
$H_0$. Thus none of the three pair factors vanishes identically on the
irreducible variety $H_c^3$. It follows that $P(p_1+p_2+p_3)$ vanishes
identically there. Since the sum map has image $H_{3c}$, we obtain
$H_{3c}\subseteq W$. Iteration gives $H_{3^kc}\subseteq W$ for every
$k\ge0$. The pairwise nonassociate factors $\ell-3^kc$ cannot all
divide a nonzero polynomial.
\end{proof}

\begin{corollary}[Necessary conditions]\label{b:cor:rank}
Under the hypotheses of Theorem~\textup{\ref{b:thm:triples}} suppose that $\cZ$ has a principal
component \textup{(}this holds for $s\ge3$\textup{)}. Then for general $x\in V$ the restriction of
$Q$ to $T_xV$ is not zero and has rank at most two. Consequently the possibilities are
\begin{enumerate}
\item[\textup{(1)}] $\rank Q\le2$,
\item[\textup{(2)}] $s=3$ and $\rank Q=3$, or
\item[\textup{(3)}] $s=4$, $\rank Q=4$, and $Q^*(DP(x))=0$ for all $x\in V$.
\end{enumerate}
In particular $\rank Q\le2$ if $s\ge5$.
\end{corollary}

\begin{remark}[Scope]\label{b:rem:scope}
(i) \emph{Cones.} If $V$ is a cone, then $P$ is homogeneous, and by \cite[Theorem~3.1]{II} the 3SC
on $V$ holds if and only if $P$ is a quadratic form. In that case all $N$SC hold. On a quadric cone in
$\C^3$ the conditions (R1), (R2) fail (Remark~\ref{a:rem:scope}). Thus the hypothesis that $V$ is not a
cone cannot be omitted in Theorem~\ref{b:thm:triples}.

(ii) \emph{The constant term.} Theorem~\ref{b:thm:constant} excludes, for instance,
$X^4-4XT+3Y^2+1$ (Section~\ref{b:sec:examples}). If the 3SC is assumed only on a
component $V_0$ and $P(0)\ne0$, the same calculation gives $3V_0\subseteq V(P)$.
Iteration would require control of the component containing $3V_0$.

(iii) \emph{The conjecture.} Conjecture~\ref{conj:main} concerns an irreducible component
$V_0=V(C)$ of $V(P)$ along which $P=CK$ vanishes to order one. Theorem~\ref{b:thm:main} is the case
of a constant $K$.

(iv) \emph{Cofactors.} Let $P=CK$ be as in \eqref{a:eq:setting}, with $K$ nonconstant.
Define flatness on $V=V(C)$ using $DC$. By Lemma~\ref{b:lem:parallel}, (R1) is again
equivalent to the absence of flat principal components. For $s\ge3$ it follows if the
Gauss map of $V$ has rank at least two (Proposition~\ref{a:prop:gauss}(b)).

Suppose that $P$ satisfies the 3SC on $V$, that $P(0)=0$, that $C\nmid K$, and that
$P(2x)$ does not vanish identically on $V$. Then $Q\ne0$ by \cite[Theorem~4.1(a)]{II}.
On any principal component on which at least one of the functions $P(x_i-x_j)$ is
not identically zero, Lemmas~\ref{p:lem:beta} and~\ref{p:lem:expansion} give
\eqref{b:eq:identity} whenever $x_i\in V_\sm$ and $v\in T_{x_i}V$.
If all three functions vanish identically, Lemma~\ref{p:lem:beta} gives no information
about $\beta_x|_V$. In addition, the lattice argument of Lemma~\ref{b:lem:lattice}
requires the differences in question to lie on $V$ itself. A zero of $P$ may instead
lie on a different component.
\end{remark}

\begin{example}\label{b:ex:KP}
Let $P=X^4-4XT+3Y^2$ and $\kappa(a,b)=(a-b,a^2-b^2,a^3-b^3)$ in coordinates $(X,Y,T)$.
Take $x_1=\kappa(\alpha,\beta)$, $x_2=\kappa(\beta,\delta)$ and $x_3=-\kappa(\alpha,\delta)$
with $\beta\ne\delta$, so that $x_2$ is smooth on $V$. For
$v=(v_X,v_Y,v_T)\in T_{x_2}V$, direct substitution gives
\begin{gather*}
P(x_1-x_2)=12(\alpha-\beta)^2(\beta-\delta)^2,\qquad
P(x_3-x_2)=12(\alpha-\delta)^2(\beta-\delta)^2,\\
P(2x_2)=12(\beta-\delta)^4,\qquad
Q(v)=3\,(v_Y-2\beta v_X)(v_Y-2\delta v_X),\\
DP(x_1)[v]=6(\alpha-\beta)(\alpha-\delta)(v_Y-2\beta v_X),\\
DP(x_3)[v]=-6(\alpha-\beta)(\alpha-\delta)(v_Y-2\delta v_X).
\end{gather*}
The first term of \eqref{b:eq:identity} for $i=2$ is therefore
\[
432(\alpha-\beta)^2(\alpha-\delta)^2(\beta-\delta)^4(v_Y-2\beta v_X)(v_Y-2\delta v_X),
\]
and the second is its negative. The two null lines of $Q$ in the tangent plane at
$\kappa(\beta,\delta)$ are spanned by $\partial\kappa/\partial\beta$ and
$\partial\kappa/\partial\delta$, respectively.
\end{example}

\subsection{Proofs}\label{b:sec:proofs}

\subsubsection{Parallel normals and images of principal components}
\begin{lemma}\label{b:lem:parallel}
Let $C$ be an irreducible polynomial on $\C^s$ with $C(-x)=\pm C(x)$ which is not a cylinder,
$V=V(C)$, and let $\cZ'$ be a principal component of the variety of zero-sum triples of $V$. If for
some $i\neq j$ the covectors $DC(x_i)$, $DC(x_j)$ are proportional at general points of $\cZ'$, then
$\cZ'$ is flat.
\end{lemma}
\begin{proof}
Let $k$ be the third index. Since $\cZ'\subset V^3\cap\{x_1+x_2+x_3=0\}$, at a general point $x$ of
$\cZ'$ (a smooth point of $\cZ'$ with $x_1,x_2,x_3\in V_\sm$) the tangent space of $\cZ'$ is
contained in $\{(\xi_1,\xi_2,\xi_3):\ \xi_m\in T_{x_m}V,\ \xi_1+\xi_2+\xi_3=0\}$. If
$T_{x_i}V=T_{x_j}V=:T$, then $\xi_k=-\xi_i-\xi_j\in T$ for every tangent vector, so the differential
of the projection $\pr_k\colon\cZ'\to V$ at $x$ has its image in $T\cap T_{x_k}V$. But $\pr_k$ is
dominant, so its differential is surjective onto $T_{x_k}V$ at a general point
\cite[Corollary~III.10.7]{Hartshorne1977}. Hence $T_{x_k}V\subset T$, and $T_{x_k}V=T$.
\end{proof}

\begin{lemma}\label{b:lem:component}
In the setting \eqref{b:eq:setting}, let $Y\subset\cZ$ be an irreducible closed subset of dimension
$2s-3$ such that $\pr_1(Y)$ is dense in $V$ and neither $x_2$ nor $x_3$ vanishes identically on
$Y$. Then $Y$ is a principal component of $\cZ$.
\end{lemma}
\begin{proof}
Let $Y'$ be an irreducible component of $\cZ$ which contains $Y$. Then $\pr_1(Y')$ is dense in $V$,
and the fibers of $\pr_1$ over points $a\neq0$ have dimension at most $s-2$
(Lemma~\ref{a:lem:triples}(i)), so $\dim Y'\le2s-3$ and $Y'=Y$. By assumption $Y$ is contained neither in
$\{x_2=0\}$ nor in $\{x_3=0\}$, so it is principal.
\end{proof}

\begin{lemma}\label{b:lem:exist}
In the setting \eqref{b:eq:setting}, if $s\ge3$ or $P(0)\neq0$, then $\cT$ has a principal component.
\end{lemma}
\begin{proof}
If $s\ge3$, let $\Gamma$ be an irreducible component of a general plane section of $V$. It does not
contain the origin (Lemma~\ref{a:lem:sections}(i)). If $s=2$ and $P(0)\neq0$, let $\Gamma=V$. Again
$0\notin\Gamma$. For general $p\in V$ the function $P(\cdot-p)|_\Gamma$ has $\pi(\Gamma)\ge1$ zeros
(Lemma~\ref{a:lem:orders}), and $p\notin\Gamma$ if $s\ge3$, while $P(p-p)\neq0$ if $P(0)\neq0$. At such a
zero $q$ the pair $(p,q-p)$ lies on $\cT$, $q\neq p$ and $q\neq0$. Thus some irreducible component of
$\cT$ contains such pairs for a dense set of points $p$. Its first projection is dense in $V$, and
it is contained neither in $V\times\{0\}$ nor in $\{(a,-a)\}$.
\end{proof}

\subsubsection{Components on which some differences lie on \texorpdfstring{$V$}{V}}
\begin{lemma}\label{b:lem:types}
In the setting \eqref{b:eq:setting} suppose that $V$ is not a cone, $P(0)=0$, and $P$ satisfies the
\textup{3SC} on $V$. Let $\cZ'$ be a principal component of $\cZ$ on which at least one, but not
all, of the functions $\delta_1,\delta_2,\delta_3$ vanish identically. Then $\cZ'$ is flat.
\end{lemma}
\begin{proof}
By Lemma~\ref{p:lem:beta}, $\beta_x$ vanishes on $V$ for every $x\in\cZ'$.
Suppose that $\delta_k=P(x_i-x_j)$ vanishes identically. Take a general $x\in\cZ'$.
Each $x_m$ is a general point of $V$ by dominance. In particular $x_m\in V_\sm$ and
$P(2x_i)\ne0$, since $2V\ne V$ by \cite[Lemma~4.3]{II}. Each
$v\in T_{x_i}V=T_{-x_i}V$ is the velocity of an analytic arc in $V$ through $-x_i$.
As $P(x_j-x_i)=0$, Lemma~\ref{p:lem:expansion} gives
\[
 P(2x_i)DP(x_j)[v]DP(x_k)[v]=0\qquad(v\in T_{x_i}V).
\]
The polynomial ring on $T_{x_i}V$ is a domain, so one of these two linear forms vanishes
on $T_{x_i}V$. Equivalently, $DP(x_j)$ or $DP(x_k)$ is proportional to $DP(x_i)$.
The two rank conditions are closed. By irreducibility one holds throughout $\cZ'$,
and Lemma~\ref{b:lem:parallel} implies flatness.
\end{proof}

\begin{lemma}\label{b:lem:flat2}
In the setting \eqref{b:eq:setting} suppose that $V$ is not a cone, $P(0)=0$, and $P$ satisfies the
\textup{3SC} on $V$. Then $Q\neq0$, and on every flat principal component of $\cZ$ at least two of
the functions $\delta_1,\delta_2,\delta_3$ vanish identically.
\end{lemma}
\begin{proof}
The factor $P$ has multiplicity one and $2V$ is not a component of $V(P)=V$, since $V$
is not a cone. Thus $Q\ne0$ by \cite[Theorem~4.1(a)]{II}. The tangent hyperplanes of
$V$ take infinitely many values \cite[Lemma~2.2(a)]{II}. Each hyperplane on which $Q$
vanishes identically gives a linear factor of $Q$, so there are at most two such
hyperplanes. It follows that
\begin{equation}\label{b:eq:QT}
Q|_{T_xV}\neq0\qquad\text{for general }x\in V .
\end{equation}
Let $\cZ'$ be a flat principal component, and suppose that $\delta_i$ and $\delta_j$ do not vanish
identically on it. These are the functions $P(x_j-x_k)$ and $P(x_i-x_k)$. By Lemma~\ref{p:lem:beta},
$\beta_x$ vanishes on $V$ for $x\in\cZ'$, and Lemma~\ref{p:lem:expansion} for arcs on $V$ through
$-x_k$ gives $P(x_i-x_k)P(x_j-x_k)Q(v)+P(2x_k)DP(x_i)[v]DP(x_j)[v]=0$ for $v\in T_{x_k}V$ at a
general point $x$ of $\cZ'$. The second term vanishes because $\cZ'$ is flat. Hence
$Q|_{T_{x_k}V}=0$, where $x_k$ is a general point of $V$. This contradicts \eqref{b:eq:QT}.
\end{proof}

For a point $x\in V_\sm$ and a vector $n\notin T_xV$ let $h_x$ be the symmetric bilinear form
\[
h_x(v,v'):=\frac{D^2P(x)[v,v']}{DP(x)[n]}\qquad(v,v'\in T_xV)
\]
(the second fundamental form of $V$ at $x$ with respect to $n$). By \cite[Lemma~2.2(b)]{II},
$h_x\neq0$ for general $x\in V$.

\begin{lemma}\label{b:lem:flat3}
In the setting \eqref{b:eq:setting} suppose that $V$ is not a cone, $P(0)=0$, and $P$ satisfies the
\textup{3SC} on $V$. Then there is no flat principal component of $\cZ$ on which exactly two of the
functions $\delta_1,\delta_2,\delta_3$ vanish identically.
\end{lemma}
\begin{proof}
Suppose that $\cZ'$ is such a component. After a permutation of the indices, $P(x_1-x_2)$ and
$P(x_1-x_3)$ vanish identically on $\cZ'$ and $P(x_2-x_3)$ does not. By Lemma~\ref{p:lem:beta},
$\beta_x$ vanishes on $V$ for $x\in\cZ'$. Let $x$ be a general point of $\cZ'$, and let
$T:=T_{x_1}V=T_{x_2}V=T_{x_3}V$. Then $P(2x_1)\neq0$, $P(x_2-x_3)\neq0$, and $Q|_T\neq0$ by
\eqref{b:eq:QT}. Recall that every $v\in T$ is the velocity of an arc on $V$ through $-x_m$,
$m=1,2,3$.

\emph{Step 1. $DP(x_1-x_2)$ and $DP(x_1-x_3)$ vanish on $T$.} By Lemma~\ref{p:lem:higher}(a) with
$(i,j,k)=(2,1,3)$, $P(x_3-x_2)Q(v)DP(x_1-x_2)[v]=0$ for all $v\in T$. Since $Q|_T\neq0$ and $T$ is a
vector space, the linear form $DP(x_1-x_2)$ vanishes on $T$. The same argument with
$(i,j,k)=(3,1,2)$ applies to $DP(x_1-x_3)$.

\emph{Step 2.} Fix $n\notin T$. We claim that $h_{x_2}=-h_{x_1}$ or $h_{x_3}=-h_{x_1}$ on $T$. Let
$v\in T$ and let $q(t)=-x_1+tv+t^2w+O(t^3)$ be an arc on $V$. Since $-q(t)$ lies on $V$,
$0=P(x_1-tv-t^2w-\dots)=t^2\bigl(-DP(x_1)[w]+\frac12D^2P(x_1)[v,v]\bigr)+O(t^3)$, so that
$DP(x_1)[w]=\frac12D^2P(x_1)[v,v]$. As $DP(x_m)=c_mDP(x_1)$ with $c_m=DP(x_m)[n]/DP(x_1)[n]$, the
numbers $\kappa_m$ of Lemma~\ref{p:lem:higher}(b) are
\begin{align*}
\kappa_m&=\tfrac12\bigl(c_mD^2P(x_1)[v,v]+D^2P(x_m)[v,v]\bigr)\\
&=\tfrac12DP(x_m)[n]\,\bigl(h_{x_1}(v,v)+h_{x_m}(v,v)\bigr),\qquad m=2,3 .
\end{align*}
By Step~1 and since $DP$ is odd, Lemma~\ref{p:lem:higher}(b) applies with $(i,j,k)=(1,2,3)$ and gives
$P(2x_1)\kappa_2\kappa_3=0$. Hence the product of the quadratic forms $h_{x_1}+h_{x_2}$ and
$h_{x_1}+h_{x_3}$ vanishes on $T$, so at least one of these forms vanishes identically on $T$.

\emph{Step 3. A relation along $\cZ'$.} Near $x$ the three maps $y\mapsto DP(y_m)/DP(y_m)[n]$,
$m=1,2,3$, from $\cZ'$ to the space of covectors coincide, because $\cZ'$ is flat. Let
$\xi=(\xi_1,\xi_2,\xi_3)$ be a tangent vector of $\cZ'$ at $x$. Then $\xi_m\in T$ and
$\xi_1+\xi_2+\xi_3=0$. The derivative of the $m$-th map in the direction $\xi$ is
$D^2P(x_m)[\xi_m,\cdot\,]/DP(x_m)[n]$ plus a multiple of $DP(x_m)$, and its restriction to $T$ is
$h_{x_m}(\xi_m,\cdot\,)$. Hence
\[
h_{x_1}(\xi_1,\cdot\,)=h_{x_2}(\xi_2,\cdot\,)=h_{x_3}(\xi_3,\cdot\,)\qquad\text{on }T .
\]

\emph{Step 4. Conclusion.} If $h_{x_2}=-h_{x_1}$, Step~3 gives $h_{x_1}(\xi_1+\xi_2,\cdot\,)=0$,
that is, $h_{x_1}(\xi_3,\cdot\,)=0$ for all tangent vectors $\xi$ of $\cZ'$ at $x$. The third
projection of $\cZ'$ is dominant, so its differential at the general point $x$ is surjective
\cite[Corollary~III.10.7]{Hartshorne1977}, and $\xi_3$ takes all values in $T$. Hence $h_{x_1}=0$, where $x_1$ is
a general point of $V$. This contradicts \cite[Lemma~2.2(b)]{II}. If $h_{x_3}=-h_{x_1}$, Step~3
gives $h_{x_1}(\xi_1+\xi_3,\cdot\,)=0$, that is, $h_{x_1}(\xi_2,\cdot\,)=0$ for all $\xi$, and the
second projection leads to the same contradiction.
\end{proof}

\subsubsection{Components on which all differences lie on \texorpdfstring{$V$}{V}}
For $M=(m_{ij})\in\GL_2(\Z)$ let
$\varphi_M(a,b):=(m_{11}a+m_{12}b,\ m_{21}a+m_{22}b)$, an invertible linear map of
$\C^s\times\C^s$. We use the description of triples by pairs $(a,b)\in\cT$.

\begin{lemma}\label{b:lem:lattice}
In the setting \eqref{b:eq:setting} suppose that $V$ is not a cone and that every principal component
of $\cT$ on which $P(a-b)$ vanishes identically has the property that $P(2a+b)$ and $P(a+2b)$ vanish
identically on it as well. Then $P(a-b)$ does not vanish identically on any principal component.
\end{lemma}
\begin{proof}
Suppose that $\cT'$ is a principal component on which $P(a-b)$ vanishes identically. Let $\cG$ be
the set of all $M\in\GL_2(\Z)$ such that $\varphi_M(\cT')$ is a principal component of $\cT$ on which
$P(a-b)$ vanishes identically. The identity matrix belongs to $\cG$. Let $M\in\cG$ and
$\cT'':=\varphi_M(\cT')$. By the hypothesis, $a-b$, $2a+b$ and $a+2b$ lie on $V$ for all
$(a,b)\in\cT''$. We claim that $EM$, $SM$ and $JM$ belong to $\cG$, where
\[
E:=\begin{pmatrix}1&1\\1&0\end{pmatrix},\qquad S:=\begin{pmatrix}0&1\\1&0\end{pmatrix},\qquad
J:=\begin{pmatrix}1&0\\0&-1\end{pmatrix}.
\]
For $E$, the image consists of pairs $(a+b,a)$ with $(a,b)\in\cT''$. Their sum $2a+b$
lies on $V$, as does their difference $b$. The first projection is dominant, and neither
$a$ nor $2a+b$ vanishes identically. Indeed, $b=-2a$ identically would give $2V=V$
by dominance, contradicting \cite[Lemma~4.3]{II}. The image is irreducible and closed
of dimension $2s-3$, so Lemma~\ref{b:lem:component} shows that it is principal.
For $S$, the assertion follows by symmetry. For $J$, the pairs $(a,-b)$ have sum
$a-b\in V$ and difference $a+b\in V$. The first projection is dominant, and neither
$-b$ nor $a-b$ vanishes identically, since $a=b$ identically would again give $2V=V$.
Lemma~\ref{b:lem:component} applies once more.

Thus $\cG$ is closed under left multiplication by $E$, $S$ and $J$. We record the full
action for use below. With $U:=ES=\bigl(\begin{smallmatrix}1&1\\0&1\end{smallmatrix}\bigr)$
we have $U^{-1}=JUJ$, $E^{-1}=SU^{-1}$ and $S^{-1}=S$, $J^{-1}=J$. Left multiplication
by these matrices allows us to interchange rows, change the sign of a row and add an
integer multiple of one row to the other. Successive Euclidean divisions reduce any matrix in
$\GL_2(\Z)$ to the identity by these operations. Hence $E,S,J$ generate $\GL_2(\Z)$ as
a monoid and $\cG=\GL_2(\Z)$. Every primitive vector
$(m,n)\in\Z^2$ is the first row of a matrix in $\GL_2(\Z)$, so
\begin{equation}\label{b:eq:primitive}
ma+nb\in V\qquad\text{for all }(a,b)\in\cT'\text{ and all coprime }m,n\in\Z .
\end{equation}
In particular, taking $m=1$ in \eqref{b:eq:primitive} gives $P(a+nb)=0$ for every
$n\in\Z$. Thus $t\mapsto P(a+tb)$ vanishes identically. Writing $d=\deg P$, the
coefficient of $t^d$ is $P_d(b)$, where $P_d$ is the highest homogeneous part of $P$.
The second projection of $\cT'$ is dominant, so $P_d$ vanishes on $V$. Irreducibility
gives $P\mid P_d$, and equality of the degrees forces $P=P_d$. This contradicts
the hypothesis that $V$ is not a cone.
\end{proof}

\subsubsection{Proofs of the theorems}
\begin{proof}[Proof of Theorem~\textup{\ref{b:thm:triples}}]
(a) Let $\cZ'$ be a principal component on which at least one of the functions $\delta_k$ vanishes
identically. If not all three vanish identically, then $\cZ'$ is flat (Lemma~\ref{b:lem:types}), so
at least two of them vanish identically (Lemma~\ref{b:lem:flat2}). Thus exactly two do, which
contradicts Lemma~\ref{b:lem:flat3}. Hence all three vanish identically on $\cZ'$. This shows that
the hypothesis of Lemma~\ref{b:lem:lattice} is satisfied. Its conclusion, applied to the images of a
principal component under $S_3$, shows that none of the $\delta_k$ vanishes identically on a
principal component, which proves (R2). By Lemma~\ref{b:lem:flat2} there is then no flat principal
component, and this is (R1) (Lemma~\ref{b:lem:parallel}).

(b) Fix a principal component $\cZ'$. By (a) and Lemma~\ref{p:lem:beta}, $\beta_x$
vanishes on $V$ for every $x\in\cZ'$. If $x_i\in V_\sm$, every $v\in T_{x_i}V$
is the velocity of an analytic arc on $V$ through $-x_i$. Applying
Lemma~\ref{p:lem:expansion} to this arc gives \eqref{b:eq:identity}.
For \eqref{b:eq:identity-ab}, take $x=(a,b,-a-b)$, $i=2$, and use $DP(-a-b)=-DP(a+b)$.

(c) $Q\neq0$ by Lemma~\ref{b:lem:flat2}. At a general point $x$ of a principal component we have
$P(x_1-x_2)P(x_3-x_2)\neq0$ by (a), $P(2x_2)\neq0$, and $DP(x_1)$, $DP(x_3)$ do not vanish on
$T_{x_2}V$ by (a). The assertion is \eqref{b:eq:identity} for $i=2$.
\end{proof}

\begin{proof}[Proof of Theorem~\textup{\ref{b:thm:main}}]
By Theorem~\ref{b:thm:constant}, $P(0)=0$. Let $N_0:=\{u\in\C^s:D_uP=0\}$, and let
$\lambda\colon\C^s\to\C^s/N_0\cong\C^{s'}$ be the quotient map. Then
$P=P'\circ\lambda$ with an irreducible even polynomial $P'$ which is not a cylinder, $P'(0)=0$,
$V(P)=\lambda^{-1}(V(P'))$, and $S_N[P]=S_N[P']\circ\lambda^{\times N}$ \cite[Lemma~2.1]{II}. Thus the
3SC and the $N$SC for $P$ on $V(P)$ are equivalent to those for $P'$ on $V(P')$. Here $s'\ge2$,
because an irreducible polynomial in one variable is linear and not even. Hence we may assume that
$P$ is not a cylinder. If $V(P)$ is a cone, $P$ is homogeneous of degree at least two, and
\cite[Theorem~3.1]{II} shows that $P$ is a quadratic form and that all $N$SC hold. If $V(P)$ is not
a cone, then $V(P)$ satisfies (R1) and (R2) by Theorem~\ref{b:thm:triples}(a), and
Theorem~\ref{a:thm:A} applies.
\end{proof}

\begin{proof}[Proof of Corollary~\textup{\ref{b:cor:rank}}]
Let $\cZ'$ be a principal component, whose existence for $s\ge3$ follows from
Lemma~\ref{b:lem:exist}. Its second projection is dominant, so Theorem~\ref{b:thm:triples}(c)
expresses $Q|_{T_xV}$ for general $x\in V$ as a nonzero product of two linear forms.
Its rank is therefore at most two. Write $N_Q$ for the kernel of $Q$ and
$r=\rank Q=s-\dim N_Q$. If $N_Q\not\subset T_xV$ for general $x$, the projection
$T_xV\to\C^s/N_Q$ is surjective, so the restriction has rank $r$ and $r\le2$.

Otherwise $N_Q\subseteq T_xV$ at every smooth point $x$ by closedness. For $u\in N_Q$
the polynomial $D_uP$ vanishes on $V$, so it is divisible by $P$. A nonzero derivative would have
degree less than $\deg P$, so $D_uP\equiv0$. Since $P$ is not a cylinder, this
gives $u=0$. Thus $Q$ is nondegenerate and $r=s$. The restriction of $Q$ to a hyperplane
$\ker\xi$ has rank $s-1$ or $s-2$, with the latter occurring precisely when the
orthogonal line $\C A^{-1}\xi^{\mathsf T}$ lies in $\ker\xi$, or equivalently when
$Q^*(\xi)=0$. Hence $s-2\le2$. If $s=4$, we must have $Q^*(DP(x))=0$ for general
$x\in V$, and therefore for all $x\in V$.
\end{proof}

\section{Components through the origin}\label{d:sec:statements}
\subsection{Setting}
Let $P$ be a nonzero even polynomial on $\C^s$ with $P(0)=0$, and let $C$ be an irreducible
factor of $P$. Write $V=V(C)$ and call $V$ \emph{simple} if $C^2\nmid P$. We use the
notation of Section~\ref{p:sec:prelim} for essential variables, $C_{\min}$, $\ord_0C$ and
cones. In particular, $C$ is not a cylinder precisely when it has $s$ essential variables.
By Lemma~\ref{p:lem:F}, changing the sign of one argument multiplies $S_N[P]$ by $(-1)^{N-1}$.
Consequently the $N$SC on $V$ implies the same condition on $V\cup(-V)$, including all
distributions of the momenta between the two sets.

\subsection{Results}
\begin{theorem}[Essential variables]\label{d:thm:essential}
Let $C(0)=0$, and let $V$ be a simple component of $V(P)$ which is neither a hyperplane nor a cone.
Suppose that $P$ satisfies the \textup{3SC} on $V$, and that either the origin is a smooth point of
$V$, or $\ord_0C=2$ and the quadratic form $C_{\min}$ has rank at most two. Then $C$ has exactly two
essential variables.
\end{theorem}
We impose no a priori bound on the degree of $P/C$ and allow it to depend on variables
absent from $C$. By \cite[Corollary~5.2(2)]{II}, a simple component through the origin
that carries the 3SC and is not a cone satisfies $\ord_0C\in\{1,2\}$. We obtain the following
consequence.

\begin{corollary}\label{d:cor:essential}
Let $V$ be a simple component of $V(P)$ through the origin which is not a cone, and suppose that $P$
satisfies the \textup{3SC} on $V$. If $C$ has at least three essential variables, then the origin is
a double point of $V$ and the quadratic form $C_{\min}$ has rank at least three.
\end{corollary}

\begin{theorem}[Reflection pairs]\label{d:thm:reflection}
Let $C$ be an irreducible polynomial with $C(0)=0$ such that $V=V(C)$ is not a hyperplane and
$V\neq-V$, and let $P=\lambda\,C(x)\,C(-x)$ with $\lambda\neq0$. If $P$ satisfies the \textup{3SC} on
$V$, then it satisfies the $N$\textup{SC} on $V\cup(-V)=V(P)$ for every $N\ge3$.
\end{theorem}
The theorem requires no parametrization, rationality assumption or degree bound.
For instance, $C=v-u^2$ gives $P=u^4-v^2$ for $\lambda=1$ \cite[Theorem~9.10]{I}.

\begin{theorem}[Cofactors in one linear form]\label{d:thm:onevariable}
Let $C\in\C[x,y]$ be an irreducible even polynomial with $C(0)=0$, $\ell$ a nonzero linear
form, and $f$ a nonzero polynomial in one variable such that $P=C\,f(\ell)$ is even.
If $P$ satisfies the \textup{3SC} on $V(C)$, then $f$ is constant and $P$ satisfies
the $N$\textup{SC} on $V(C)$ for every $N\ge3$.
\end{theorem}
The last assertion follows from Theorem~\ref{b:thm:main}.
Corollary~\ref{g:cor:onevariable} extends this result to arbitrary
dimension. The evenness of $C$ is essential. If $C$ is odd, then
$V(C)=-V(C)$ still holds, but the symbols $\ell C$ of
Section~\ref{c:sec:statements} admit a nonconstant linear cofactor.

\subsection{Remarks}
(i) Theorem~\ref{d:thm:essential} is proved in Sections~\ref{d:sec:colours}--\ref{d:sec:proof-essential},
Theorem~\ref{d:thm:reflection} in Section~\ref{d:sec:reflection}, and Theorem~\ref{d:thm:onevariable} in
Section~\ref{d:sec:onevariable}.

(ii) By Corollary~\ref{d:cor:essential}, for nonconical components through the origin with
at least three essential variables we need only consider double points with an irreducible
quadratic tangent cone. Section~\ref{g:sec:class} classifies this case.
Up to a linear change of coordinates, only the Kadomtsev--Petviashvili polynomial and the
polynomials $\mathsf E_6$, $\mathsf E_2$ of \cite[Section~9.6]{II} occur, each with constant
cofactor (Theorem~\ref{g:thm:class}).

(iii) In Theorems~\ref{d:thm:reflection} and~\ref{d:thm:onevariable} the symbol is prescribed. For a
plane component through the origin with an arbitrary cofactor the conjecture remains open.

\subsection{Colored zero-sum triples}\label{d:sec:colours}
Except in Lemma~\ref{d:lem:passive}, we use the following assumptions throughout
Sections~\ref{d:sec:colours}--\ref{d:sec:proof-essential}.
\begin{equation}\label{d:eq:setting}
\begin{gathered}
s\ge3;\quad C\text{ is irreducible and not a cylinder},\ C(0)=0,\ V=V(C)\text{ is not a cone};\\
V\text{ is a simple component of }V(P),\text{ and }P\text{ satisfies the 3SC on }V .
\end{gathered}
\end{equation}
Thus $s$ is the number of essential variables of $C$, and $V$ is not a hyperplane. Put
$V^+:=V$, $V^-:=-V$, $C^+:=C$, $C^-(x):=C(-x)$ and $W:=V^+\cup V^-$. By the rule of signs $S_3[P]$
vanishes on $W^3$. For a \emph{coloring} $c=(c_1,c_2,c_3)\in\{+,-\}^3$ let
\[
\cZ_c:=\{x=(x_1,x_2,x_3)\in V^{c_1}\times V^{c_2}\times V^{c_3}:\ x_1+x_2+x_3=0\}.
\]
A general point $x$ of $V^\pm$ is a smooth point at which $P/C^\pm$ does not vanish, so that
$n(x):=DP(x)$ is a nonzero multiple of $DC^\pm(x)$. We put $T_x:=\ker n(x)$, the tangent hyperplane.
For $x\in\cZ_c$ we write $n_m:=n(x_m)$, $T_m:=T_{x_m}$ and $\delta_{ij}(x):=P(x_i-x_j)$, and we use
the function $\beta_x$ of Section~\ref{p:subsec:triples}.

\begin{lemma}\label{d:lem:components}
The following properties hold under \eqref{d:eq:setting}.
\begin{enumerate}
\item[\textup{(i)}] The variety $\cZ_c$ has pure dimension $2s-3$. For $m=1,2,3$, the
projection $x\mapsto x_m$ maps each irreducible component dominantly onto $V^{c_m}$.
\item[\textup{(ii)}] Let $\cZ'$ be an irreducible component of $\cZ_c$. If $n_i,n_j$ are
proportional at a general point of $\cZ'$ for some $i\ne j$, then all three normals are
pairwise proportional at a general point of $\cZ'$.
\item[\textup{(iii)}] If some $\delta_{ij}$ does not vanish identically on an irreducible
component $\cZ'$ of $\cZ_c$, then $\beta_x$ vanishes on $W$ for every $x\in\cZ'$.
\end{enumerate}
\end{lemma}
\begin{proof}
(i) $\cZ_c$ is isomorphic to $\{(a,b)\in V^{c_1}\times V^{c_2}:C^{c_3}(-a-b)=0\}$. The maps
$(p,q)\mapsto p\pm q$ are dominant on $V\times V$ \cite[Lemma~2.2(c)]{II}, so the function
$C^{c_3}(-a-b)$ does not vanish identically. As $\mathbf0\in\cZ_c$, the variety has pure dimension $2s-3$. For
$a\in V^{c_1}$ the fiber $V^{c_2}\cap(-V^{c_3}-a)$ of the first projection has dimension at most
$s-2$, unless $V^{c_2}=-V^{c_3}-a$. This happens for at most one point $a$, because $C$ is not a
cylinder (see the proof of Lemma~\ref{a:lem:translations}(i), which does not use the symmetry assumed there),
and then the fiber has dimension $s-1$. If the first projection of
a component $\cZ'$ were not dominant, its image would have dimension at most $s-2$, and
$\dim\cZ'\le\max(2s-4,\,s-1)<2s-3$ because $s\ge3$. The other coordinates are treated in the same
way.

(ii) At a general smooth point the tangent vectors $(\xi_1,\xi_2,\xi_3)$ of $\cZ'$ satisfy
$\xi_m\in T_m$ and $\xi_1+\xi_2+\xi_3=0$. If $T_i=T_j$, then $\xi_k\in T_i$ for the third index $k$.
By (i) and generic smoothness, the differential of the $k$-th projection is surjective onto
$T_k$, so $T_k=T_i$.

(iii) Apply Lemma~\ref{p:lem:beta} to $W$, using the 3SC on $W$ and $x\in W^3$.
\end{proof}

Let $\nu\in\{0,1\}$ be the multiplicity of $2V$ in $P$. By \cite[Corollary~5.2]{II},
\begin{equation}\label{d:eq:nu}
\ord_0P=2+2\nu,\qquad\ord_0C\in\{1,2\}.
\end{equation}
Let $Q$ be the quadratic part of $P$, and for $\nu=1$ let $F$ be the part of degree four of $P$, its
initial form. For $\nu=1$ we write $P(z)=C^\pm(z/2)\,H_2^\pm(z)$. Since $P$ is even, $-2V$ also has
multiplicity one, and $H_2^\pm(2x)\neq0$ for general $x\in V^\pm$.

\begin{lemma}[Two identities]\label{d:lem:identities}
In the setting \eqref{d:eq:setting}, let $\cZ'$ be an irreducible component of $\cZ_c$ on which some
$\delta_{ij}$ does not vanish identically, let $x$ be a general point of $\cZ'$,
$\{i,j,k\}=\{1,2,3\}$ and $v\in T_i$.
\begin{enumerate}
\item[\textup{(a)}] If $\nu=0$, then
\begin{equation}\label{d:eq:id2}
\delta_{ij}(x)\,\delta_{ik}(x)\,Q(v)+P(2x_i)\,n_j(v)\,n_k(v)=0 .
\end{equation}
\item[\textup{(b)}] If $\nu=1$, then, with $\eps:=c_i$,
\begin{equation}\label{d:eq:id4}
\delta_{ij}(x)\,\delta_{ik}(x)\,F(v)=\tfrac18\,H_2^\eps(2x_i)\;D^2C^\eps(x_i)[v,v]\;n_j(v)\,n_k(v) .
\end{equation}
\end{enumerate}
\end{lemma}
\begin{proof}
Set $\eps=c_i$. By Lemma~\ref{d:lem:components}(iii), $\beta_x$ vanishes on $W$.
The point $-x_i$ lies on $-V^\eps\subset W$. Let $q(t)=-x_i+\eta(t)$, $\eta(t)=tv+t^2w+O(t^3)$, be an analytic
arc on $-V^\eps$. Then $C^\eps(x_i-\eta)=0$ gives $v\in T_i$ and
$DC^\eps(x_i)[w]=\tfrac12D^2C^\eps(x_i)[v,v]$, and every $v\in T_i$ occurs. Since
$-x_i-x_j=x_k$ and $P$ is even,
\[
\beta_x(q)=P(\eta)\,P(x_j-x_i+\eta)\,P(x_k-x_i+\eta)
+P(2x_i-\eta)\,P(x_k+\eta)\,P(x_j+\eta),
\]
and $P(x_m+\eta)=t\,n_m(v)+O(t^2)$ for $m=j,k$. If $\nu=0$, then $P(\eta)=t^2Q(v)+O(t^3)$,
and the coefficient of $t^2$ is the left-hand side of \eqref{d:eq:id2}. This is the expansion of
Lemma~\ref{p:lem:expansion}. If $\nu=1$, then $P(\eta)=t^4F(v)+O(t^5)$, and
\[
C^\eps\bigl(x_i-\tfrac12\eta\bigr)=-\tfrac12t^2\,DC^\eps(x_i)[w]+\tfrac18t^2\,D^2C^\eps(x_i)[v,v]+O(t^3)
=-\tfrac18t^2\,D^2C^\eps(x_i)[v,v]+O(t^3),
\]
so that $P(2x_i-\eta)=-\tfrac18t^2H_2^\eps(2x_i)D^2C^\eps(x_i)[v,v]+O(t^3)$. The coefficient of
$t^4$ gives \eqref{d:eq:id4}.
\end{proof}
For $\nu=1$ the factor $P(2x_i)$ of \eqref{d:eq:id2} vanishes. The identity \eqref{d:eq:id4} still
contains the normals at the two other points.

\begin{lemma}[Independent normals]\label{d:lem:independent}
In the setting \eqref{d:eq:setting}, let $\cZ'$ be an irreducible component of $\cZ_c$, and suppose
that at one point of $\cZ'$ the covectors $DC^{c_1}(x_1)$, $DC^{c_2}(x_2)$, $DC^{c_3}(x_3)$ are
linearly independent. Then $n_1,n_2,n_3$ are linearly independent at the general points of $\cZ'$,
none of the functions $\delta_{ij}$ vanishes identically on $\cZ'$, and Lemma~\textup{\ref{d:lem:identities}}
applies to $\cZ'$.
\end{lemma}
\begin{proof}
Linear independence holds on a nonempty open subset of $\cZ'$. By
Lemma~\ref{d:lem:components}(i), we can choose a point of this subset at which all three
cofactors $(P/C^{c_m})(x_m)$ are nonzero. Then $n_m$ is a nonzero multiple of $DC^{c_m}(x_m)$
for each $m$, proving generic independence. In the two free vector coordinates of $\cZ_c$
the three scalar equations have independent differentials there. Thus $\cZ_c$ is smooth of
dimension $2s-3$ near this point, with tangent vectors precisely the triples
$(\xi_1,\xi_2,\xi_3)$ satisfying $\xi_m\in\ker n_m$ and $\xi_1+\xi_2+\xi_3=0$.

To see that $x\mapsto x_i-x_j$ has surjective differential, let $h\in\C^s$ and solve
\[
 n_j(\xi_j)=0,\qquad n_i(\xi_j)=-n_i(h),\qquad n_k(\xi_j)=-\tfrac12 n_k(h).
\]
Put $\xi_i=h+\xi_j$ and $\xi_k=-\xi_i-\xi_j$. This gives a tangent vector with
$\xi_i-\xi_j=h$. Hence the difference map is dominant on $\cZ'$, and the nonzero
polynomial $P$ cannot vanish identically on its image.
\end{proof}

\begin{lemma}[The triangle]\label{d:lem:triangle}
In the setting \eqref{d:eq:setting}, let $\cZ'$ be an irreducible component of $\cZ_c$ on which none
of the functions $\delta_{ij}$ vanishes identically, and let $G:=Q$ if $\nu=0$ and $G:=F$ if
$\nu=1$.
\begin{enumerate}
\item[\textup{(a)}] If $\nu=0$, then $Q$ is not a product of two linearly independent linear forms.
\item[\textup{(b)}] If $\nu=0$ and $Q=\kappa\,\ell^2$ with a linear form $\ell$, then at the general
points of $\cZ'$ the form $\ell$ lies in the span of $n_i$ and $n_j$ for all $i\neq j$.
\item[\textup{(c)}] If $G=\kappa\,\ell^a$ or $G=\kappa\,\ell^am^b$ with linear forms $\ell,m$ and $a,b\ge1$,
then $n_1,n_2,n_3$ are linearly dependent at the general points of $\cZ'$.
\end{enumerate}
\end{lemma}
\begin{proof}
Let $x$ be a general point of $\cZ'$. By Lemma~\ref{d:lem:components}(i), each $x_i$ is
general on its component. For any \emph{fixed} independent linear forms $\ell,m$, we
have $n_i\notin\langle\ell,m\rangle$ at a general point. Otherwise every nonzero vector
$u$ annihilated by both forms would satisfy $D_uC|_V=0$, hence $D_uC=0$ by degree.
Such a vector exists since $s\ge3$, contradicting our assumption on cylinders.
Thus $\ell|_{T_i},m|_{T_i}$ are independent. A nonzero restriction $n|_{T_i}$ is proportional
to $\ell|_{T_i}$ precisely when $\ell\in\langle n_i,n\rangle$. We use unique factorization
in the polynomial ring of $T_i$.

(a) Let $Q=\kappa\,\ell m$ with $\ell,m$ independent. By \eqref{d:eq:id2}, where $\delta_{ij}\delta_{ik}\neq0$
and $P(2x_i)\neq0$ (because $\nu=0$), the product $n_j|_{T_i}\,n_k|_{T_i}$ is a nonzero multiple of
$\ell|_{T_i}\,m|_{T_i}$. Thus one of the forms $n_j|_{T_i}$, $n_k|_{T_i}$ is proportional to $\ell|_{T_i}$
and the other one to $m|_{T_i}$. Thus the plane $\langle n_i,n_j\rangle$ contains exactly one of $\ell$,
$m$ (not both, since $n_i\notin\langle\ell,m\rangle$), and $\langle n_i,n_k\rangle$ contains the other
one. Label the edge $\{i,j\}$ of the triangle with the vertices $1,2,3$ by the form contained in
$\langle n_i,n_j\rangle$. Then at every vertex the two edges have different labels. This is
impossible with two labels and three edges.

(b) By \eqref{d:eq:id2}, $n_j|_{T_i}\,n_k|_{T_i}$ is a nonzero multiple of $(\ell|_{T_i})^2\neq0$, so both
factors are proportional to $\ell|_{T_i}$.

(c) Suppose that $n_1,n_2,n_3$ are independent at $x$. Then $n_j|_{T_i}$ and $n_k|_{T_i}$
are independent. Moving the second term of \eqref{d:eq:id2} to the right when $\nu=0$,
we see from \eqref{d:eq:id2} or \eqref{d:eq:id4} that the product of these restrictions
divides $G|_{T_i}\ne0$. If $G$ is a power of a single linear form up to scaling, both
restrictions must be proportional, a contradiction. Otherwise one is proportional to
$\ell|_{T_i}$ and the other to $m|_{T_i}$. The edge labeling from (a) again gives a
contradiction.
\end{proof}

\subsection{Sections by parallel hyperplanes}\label{d:sec:sections}
\begin{lemma}\label{d:lem:planes}
Let $s\ge3$, let $C$ be an irreducible polynomial on $\C^s$ which is not a cylinder, $V=V(C)$, and
let $t$ be a nonzero linear form such that for general $\tau\in\C$ every irreducible component of
$V_\tau:=V\cap\{t=\tau\}$ is an affine subspace of dimension $s-2$. Then the variety
$\{(x_1,x_2,x_3)\in V^3:x_1+x_2+x_3=0\}$ has an irreducible component at whose general points the
covectors $DC(x_1)$, $DC(x_2)$, $DC(x_3)$ are linearly independent.
\end{lemma}
\begin{proof}
We use coordinates $(t,y)$, $y\in\C^{s-1}$. The form $t$ is not constant on $V$, so for general $\tau$
the set $V_\tau$ is a nonempty union of finitely many affine hyperplanes
$A=\{t=\tau,\ d_A\cdot y=e_A\}$ of $\{t=\tau\}$. The class $[d_A]\in\PP^{s-2}$ is the
\emph{direction} of $A$.

\emph{Step 1. The direction curve.}
A general point $p\in V$ is smooth on both $V$ and $V_{t(p)}$ and lies on a unique component
$A_p$ of $V_{t(p)}$. The direction of $A_p$ is the class $g(p)$ of the restriction of $DC(p)$ to
$\ker t$. The rational map $g\colon
V\dashrightarrow\PP^{s-2}$ is nonconstant. Otherwise $D_uC$ would vanish on $V$ for the vectors
$u\in\ker t$ annihilated by the constant direction, which form a space of dimension $s-2\ge1$, and
$C$ would be a cylinder. Let $\Delta\subset\C\times\PP^{s-2}$ be the closure of the image of
$(t,g)$. Since $(t,g)$ is constant on the hyperplanes $A_p$, $\Delta$ is an irreducible curve. Its
projection to $\PP^{s-2}$ is not constant, and its projection to $\C$ is dominant.

\emph{Step 2. Two directions.}
For general $\tau$ we claim that there are components $A$ of $V_\tau$
and $B$ of $V_{-2\tau}$ with $[d_A]\ne[d_B]$. This is a constructible condition on $\tau$
by projection from the corresponding pairs in $\Delta$. If it fails generically, then all
components of the two fibers have the same direction for general $\tau$.
It follows that $(-2\tau,\gamma)\in\Delta$ for general
$(\tau,\gamma)\in\Delta$, and then for all $(\tau,\gamma)\in\Delta$. For a point
$(\tau_0,\gamma_0)\in\Delta$ with $\tau_0\neq0$ the points $((-2)^n\tau_0,\gamma_0)$, $n\ge0$, lie on
$\Delta$. Thus the fiber of $\Delta$ over $\gamma_0$ is infinite and
$\Delta=\C\times\{\gamma_0\}$, a contradiction.

\emph{Step 3. Local sheets.}
On a dense open subset of $V$, the hypersurface is smooth, $t|_V$ is a submersion and
$dg\ne0$, since both maps are nonconstant. For general $\tau$, every component of
$V_\tau$ and $V_{-2\tau}$ meets this open set. Indeed, the complement has dimension at most
$s-2$ and its general fibers over the $t$-line have dimension at most $s-3$.

Choose $\tau,A,B$ as in Step~2 and a general point of $A$. After reordering the
$y$-coordinates, the implicit function theorem writes $V$ locally as a graph
$y_{s-1}=\phi(t,y_1,\ldots,y_{s-2})$ over a polydisc. We may take the $t$-disc to avoid
all exceptional levels. At each fixed $t$ the graph is contained in a finite union of
hyperplanes, hence in one of them by the identity theorem. Thus $\phi$ is affine in the
$y$-variables, with holomorphic coefficients in $t$. We can write its equation as
$d(t)\cdot y=e(t)$, with $d(\tau)=d_A$ and $e(\tau)=e_A$. For each fixed $t$, the
polynomial $C(t,\cdot)$ vanishes on an open piece of the hyperplane and therefore on
the entire hyperplane.

The union of these hyperplanes over the disc is a smooth sheet $S_A\subset V$, with
conormal at $(\tau,y)\in A$ given by
\[
 d_A\,dy+\bigl(d'(\tau)\cdot y-e'(\tau)\bigr)\,dt .
\]
Since $g=[d(t)]$ near the chosen point and $dg\ne0$ there, $d'(\tau)$ is not proportional
to $d_A$. The same construction gives a sheet $S_B\subset V$ along $B$, with conormals
of the form $d_B\,dy+\lambda(y)\,dt$ on $B$.

\emph{Step 4. A triple.} The set $-2A=\{-2a:a\in A\}$ is a hyperplane of the level $\{t=-2\tau\}$
with the direction $[d_A]\neq[d_B]$. Thus it meets $B$. Choose $c\in B\cap(-2A)$ and put
$a_0:=-\tfrac12c\in A$. For $a\in A$ the point $b:=2a_0-a$ lies on the affine space $A$, and
$a+b+c=0$. The conormals of $S_A$ at $a$ and $b$ have the same part $d_A\,dy$, and their
coefficients of $dt$ differ by $d'(\tau)\cdot(y_a-y_b)=2\,d'(\tau)\cdot(y_a-y_{a_0})$. Here
$y_a-y_{a_0}$ runs through $\ker d_A$, on which $d'(\tau)$ does not vanish. Thus for general $a\in A$
the two conormals span $\langle dt,\,d_A\,dy\rangle$, and the conormal of $S_B$ at $c$ does not lie in
this plane, because $d_B$ is not proportional to $d_A$. Thus the conormals of the sheets $S_A$,
$S_A$, $S_B$ at $a$, $b$, $c$ are linearly independent.

\emph{Step 5. Passing to smooth points.}
The point $c$ need not be smooth on $V$. Near $(a,b,c)$ the set
$\{(x_1,x_2,x_3)\in S_A\times S_A\times S_B:x_1+x_2+x_3=0\}$ is a complex manifold of dimension
$2s-3$, and each of its three projections to the sheets is a submersion at $(a,b,c)$, because the
tangent hyperplanes of the other two sheets are different and span $\C^s$. The singular points of
$V$ form a nowhere dense analytic subset of each sheet. Hence there are zero-sum triples
$(x_1,x_2,x_3)$ arbitrarily close to $(a,b,c)$ with $x_1,x_2\in S_A$, $x_3\in S_B$ smooth points of
$V$. There $DC(x_m)$ is a conormal of the sheet, and the three covectors are linearly independent.
Such a triple lies on an irreducible component of the variety of zero-sum triples of $V$, and the
independence is an open condition on this component.
\end{proof}

\begin{lemma}\label{d:lem:flat-sections}
Let $s\ge3$, $C$, $V$ and $t$ be as in Lemma~\textup{\ref{d:lem:planes}}, without the hypothesis on
$V_\tau$. If for general $p\in V$ the quadratic form $D^2C(p)$ vanishes on $\ker DC(p)\cap\ker t$,
then for general $\tau$ every irreducible component of $V_\tau$ is an affine subspace of dimension
$s-2$.
\end{lemma}
\begin{proof}
For general $\tau$ the set $V_\tau$ is a hypersurface of the affine space $\{t=\tau\}$ of dimension
$s-1\ge2$, with the equation $C|_{\{t=\tau\}}$, and the hypothesis holds at the general points of each
of its components. At such a point $p$ the tangent space of $V_\tau$ is $\ker DC(p)\cap\ker t$, and
the differential in a tangent direction $v$ of the Gauss map $p\mapsto[DC(p)|_{\ker t}]$
is represented by the class of $D^2C(p)[v,\cdot\,]|_{\ker t}$ modulo the span of $DC(p)|_{\ker t}$.
This class vanishes precisely when $D^2C(p)[v,u]=0$ for every tangent vector $u$, which
follows by polarization. Thus the Gauss map has zero differential and is constant on
each irreducible component. A linear form defining this fixed tangent direction is constant
on the component, which is therefore an affine hyperplane of $\{t=\tau\}$.
\end{proof}

\subsection{Proof of Theorem~\ref{d:thm:essential}}\label{d:sec:proof-essential}
\subsubsection{Reduction to the essential variables}
\begin{lemma}[Passive variables]\label{d:lem:passive}
Let $\C^s=\C^r\times\C^{s-r}$ with coordinates $(x,z)$, $r\ge2$, let $C$ be an irreducible polynomial
in $x$ alone such that $V(C)$ is a simple component of $V(P)$, and suppose that $P$ satisfies the
\textup{3SC} on $V(C)$. For a linear map $L\colon\C^r\to\C^{s-r}$ put $P_L(x):=P(x,Lx)$. Then for
general $L$ the polynomial $P_L$ on $\C^r$ is even and not zero, $P_L(0)=0$, $C$ is a simple factor of
$P_L$, and $P_L$ satisfies the \textup{3SC} on the zero set of $C$ in $\C^r$.
\end{lemma}
\begin{proof}
The graph of $L$ is a linear subspace, so
\[
S_3[P_L](x_1,x_2,x_3)=S_3[P]\bigl((x_1,Lx_1),(x_2,Lx_2),(x_3,Lx_3)\bigr),
\]
and $(x,Lx)\in V(C)$ if and only if $C(x)=0$. Write $P=C\,H$ with $C\nmid H$. The maps $L$
for which $H(x,Lx)$ vanishes on $\{C=0\}\subset\C^r$ form a closed set, since each fixed $x$
gives a polynomial equation in the entries of $L$. If this set contained all $L$, then for
every $x\neq0$ with $C(x)=0$, the values $Lx$ would exhaust $\C^{s-r}$, forcing $H(x,\cdot)$
to vanish identically. This would give $C\mid H$ by density, a contradiction.
\end{proof}

\begin{proposition}\label{d:prop:impossible}
In the setting \eqref{d:eq:setting} the origin is not a smooth point of $V$, and if $\ord_0C=2$, the
quadratic form $C_{\min}$ has rank at least three.
\end{proposition}
\begin{proof}[Proof of Theorem~\textup{\ref{d:thm:essential}}, assuming
Proposition~\textup{\ref{d:prop:impossible}}]
Let $r$ be the number of essential variables of $C$. If $r=1$, the irreducible polynomial $C$ is a
polynomial in one linear form, hence linear, and $V$ is a hyperplane. Suppose $r\ge3$, and choose
linear coordinates $(x,z)$ such that $C$ is a polynomial in $x\in\C^r$ alone. On $\C^r$ the polynomial
$C$ is irreducible and not a cylinder, its zero set is not a cone, and $C_{\min}$ is unchanged. By
Lemma~\ref{d:lem:passive} we may replace $P$ by $P_L$. Then \eqref{d:eq:setting} holds with $s=r$, and
the hypothesis of the theorem contradicts Proposition~\ref{d:prop:impossible}. Hence $r=2$.
\end{proof}
The rest of this subsection proves Proposition~\ref{d:prop:impossible} in the setting
\eqref{d:eq:setting}. We treat $\nu=0$ and $\nu=1$ separately. We use repeatedly that the
tangent hyperplanes of $V$ take infinitely many values and that $D^2C(p)|_{T_p}\ne0$
at a general $p\in V$ \cite[Lemma~2.2]{II}. In particular, a fixed nonzero homogeneous
polynomial cannot vanish identically on $T_p$ for general $p$, since it has only finitely
many linear factors up to scaling.

\subsubsection{The case \texorpdfstring{$\nu=0$}{nu=0}}
By \eqref{d:eq:nu}, $\ord_0P=2$ and $Q\neq0$, and $P(2x)\neq0$ for general $x\in V^\pm$.

\begin{lemma}[A double point]\label{d:lem:double}
In the setting \eqref{d:eq:setting}, let $\nu=0$ and $\ord_0C=2$, with no restriction on
the rank of $C_{\min}$. Then $V=-V$, $C$ is even and $P=C\,K$ with $K(0)\neq0$.
On every irreducible component of $\cZ_{+++}$ containing $\mathbf0:=(0,0,0)$,
none of the functions $\delta_{12}$, $\delta_{13}$, $\delta_{23}$ vanishes identically.
\end{lemma}
\begin{proof}
If $V\neq-V$, then $C$ and $C^-$ are different factors of $P$ which vanish at the origin to order
two, and $\ord_0P\ge4$. Thus $V=-V$, $C(-x)=\pm C(x)$, and $C$ is even because $C_{\min}$ has degree two.
Then $K:=P/C$ has order zero at the origin, and $Q=K(0)\,C_{\min}$. For general $x\in V$ we have
$n(x)=K(x)DC(x)$, and on $T_x$ the forms $D^2P(x)$ and $K(x)D^2C(x)$ coincide. So
$Q|_{T_x}\neq0$ and $D^2P(x)|_{T_x}\neq0$.

Let $\mathfrak F$ be the set of the irreducible components of $\cZ_{+++}$ which contain $\mathbf0$. It
is not empty. We use two facts. (1) If $\cZ'\in\mathfrak F$ and $m,n\in\Z$, then $P(mx_1+nx_2)$
vanishes identically on $\cZ'$ if and only if $C(mx_1+nx_2)$ does, since the function $K(mx_1+nx_2)$ on the
irreducible variety $\cZ'$ is not zero at $\mathbf0$. (2) An irreducible closed subset of
$\cZ_{+++}$ of dimension $2s-3$ which contains $\mathbf0$ belongs to $\mathfrak F$, because
$\cZ_{+++}$ has pure dimension $2s-3$.

\emph{None or all.} Let $\cZ'\in\mathfrak F$. The proofs of Lemmas~\ref{b:lem:types},
\ref{b:lem:flat2} and~\ref{b:lem:flat3} apply here. Indeed, if some $\delta_{ij}$ does
not vanish identically, then $\beta_x|_V=0$ by Lemma~\ref{d:lem:components}(iii).
The expansions of Lemmas~\ref{p:lem:expansion} and~\ref{p:lem:higher} apply to arcs
on $V$ through $-x_i$. We also have surjective differentials of the three projections
at a general point, together with $P(2x_i)\ne0$, $Q|_{T_i}\ne0$ and $D^2P(x_i)|_{T_i}\ne0$.
If at least one but not all of the three functions vanish identically, the first of the
three arguments gives proportional normals. The second forces at least two functions to
vanish identically, and the third excludes exactly two. Thus either none or all vanish
identically on $\cZ'$.

\emph{Not all.} Suppose that all three vanish identically on some $\cZ'\in\mathfrak F$. We write the
triples as $(a,b,-a-b)$ and use the maps $\varphi_M$, $M\in\GL_2(\Z)$, and the matrices $E$, $S$, $J$
of Lemma~\ref{b:lem:lattice}. Let $\cG$ be the set of all $M$ such that $\varphi_M(\cZ')\in\mathfrak F$
and all three functions $\delta_{ij}$ vanish identically on $\varphi_M(\cZ')$. Let $M\in\cG$ and
$\cZ'':=\varphi_M(\cZ')$. By (1) the points $a-b$, $2a+b$, $a+2b$ lie on $V$ for $(a,b,-a-b)\in\cZ''$.
Hence the triples $(a+b,\,a,\,-2a-b)$ lie in $\cZ_{+++}$. They form an irreducible closed set of
dimension $2s-3$ through $\mathbf0$, which belongs to $\mathfrak F$ by (2). The difference of its
first two entries is $b\in V$, so one of its functions $\delta_{ij}$ vanishes identically, and then
all do. Thus $EM\in\cG$. In the same way the triples $(a,-b,b-a)$ form an element of $\mathfrak F$ on
which the difference $a+b$ of the first two entries lies on $V$, so $JM\in\cG$, and $SM\in\cG$ by the
symmetry. Since $E$, $S$, $J$ generate $\GL_2(\Z)$ as a monoid, $\cG=\GL_2(\Z)$.
In particular $C(a+nb)=0$ for every integer $n$ and every $(a,b,-a-b)\in\cZ'$.
The leading coefficient in degree $d=\deg C$ of this polynomial in $n$ is $C_d(b)$,
where $C_d$ is the top homogeneous part of $C$. Dominance of the second projection
gives $C\mid C_d$, forcing $C$ to be homogeneous, a contradiction.
\end{proof}

\begin{lemma}[A smooth point]\label{d:lem:smooth}
Let $\nu=0$, and let the origin be a smooth point of $V$. Then $\cZ_{++-}$ has an irreducible
component on which none of the functions $\delta_{12}$, $\delta_{13}$, $\delta_{23}$ vanishes
identically. At its general points the covectors $n_1,n_2,n_3$ are pairwise nonproportional.
\end{lemma}
\begin{proof}
The triples $(a,0,-a)$, $a\in V$, form an irreducible subset of $\cZ_{++-}$. Let $\cZ'$ be an
irreducible component which contains it. For general $a\in V$ the covector $DC(a)$ is not proportional to
$DC(0)\neq0$, and $DC^-(-a)=-DC(a)$. Thus neither the pair $DC(x_1),DC(x_2)$ nor the pair
$DC(x_2),DC^-(x_3)$ is proportional at all points of $\cZ'$. Hence $n_1,n_2$ are not proportional at
the general points of $\cZ'$, nor are $n_2,n_3$, and by Lemma~\ref{d:lem:components}(ii) nor are
$n_1,n_3$. At $(a,0,-a)$ we have $\delta_{13}=P(2a)\neq0$ for general $a$. Thus $\delta_{13}$ does not
vanish identically on $\cZ'$, and \eqref{d:eq:id2} holds at the general points of $\cZ'$ for
$i=1,2,3$. If $\delta_{12}$ vanished identically, \eqref{d:eq:id2} for $i=1$ would give
$n_2(v)\,n_3(v)=0$ for $v\in T_1$, so that $n_2$ or $n_3$ would be proportional to $n_1$. If
$\delta_{23}$ vanished identically, \eqref{d:eq:id2} for $i=3$ would give the same for $n_1$ or $n_2$
and $n_3$.
\end{proof}

\begin{lemma}[Rank one]\label{d:lem:levels}
Let $\nu=0$ and $Q=\kappa\,\ell^2$ with a linear form $\ell$, and suppose that some $\cZ_c$ has an
irreducible component $\cZ'$ on which none of the functions $\delta_{ij}$ vanishes identically. Then
for general $\tau$ every irreducible component of $V\cap\{\ell=\tau\}$ is an affine subspace of
dimension $s-2$.
\end{lemma}
\begin{proof}
Let $f^\pm\colon V^\pm\dashrightarrow\PP^{s-2}$ send $x$ to the class of $DC^\pm(x)$
modulo $\ell$. This is defined at a general point, since $T_x\ne\ker\ell$ there.
The maps have the same image closure $I$ because $DC^-(-x)=-DC(x)$. Write $k=\dim I$.
If $k=0$, all normals lie in a fixed two-dimensional space, making $C$ a cylinder.
Hence $k\ge1$, and the general fibers of $f^\pm$ have pure dimension $s-1-k$.
By Lemma~\ref{d:lem:triangle}(b), on a dense open subset of $\cZ'$ we have
$\ell\in\langle n_i,n_j\rangle$ for every $i\ne j$. Thus the three values
$f^{c_i}(x_i)$ agree there. Let $\psi\colon\cZ'\dashrightarrow I$ denote their common
value. The first projection is dominant, so $\psi$ is dominant as well.
The general fiber $\psi^{-1}(\gamma)$ has pure dimension $2s-3-k$ and injects into the
product of the fibers of $f^{c_1},f^{c_2}$ over $\gamma$. Therefore
$2s-3-k\le2(s-1-k)$, giving $k=1$,
and for every irreducible component of $\psi^{-1}(\gamma)$ there are irreducible components $X$, $Y$
of the closures of these two fibers, of dimension $s-2$, such that the pairs $(x_1,x_2)$ are dense
in $X\times Y$. The third entries $-x_1-x_2$ lie in the fiber of $f^{c_3}$ over $\gamma$, of dimension
$s-2$. Let $Z$ be the closure of $-(X+Y)$, an irreducible set of dimension at most $s-2$. For
$y\in Y$ the irreducible closed set $X+y$ of dimension $s-2$ is contained in $-Z$, so $X+y=-Z$.
Therefore $Z+(y-y')=Z$ for all $y,y'\in Y$. The stabilizer $\Lambda:=\{u\in\C^s:Z+u=Z\}$ is a closed
subgroup of $\C^s$. Indeed, the conditions $z+u,z-u\in Z$ for all $z\in Z$ are closed.
If $u\in\Lambda$, then all integer multiples of $u$ lie in $\Lambda$, so closedness gives
$\C u\subset\Lambda$. Thus $\Lambda$ is linear. Since $Y-Y\subset\Lambda$ and $Z$ contains
a translate of $\Lambda$, we have $s-2\le\dim\Lambda\le\dim Z=s-2$.
Hence $Z,Y,X$ are translates of $\Lambda$.

Let $x$ be a general point of $\cZ'$ and $\gamma:=\psi(x)$. Then $x_1\in X$ for sets $X,Y,Z$ as above,
with $x_2\in Y$ and $x_3\in Z$. Since $X\subset V^{c_1}$, $Y\subset V^{c_2}$, $Z\subset V^{c_3}$, the
subspace $\Lambda$ lies in $T_1\cap T_2\cap T_3$. Thus it is annihilated by $n_1,n_2$ and by
$\ell\in\langle n_1,n_2\rangle$. Hence $X=x_1+\Lambda$ is an affine subspace of dimension $s-2$
contained in $V^{c_1}\cap\{\ell=\ell(x_1)\}$, and it is an irreducible component of this set, which has
pure dimension $s-2$. The first projection of $\cZ'$ is dominant, so the
points $x_1$ obtained in this way contain a dense open subset of $V^{c_1}$.
Shrinking this subset, we may assume that $\ell|_{V^{c_1}}$ is smooth
there. Thus each such $x_1$ belongs to a unique component of its fiber.
The complement has dimension at most $s-2$, so its intersection with a
general fiber is empty or has dimension at most $s-3$. Every component of
that fiber has dimension $s-2$ and hence meets the open subset. Each
component is therefore an affine subspace. The assertion for the other
sign follows from $V^-=-V^+$.
\end{proof}

\begin{proof}[Proof of Proposition~\textup{\ref{d:prop:impossible}} for $\nu=0$]
Suppose that the origin is smooth or is a double point with $\rank C_{\min}\le2$.
In the smooth case $C_{\min}$ is linear and $P/C$ has order one at the origin, so $Q$
splits into two linear factors. In the double-point case $Q=K(0)\,C_{\min}$ has rank
at most two and splits over $\C$ as well. Write $Q=\kappa\,\ell m$. By
Lemma~\ref{d:lem:smooth}, respectively Lemma~\ref{d:lem:double}, there is a coloring $c$ and an
irreducible component $\cZ'$ of $\cZ_c$ on which none of the functions $\delta_{ij}$ vanishes
identically. By Lemma~\ref{d:lem:triangle}(a) the forms $\ell,m$ are proportional, so $Q=\kappa'\ell^2$. By
Lemma~\ref{d:lem:levels} and Lemma~\ref{d:lem:planes} with $t=\ell$ there is an irreducible component
of $\cZ_{+++}$ at whose general points the three normals are linearly independent. By
Lemma~\ref{d:lem:independent} none of its functions $\delta_{ij}$ vanishes identically, and
Lemma~\ref{d:lem:triangle}(c) gives a contradiction.
\end{proof}

\subsubsection{The case \texorpdfstring{$\nu=1$}{nu=1}}
Now $\ord_0P=4$, and $F$ is the initial form of $P$. Let $C_{[2]}(z):=C(z/2)$, $H:=P/C$ and
$H_2:=P/C_{[2]}$. An \emph{arc direction} of $V$ is a vector $e\neq0$ such that there is a convergent
power series $\gamma(\epsilon)=\epsilon^ke+O(\epsilon^{k+1})$, $k\ge1$, with $C(\gamma(\epsilon))=0$
\cite[Section~5.1]{II}.

\begin{lemma}\label{d:lem:arcdir}
Every vector $e\neq0$ with $C_{\min}(e)=0$ is an arc direction of $V$.
\end{lemma}
\begin{proof}
Let $\pi\colon B\to\C^s$ be the blow-up of the origin, $E=\PP^{s-1}$ the exceptional divisor and
$\widetilde V$ the closure of $\pi^{-1}(V\setminus\{0\})$. Then $\widetilde V\cap E$ is the set of the
classes $[e]$ with $C_{\min}(e)=0$, and no irreducible component of $\widetilde V$ lies in $E$. For a
point $\xi=[e]\in\widetilde V\cap E$ take an irreducible curve through $\xi$ in
$\widetilde V$ not contained in $E$. For instance, cut by general local hyperplanes
through $\xi$ until the intersection with $E$ is zero-dimensional at $\xi$, and take
a curve component through that point. A branch on its normalization gives a holomorphic
arc $\alpha$ with $\alpha(0)=\xi$ and $\alpha(\epsilon)\notin E$ for $\epsilon\ne0$ near zero.
The projected arc $\gamma=\pi\circ\alpha$ has leading term $\epsilon^k e'$ with $e'\ne0$,
and its lift tends to $[e']=[e]$. Write $e'=ce$ and choose $\zeta^k=c^{-1}$.
Then $\gamma(\zeta\epsilon)$ has the prescribed leading vector $e$.
\end{proof}

\begin{lemma}\label{d:lem:soft}
Let $\nu=1$, and let $p$ be a general point of $V$. For every arc direction $e$ of $V$ with
$D_eC(p)\neq0$ and every $v\in T_p$ with $F(v)\neq0$,
\begin{equation}\label{d:eq:soft}
\frac34\,\frac{D_e^2C(p)}{D_eC(p)}+2\,\frac{D_eH(p)}{H(p)}-\frac{D_eH_2(2p)}{H_2(2p)}
=\frac{D^2C(p)[v,v]\;D_e^2F(v)}{8\,D_eC(p)\,F(v)} .
\end{equation}
We obtain two consequences.
\begin{enumerate}
\item[\textup{(a)}] If $\ell$ is a linear form with $\ker\ell\subset\{C_{\min}=0\}$ and $D_e^2F=0$ for
all $e\in\ker\ell$, then $D^2C(p)$ vanishes on $T_p\cap\ker\ell$.
\item[\textup{(b)}] If $e$ is an arc direction and $D_e^2F=\kappa\,F/G$ with a constant
$\kappa\neq0$ and a quadratic form $G$, then $D^2C(p)|_{T_p}$ is a multiple of $G|_{T_p}$.
\end{enumerate}
\end{lemma}
\begin{proof}
\eqref{d:eq:soft} is \cite[Lemma~5.6]{II} for a simple component. In that case the multiplicity is $\mu=1$,
$\Theta(p)=D_e^2C(p)/D_eC(p)+2D_eH(p)/H(p)$, and the conditions on $p$ are that $p$ is a smooth point
with $H(p)H_2(2p)\neq0$, which holds for general $p$. Recall that $F|_{T_p}\neq0$. (a) Fix a general
$p$. By Lemma~\ref{d:lem:arcdir} every nonzero $e\in\ker\ell$ is an arc direction, and for those with
$D_eC(p)\neq0$ the right-hand side of \eqref{d:eq:soft} vanishes. Multiplying by $D_eC(p)H(p)H_2(2p)$ we
obtain an identity between quadratic forms in $e$,
\[
3\,D_e^2C(p)\,H(p)H_2(2p)=4\,D_eC(p)\,\bigl[D_eH_2(2p)\,H(p)-2\,D_eH(p)\,H_2(2p)\bigr],
\]
which holds on a dense subset of $\ker\ell$, hence on $\ker\ell$. For $e\in\ker\ell\cap T_p$ the
right-hand side vanishes. (b) The left-hand side of \eqref{d:eq:soft} does not depend on $v$. So
$D^2C(p)[v,v]=\kappa'\,G(v)$ for all $v\in T_p$ with $F(v)\neq0$, with a number $\kappa'$ depending on
$p$ and $e$, and then for all $v\in T_p$. (Here $D_eC(p)\neq0$ for general $p$, because $C$ is not a
cylinder.)
\end{proof}

\begin{proof}[Proof of Proposition~\textup{\ref{d:prop:impossible}} for $\nu=1$]
Suppose that the origin is smooth or is a double point with $\rank C_{\min}\le2$.
We first exclude $F=\kappa\,\ell^4$ and $F=\kappa\,\ell^3m$ with $\ker\ell\subset\{C_{\min}=0\}$.
For either form, $D_e^2F=0$ for every $e\in\ker\ell$,
so by Lemma~\ref{d:lem:soft}(a) and Lemma~\ref{d:lem:flat-sections} the general level sets of $\ell$ on
$V$ are unions of affine subspaces of dimension $s-2$. By Lemmas~\ref{d:lem:planes}
and~\ref{d:lem:independent} there is a component of $\cZ_{+++}$ with linearly independent normals on
which no $\delta_{ij}$ vanishes identically, and this contradicts Lemma~\ref{d:lem:triangle}(c).

\emph{The origin is a double point.} By \cite[Corollary~5.2(3)]{II}, $V=-V$. Thus $C$ is even,
$P=C\,C_{[2]}K'$ with $K'(0)\neq0$, and $F=\tfrac14K'(0)\,C_{\min}^2$. If $C_{\min}=\kappa\,\ell^2$, then
$F=\kappa'\ell^4$ and $\ker\ell=\{C_{\min}=0\}$, which was excluded. Let $C_{\min}=\kappa\,\ell m$ with $\ell,m$
linearly independent, so that $F=\kappa'\ell^2m^2$. For $e\in\ker\ell$ with $m(e)\neq0$ we have
$C_{\min}(e)=0$ and $D_e^2F=2m(e)^2F/m^2$. By Lemmas~\ref{d:lem:arcdir} and~\ref{d:lem:soft}(b),
$D^2C(p)|_{T_p}$ is a multiple of $m^2|_{T_p}$ for general $p$, and by the symmetry a multiple of
$\ell^2|_{T_p}$. Since $\ell|_{T_p}$ and $m|_{T_p}$ are linearly independent for general $p$ (see the
proof of Lemma~\ref{d:lem:triangle}), $D^2C(p)|_{T_p}=0$, contrary to \cite[Lemma~2.2(b)]{II}.

\emph{The origin is a smooth point and $V\neq-V$.} By \cite[Corollary~5.2(3)]{II},
$P=C\,C^-C_{[2]}C_{[2]}^-K$ with $K(0)\neq0$. The four factors have the linear parts $\ell$, $-\ell$,
$\frac12\ell$, $-\frac12\ell$ with $\ell:=C_{\min}$. Thus $F=\kappa\,\ell^4$ and $\ker\ell=\{C_{\min}=0\}$,
which was excluded.

\emph{The origin is a smooth point and $V=-V$.} Then $C$ is odd, $P=C\,C_{[2]}K'$ with $\ord_0K'=2$,
and $F=\frac12\ell^2R$, where $\ell:=C_{\min}$ and $R\neq0$ is the quadratic part of $K'$. If $R$
vanishes on $\ker\ell$, then $F=\kappa\,\ell^3m$, which was excluded. Thus there is $e\in\ker\ell$ with
$R(e)\neq0$. It is an arc direction, $D_e^2F=2R(e)F/R$, and by Lemma~\ref{d:lem:soft}(b)
\begin{equation}\label{d:eq:hR}
D^2C(p)|_{T_p}=h(p)\,R|_{T_p}\qquad\text{for general }p\in V,
\end{equation}
where $h(p)\neq0$ and $R|_{T_p}\neq0$, because the left-hand side is not zero. Let $\rho\ge1$ be the
rank of $R|_{T_p}$ for general $p$.

\emph{Case $\rho\ge2$.} Choose coordinates $(y_1,\dots,y_{s-1},z)$ with $z=\ell$. Near the origin $V$
is a graph $z=\phi(y)$ with $\phi(0)=0$, $d\phi(0)=0$, and $\phi$ is odd because $V=-V$. Thus all
second derivatives $\phi_{ij}$ vanish at $0$. The vectors $\tau_i:=e_i+\phi_ie_z$ span the tangent
space at $(y,\phi(y))$. Let $B$ be the polar form of $R$, $g_{ij}:=B(\tau_i,\tau_j)$ and
$b_i:=B(e_z,\tau_i)$. Since $C$ is a unit multiple of $z-\phi(y)$ near the origin, \eqref{d:eq:hR} says
that the matrices $(\phi_{ij})$ and $(g_{ij})$ are proportional at the general points, hence
$\phi_{ij}g_{kl}=\phi_{kl}g_{ij}$ identically. As $R$ does not vanish on $\ker\ell$, some
$g_{i_0j_0}(0)=B(e_{i_0},e_{j_0})$ is not zero. Thus $\lambda:=\phi_{i_0j_0}/g_{i_0j_0}$ is analytic near
the origin, $\lambda(0)=0$, and $\phi_{ij}=\lambda\,g_{ij}$. Now
$\partial_kg_{ij}=\phi_{ik}b_j+\phi_{jk}b_i$, and $\partial_k\phi_{ij}=\partial_j\phi_{ik}$ gives
\[
(\lambda_k-\lambda^2b_k)\,g_{ij}=(\lambda_j-\lambda^2b_j)\,g_{ik}\qquad\text{for all }i,j,k,
\]
where $\lambda_k:=\partial_k\lambda$. If the functions $\omega_k:=\lambda_k-\lambda^2b_k$ do not all
vanish identically, then at the points where some $\omega_k\neq0$ all columns of $(g_{ij})$ are
multiples of the $k$-th column, and the matrix $(g_{ij})$ of $R|_{T_p}$ has rank at most one,
contrary to $\rho\ge2$. Thus $d\lambda=\lambda^2\sum_kb_k\,dy_k$. If $\lambda$ is not
identically zero and has order $d\ge1$ at the origin, the left-hand side has order
$d-1$ and the right-hand side has order at least $2d$. Hence $\lambda=0$.
All second derivatives of $\phi$ vanish, so $\phi=0$ by its initial values.
This would force $V$ to be a hyperplane.

\emph{Case $\rho=1$, $R$ degenerate.} Let $N_R\neq0$ be the kernel of $R$. For general $p$,
$N_R\not\subset T_p$. Otherwise $D_uC$ would vanish on $V$ for $u\in N_R$. Thus $T_p+N_R=\C^s$ and
$R|_{T_p}$ has the rank of $R$. Hence $R=\kappa\,m^2$, and by \eqref{d:eq:hR}, $D^2C(p)$ vanishes on
$T_p\cap\ker m$. By Lemmas~\ref{d:lem:flat-sections}, \ref{d:lem:planes} and~\ref{d:lem:independent} there is
a component of $\cZ_{+++}$ with linearly independent normals at whose general points
\eqref{d:eq:id4} holds. With $F=\frac\kappa2\ell^2m^2$ and \eqref{d:eq:hR} it reads, for $v\in T_i$,
\[
\tfrac\kappa2\,\delta_{ij}\delta_{ik}\,\ell(v)^2m(v)^2=\tfrac\kappa8\,H_2(2x_i)\,h(x_i)\,m(v)^2\,n_j(v)\,n_k(v).
\]
Since $m|_{T_i}\neq0$, the product $n_j|_{T_i}\,n_k|_{T_i}$ of two linearly independent forms is a
nonzero multiple of $(\ell|_{T_i})^2$, which is impossible.

\emph{Case $\rho=1$, $R$ nondegenerate.} The restriction of a nondegenerate quadratic form to a
hyperplane has rank at least $s-2$. Thus $s=3$, and the general tangent plane $T_p$ is tangent to the
cone $R=0$. Thus the classes $[DC(p)]$ lie on the smooth conic $R^*=0$ of the dual projective
plane, where $R^*$ is the dual form. Let $\cZ'$ be an irreducible component of $\cZ_{+++}$ which
contains the triples $(a,0,-a)$, $a\in V$. As in the proof of Lemma~\ref{d:lem:smooth} the covectors
$DC(x_1)$, $DC(x_2)$, $DC(x_3)$ are pairwise nonproportional at the general points of $\cZ'$. Three
different points of a smooth conic are not collinear, so the three covectors are linearly
independent. By Lemma~\ref{d:lem:independent}, \eqref{d:eq:id4} holds, and with \eqref{d:eq:hR} and
$R|_{T_i}\neq0$ we get as before that $n_j|_{T_i}\,n_k|_{T_i}$ is a nonzero multiple of
$(\ell|_{T_i})^2$, a contradiction.
\end{proof}

\subsection{Reflection pairs: proof of Theorem~\ref{d:thm:reflection}}\label{d:sec:reflection}
In this subsection $C$, $V$ and $P=\lambda\,C(x)C(-x)$ are as in Theorem~\ref{d:thm:reflection}, and $P$
satisfies the 3SC on $V$, hence on $W:=V\cup(-V)=V(P)$. We write $C^-(x):=C(-x)$, $V^+:=V$,
$V^-:=-V$.

\subsubsection{Reductions}
\begin{lemma}\phantomsection\label{d:lem:refl-reduction}
\begin{enumerate}
\item[\textup{(i)}] $V$ is not a cone, the origin is a smooth point of $V$, neither $2V$ nor $-2V$ is
a component of $W$, $\ord_0P=2$, and the quadratic part of $P$ is $Q=-\lambda\,\ell^2$ with the
nonzero linear form $\ell:=C_{\min}$.
\item[\textup{(ii)}] $C$ has exactly two essential variables.
\end{enumerate}
\end{lemma}
\begin{proof}
(i) A homogeneous polynomial satisfies $C(-x)=\pm C(x)$. Thus $V$ is not a cone. Since $V\neq-V$, the
factors $C$, $C^-$ are not associated, $V$ is a simple component, and $\ord_0C=1$ by
\cite[Corollary~5.2(3)]{II}. If $2V=\pm V$, then $4V=V$ and $C(4x)=c\,C(x)$, so that $C$ would be
homogeneous. Hence $2V$ is not a component of $W$, $\ord_0P=2$ by \cite[Corollary~5.2(1)]{II}, and
$Q=\lambda\,\ell(x)\,\ell(-x)$. (ii) is Theorem~\ref{d:thm:essential}.
\end{proof}
By (ii) we may choose linear coordinates in which both $C$ and $P$ depend only on the
first two variables. The conditions on $\C^s$ are then the pullbacks of those on $\C^2$
\cite[Lemma~2.1]{II}. We now set $s=2$. The components $V^+$ and $V^-$ of $W$ are distinct
irreducible nonlinear plane curves. Write $W_\sm$ for the points smooth on one component
and not on the other. For $x\in W_\sm$, the tangent line is $T_x=\ker DP(x)$.

\begin{lemma}\phantomsection\label{d:lem:refl-basic}
\begin{enumerate}
\item[\textup{(i)}] If $d\neq0$, then $V^\eps+d\neq V^{\eps'}$ for all signs $\eps,\eps'$.
Consequently every irreducible curve in $W$ is $V^+$ or $V^-$, $V^\eps+d\not\subset W$ for
$d\ne0$, and neither $P(x+y)$ nor $P(x-y)$ vanishes identically on $V^\eps\times V^{\eps'}$.
\item[\textup{(ii)}] For general $x\in V^\eps$ we have $x\in W_\sm$, $P(2x)\neq0$, $Q|_{T_x}\neq0$ and
$D^2P(x)|_{T_x}\neq0$.
\end{enumerate}
\end{lemma}
\begin{proof}
(ii) $P(2x)$ does not vanish identically on $V^\eps$ by Lemma~\ref{d:lem:refl-reduction}(i). The
tangent line of a curve which is not a line is not constant. Thus $T_x\neq\ker\ell$ and
$Q|_{T_x}=-\lambda(\ell|_{T_x})^2\neq0$ for general $x$. Near $x\in W_\sm\cap V^\eps$ we have
$P=C^\eps H$ with $H(x)\neq0$, and $D^2P(x)[\tau,\tau]=H(x)D^2C^\eps(x)[\tau,\tau]$ for $\tau\in T_x$.
If this vanished at the general points, then for a local parametrization $\gamma$ of $V^\eps$ the
relation $D^2C^\eps(\gamma)[\gamma',\gamma']+DC^\eps(\gamma)[\gamma'']=0$ would show that $\gamma''$ is
proportional to $\gamma'$, and $V^\eps$ would be a line.

(i) A curve which is not a line is not invariant under a nonzero translation. Thus it remains to
exclude $V+d=-V$ with $d\neq0$ (the case $-V+d=V$ is the same with $-d$). Suppose $V+d=-V$. Then
$-d\in V$, because $0\in-V$. Thus $d\in W$. For $a\in V$ the points $x_1:=a$, $x_2:=-a-d$, $x_3:=d$ lie
on $W$ ($x_2\in-(V+d)=V$) and have the sum zero. None of the functions $P(a-d)$, $P(a+2d)$,
$P(2a+d)$ vanishes identically on $V$. Otherwise $V-d$, $V+2d$ or $2V+d$ would be one of the curves
$V$, $-V=V+d$. In the first two cases $V$ would be invariant under a nonzero translation. If
$2V+d=V+d$, then $2V=V$, and if $2V+d=V$, then $2(V+d)=V+d$, so that $-V$ would be a cone. Hence
for general $a\in V$ the differences $x_1-x_2=2a+d$, $x_1-x_3=a-d$, $x_2-x_3=-(a+2d)$ are not zeros of
$P$, and $\beta_x$ vanishes on $W$ by Lemma~\ref{p:lem:beta} and the 3SC. Let $v$ span $T_a$. For an
arc on $-V$ through $-a$ with the velocity $v$, Lemma~\ref{p:lem:expansion} gives
\[
P(2a+d)\,P(a-d)\,Q(v)+P(2a)\,DP(x_2)[v]\,DP(d)[v]=0 .
\]
The point $-x_2=a+d$ is a general point of $V+d=-V$, and the tangent line of $V+d$ at $a+d$ is
$T_a$. Thus $DP(x_2)=-DP(a+d)$ vanishes on $T_a$. Hence $Q(v)=0$ for general $a\in V$, which
contradicts (ii). Finally, $P(x\pm y)=0$ identically on $V^\eps\times V^{\eps'}$ would give
$V^\eps\pm y\subset W$ for every $y\in V^{\eps'}$, contrary to the translation assertion.
\end{proof}

\subsubsection{Zero-sum triples}
Let $\cZ:=\{x\in W^3:x_1+x_2+x_3=0\}$. An irreducible component of $\cZ$ is \emph{principal} if none of
the coordinates $x_1,x_2,x_3$ is constant on it. For $x\in\cZ$ and $\{i,j,k\}=\{1,2,3\}$ let
$\delta_k(x):=P(x_i-x_j)$, and let $\beta_x$ be as in Section~\ref{p:subsec:triples}.

\begin{lemma}\phantomsection\label{d:lem:refl-Z}
\begin{enumerate}
\item[\textup{(i)}] $\cZ$ has pure dimension one. Its components which are not principal are the
curves $\{(a,-a,0)\}$, $\{(a,0,-a)\}$, $\{(0,a,-a)\}$, where $a$ runs through $V^+$ or $V^-$. On a
principal component each coordinate maps onto a dense subset of $V^+$ or of $V^-$.
\item[\textup{(ii)}] On a principal component none of the functions
$\delta_1,\delta_2,\delta_3$ vanishes identically.
\item[\textup{(iii)}] Let $\eps=\pm1$. For general $p\in V^\eps$, every point $q\in V\setminus\{0,p\}$
with $P(q-p)=0$ lies in $W_\sm$ and satisfies $P(q+p)\neq0$.
\end{enumerate}
\end{lemma}
\begin{proof}
(i) $\cZ$ is the union of the sets $\{(a,b,-a-b):(a,b)\in V^\eps\times V^{\eps'},\ P(a+b)=0\}$, which
are curves by Lemma~\ref{d:lem:refl-basic}(i). If a coordinate, say $x_3$, has the constant value $d$ on
a component, then this component consists of triples $(a,-a-d,d)$ with $a$ in a dense subset of some
$V^\eps$, so that $V^\eps+d\subset-W=W$, and $d=0$. A nonconstant coordinate maps the component onto
a dense subset of a component of $W$.

(ii) Let $\cZ'$ be a principal component. By Lemma~\ref{p:lem:beta} and the 3SC on $W$, if some
$\delta_k$ does not vanish identically on $\cZ'$, then $\beta_x$ vanishes on $W$ for all
$x\in\cZ'$. At a general point of $\cZ'$, Lemma~\ref{d:lem:refl-basic}(ii) applies to each
$x_m$. Each $v\in T_{x_i}$ is the velocity of an arc on $W$ through $-x_i$.
Since the three projections are nonconstant, a nonzero tangent vector
$(\xi_1,\xi_2,\xi_3)$ at a general point of $\cZ'$ has nonzero entries $\xi_m\in T_{x_m}$
with sum zero. The arguments of Lemmas~\ref{b:lem:parallel}, \ref{b:lem:types},
\ref{b:lem:flat2} and~\ref{b:lem:flat3} therefore apply with $W$ in place of $V$.
If some but not all of the $\delta_k$ vanish identically, the tangent lines coincide at
a general point. This forces at least two of the $\delta_k$ to vanish identically, whereas
exactly two are impossible. Thus either none or all vanish identically.

Suppose that all three vanish identically on $\cZ'$. We write the triples as $(a,b,-a-b)$ and use
the maps $\varphi_M$, $M\in\GL_2(\Z)$, and the matrices $E$, $S$, $J$ of Lemma~\ref{b:lem:lattice}. Let
$\cG$ be the set of all $M$ such that $\varphi_M(\cZ')$ is a principal component of $\cZ$ on which
$\delta_1,\delta_2,\delta_3$ vanish identically, and let $M\in\cG$, $\cZ'':=\varphi_M(\cZ')$. On
$\cZ''$ the points $a-b$, $2a+b$, $a+2b$ lie on $W$. The triples $(a+b,\,a,\,-2a-b)$ lie in $\cZ$ and
form an irreducible curve, hence a component of $\cZ$. Its first two coordinates are not constant.
If the third one is, then $b=-2a$ on $\cZ''$ by (i), and $-2a\in W$ for $a$ in a dense subset of some
$V^\eps$, contrary to Lemma~\ref{d:lem:refl-reduction}(i). Thus this component is principal. The
difference of its first two coordinates is $b\in W$, so one of its functions $\delta_k$ vanishes
identically, and hence all do. Thus $EM\in\cG$. The triples $(a,-b,b-a)$ form a component of $\cZ$ whose
third coordinate is not constant, because otherwise $a=b$ on $\cZ''$ and $2a=a+b\in W$ for $a$ in a
dense subset of some $V^\eps$, which is excluded in the same way. The difference $a+b$ of its first
two coordinates lies on $W$, so again all its functions $\delta_k$ vanish identically, and
$JM\in\cG$. The symmetry gives $SM\in\cG$. Since $E$, $S$, $J$ generate $\GL_2(\Z)$
as a monoid, $a+nb\in W$ for every $(a,b,-a-b)\in\cZ'$ and every integer $n$.
Choosing $b\ne0$, we obtain infinitely many points on the line $a+\C b$.
This forces $W$ to contain that line, a contradiction.

(iii) The pairs $(q,p)\in V\times V^\eps$ with $P(q-p)=0$ form a curve with finitely many
irreducible components. Those on which $p$ is constant concern finitely many points $p$. Let $E'$ be
a component on which $p$ is not constant. The triples $(q,-p,p-q)$, $(q,p)\in E'$, form a component
of $\cZ$. If it is not principal, then $q=0$ on $E'$ or $q=p$ on $E'$ by (i). If it is principal,
then $q$ is not constant on $E'$ and $\delta_3=P(q+p)$ does not vanish identically by (ii). Thus only
finitely many points of $E'$ have $P(q+p)=0$ or $q\notin W_\sm$.
\end{proof}

\subsubsection{Zeros and poles}
Let $X$ be the smooth projective model of $V$, $X_\infty$ the set of its places at infinity, and for
a nonzero regular function $f$ on $V$ let $Z(f)=-\sum_{\nu\in X_\infty}\ord_\nu f$ be the number of
its zeros on $X\setminus X_\infty$, as in Section~\ref{p:subsec:infinity}.

\begin{lemma}\label{d:lem:refl-orders}
There is an integer $D\ge3$ with the following properties.
\begin{enumerate}
\item[\textup{(i)}] If $F\neq0$ is a linear combination of products of $N$ functions
$P(\cdot+w)|_V$, $w\in\C^2$, then $Z(F)\le N\,D$.
\item[\textup{(ii)}] For general $p\in V$ the function $P(\cdot-p)|_V$ has $D$ zeros in total, namely a simple
zero at the origin, a zero of order two at $p$, and $D-3$ zeros at points $q\in V\setminus\{0,p\}$.
For general $p\in-V$ it has $D$ zeros in total, namely a simple zero at the origin and $D-1$ zeros at points
$q\in V\setminus\{0\}$.
\end{enumerate}
\end{lemma}
\begin{proof}
Let $\nu\in X_\infty$, let $t$ be a local parameter at $\nu$ and $q_\nu$ the vector of the
expansions of the coordinate functions. For $A\in\{C,C^-\}$ let $m^A_\nu$ be the minimum of the
orders at $\nu$ of the functions $\partial^\alpha A|_V$ over all multi-indices $\alpha$. Since $A$ is
not a cylinder and $q_\nu$ has a pole, $m^A_\nu<0$ by Lemma~\ref{p:lem:arcs}. By Taylor's formula
$\ord_\nu A(\cdot+w)\ge m^A_\nu$ for all $w$, with equality if and only if $L^A_\nu(w)\neq0$, where
$L^A_\nu(w)$ is the coefficient of $t^{m^A_\nu}$ in $A(q_\nu+w)=\sum_\alpha\frac1{\alpha!}\partial^\alpha
A(q_\nu)\,w^\alpha$. The monomials $w^\alpha$ of degree $\deg A$ do not occur in $L^A_\nu$, because their
coefficients are constants and $m^A_\nu<0$. Thus $L^A_\nu$ is a nonzero polynomial of degree less than
$\deg C=\deg C^-$. It is divisible neither by $C$ nor by $C^-$, and it does not vanish identically
on $V$ or on $-V$. Put $D:=-\sum_\nu(m^C_\nu+m^{C^-}_\nu)$. Then (i) holds, and for general
$p\in\pm V$ the function $P(\cdot-p)|_V$ has the order $m^C_\nu+m^{C^-}_\nu$ at every $\nu$, hence
exactly $D$ zeros.

The origin is a smooth point of $V$, and $P(q-p)=P(p-q)=-DP(p)[q]+O(|q|^2)$. For general $p\in\pm V$
the covector $DP(p)$ does not vanish on the tangent line $\ker\ell$ of $V$ at the origin, so the
zero at the origin is simple. A general point $p$ of $-V$ does not lie on $V$. For a general point
$p$ of $V$ and a local coordinate $z$ of $V$ at $p$ with $q-p=z\tau+O(z^2)$ we have
$P(q-p)=Q(\tau)z^2+O(z^3)$ and $Q(\tau)\neq0$ by Lemma~\ref{d:lem:refl-basic}(ii). In particular
$D\ge3$.
\end{proof}

\begin{lemma}\label{d:lem:refl-two}
Let $\eps,\eps'$ be signs. Both assertions hold for all $(p,p')$ in a dense open subset of $V^\eps\times V^{\eps'}$.
\begin{enumerate}
\item[\textup{(i)}] There is no $q\in V\setminus\{0\}$ with $P(q-p)=0$ and $P(q-p')\,P(q+p')=0$.
\item[\textup{(ii)}] $P(q-p-p')\neq0$ for every $q\in V\setminus\{p\}$ with $P(q-p)=0$.
\end{enumerate}
\end{lemma}
\begin{proof}
The pairs $(q,p)\in V\times V^\eps$ with $P(q-p)=0$ form a curve. For $q\neq0$ the set of the
$p'\in V^{\eps'}$ with $P(q\mp p')=0$ is finite, since otherwise $\mp V^{\eps'}+q$ would be a component
of $W$, and for $q\neq p$, $r:=q-p\in W\setminus\{0\}$, the set of the $p'$ with $P(r-p')=0$ is
finite for the same reason (Lemma~\ref{d:lem:refl-basic}(i)). Thus the triples $(q,p,p')$ which violate
(i) or (ii) form a set of dimension at most one, and its image in the surface
$V^\eps\times V^{\eps'}$ is not dense.
\end{proof}

\subsubsection{The count}
\begin{proof}[Proof of Theorem~\textup{\ref{d:thm:reflection}}]
By the rule of signs it suffices to show that $S_N[P]$ vanishes on $V^N$ for every $N\ge3$. Then it
vanishes on $W^N$. For $N=3$ this is the hypothesis. Let $N\ge4$ and suppose that $S_M[P]$ vanishes on
$W^M$ for $3\le M<N$. Recall $S_2[P]=0$. Let $\cU\subset V^{N-1}$ be the set of all
$(p_2,\dots,p_N)$ such that
\begin{enumerate}
\item[(1)] For every $j$ we have $p_j\in W_\sm$, $p_j\neq0$, $P(2p_j)\neq0$, and $p_j\in V$, $-p_j\in-V$ are
general in the sense of Lemma~\ref{d:lem:refl-Z}(iii) and Lemma~\ref{d:lem:refl-orders}(ii).
\item[(2)] For all $j\neq k$ and all signs $\eps,\eps'$ we have $P(p_j\pm p_k)\neq0$, and the pair
$(\eps p_j,\eps'p_k)$ is general in the sense of Lemma~\ref{d:lem:refl-two}.
\end{enumerate}
It contains a dense open subset of $V^{N-1}$. Fix $(p_2,\dots,p_N)\in\cU$, let
$F:=S_N[P](\cdot,p_2,\dots,p_N)|_V$, and suppose $F\neq0$. For $2\le j\le N$ and $\eps=\pm1$ let
$g_{j,\eps}:=P(\cdot-\eps p_j)|_V$, and let $Z_{j,\eps}\subset V\cap W_\sm$ be the set of its zeros
other than $0$ and $\eps p_j$.

\emph{Step 1. $\ord_xF\ge\ord_xg_{j,\eps}$ for every $x\in Z_{j,\eps}$.} Put $p':=\eps p_j\in W$. By
the rule of signs $F=\pm S_N[P](\cdot,p',(p_k)_{k\neq j})$. We apply Lemma~\ref{p:lem:local} to the curve
$V$, the point $x$ and these momenta. Its hypothesis (a) is the 3SC on $W$. For (b), by the
induction hypothesis the polynomial $r\mapsto S_{N-1}[P](r,(p_k)_{k\neq j})$ vanishes on $W=V(P)$, so
it is divisible by $P$, which has no multiple factors. Hence
$q\mapsto S_{N-1}[P](q-p',(p_k)_{k\neq j})$ is divisible by $g_{j,\eps}$. For (c), we have $P(x+p')\neq0$ by
Lemma~\ref{d:lem:refl-Z}(iii), and $P(x-p'-p_k)\neq0$ for $k\neq j$ by Lemma~\ref{d:lem:refl-two}(ii).

\emph{Step 2. The sets $Z_{j,\eps}$ are pairwise disjoint and contain no point $\pm p_k$.} On
$Z_{j,+}$ we have $P(x+p_j)\neq0$, so $Z_{j,+}\cap Z_{j,-}=\emptyset$. For $j\neq k$,
$Z_{j,\eps}\cap Z_{k,\eps'}=\emptyset$ by Lemma~\ref{d:lem:refl-two}(i), and $\pm p_k\notin Z_{j,\eps}$
because $P(p_k\pm p_j)\neq0$ for $k\neq j$ and $P(2p_j)\neq0$.

\emph{Step 3. The origin and the coincidences.} Every summand of $F$ contains the $N-1$ factors
$P(\cdot-\sg_1\sg_jp_j)$, $j\ge2$ (Lemma~\ref{p:lem:F}(i)), each of which vanishes at the origin. So
$F$ vanishes there to order at least $N-1$. At each of the $N-1$ points $p_j$ the function $F$
vanishes to order at least two. Indeed, the coincidence formula
(Lemma~\ref{p:lem:fusion}(iii)) and the induction hypothesis give vanishing along the
diagonal in $V\times V$, and symmetry raises the order to at least two
(Lemma~\ref{a:lem:coincidence}).

\emph{The count.} By Lemma~\ref{d:lem:refl-orders}(ii) the set $Z_{j,+}$ carries $D-3$ zeros of
$g_{j,+}$ and $Z_{j,-}$ carries $D-1$ zeros of $g_{j,-}$, counted with multiplicities. By Steps 1--3,
\[
Z(F)\ \ge\ (N-1)+2(N-1)+(N-1)\bigl[(D-3)+(D-1)\bigr]=(N-1)(2D-1),
\]
and $Z(F)\le N\,D$ by Lemma~\ref{d:lem:refl-orders}(i). But
$(N-1)(2D-1)-N\,D=(N-2)D-(N-1)\ge2N-5>0$, because $D\ge3$. This contradiction shows $F=0$ for all
$(p_2,\dots,p_N)\in\cU$, hence $S_N[P]=0$ on $V^N$.
\end{proof}
For $P=u^4-v^2$ and $V=\{v=u^2\}$, with $\mathbf q(t)=(t,t^2)$, one has
$P(\mathbf q(t)-\mathbf q(s))=-4st(t-s)^2$ and $P(\mathbf q(t)+\mathbf q(s))=4st(t^2+ts+s^2)$. Here
$D=3$, the set $Z_{j,+}$ is empty and $Z_{j,-}$ consists of two points. The example shows that the
two functions $P(\cdot\mp p_j)|_V$ have to be treated separately.

\subsection{Cofactors in one linear form: proof of Theorem~\ref{d:thm:onevariable}}\label{d:sec:onevariable}
Choose linear coordinates with $\ell=x$. We have $P=C\,f(x)$, where $C\in\C[x,y]$ is
irreducible and even, with $C(0)=0$. Thus $V=V(C)$ is a nonlinear plane curve and $V=-V$.

\emph{Step 1. $f(0)\neq0$.} The polynomial $C$ is not a polynomial in $x$ alone, so it does not
divide $f(x)$, and $V$ is a simple component of $V(P)$. The other components are the lines
$x=\alpha$, $f(\alpha)=0$. The curve $2V$ is not a line, and $2V\neq V$ because $V$ is not a cone (an irreducible homogeneous
polynomial in two variables is linear). So
$2V$ is not a component of $V(P)$, and $\ord_0P=2$ by \cite[Theorem~4.1(a)]{II}. Since $C$ is even
and $C(0)=0$, $\ord_0C=2$, hence $f(0)\neq0$. The polynomial $f$ is even. Suppose that $f$ is not
constant. Among its roots, which are not zero, there is one, $\alpha$, such that $f(2\alpha)\neq0$.

\emph{Step 2. There is no irreducible curve $Y\subset V\times V$ such that $a+b\in V$ and
$x(a)-x(b)=\alpha$ for all $(a,b)\in Y$.} Suppose that $Y$ is such a curve. On $Y$ the function
$x(b)$ is nonconstant. Otherwise $x(a)$ would be constant as well, and $Y$ would be a point. Let
$X$ be the smooth projective model of $V$. Call $\xi\in X$ \emph{bad} if $x(\xi)$ is
finite and either $x\colon X\to\PP^1$ ramifies at $\xi$ or $y$ has a pole there.
Write $E$ for the finite set of $x$-values at bad points. The symmetry $V=-V$ lifts
to $X$ and gives $E=-E$. On the smooth projective model $\widetilde Y$ of $Y$, the maps
$a$, $b$ and $a+b$ lift to nonconstant maps to $X$, since $x(a)=x(b)+\alpha$ and
$x(a+b)=2x(b)+\alpha$. They are therefore surjective. Let $\beta\in E$ and choose a bad point
$\xi$ over $\beta$. Choose
$\eta\in\widetilde Y$ with $b(\eta)=\xi$. We claim that $\beta+\alpha\in E$ or $2\beta+\alpha\in E$.
Otherwise the points $a(\eta)$ and $(a+b)(\eta)$, at which $x$ takes the values $\beta+\alpha$ and
$2\beta+\alpha$, are not bad. Near them $x$ is a local coordinate of $X$ and $y$ is holomorphic. So
on a neighborhood of $\eta$ the functions $y(a)$ and $y(a+b)$ are holomorphic functions of $x(b)$,
and so is $y(b)=y(a+b)-y(a)$. Thus there is a function $\varphi$, holomorphic near $\beta$, with
$y\circ b=\varphi(x\circ b)$ near $\eta$. The map $b$ is open, so $y=\varphi(x)$ on a neighborhood of
$\xi$ in $X$. Then $y$ has no pole at $\xi$, and $x$ is not ramified at $\xi$. Indeed, the functions $x$ and
$y$ generate the function field of $X$, and if $x-\beta$ had the order $e>1$ at $\xi$, all functions
in $\C(x,\varphi(x))$ would have orders divisible by $e$ at $\xi$. Thus $\xi$ is not bad, a
contradiction, and the claim is proved.

Choose a real linear form $\Lambda\colon\C\to\mathbb R$ with $\Lambda(\alpha)>0$. If $E\neq\emptyset$,
let $\beta\in E$ be a point at which $\Lambda$ is maximal. Then $\Lambda(\beta)\ge0$ because $E=-E$,
so $\Lambda(\beta+\alpha)>\Lambda(\beta)$ and $\Lambda(2\beta+\alpha)>\Lambda(\beta)$, and neither
$\beta+\alpha$ nor $2\beta+\alpha$ lies in $E$, contrary to the claim. Hence $E=\emptyset$. The map
$x\colon X\to\PP^1$ of degree $n\ge1$ is ramified only over $\infty$, and $y$ has no poles over
$\C$. By the Riemann--Hurwitz formula the genus $g$ of $X$ satisfies
$2g-2\le-2n+(n-1)$, so $n=1$. Thus $x$ is an isomorphism, $y$ is a polynomial $h(x)$, and $V$ is the
graph $y=h(x)$. Since $V=-V$, $h$ is odd, and the irreducible equation $y-h(x)$ of $V$ is odd. This
contradicts the assumption that $C$ is even.

\emph{Step 3. The three-soliton condition at two resonances.} Let $a,b,c\in V$ be points with
$x(a)=t+\alpha$, $x(b)=t$, $x(c)=t-\alpha$. Then $P(a-b)=P(b-c)=0$, because $f(\alpha)=0$, and of
the four pairs of summands of $S_3[P](a,b,c)$ only one does not contain $P(a-b)$ or $P(b-c)$. We obtain
\begin{equation}\label{d:eq:one-term}
0=S_3[P](a,b,c)=2\,P(a-b+c)\,P(a+b)\,P(a-c)\,P(b+c).
\end{equation}
Let $Y'$ be an irreducible component of the curve of these triples $(a,b,c)$ on which $t$ is not
constant. On $Y'$ the function $P(a+b)$ does not vanish identically. Indeed,
$f(x(a+b))=f(2t+\alpha)$ is generically nonzero, and if $C(a+b)$ vanished identically,
the closure of the image of $(a,b)$ would give a curve excluded by Step~2. The same
argument for $(b,c)$ applies to $P(b+c)$. Also $f(x(a-c))=f(2\alpha)\neq0$, and
if $C(a-c)$ vanished identically on $Y'$, then $a-c$ would lie in the finite set
$V\cap\{x=2\alpha\}$, so it would be a constant vector $d\neq0$, and $V+d=V$, because $c$ runs
through a dense subset of $V$. This is impossible for a curve which is not a line. Hence
\eqref{d:eq:one-term} gives $P(a-b+c)=0$ on $Y'$, and since $f(x(a-b+c))=f(t)$ does not vanish
identically, $C(a-b+c)=0$ on $Y'$. For general $t$ every triple $(a,b,c)$ as above lies on such a
component.

For general $t$ let $Y_t$ be the finite, nonempty set of the numbers $y$ with $(t,y)\in V$. We have
shown that
\[
Y_{t+\alpha}-Y_t+Y_{t-\alpha}\subset Y_t .
\]
Fix $y_a\in Y_{t+\alpha}$ and $y_c\in Y_{t-\alpha}$. The map $y\mapsto y_a+y_c-y$ maps the finite set
$Y_t$ into itself, hence onto itself. If $Y_{t+\alpha}$ contained a second point $y_a'$, the
composition of the two maps would be the translation by $y_a'-y_a\neq0$, which cannot preserve a
finite nonempty set. Hence a general fiber of the projection onto the
$x$-axis consists of one point. Since $C$ is irreducible and the ground
field has characteristic zero, $\deg_y C=1$. Write $C=A(x)y+B(x)$.
Evenness of $C$ makes $A$ odd and $B$ even. Since $B(0)=C(0)=0$, both
coefficients are divisible by $x$, contradicting irreducibility.
This proves that $f$ is constant.

Finally $P=f\cdot C$ is an irreducible even polynomial with $P(0)=0$ which satisfies the 3SC on
$V(P)$, and Theorem~\ref{b:thm:main} gives the $N$SC for all $N$. \qed

\section{Components through the origin with three essential variables}\label{g:sec:class}
Let $V=V(C)$ be a simple component through the origin, and suppose that $V$ is not a cone and
carries the 3SC. If $C$ has at least three essential variables, Corollary~\ref{d:cor:essential}
makes the origin a double point of $V$ with a quadratic tangent cone of rank at least three.
We will show that the rank and the number of essential variables are both three, and that the
cofactor $P/C$ is constant. Up to linear changes of coordinates and scaling, the only possibilities
are the Kadomtsev--Petviashvili polynomial and the two polynomials $\mathsf E_6$ and $\mathsf E_2$
of \cite[Section~9.6]{II}, given by
\begin{equation}\label{g:eq:models}
\mathrm{KP}=X^4-4XT+3Y^2,\qquad \mathsf E_6=X^6-5X^3T-5T^2+9XZ,\qquad \mathsf E_2=X^3T-3X^2-TY .
\end{equation}
After removing the unused coordinates, their dispersion varieties are the difference surfaces of
the curves $(t,t^2,t^3)$, $(t,t^3,t^5)$ and $(t,t^{-1},t^3)$ in coordinates $(X,Y,T)$, $(X,T,Z)$
and $(X,T,Y)$, respectively (Lemma~\ref{g:lem:equations}).

\subsection{Statement}
\begin{theorem}[Three essential variables]\label{g:thm:class}
Let $P$ be a nonzero even polynomial on $\C^s$ with $P(0)=0$. Let $C$ be a simple irreducible factor
of $P$ with $C(0)=0$, and suppose that $V=V(C)$ is not a cone. If $P$ satisfies the \textup{3SC}
on $V$ and $C$ has at least three essential variables, then $C$ has exactly three. Moreover,
there exist $A\in\GL_s(\C)$ and $\lambda,\mu\in\C^\times$ such that
\[
 C\circ A=\mu M,\qquad P\circ A=\lambda M,
\]
where $M$ is one of the polynomials \eqref{g:eq:models} in three of the coordinates.
In particular, $P$ satisfies the $N$\textup{SC} on $V(P)$ for every $N\ge3$.
\end{theorem}
For every $N\ge3$, the $N$-soliton condition on the whole dispersion
variety follows from \cite[Theorem~9.18]{I} for KP and from
\cite[Proposition~9.14 and Corollary~9.15(a)]{II} for $\mathsf E_6$ and $\mathsf E_2$.
For a nonlinear irreducible cone carrying the 3SC, \cite[Theorem~3.1]{II} shows that
$P$ is a constant multiple of an irreducible quadratic form. Such a form can have arbitrarily
many essential variables. At the other extreme, an irreducible polynomial with just one
essential variable is linear. We therefore obtain the following dichotomy.

\begin{corollary}\label{g:cor:origin}
Let $P$ be a nonzero even polynomial and $C$ a simple irreducible factor with $C(0)=0$.
Suppose that $V=V(C)$ is neither a hyperplane nor a cone and that $P$ satisfies the \textup{3SC}
on $V$. Then either $C$ has exactly two essential variables or, up to an invertible linear change
of coordinates, $P$ is a constant multiple of one of the polynomials \eqref{g:eq:models} and
$C$ is a constant multiple of $P$.
\end{corollary}
Thus Conjecture~\ref{conj:main} holds for all simple components through the origin with at
least three essential variables. For components through the origin, the remaining problem
concerns plane curves and cylinders over them, with arbitrary cofactors.

The proof has three parts. First, the 3SC on the tangent cone forces $K:=P/C$ to be a unit at the
origin. We remove the unused coordinates and apply the resonance identity to components of
the zero-sum triple variety through $(0,0,0)$. This bounds the number of essential variables by
three (Sections~\ref{g:subsec:cone}--\ref{g:subsec:three}). Second, the three instances of the
identity at a triple exhibit the reduced surface as $\overline{\Gamma-\Gamma}$ for a curve
$\Gamma$ whose tangent vectors are null for the quadratic part of $P$
(Section~\ref{g:subsec:difference}). Third, multiplicativity along chains of resonances determines
the phase factor and forces $\Gamma$ to be rational. The poles and residues of $d\gamma$
then determine the three parametrizations above
(Sections~\ref{g:subsec:phase} and~\ref{g:subsec:curves}).

\subsection{The tangent cone at the origin}\label{g:subsec:cone}
\begin{lemma}\label{g:lem:cone}
In the situation of Theorem~\textup{\ref{g:thm:class}}, the origin is a double point of $V$ and the
quadratic part $C_2$ of $C$ has rank at least three. Write $P=CK$. Then $K(0)\neq0$, $C$ does not
divide $K$, the homogeneous part of lowest degree of $P$ is $K(0)\,C_2$, and $C$ is even.
\end{lemma}
\begin{proof}
The first assertion follows from Corollary~\ref{d:cor:essential}. In particular, $C_2$ is irreducible,
since a product of two linear forms has rank at most two. The lowest homogeneous part of $P$
is $P_{\min}=C_2K_{\min}$. By \cite[Lemma~9.1]{II} with weight $\omega=-(1,\dots,1)$, the polynomial
$S_3[P_{\min}]$ vanishes on $V(C_2)^3$. As $P_{\min}$ is even and divisible by $C_2$,
\cite[Theorem~3.1]{II} gives $P_{\min}=\lambda C_2$ with $\lambda\neq0$.
Thus $K(0)=\lambda\neq0$ and $C\nmid K$. The irreducible polynomial $C(-x)$ divides $P(-x)=P(x)$.
If it were not associated to $C$, it would divide $K$, contradicting $K(0)\neq0$.
Comparing quadratic terms in $C(-x)=\pm C(x)$ gives the plus sign.
\end{proof}

\subsection{Zero-sum triples through the origin}\label{g:subsec:triples}
Through Section~\ref{g:subsec:three} we work under the following hypotheses.
\begin{equation}\label{g:eq:setting}
\begin{gathered}
s\ge3;\ C\text{ is irreducible, even, not a cylinder},\ C(0)=0,\ V=V(C)\text{ is not a cone};\\
P=CK\text{ is even},\ K(0)\neq0,\ \rank Q\ge3\text{ for }Q:=K(0)\,C_2,\quad S_3[P]|_{V^3}=0.
\end{gathered}
\end{equation}
Then $Q$ is the quadratic part of $P$. Let $\cZ:=\{x\in V^3:x_1+x_2+x_3=0\}$,
$\mathbf0:=(0,0,0)\in\cZ$, and for $x\in\cZ$ and $\{i,j,k\}=\{1,2,3\}$ let
$\delta_k(x):=P(x_i-x_j)$, $n_m:=DP(x_m)$ and $T_m:=\ker n_m$ where $n_m\neq0$.
We use $\beta_x$ from Lemma~\ref{p:lem:beta}. At $y\in V_\sm$ with $K(y)\neq0$ we have
$DP(y)=K(y)DC(y)$, so $T_y:=\ker DP(y)$ is the tangent hyperplane of $V$ at $y$.

\begin{lemma}\label{g:lem:Z}
The following properties hold under \eqref{g:eq:setting}.
\begin{enumerate}
\item[\textup{(i)}] Every irreducible component of $\cZ$ has dimension $2s-3$, and each of the three
coordinates maps it onto a dense subset of $V$. In particular it is principal.
\item[\textup{(ii)}] If $\cZ'$ is an irreducible component of $\cZ$ which contains $\mathbf0$, then
$\delta_k$ vanishes identically on $\cZ'$ if and only if $C(x_i-x_j)$ does.
\item[\textup{(iii)}] $P(2x)$ does not vanish identically on $V$. The form $Q$ does not vanish identically on
any hyperplane, and for general $y\in V$ the restriction of $D^2P(y)$ to $T_y$ is not zero.
\end{enumerate}
\end{lemma}
\begin{proof}
Part (i) follows from Lemma~\ref{d:lem:components}(i) with coloring $(+,+,+)$, since $-V=V$.
For (ii), $K(x_i-x_j)$ takes the value $K(0)\neq0$ at $\mathbf0$. We can therefore cancel it
in the coordinate ring of $\cZ'$. For (iii), $2V\neq V$ by \cite[Lemma~4.3]{II}, and
$K(2x)$ is nonzero at the origin. Hence $P(2x)$ does not vanish identically on $V$.
Any quadratic form vanishing on $\ker\ell$ is divisible by $\ell$ and has rank at most two.
Finally, at a general $y\in V$,
\[
 D^2P(y)|_{T_y}=K(y)\,D^2C(y)|_{T_y}\ne0
\]
by \cite[Lemma~2.2(b)]{II}.
\end{proof}

\begin{lemma}\label{g:lem:through0}
In the setting \eqref{g:eq:setting}, let $\cZ'$ be an irreducible component of $\cZ$ which contains
$\mathbf0$. Then none of the functions $\delta_1,\delta_2,\delta_3$ vanishes identically on $\cZ'$.
Consequently $\beta_x$ vanishes on $V$ for every $x\in\cZ'$, the normals $n_1,n_2,n_3$ are pairwise
nonproportional at the general points of $\cZ'$, and at a general point $x$ of $\cZ'$
\begin{equation}\label{g:eq:A1}
P(x_j-x_i)\,P(x_k-x_i)\,Q(v)+P(2x_i)\,n_j(v)\,n_k(v)=0\qquad(v\in T_i,\ \{i,j,k\}=\{1,2,3\}),
\end{equation}
with $P(x_j-x_i)P(x_k-x_i)P(2x_i)\neq0$.
\end{lemma}
\begin{proof}
We have $\ord_0C=2$ and $\nu=0$ in the notation of Section~\ref{d:sec:colours},
the latter by Lemma~\ref{g:lem:Z}(iii). Since $K(0)\ne0$, the factor $C$ is simple.
Thus Lemma~\ref{d:lem:double}, which imposes no rank restriction on $C_2$, applies to $\cZ'$.
It shows that none of the three differences gives an identically vanishing $\delta_k$.
Lemma~\ref{d:lem:components}(iii) now gives $\beta_x|_V=0$ for every $x\in\cZ'$, and
Lemma~\ref{d:lem:identities}(a) gives \eqref{g:eq:A1}. By Lemma~\ref{g:lem:Z}(i),(iii)
the three factors in the nonvanishing assertion are nonzero at a general point.
Since $Q|_{T_i}\ne0$, \eqref{g:eq:A1} implies that both $n_j|_{T_i}$ and $n_k|_{T_i}$ are
nonzero. This proves the assertion on the normals.
\end{proof}

\subsection{Three variables}\label{g:subsec:three}
For a nondegenerate quadratic form $Q(x)=x^{\mathsf T}Ax$ let $Q^*(\xi):=\xi A^{-1}\xi^{\mathsf T}$ be
the dual form on covectors. The restriction of $Q$ to a hyperplane $H=\ker\xi$ has rank at least
$s-2$, and it is degenerate if and only if $Q^*(\xi)=0$. Indeed, the $Q$-orthogonal complement of $H$ is
spanned by $w=A^{-1}\xi^{\mathsf T}$, and $Q|_H$ is degenerate if and only if $w\in H$, that is,
$\xi(w)=Q^*(\xi)=0$.

\begin{lemma}\label{g:lem:dual}
Let $C$ be an irreducible polynomial on $\C^s$, $s\ge3$, with $C(0)=0$, whose homogeneous part of
lowest degree $C_2$ is a nondegenerate quadratic form, and let $C_2^*$ be its dual form. If $C_2^*(DC)$
vanishes on $V(C)$, then $C$ is homogeneous.
\end{lemma}
\begin{proof}
Write $C_2(x)=x^{\mathsf T}Ax$, $C=\sum_{m\ge2}C_m$ with $C_m$ homogeneous of degree $m$, and
$\langle F,G\rangle:=DF\,A^{-1}\,DG^{\mathsf T}$ for polynomials $F,G$. Then $\langle C_2,C_2\rangle=4C_2$
and $\langle C_2,G\rangle=2\,x\cdot\nabla G=2\deg(G)\,G$ for homogeneous $G$. By irreducibility,
$\langle C,C\rangle=HC$ for a polynomial $H$. The terms of degree two give $H(0)=4$.
We prove by induction that $C_2$ divides every $C_m$. Fix $m\ge3$ and assume divisibility in
degrees $2,\dots,m-1$. Each term $\langle C_j,C_k\rangle$ with $3\le j,k<m$ is divisible by
$C_2$, since $\langle C_2R,C_2S\rangle\equiv RS\langle C_2,C_2\rangle\equiv0\pmod{C_2}$.
Comparison in degree $m$ modulo $C_2$ now gives
\[
 4m\,C_m=2\langle C_2,C_m\rangle\equiv H(0)\,C_m=4\,C_m\pmod{C_2}.
\]
Thus $C_2\mid C_m$. It follows that $C_2\mid C$ and, by irreducibility, that $C=C_2$.
\end{proof}

\begin{lemma}\label{g:lem:three}
In the setting \eqref{g:eq:setting}, $Q$ is nondegenerate, $s=3$, and for general $y\in V$ the
restriction of $Q$ to $T_y$ is nondegenerate, of rank two.
\end{lemma}
\begin{proof}
Choose an irreducible component $\cZ'$ of $\cZ$ containing $\mathbf0$.
At a general $x\in\cZ'$, \eqref{g:eq:A1} expresses $Q|_{T_1}$ as a multiple of the product
of $n_2|_{T_1}$ and $n_3|_{T_1}$. Hence $\rank(Q|_{T_y})\le2$ for general $y\in V$ by
Lemma~\ref{g:lem:Z}(i). If the radical $R$ of $Q$ is nonzero and $T_y$ does not contain $R$,
then $T_y\to\C^s/R$ is surjective, giving $\rank(Q|_{T_y})=\rank Q\ge3$.
Thus $R\subset T_y$ for general $y$. For each $u\in R$ the polynomial $D_uC$ then vanishes
on $V$, hence identically by its degree. A nonzero $R$ would make $C$ a cylinder.

We have proved that $Q$ is nondegenerate. Consequently
$s-2\le\rank(Q|_{T_y})\le2$, so $s\le4$. If $Q|_{T_y}$ were degenerate for general $y$,
we would have $Q^*(DC)=0$ on $V$. Since $C_2=Q/K(0)$, Lemma~\ref{g:lem:dual} would make
$C$ homogeneous. This rules out degeneracy and in particular rules out $s=4$.
\end{proof}

\subsection{The difference surface}\label{g:subsec:difference}
\begin{proposition}\label{g:prop:difference}
In the setting \eqref{g:eq:setting} there is an irreducible curve $\Gamma\subset\C^3$, not contained in
a plane, such that $V=\overline{\Gamma-\Gamma}$, where $\Gamma-\Gamma=\{\gamma-\gamma':\gamma,\gamma'\in
\Gamma\}$, and such that $Q(\tau)=0$ for every tangent vector $\tau$ of $\Gamma$ at its smooth points.
\end{proposition}
\begin{proof}
By Lemma~\ref{g:lem:three}, $s=3$ and $Q$ is nondegenerate. Put
$\mathcal N:=\{[v]\in\PP^2:Q(v)=0\}$, a smooth conic. For general $y\in V$, the line
$\PP(T_y)$ meets $\mathcal N$ in two distinct points, the \emph{null directions} of $T_y$.
Their unordered pair determines $T_y$. Fix an irreducible component $\cZ'$ of $\cZ$ through
$\mathbf0$.

\emph{Step 1. Null directions at a triple.}
Let $x$ be a general point of $\cZ'$. By \eqref{g:eq:A1}, $Q|_{T_i}$ is a nonzero multiple of
$n_j|_{T_i}\,n_k|_{T_i}$. Thus its two distinct null lines are $T_i\cap T_j$ and $T_i\cap T_k$.
In particular $T_1\cap T_2\cap T_3=\{0\}$. Denote the directions of $T_3\cap T_1$, $T_1\cap T_2$
and $T_2\cap T_3$ by $\mathbf u,\mathbf v,\mathbf w$, respectively. These are pairwise distinct
points of $\mathcal N$. The three pairs of null directions are
$\{\mathbf u,\mathbf v\}$, $\{\mathbf v,\mathbf w\}$ and $\{\mathbf w,\mathbf u\}$.

\emph{Step 2. The Gauss map is generically finite.}
Let $\mathcal G\colon V\dashrightarrow\operatorname{Sym}^2\mathcal N$ send a general point to
the pair of null directions of its tangent plane. It determines the Gauss map and cannot be
constant, since $V$ is not a plane. Suppose its image has closure a curve $B$. For a fixed
$[e]\in\mathcal N$, the pairs containing $[e]$ form a line in
$\operatorname{Sym}^2\mathcal N\cong\PP^2$. If $B$ were such a line, then $e\in T_y$ for general
$y\in V$, so $D_eC$ would vanish identically and $C$ would be a cylinder. Thus $B$ meets each
such line in finitely many points. Each pair in $B$ has an element in common with only finitely
many other pairs in $B$.

Consider $\Phi(x)=(\mathcal G(x_1),\mathcal G(x_2),\mathcal G(x_3))$ on $\cZ'$.
By Step~1 and the finiteness just proved, $\dim\overline{\Phi(\cZ')}\le1$.
At a general smooth point $x$ of the threefold $\cZ'$ we have $\dim\ker d\Phi_x\ge2$.
Moreover, each $L_i:=\ker d\mathcal G_{x_i}\subset T_i$ is a line, since the projections
are dominant and $\mathcal G$ has generic rank one. Differentiating $x_1+x_2+x_3=0$ gives
\[
 \ker d\Phi_x\subseteq\ker\Bigl(L_1\oplus L_2\oplus L_3\longrightarrow\C^3,\qquad
       (\xi_1,\xi_2,\xi_3)\longmapsto\sum_i\xi_i\Bigr).
\]
The sum map has rank at most one. Thus $L_1=L_2=L_3$, contradicting
$T_1\cap T_2\cap T_3=\{0\}$. The image of $\mathcal G$ is therefore two-dimensional.

\emph{Step 3. Separation of the parameters.}
Consider the rational map $\Psi\colon\cZ'\dashrightarrow\mathcal N^3$ given by
$x\mapsto(\mathbf u,\mathbf v,\mathbf w)$. At a general point, $\{\mathbf u,\mathbf v\}$
determines $x_1$ up to finitely many choices by Step~2. The same holds for the other two
pairs and $x_2,x_3$. Hence $\Psi$ is generically finite and dominant, since both varieties
have dimension three. In characteristic zero its differential is invertible at a general
smooth point. Choose a local holomorphic inverse on a product of three small discs with
coordinates $u,v,w$, shrinking the discs so that the three pairs stay in the locus of finite
fibers of $\mathcal G$. For fixed $(u,v)$, the point $x_1$ varies continuously in a finite
set as $w$ varies over a connected disc. Applying the same argument cyclically gives
\[
x_1=r_{12}(u,v),\qquad x_2=r_{23}(v,w),\qquad x_3=r_{31}(w,u),\qquad r_{12}+r_{23}+r_{31}=0,
\]
where the $r_{ij}$ are holomorphic. Differentiating the sum first in $u$ and then in $v$ gives
$\partial_u\partial_v r_{12}=0$. The other mixed derivatives vanish similarly. Separating
variables and absorbing the additive constants, we obtain
\[
 r_{12}=A(u)+B(v),\qquad r_{23}=-B(v)+D(w),\qquad r_{31}=-D(w)-A(u).
\]
All three arcs $A,B,D$ are nonconstant, since $\mathcal G(x_1)=\{\mathbf u,\mathbf v\}$
depends on both $u,v$ and $\mathcal G(x_2)$ depends on $w$. Wherever nonzero,
$A'(u)=\partial_u x_1=-\partial_u x_3$ spans $T_1\cap T_3$, and likewise $B'(v)$ and $D'(w)$
span the directions $\mathbf v$ and $\mathbf w$.

Fix $v$ and choose a nonzero representative $e$ of $\mathbf v$. Then $A(u)+B(v)$ belongs to
$V\cap V(D_eC)$, a curve since $C$ is not a cylinder. Thus the Zariski closure of the arc
$A$ is an irreducible algebraic curve $\Gamma_A$ (irreducibility follows from the identity
theorem on the disc). Define $\Gamma_B$ and $\Gamma_D$ similarly. Each sum of two arcs
above has rank two at a general parameter pair, since their tangent directions are distinct.
The arcs are dense in their respective curves, so
\[
 V=\overline{\Gamma_A+\Gamma_B}
   =\overline{-\Gamma_B+\Gamma_D}
   =\overline{-\Gamma_D-\Gamma_A}.
\]

\emph{Step 4. Recovery of a single curve.}
Write $[\Gamma']$ for the class of an irreducible curve $\Gamma'$ up to translation.
Choose a general $y\in V$ and, for each of the three sum maps above, choose a preimage at which
the map is locally biholomorphic. Such preimages exist by the rank statement in Step~3.
Near $y$ the two null directions define distinct holomorphic line fields. Each has a unique
integral curve germ through $y$. In each parametrization these two germs are obtained by fixing
one of the two parameters in turn, since the tangent directions of the summands are null.
Two irreducible algebraic curves sharing an open arc coincide. Hence the unordered pairs
of translation classes, counted with multiplicity,
\[
\{[\Gamma_A],[\Gamma_B]\},\qquad\{[-\Gamma_B],[\Gamma_D]\},\qquad\{[-\Gamma_D],[-\Gamma_A]\}
\]
are equal. If $[-\Gamma_B]\neq[\Gamma_B]$, the first two pairs give $[\Gamma_A]=[-\Gamma_B]$.
If $[-\Gamma_B]=[\Gamma_B]$, they give $[\Gamma_A]=[\Gamma_D]$. The third pair then consists
of two copies of $[-\Gamma_A]$, again giving $[\Gamma_A]=[-\Gamma_B]$. Thus
$V=h+\overline{\Gamma_B-\Gamma_B}$ for some $h$. Both $V$ and the difference surface are
symmetric about the origin, so $V+2h=V$. Since $C$ is not a cylinder, $h=0$.
Take $\Gamma=\Gamma_B$. The null tangent condition extends from the arc $B$ to the smooth
locus of $\Gamma$ by density. If $\Gamma$ were planar, $V$ would be a plane through the origin.
\end{proof}

\subsection{The phase factor}\label{g:subsec:phase}
We now pass to the smooth projective model $X$ of $\Gamma$. For this subsection and the next
we use the following assumptions, obtained above after reduction to three variables.
\begin{equation}\label{g:eq:curve}
\begin{gathered}
X\text{ is a smooth projective curve and }\gamma\colon X\dashrightarrow\C^3\text{ is birational onto an
irreducible curve }\Gamma\\
\text{which lies in no plane};\ V=\overline{\Gamma-\Gamma}=V(C)\text{ with }C\text{ irreducible};\
P\text{ is even},\ P(0)=0,\\
C\text{ is a simple factor of }P,\ P\text{ satisfies the 3SC on }V;\ \text{the origin is a double point
of }V,\\
\text{and the quadratic part }C_2\text{ of }C\text{ is nondegenerate}.
\end{gathered}
\end{equation}
We write $\gamma(t)$, $t\in X$, and $p(t,u):=\gamma(t)-\gamma(u)$. Equalities of functions of several
points of $X$ are identities in the function field.

Three general tangent vectors $\gamma'(t),\gamma'(u),\gamma'(r)$ are linearly independent.
Otherwise all tangent vectors would belong to a fixed plane through the origin, forcing
$\Gamma$ to lie in an affine plane. Thus every map
$(t,u,r)\mapsto a\gamma(t)+b\gamma(u)+c\gamma(r)$ with $abc\ne0$ is dominant onto $\C^3$.

For general $t,u$, the tangent plane of $V$ at $p(t,u)$ is spanned by $\gamma'(t)$ and
$\gamma'(u)$. The same holds for $\Sigma:=\overline{\Gamma+\Gamma}$ at $\gamma(t)+\gamma(u)$.
Fix $e\ne0$ and choose a general $u$ with $\gamma'(u)$ not parallel to $e$. Only finitely many
$t$ have $\gamma'(t)\in\langle e,\gamma'(u)\rangle$, since the tangent directions span $\C^3$.
Hence neither surface is a cylinder, and neither surface nor $\Gamma$ is invariant under
a nonzero translation.

For general $t_0$, the direction of $\gamma(t)-\gamma(t_0)$ tends to $[\gamma'(t_0)]$ as
$t\to t_0$. Hence $[\gamma'(t_0)]$ lies on the projective tangent cone
$\mathcal N=\{C_2=0\}$ at the origin. This defines a map $h\colon X\to\mathcal N$ by
$t\mapsto[\gamma'(t)]$ on a dense open set and extension to the smooth projective curve $X$.
The map is nonconstant, hence surjective. For general $t,u$ the two distinct null directions
of $T_{p(t,u)}V$ are $h(t)$ and $h(u)$.

\begin{lemma}[Multiplicativity]\label{g:lem:mult}
In the setting \eqref{g:eq:curve} put
\[
A(t,u;v,w):=-\frac{P\bigl(p(t,u)-p(v,w)\bigr)}{P\bigl(p(t,u)+p(v,w)\bigr)}\qquad(t,u,v,w\in X).
\]
Then $A(t,r;v,w)=A(t,u;v,w)\,A(u,r;v,w)$, $A(t,u;v,w)=A(v,w;t,u)$, and, for fixed general points
$b,c\in X$ and $R(t,v):=A(t,b;v,c)$,
\begin{equation}\label{g:eq:E1}
A(t,u;v,w)=\frac{R(t,v)\,R(u,w)}{R(t,w)\,R(u,v)} .
\end{equation}
\end{lemma}
\begin{proof}
The map $(t,u,v,w)\mapsto p(t,u)\pm p(v,w)$ is dominant, so $A$ is a nonzero rational function.
Set $a:=p(t,u)$ and $b':=p(u,r)$. Since $a+b'=p(t,r)\in V$, the pair $(q,p):=(a,-b')$
satisfies $P(q-p)=0$. Also $P(q+p)=P(\gamma(t)-2\gamma(u)+\gamma(r))$ is generically nonzero.
For $x\in V$, the 3SC and Lemma~\ref{p:lem:fusion}(i) give $0=S_3[P](q,p,x)=2P(q+p)\,\beta(x)$,
where $\beta(x)=P(q-p+x)P(q-x)P(p+x)+P(q-p-x)P(q+x)P(p-x)$.
Cancelling $P(q+p)$ and using evenness, we obtain the rational identity
\[
-\frac{P(a+b'-x)}{P(a+b'+x)}=\Bigl(-\frac{P(a-x)}{P(a+x)}\Bigr)\Bigl(-\frac{P(b'-x)}{P(b'+x)}\Bigr).
\]
Taking $x=p(v,w)$ proves multiplicativity. Evenness gives symmetry and also
$A(b,u;v,w)=A(u,b;v,w)^{-1}$. Splitting each pair at the corresponding base point gives
\[
 A(t,u;v,w)=\frac{A(t,b;v,w)}{A(u,b;v,w)},\qquad
 A(t,b;v,w)=\frac{R(t,v)}{R(t,w)},
\]
which proves \eqref{g:eq:E1}.
\end{proof}
Note that \eqref{g:eq:E1} does not change if $R(t,v)$ is multiplied by a function of $t$ alone or of
$v$ alone. We call an irreducible divisor of $X\times X$ \emph{mixed} if both projections map it onto
$X$. The other irreducible curves in $X\times X$ are fibers $\{t_0\}\times X$ or $X\times\{v_0\}$.

\begin{lemma}\label{g:lem:divisor}
In the setting \eqref{g:eq:curve} the mixed part of the divisor of $R$ is $\Delta$, the diagonal, if
$\Gamma$ is not centrally symmetric, and $\Delta-\operatorname{Graph}(\iota)$ if $\Gamma=c-\Gamma$ for
a vector $c$, where $\iota$ is the involution of $X$ with $\gamma(\iota t)=c-\gamma(t)$.
\end{lemma}
\begin{proof}
Let $D$ be a mixed zero of $R$. At a general $(t,v)\in D$ and for general $u,w$ the other
factors on the right of \eqref{g:eq:E1} are finite and nonzero. It follows by clearing the
denominator that $P(\gamma(t)-\gamma(v)-p(u,w))=0$. As $p(u,w)$ ranges over a dense subset of
$V$, the surface $\gamma(t)-\gamma(v)-V=V+\gamma(t)-\gamma(v)$ is a component of $V(P)$.
There are finitely many components and no two distinct translation vectors give the same
translate of $V$. Thus $\gamma(t)-\gamma(v)$ is constant, say $d$, on the irreducible curve
$D$. Both projections are surjective, so $\Gamma-d=\Gamma$ and $d=0$. Birationality gives
$D=\Delta$.

Conversely, for general $t,u,w$, the function $v\mapsto P(\gamma(t)-\gamma(v)-p(u,w))$ has
a simple zero at $v=t$. Indeed $-p(u,w)$ is general on the simple component $V$, and
$\gamma'(t)$ is transverse to its tangent plane. The denominator
$P(2\gamma(t)-\gamma(u)-\gamma(w))$ is generically nonzero by dominance. Thus $R$ vanishes to
order one along $\Delta$.

For a mixed pole $D$, the same argument gives $P(\gamma(t)+\gamma(v)-\gamma(u)-\gamma(w))=0$
for general $(t,v)\in D$ and general $u,w$. Thus $\gamma(t)+\gamma(v)-\Sigma$ is a component
of $V(P)$. As $\Sigma$ has no nonzero translational symmetry, $\gamma(t)+\gamma(v)=c$ is
constant on $D$. This implies $\Gamma=c-\Gamma$. The reflection induces an involution $\iota$
on $X$, and $D$ is its graph. Conversely, if $\Gamma=c-\Gamma$, then $c-\Sigma=V$.
At $v=\iota t$ the denominator has a simple zero by the same transversality argument.
The numerator $P(2\gamma(t)-c-p(u,w))$ is generically nonzero by dominance.
\end{proof}

\begin{proposition}\label{g:prop:genus}
In the setting \eqref{g:eq:curve}, $X\cong\PP^1$. Up to multiplication
by nonzero rational functions of the two arguments separately, $R$ in
\eqref{g:eq:E1} has the following representatives in a suitable coordinate $t$.
If $\Gamma$ is not centrally symmetric, then $\deg h=1$ and
$R_0(t,v)=t-v$. If $\Gamma=c-\Gamma$, then $\iota(t)=-t$, $h$ is the
composition of $t\mapsto t^2$ with an isomorphism, and
$R_0(t,v)=(t-v)/(t+v)$.
\end{proposition}
\begin{proof}
\emph{Degree of the difference map.}
Let $\delta$ be the degree of $p\colon X\times X\dashrightarrow V$. At a general $y\in V$,
each preimage $(t,u)$ is a point at which $p$ is locally biholomorphic, with $t$ and $u$ in
the locus where $\gamma$ is one-to-one. The two null directions at $y$ are distinct.
The corresponding integral curve germs are the germs of $\Gamma-\gamma(u)$ and
$\gamma(t)-\Gamma$, obtained by varying $t$ and $u$, respectively. Once the direction $h(t)$
is chosen, uniqueness of integral curves determines the germ of $\Gamma-\gamma(u)$, hence
its algebraic closure. As $\Gamma$ has no nonzero translational symmetry, this determines
$\gamma(u)$ and then $\gamma(t)=y+\gamma(u)$. Thus $\delta\le2$. If $\delta=2$, the two
preimages interchange the directions, so a translate of $\Gamma$ equals a translate of
$-\Gamma$. Conversely, if $\Gamma=c-\Gamma$, the pairs $(t,u)$ and $(\iota u,\iota t)$
are distinct for general $t,u$ and have the same difference. Hence $\delta=2$ in the
centrally symmetric case and $\delta=1$ otherwise.

\emph{Degree of the tangent direction map.}
Blow up the origin of $V$. Since $C_2$ is nondegenerate, the exceptional curve is the
smooth conic $\mathcal N$, and the strict transform is smooth along it.
Near a general point of the diagonal, in a local coordinate,
\[
 p(t,u)=(t-u)\gamma'(u)+O((t-u)^2).
\]
Dividing out $t-u$ in the direction coordinates lifts $p$ to the blow-up. The lift
restricts on the diagonal to $h$. A general point of $\mathcal N$ has $\deg h$ distinct
preimages on the diagonal, all unramified for $h$ and with $\gamma'(u)\ne0$. At each,
a local equation of the exceptional curve pulls back to $t-u$ times a unit, as one
sees in a chart corresponding to a nonzero coordinate of $\gamma'(u)$. The differential
of the lift is therefore invertible. Choose disjoint neighborhoods of these preimages
on which the lift is biholomorphic onto neighborhoods of the chosen point. A nearby general
point off the exceptional curve has at least $\deg h$ preimages. Thus $\deg h\le\delta$.

\emph{Rationality.}
If $\delta=1$, then $h$ is an isomorphism onto the smooth conic and $X\cong\PP^1$.
Suppose $\delta=2$. Differentiating $\gamma(\iota t)=c-\gamma(t)$ gives $h\circ\iota=h$,
so $\deg h=2$, and the general fibers $[v]+[\iota v]$ of $h$ are linearly equivalent.
By Lemma~\ref{g:lem:divisor}, restricting the divisor of $R$ to $X\times\{v\}$ for
general $v$ gives the principal divisor $[v]-[\iota v]+F$, where $F$ is independent
of $v$. Adding these two divisor classes shows that the divisors $2[v]$ are linearly
equivalent for general $v$.

Fix such a $v_0$. For every general $v\ne v_0$ there is a function $f_v$ with divisor
$2[v]-2[v_0]$. Two of these functions, together with $1$, must be linearly independent.
Otherwise all $f_v$ would be affine functions of a single degree-two function, which
would then ramify at every general $v$. Taking a linear combination of two such independent
functions to cancel their double poles gives a nonconstant function with at most a simple
pole at $v_0$ and no other poles. This proves $X\cong\PP^1$. In a coordinate with
$\iota(t)=-t$, the degree-two map $h$ factors through $t\mapsto t^2$ followed by an
isomorphism.

\emph{The function $R$.}
Take $R_0(t,v)=t-v$ for $\delta=1$ and $R_0(t,v)=(t-v)/(t+v)$ for $\delta=2$.
By Lemma~\ref{g:lem:divisor}, the divisor of $R/R_0$ on $\PP^1\times\PP^1$ is supported on
fibers and has bidegree $(0,0)$. The fibers in each ruling thus occur with coefficients
summing to zero. Each degree-zero divisor on $\PP^1$ is principal, so
$R=\kappa f(t)g(v)R_0$ for a constant $\kappa\ne0$. These extra factors cancel
in \eqref{g:eq:E1}.
\end{proof}

\subsection{The three curves}\label{g:subsec:curves}
\begin{lemma}\label{g:lem:immersion}
In the setting \eqref{g:eq:curve}, after a linear change of the coordinates of $\C^3$, a choice of the
coordinate $t$ on $X=\PP^1$, and a translation of $\Gamma$,
\begin{equation}\label{g:eq:F1}
d\gamma=H(t)\,(1,t^m,t^{2m})\,dt,
\end{equation}
where $m=1$ if $\Gamma$ is not centrally symmetric and $m=2$ if it is, $H$ is a rational function, and
for $m=2$ moreover $\gamma(-t)=-\gamma(t)$ and $H$ is even. At every point $a\in X$ with $\gamma(a)$
finite, $\gamma'(a)\neq0$.
\end{lemma}
\begin{proof}
After a linear change of coordinates, the conic $\mathcal N$ is parametrized by
$[a:b]\mapsto[a^2:ab:b^2]$. Every projective change of $[a:b]$ induces a linear change
of the three quadratic coordinates. By Proposition~\ref{g:prop:genus}, we can therefore
take $h(t)=[1:t^m:t^{2m}]$, with $\iota(t)=-t$ when $m=2$. This proves \eqref{g:eq:F1}.
In the symmetric case translate $\Gamma$ by $-c/2$. Then $\gamma$ is odd, so $\gamma'$
and $H$ are even.

Suppose $\gamma(a)$ is finite. Write $\gamma(v)-\gamma(a)=z^k\xi+O(z^{k+1})$ with $\xi\ne0$
and $k\ge1$ in a local coordinate $z$ centered at $a$. Suppose first that $\Gamma$ is not
centrally symmetric or that $\iota(a)\neq a$.
Fix $t=a$ and general $u,w$. By Proposition~\ref{g:prop:genus} the function
$v\mapsto A(a,u;v,w)$ has a simple zero at $v=a$. Its numerator
$P(p(w,u)-(\gamma(v)-\gamma(a)))$ vanishes to order exactly $k$ at $v=a$, because $p(w,u)$ is a general
point of $V$ and $\xi$ is not tangent to $V$ there ($V$ is not a cylinder). Its denominator
$P(2\gamma(a)-\gamma(u)-\gamma(w)+(\gamma(v)-\gamma(a)))$ either does not vanish at $v=a$, or the surface
$2\gamma(a)-\Sigma$ is a component of $V(P)$, of some multiplicity $\nu\ge1$, and then the denominator
vanishes to order exactly $k\nu$, since the fixed vector $\xi$ is transverse to a general
tangent plane of $\Sigma$. The difference of the orders must be one. Thus the denominator
does not vanish, and $k=1$.

Now let $\Gamma$ be centrally symmetric and $\iota(a)=a$. In the coordinate of \eqref{g:eq:F1},
$a\in\{0,\infty\}$, and by symmetry ($t\mapsto1/t$) we may take $a=0$, so that $\gamma(0)=0$ and $k$ is
odd. Put $t=\eps a_1$, $v=\eps a_2$ with general constants $a_1,a_2$ and general $u,w$.
The numerator polynomial before the overall minus sign in $A(t,u;v,w)$ is
$P(p(w,u)+\gamma(\eps a_1)-\gamma(\eps a_2))=\eps^k(a_1^k-a_2^k)\,DP(p(w,u))[\xi]+O(\eps^{k+1})$, and
the denominator is $P(\gamma(-u)-\gamma(w)+\gamma(\eps a_1)+\gamma(\eps a_2))=\eps^k(a_1^k+a_2^k)\,
DP(\gamma(-u)-\gamma(w))[\xi]+O(\eps^{k+1})$, where $p(w,u)$ and $\gamma(-u)-\gamma(w)$ are general points
of $V$. The two displayed differentials are nonzero on the fixed vector $\xi$, since $V$
is not a cylinder. On the other hand, by Proposition~\ref{g:prop:genus},
$A(t,u;v,w)\to-\frac{a_1-a_2}{a_1+a_2}\,R_0(u,w)$ as $\eps\to0$, because $R_0(0,w)=-1$ and
$R_0(u,0)=1$. Comparing, $(\lambda^k-1)/(\lambda^k+1)$ is a constant multiple of $(\lambda-1)/(\lambda+1)$
as rational functions of $\lambda=a_1/a_2$. The degrees are $k$ and $1$, so $k=1$.
\end{proof}

\begin{proposition}\label{g:prop:curves}
In the setting \eqref{g:eq:curve}, up to a translation, an invertible linear map of $\C^3$ and a
change of the coordinate $t$, the curve $\Gamma$ is parametrized by one of
\[
(t,\,t^2,\,t^3),\qquad(t,\,t^3,\,t^5),\qquad(t,\,t^{-1},\,t^3).
\]
\end{proposition}
\begin{proof}
Use \eqref{g:eq:F1}. At an unramified point $p$ of $h$, choose a projective
coordinate $w$ on the smooth conic with $w(h(p))=0$. Then $z=w\circ h$
is a local parameter at $p$. Write $d\gamma=H_0(z)\,U(z)\,dz$, with $U$
a nonvanishing local lift of $h$. In suitable linear coordinates and after
rescaling the lift by a unit, we have $U(z)=(1,z,z^2)$.
The determinant of $U(0),U'(0),U''(0)$ is then $2$. If $H_0$ has a pole of order
$j\in\{1,2,3\}$ with leading coefficient $c\ne0$, the residue of $H_0U\,dz$ is
\[
 \frac{c}{(j-1)!}U^{(j-1)}(0)+\sum_{i<j-1}c_i U^{(i)}(0)\ne0 .
\]
This is impossible because each coordinate of $d\gamma$ is an exact rational differential.
Every pole of $d\gamma$ at an unramified point of $h$ therefore has order at least four.

At a point where $\gamma$ is finite, $d\gamma$ is holomorphic and nonzero by
Lemma~\ref{g:lem:immersion}. At a pole of $\gamma$, at least one coordinate of
$d\gamma$ has a pole. Thus the local scalar coefficient relative to a nonvanishing lift
of $h$ has no zeros. At infinity take $z=1/t$ and write
\[
 d\gamma=\widetilde H(z)(z^{2m},z^m,1)\,dz,\qquad
 \widetilde H(z)=-z^{-2-2m}H(1/z).
\]
The sum of the orders of the rational function $H$ on $\PP^1$ is zero, so
$\sum_{a\in\C}\ord_aH+\ord_{z=0}\widetilde H=-2-2m$.
All the summands are nonpositive. Hence the total pole order of $d\gamma$ is $2+2m$.

If $m=1$, then $h$ is unramified everywhere, so there is exactly one pole, of order four. We move it to
$t=\infty$ by a change of the coordinate $t$ together with the corresponding linear map of $\C^3$,
which preserves the form \eqref{g:eq:F1}. Then $H$ has neither zeros nor poles in $\C$, so it is a
constant, and integrating, $\gamma(t)=(t,t^2/2,t^3/3)$ up to a constant factor and a translation,
which is linearly equivalent to $(t,t^2,t^3)$.

If $m=2$, then $h$ ramifies precisely at $0$ and $\infty$. Since $H$ is even, a pole
in $\C^\times$ would occur in a pair $\{a,-a\}$, contributing at least eight to a total
pole order of six. Thus $H=c\,t^{-j}$ for a nonzero $c$ and an even integer $j$.
The pole orders at $0$ and $\infty$ are $j$ and $6-j$, allowing order zero.
Consequently $j\in\{0,2,4,6\}$. Inversion $t\mapsto1/t$ exchanges $j$ and $6-j$
after reversing the coordinates. Integration gives $\gamma(t)=c\,(t,t^3/3,t^5/5)$
for $j=0$ and $\gamma(t)=c\,(-t^{-1},t,t^3/3)$ for $j=2$. Rescaling and reordering
coordinates gives the last two curves.
\end{proof}

\begin{lemma}\label{g:lem:equations}
The difference surfaces of the three curves of Proposition~\textup{\ref{g:prop:curves}} are the zero
sets of the irreducible polynomials \eqref{g:eq:models}, in the coordinates $(X,Y,T)$, $(X,T,Z)$ and
$(X,T,Y)$ respectively. If $C$ is one of these polynomials and $P$ is an even polynomial on $\C^s$
with $P(0)=0$ which is divisible by $C$ and satisfies the \textup{3SC} on $V(C)$, then $P=\lambda C$
with a constant $\lambda$.
\end{lemma}
\begin{proof}
Put $d=t-u$, $b=tu$ and $\sigma=t+u$. For the first curve, $X=d$, $Y=d\sigma$
and $4T=d(3\sigma^2+d^2)$, giving $4XT=3Y^2+X^4$. For the other two curves use
\[
 t^3-u^3=d(d^2+3b),\quad t^5-u^5=d(d^4+5bd^2+5b^2),\quad
 t^{-1}-u^{-1}=-d/b .
\]
Substitution in $\mathsf E_6$ and $\mathsf E_2$ gives, respectively,
\begin{align*}
 &d^2\bigl[d^4-5d^2(d^2+3b)-5(d^2+3b)^2+9(d^4+5bd^2+5b^2)\bigr]=0,\\
 &-d^4/b-3d^2+d^2(d^2+3b)/b=0.
\end{align*}
Each polynomial is linear in its last variable ($T$, $Z$ or $Y$) with coprime
coefficients, hence irreducible. As the difference map has rank two at a general pair,
its image is dense in the corresponding zero set.

For $\mathsf E_6$ and $\mathsf E_2$, rigidity follows from \cite[Theorem~9.10]{II},
which allows additional coordinates. In the notation of that theorem,
$\mathsf E_6=\widehat{\mathsf D}(X,-T,9Z)$ and
$\mathsf E_2=\widehat{\mathsf B}_{-3}(X,T,-Y)$. For KP we use the
weights $\omega=(1,2,1)$ on $(X,Y,T)$ and $1$ on the other coordinates. Then $C^\omega=X^4+3Y^2$, and by
\cite[Lemma~9.1]{II} the polynomial $S_3[P^\omega]$ vanishes on $V(C^\omega)^3$, in particular on the
zero set of the irreducible factor $X^2+i\sqrt3\,Y$ of $C^\omega$, whose quadratic part has rank one.
Since all weights are positive, $P^\omega$ is even with $P^\omega(0)=0$, so by
\cite[Theorem~9.17]{I} it is a constant multiple of $X^4+3Y^2$. Writing $P=CK$, we get
$P^\omega=C^\omega K^\omega$, so $K^\omega$ is a constant. Since all weights are positive, $K$ is a
constant.
\end{proof}

\subsection{Proof of Theorem~\ref{g:thm:class}}
By Lemma~\ref{g:lem:cone}, $P=CK$ with $K(0)\neq0$, $C$ is even and $C_2$ has rank at least
three. Let $r\ge3$ be the number of essential variables of $C$, and choose coordinates
$(x,z)\in\C^r\times\C^{s-r}$ in which $C$ depends on $x$ alone. Restrict to $z=0$.
The polynomial $P_0(x):=P(x,0)$ has $C$ as a simple factor because $K(0,0)\ne0$.
The 3SC on $V(C)$ restricts to the 3SC for $P_0$ on $\{x\in\C^r:C(x)=0\}$.
Thus \eqref{g:eq:setting} holds in dimension $r$, and Lemma~\ref{g:lem:three} gives
$r=3$ and nondegeneracy of $C_2$ in the three active coordinates.

By Proposition~\ref{g:prop:difference}, the reduced surface $\{x\in\C^3:C(x)=0\}$ is
$\overline{\Gamma-\Gamma}$ for a nonplanar curve $\Gamma$. Taking its smooth projective
model gives the setting \eqref{g:eq:curve} with symbol $P_0$. Proposition~\ref{g:prop:curves}
and Lemma~\ref{g:lem:equations} identify $C$, after a linear change of $x$ and a rescaling,
with one of the three polynomials \eqref{g:eq:models}. Apply the rigidity assertion of
Lemma~\ref{g:lem:equations} to the original $P$ in all $s$ coordinates. It yields
$P=\lambda C$ for some $\lambda\ne0$. The $N$-soliton conditions now
follow from \cite[Theorem~9.18]{I} and \cite[Corollary~9.15(a)]{II}.\qed

\subsection{Cofactors in one linear form in arbitrary dimension}
We can now extend Theorem~\ref{d:thm:onevariable} to arbitrary dimension.
The only case left by the classification is that of a cylinder over a
plane curve, which we handle by restriction to a linear section.

\begin{corollary}\label{g:cor:onevariable}
Let $s\ge2$ and let $C$ be an irreducible even polynomial on $\C^s$ with
$C(0)=0$. Let $\ell$ be a nonzero linear form and $f\in\C[t]$ a nonzero
polynomial such that $P=Cf(\ell)$ is even. If $P$ satisfies the
\textup{3SC} on $V(C)$, then $f$ is constant and $P$ satisfies the
$N$\textup{SC} on $V(P)$ for every $N\ge3$.
\end{corollary}
\begin{proof}
Since $C$ is even and nonconstant, it is nonlinear. Every irreducible
factor of $f(\ell)$ has degree one, so $C$ is a simple factor of $P$.
If $C$ is homogeneous, \cite[Theorem~3.1]{II} gives $P=\lambda C$.
If $C$ is nonhomogeneous and has at least three essential variables,
Theorem~\ref{g:thm:class} gives the same conclusion. In either case $f$
is constant because $\ell$ is surjective.

An irreducible polynomial in one essential variable is linear over $\C$,
so it remains to consider exactly two essential variables. For $s=2$
apply Theorem~\ref{d:thm:onevariable} directly. For $s>2$, choose linear
coordinates $(x,z)\in\C^2\times\C^{s-2}$ in which $C=C(x)$, and write
$\ell(x,z)=a(x)+b(z)$. For a general linear map $L\colon\C^2\to\C^{s-2}$,
the form $\ell_L=a+b\circ L$ is nonzero. Indeed, if $b=0$ then $a\ne0$,
and otherwise $b\circ L=-a$ defines a proper affine subspace of the space
of maps. By Lemma~\ref{d:lem:passive}, the restriction
$P_L(x)=C(x)f(\ell_L(x))$ satisfies the 3SC on the plane curve $C(x)=0$.
Theorem~\ref{d:thm:onevariable} now shows that $f$ is constant.
Finally, $P$ is a nonzero scalar multiple of $C$, so
Theorem~\ref{b:thm:main} gives the assertion for every $N\ge3$.
\end{proof}

\section{Linear cofactors}\label{c:sec:statements}
\subsection{Setting}
For a linear cofactor the three-soliton condition on the nonlinear component
already controls all mixed configurations. We first prove this in the plane. In
Section~\ref{c:sec:general} we treat the case in which the cofactor depends on an
additional variable and deduce the result in arbitrary dimension.

We use the notation of Sections~\ref{p:sec:prelim}--\ref{b:sec:statements}, in particular
the function $\beta_x$ of Section~\ref{p:subsec:triples}. Our plane setting is
\begin{equation}\label{c:eq:setting}
\begin{minipage}{.86\textwidth}
$C\in\C[u,v]$ is irreducible, $C(-x)=-C(x)$, $\deg C\ge3$, and $V:=V(C)$;\\
$\ell$ is a nonzero linear form on $\C^2$, $L:=\ker\ell=\C e$;\quad $P:=\ell\,C$,\quad $W:=V\cup L=V(P)$.
\end{minipage}
\end{equation}
Thus $P$ is even, $P(0)=0$, and $C$ is a simple factor of $P$. The curve $V=-V$
contains the origin and is not a line. On $V$ we have $DP(x)=\ell(x)\,DC(x)$.
The differential $DC$ is even and $D^2C$ is odd. Write $C_1:=DC(0)$ for the linear
part of $C$, $V_\sm$ for the smooth locus of $V$ and $T_xV=\ker DC(x)$ for
$x\in V_\sm$. Set
\[
\lambda:=\#\bigl(V\cap(w+L)\bigr)\quad\text{for general }w\in\C^2.
\]
Equivalently, $\lambda$ is the degree of $C(w+\rho e)$ in $\rho$ for general $w$.
It equals $\deg C-m$, where $m$ is the multiplicity of the projective closure of
$V$ at the point at infinity of $L$, taken to be zero if the point lies off the
curve. For $N\ge3$ consider the conditions
\begin{align*}
A_N:&\quad S_N[P](p_1,\dots,p_N)=0\quad\text{for all }p_1,\dots,p_N\in V;\\
B_N:&\quad S_N[P](r,p_2,\dots,p_N)=0\quad\text{for all }r\in L,\ p_2,\dots,p_N\in V .
\end{align*}
Condition $A_N$ is the $N$SC on $V$. If two momenta $r,r'$ lie on $L$, then
$P(r\pm r')=0$ and every summand of $S_N[P]$ vanishes. Thus $A_N$ and $B_N$
together are equivalent to the $N$SC on $W$.

\subsection{Results}
\begin{theorem}[Linear cofactors in the plane]\label{c:thm:main}
Assume \eqref{c:eq:setting} and the \textup{3SC} on $V$. For every $N\ge3$,
\begin{enumerate}
\item[\textup{(a)}] $A_N$ holds, so $P$ satisfies the $N$\textup{SC} on $V$.
\item[\textup{(b)}] $B_N$ also holds, so $P$ satisfies the $N$\textup{SC} on $W=V(P)$.
\end{enumerate}
\end{theorem}

Let $\cZ:=\{x\in V^3:x_1+x_2+x_3=0\}$ be the curve of zero-sum triples.
We call the components $\{x_i=0\}$ trivial and the others principal. On a principal
component no $x_i$ is constant (Lemma~\ref{c:lem:Z}). Such a component is \emph{flat}
if the covectors $DC(x_1),DC(x_2),DC(x_3)$ are proportional at a general point.
Let
\[
R:=\{(q,p)\in V\times V:\ \ell(q)=\ell(p)\},
\]
and let $R^\nt$ be the union of the irreducible components of $R$ other than the
diagonal. Then $R^\nt\neq\emptyset$ if and only if $\lambda\ge2$. Indeed, a general
fiber of $\ell|_V$ has $\lambda$ points and every fiber is finite, since $V$
contains no line. On $R$ write $r:=q-p\in L$.

\begin{theorem}[Resonances]\label{c:thm:res}
Under the hypotheses of Theorem~\ref{c:thm:main}, the following statements hold.
\begin{enumerate}
\item[\textup{(a)}] $C_1\neq0$, and the quadratic part of $P$ is $Q=\ell\,C_1$.
\item[\textup{(b)}] No principal component of $\cZ$ is flat, and none of the functions
$P(x_1-x_2)$, $P(x_1-x_3)$, $P(x_2-x_3)$ vanishes identically on a principal component.
\item[\textup{(c)}] On every irreducible component of $R^\nt$ none of the functions $C(q+p)$,
$C(q+r)$, $C(p-r)$ vanishes identically. At its general points
\begin{equation}\label{c:eq:star}
\beta_{(r,\,p,\,-q)}(x)=0\qquad\text{for all }x\in V,
\end{equation}
and, for $v\in T_qV$,
\begin{equation}\label{c:eq:id}
P(q+p)\,P(q+r)\,C_1(v)+P(2q)\,C(r)\,DP(p)[v]=0 .
\end{equation}
\end{enumerate}
\end{theorem}

\begin{remark}\label{c:rem:scope}
(i) \emph{The conjecture.} Theorem~\ref{c:thm:main}(a) proves Conjecture~\ref{conj:main}
for $V(C)$ when the cofactor is linear. Together with Theorem~\ref{b:thm:main} for even
$C$, this covers all even symbols of least degree vanishing on a given nonlinear
irreducible plane curve $V=-V$ through the origin. For $V\ne-V$ the corresponding
symbol is $C(x)\,C(-x)$ up to a scalar, as in Theorem~\ref{d:thm:reflection}.

(ii) \emph{Examples.} For $C=u^3-v$ the 3SC on $V$ holds for every nonzero
$\ell=\alpha u+\beta v$ \cite[Theorem~6.2(b)]{II}. The choices $\ell=u$ and $\ell=v$
give the Korteweg--de~Vries and Ito symbols, respectively. Further examples are
$u\,(u^5-v)$ and $u\,(u^2v+u+v)$. For $v\,(u^5-v)$ the 3SC fails
\cite[Theorem~7.3]{II}. In the positive examples the higher conditions on $V$ were
already known \cite[Sections~6, 7 and 9.9]{II}. See Section~\ref{c:sec:examples} for
the corresponding counts.

(iii) \emph{Comparison with Theorem~\ref{a:thm:B}.} Inequality~\eqref{a:eq:hypB-b} in
Theorem~\ref{a:thm:B}(b) holds for $u\,(u^3-v)$ but fails for Ito's symbol
$v\,(u^3-v)$, where $\lambda=3$. Theorem~\ref{c:thm:main} dispenses with this inequality.
The general position conditions \textup{(R1)} and \textup{(R2)} of
Definition~\ref{a:def:triples} follow from Theorem~\ref{c:thm:res}(b).

(iv) \emph{The case $\lambda=1$.} The restriction of $C$ to any line parallel to $L$
has degree at most one and cannot vanish identically. Thus $\ell$ is injective on $V$.
In this case we prove $A_N$ without using any mixed conditions, and obtain $B_N$ from
the reduction formula~\eqref{c:eq:reduction}. This also recovers the mixed conditions
in the examples of Section~\ref{c:sec:examples} with $\lambda=1$
\cite[Theorem~7.8]{I}, \cite[Proposition~9.14]{II}.

(v) \emph{More variables.} If $C$ and $\ell$ depend on the same two coordinates, the
plane result pulls back under the projection onto those coordinates. If $\ell$ is
independent of the two coordinates of $C$, the 3SC forces $C$ to be a cubic in
suitable coordinates (Proposition~\ref{c:prop:independent}).
\end{remark}

\subsection{Outline of the proof in the plane}
Fix general $p_2,\dots,p_N\in V$ and put $F(q)=S_N[P](q,p_2,\dots,p_N)$ on $V$.
Each summand contains $N$ translates $P(\pm q+w)$. Their orders at infinity give an
upper bound $ND$ for the number of zeros of $F$ if $F\not\equiv0$. Here $D=\pi+\lambda$
counts the zeros of a general translate of $P$ on $V$, with $\pi$ from $C$ and
$\lambda$ from $\ell$.

The function $P(q-p_j)$ has $D$ zeros counted with multiplicity. Away from $q=0,p_j$,
the fused momentum $q-p_j$ lies on either $V$ or $L$. In the first case we use $A_{N-1}$,
in the second $B_{N-1}$. Local fusion (Lemma~\ref{p:lem:local}) transfers the order of
each zero to $F$. Including the zeros obtained by replacing $p_j$ by $-p_j$, and
counting $0$ and $\pm p_j$ separately, gives at least $(N-1)(2D-1)$ zeros. This
exceeds $ND$ for $N\ge4$.

To prove $B_N$ for $\lambda\ge2$ and $N\ge4$, we let $r$ vary on $L$. The resulting
polynomial has degree at most $N\lambda$, whereas fusion and the zero at $r=0$ give
at least $(N-1)(2\lambda-1)$ zeros counted with multiplicity. For $N=3$ and
$\lambda=2$ these bounds coincide. We establish $B_3$ for all $\lambda\ge2$ by a
separate count on $V$ in Section~\ref{c:sec:B3}.

\subsection{Zeros and poles on \texorpdfstring{$V$}{V}}\label{c:sec:orders}
Let $X$ be the smooth projective model of $V$. We call the points over $V$ affine and
the remaining points places at infinity. For a nonzero rational function $f$ on $X$
without affine poles, let $Z(f)$ count its affine zeros with multiplicity. Then
\begin{equation}\label{c:eq:Z}
Z(f)=-\sum_{\nu}\ord_\nu f\qquad(\nu\text{ running over the places at infinity}).
\end{equation}
The map $x\mapsto-x$ induces an involution of $X$.

\begin{lemma}\phantomsection\label{c:lem:orders}
\begin{enumerate}
\item[\textup{(a)}] For every place $\nu$ at infinity $m_\nu:=\min_{\alpha\neq0}\ord_\nu\partial^\alpha
C|_V<0$. For all $w\in\C^2$, $\ord_\nu C(p+w)\ge m_\nu$, with equality for $w$ outside the zero set
of a nonzero polynomial of degree less than $\deg C$. In particular, equality holds for $w=\pm p'$ and
general $p'\in V$. Put $\pi:=-\sum_\nu m_\nu$. Then $\pi\ge2$.
\item[\textup{(b)}] $\lambda=\sum_\nu\max(0,-\ord_\nu\ell)$, and $Z(\ell-c)=\lambda$ for general
$c\in\C$. Put $\lambda_0:=Z(\ell)=-\sum_\nu\ord_\nu\ell$. For all $w$ the degree of $C(w+\rho e)$ in
$\rho$ is at most $\lambda$, with equality for $w=\pm p'$ and general $p'\in V$ if $\lambda\ge1$.
\item[\textup{(c)}] For general $r\in L$ the orders $o_\nu:=\ord_\nu C(p+r)$ do not depend on $r$.
Put $\pi':=-\sum_\nu o_\nu=Z(C(p+r))$. Then $\pi'$ is even, and $\pi'\ge2$ if $\lambda\ge2$.
\item[\textup{(d)}] Put $D:=\pi+\lambda$ and $D_\nu:=-m_\nu+\max(0,-\ord_\nu\ell)$. Then
$-\ord_\nu P(p+w)\le D_\nu$ for all $w\in\C^2$, and $Z(P(p\mp p'))=D$ for general $p'\in V$.
\end{enumerate}
\end{lemma}
\begin{proof}
(a) The inequality $m_\nu<0$ follows from Lemma~\ref{p:lem:arcs}, since $C$ is not a
cylinder. Let $t$ be a local parameter at $\nu$. In
$C(p+w)=\sum_{\alpha\neq0}\partial^\alpha C(p)\,w^\alpha/\alpha!$ the coefficient of
$t^{m_\nu}$ is a nonzero polynomial $c_\nu(w)$. The derivatives of order $\deg C$ are
constant and do not contribute. Thus $\deg c_\nu<\deg C$, so $c_\nu$ cannot vanish
identically on $V=-V$. By \eqref{c:eq:Z}, $C(p+w)$ has $\pi$ affine zeros whenever
all $c_\nu(w)\ne0$. For $w=-p'$ with $p'$ general in $V$, these include the distinct
points $p=0$ and $p=p'$. Hence $\pi\ge2$.

(b) The affine zeros of $\ell-c$ are the points of $V$ on the line $\{\ell=c\}$, and
$\ord_\nu(\ell-c)=\min(0,\ord_\nu\ell)$ for general $c$. The points of $V$ on the line $w+L$
are given by the roots of $C(w+\rho e)$. The coefficient of $\rho^\lambda$ is the polynomial
$D_e^\lambda C(w)/\lambda!$ in $w$, which is not zero and has degree at most $\deg C-\lambda<\deg C$.

(c) For $r=\rho e$ we have $C(p+r)=\sum_{k\ge1}\rho^kD_e^kC(p)/k!$ on $V$, so for general $\rho$
the order at $\nu$ is $\min_{k\ge1}\ord_\nu D_e^kC|_V$. The affine zeros of $C(p+r)$ are the points
$p\in V$ with $p+r\in V$. The involution $p\mapsto-p-r$ pairs these points and
preserves their intersection multiplicities, since it interchanges $V$ and $V-r$.
For general $r$ all these intersections are at smooth points of both curves. Indeed,
each singular point gives only finitely many exceptional $r$, since $V$ contains no
line parallel to $L$. Fixed points require $r\in-2(V\cap L)$ and are also excluded.
Thus $\pi'$ is even. If $\lambda\ge2$ then $R^\nt\neq\emptyset$, and $(q,p)\mapsto q-p$
is nonconstant on each of its components (Lemma~\ref{c:lem:R}(a) below). A general
$r\in L$ therefore occurs as such a difference, so $\pi'\ge1$ and hence $\pi'\ge2$.

(d) follows from (a) and (b) since $\ord_\nu(\ell(p)+\ell(w))\ge\min(0,\ord_\nu\ell)$, with equality for
general $\ell(w)$.
\end{proof}

\begin{lemma}\phantomsection\label{c:lem:Z}
\begin{enumerate}
\item[\textup{(a)}] If $V+d\subset W$ for some $d\in\C^2$, then $d=0$. Hence for $x\neq0$ the
function $p\mapsto P(p+x)$ does not vanish identically on $V$. If $\mu$ is a rational number,
$\mu\neq0,\pm1$, then $\mu V\neq V$. In particular $P(2p)=2\ell(p)C(2p)$ does not vanish
identically on $V$. No line is contained in $V$.
\item[\textup{(b)}] $\cZ$ is a curve. Its nonprincipal components are the three curves
$\{x_i=0\}$. On a principal component no $x_i$ and no $\Z$-linear combination $m_1x_1+m_2x_2$ with
$(m_1,m_2)\neq0$ is constant.
\end{enumerate}
\end{lemma}
\begin{proof}
(a) $V$ is an irreducible curve of degree at least three, so it contains no line and is not
contained in $L$. If $V+d\subset W$, then $V+d=V$, hence $x+kd\in V$ for $x\in V$ and all
$k\in\Z$, and the line $x+\C d$ lies in $V$ unless $d=0$. If $\mu V=V$ with $\mu$ rational,
$\mu\neq0,\pm1$, then the powers of $\mu$ are Zariski dense in $\C^*$, so $tV=V$ for all
$t\in\C^*$ and $V$ is a union of lines through the origin.

(b) The equation $C(x_1+x_2)=0$ on $V\times V$ defines $\cZ$. Its left side is
not identically zero by (a), and its zero set contains $\{(x,-x):x\in V\}$.
Thus $\cZ$ is a curve. If $x_3\equiv c$ on a component, then $V\cap(-c-V)$ is infinite, so
$V=-c-V=V-c$ and $c=0$. Let $m_1x_1+m_2x_2\equiv c$ on a principal component. Since $x_1,x_2,x_3$
are not constant, $m_1m_2\neq0$ and $m_1\neq m_2$. Then $x\mapsto(c-m_1x)/m_2$ maps $V$ to $V$. If
$m_1=-m_2$ this is a translation, so $c=0$ and $x_1=x_2$, $x_3=-2x_1$, which gives $2V=V$. Otherwise
it is a homothety of rational ratio $\neq\pm1$ about a point $x^*$, and $V-x^*$ is invariant under a
homothety which generates a Zariski dense subgroup of $\C^*$. Then $V$ is a line.
\end{proof}

\begin{lemma}\label{c:lem:special}
Suppose that $C_1\neq0$, and let $p'\in V$ be general.
\begin{enumerate}
\item[\textup{(a)}] On $V$ the function $P(p-p')$ has a zero of order exactly two at $p=p'$ and a
simple zero at $p=0$. Its other zeros, $D-3$ with multiplicity, are the points $p\notin\{0,p'\}$ with
$p-p'\in V$ or $\ell(p)=\ell(p')$. We call them the \emph{good zeros}. The same holds for
$P(p+p')$, with $-p'$ in place of $p'$.
\item[\textup{(b)}] Let $G$ be a polynomial function on $V\times V$ with $G(p,p')=G(p',p)$ and
$G(p,p)=0$. Then $G(\,\cdot\,,p')$ vanishes to order at least two at $p=p'$.
\end{enumerate}
\end{lemma}
\begin{proof}
(a) Near $p'$ write $p=p'+tv+O(t^2)$ with $0\ne v\in T_{p'}V$. Then
$P(p-p')=Q(v)t^2+O(t^3)$ and $Q(v)=\ell(v)C_1(v)\neq0$ for general $p'$ because the
tangent direction of $V$ varies. At $p=0$ the derivative along $0\ne v_0\in T_0V$
is $-\ell(p')\,DC(p')[v_0]$, again nonzero for general $p'$. The remaining count
follows from Lemma~\ref{c:lem:orders}(d).

(b) In a local parameter of
the smooth curve germ $(V,p')$, $G(t_1,t_2)=(t_1-t_2)G_1(t_1,t_2)$ with $G_1$ antisymmetric, so
$G_1$ vanishes on the diagonal as well.
\end{proof}

\subsection{Resonances: proof of Theorem~\ref{c:thm:res}}\label{c:sec:res}
In this subsection the setting \eqref{c:eq:setting} and the 3SC on $V$ (condition $A_3$) are assumed.

\subsubsection{The quadratic part}
We apply \cite[Corollary~5.2]{II} to the component $V$ of $V(P)$, which passes through the origin, is
not a cone, and has multiplicity one. The doubled curve $2V$ is not a component of $W$
(Lemma~\ref{c:lem:Z}(a)), so $\ord_0P=2$ by part~(1) of that corollary. Hence $\ord_0C=1$, that is,
$C_1\neq0$, and $Q=\ell\,C_1$. This is Theorem~\ref{c:thm:res}(a). For $x\in V_\sm$ general and
$0\neq v\in T_xV$ we have
\begin{equation}\label{c:eq:Qv}
Q(v)=\ell(v)\,C_1(v)\neq0,
\end{equation}
because the tangent direction of $V$ is not constant.

\subsubsection{Expansions}
\begin{lemma}\label{c:lem:exp}
Let $x\in\cZ$, $\{i,j,k\}=\{1,2,3\}$, $x_i\in V_\sm$, $v\in T_{x_i}V$, and let
$q(t)=-x_i+tv+t^2w+O(t^3)$ be an arc in $V$. Then $DC(x_i)[w]=\tfrac12D^2C(x_i)[v,v]$, and the following expansions hold.
\begin{enumerate}
\item[\textup{(a)}] $\beta_x(q(t))=O(t^2)$, and the coefficient of $t^2$ is
\[
P(x_j-x_i)\,P(x_k-x_i)\,Q(v)+P(2x_i)\,DP(x_j)[v]\,DP(x_k)[v];
\]
\item[\textup{(b)}] If $DP(x_j)[v]=DP(x_k)[v]=0$ and $P(x_j-x_i)=0$, then
\[
\beta_x(q(t))=t^3\,P(x_k-x_i)\,Q(v)\,DP(x_j-x_i)[v]+O(t^4);
\]
\item[\textup{(c)}] If moreover $P(x_k-x_i)=0$ and $DP(x_j-x_i)[v]=DP(x_k-x_i)[v]=0$, then
$\beta_x(q(t))=t^4\,P(2x_i)\,\kappa_j\kappa_k+O(t^5)$ with
$\kappa_m:=DP(x_m)[w]+\tfrac12D^2P(x_m)[v,v]$.
\end{enumerate}
If $DC(x_m)[v]=0$, then $\kappa_m=\ell(x_m)\bigl(DC(x_m)[w]+\tfrac12D^2C(x_m)[v,v]\bigr)$.
\end{lemma}
\begin{proof}
Since $C$ is odd, expanding $C(-q(t))=0$ gives
\[
 0=-t\,DC(x_i)[v]+t^2\bigl(-DC(x_i)[w]+\tfrac12D^2C(x_i)[v,v]\bigr)+O(t^3).
\]
We now expand the two products in $\beta_x(q)=\prod_mP(q+x_m)+\prod_mP(q-x_m)$
at $q=q(t)$. Since $P$ is even, $P(0)=0$ and $x_i+x_j+x_k=0$, we have
\[
\begin{aligned}
 P(q+x_i)&=t^2 Q(v)+O(t^3),\qquad P(q-x_i)=P(2x_i)+O(t),\\
 P(q+x_j)&=P(x_j-x_i)+t\,DP(x_j-x_i)[v]+O(t^2),\\
 P(q-x_j)&=t\,DP(x_k)[v]+t^2\kappa_k+O(t^3).
\end{aligned}
\]
The last two expansions also hold with $j$ and $k$ interchanged.
Multiplication gives (a)--(c). In (c) the first product is $O(t^6)$.
The last assertion follows from
$D^2P(x_m)[v,v]=\ell(x_m)D^2C(x_m)[v,v]+2\ell(v)DC(x_m)[v]$.
\end{proof}

\subsubsection{The trichotomy}
On $\cZ$ put $\delta_k:=P(x_i-x_j)$ for $\{i,j,k\}=\{1,2,3\}$. The symmetric group $S_3$ acts on
$\cZ$ and permutes the principal components.

\begin{lemma}\label{c:lem:tri}
Let $Z$ be a principal component of $\cZ$.
\begin{enumerate}
\item[\textup{(i)}] If one of $\delta_1,\delta_2,\delta_3$ is not identically zero on $Z$, then at
the general points $x$ of $Z$ we have $\beta_x=0$ on $V$, and for every $i$ and $v\in T_{x_i}V$
\begin{equation}\label{c:eq:id3}
\delta_j\,\delta_k\,Q(v)+P(2x_i)\,DP(x_j)[v]\,DP(x_k)[v]=0 .
\end{equation}
\item[\textup{(ii)}] If one of $\delta_1,\delta_2,\delta_3$ vanishes identically on $Z$, then all
three do.
\item[\textup{(iii)}] If $Z$ is flat, then at least two of $\delta_1,\delta_2,\delta_3$ vanish
identically on $Z$.
\end{enumerate}
\end{lemma}
\begin{proof}
(i) Apply Lemma~\ref{p:lem:fusion}(i) with $(p_1,p_2)=(x_j,-x_k)$. Then $P(p_1-p_2)=P(x_i)=0$ and
$\beta=\beta_x$, because $\beta_x$ is invariant under permutations of $x$ and under $x\mapsto-x$.
Thus
\[
S_3[P](x_j,-x_k,q)=2\,P(x_j-x_k)\,\beta_x(q).
\] Since $-x_k\in V$, $A_3$ gives $\delta_i\,\beta_x=0$ on $V$ for every
$i$. If some $\delta_i\not\equiv0$ on $Z$, then $\beta_x=0$ on $V$ at the general points of $Z$, and
\eqref{c:eq:id3} is Lemma~\ref{c:lem:exp}(a).

(iii) Let $Z$ be flat and suppose that not all $\delta$ vanish identically. In \eqref{c:eq:id3} the
second term vanishes for every $i$, so $\delta_j\delta_k\equiv0$ on $Z$ for all pairs by
\eqref{c:eq:Qv} ($x_i$ is a general point of $V$ by Lemma~\ref{c:lem:Z}(b)). As $Z$ is irreducible, two
of the $\delta$ vanish identically.

(ii) Suppose that some, but not all, of the $\delta$ vanish identically on $Z$. Say
$\delta_3\equiv0$.

\emph{Step 1. $Z$ is flat.} In \eqref{c:eq:id3} with $i=1$ the first term is zero, and
$P(2x_1)\neq0$ at general points (Lemma~\ref{c:lem:Z}). Hence $DP(x_2)[v]\,DP(x_3)[v]=0$ for
$v\in T_{x_1}V$. Since the tangent space is a line and $\ell(x_2)\ell(x_3)\ne0$ at
a general point, $T_{x_1}V$ coincides with $T_{x_2}V$ or $T_{x_3}V$. At a general
point of $Z$ take a nonzero tangent vector $(\xi_1,\xi_2,\xi_3)$. Each $\xi_m$ is nonzero
because the three projections are nonconstant and generically unramified. Since
$\xi_m\in T_{x_m}V$ and $\sum_m\xi_m=0$, the third tangent line must coincide with
the other two. Thus $Z$ is flat.

\emph{Step 2.} By (iii) exactly two of the $\delta$ vanish identically. After a permutation,
$\delta_2\equiv\delta_3\equiv0$ and $\delta_1\not\equiv0$. Let $x\in Z$ be general, $T$ the common
tangent line and $0\neq v\in T$.

\emph{Step 3. The third order.} Lemma~\ref{c:lem:exp}(b) with $i=2$, $j=1$, $k=3$ (here
$P(x_1-x_2)=\delta_3=0$) and (i) give $\delta_1\,Q(v)\,DP(x_1-x_2)[v]=0$, hence
$DP(x_1-x_2)[v]=0$. In the same way, with $i=3$, $j=1$, $k=2$, $DP(x_1-x_3)[v]=0$.

\emph{Step 4. The fourth order.} Now Lemma~\ref{c:lem:exp}(c) applies with $i=1$ ($DP$ is odd), and
with (i) gives $P(2x_1)\kappa_2\kappa_3=0$, so $\kappa_2\kappa_3=0$. Write $DC(x_m)=c_m\,\eta$,
where $\eta$ is a covector with kernel $T$ and $c_m\neq0$, and put $h_m:=D^2C(x_m)[v,v]/c_m$. By
the first statement of Lemma~\ref{c:lem:exp}, $\eta[w]=h_1/2$, hence
$\kappa_m=\tfrac12\ell(x_m)\,c_m\,(h_1+h_m)$ for $m=2,3$. At a general point,
either $h_2=-h_1$ or $h_3=-h_1$.

\emph{Step 5.} Near a general point of $Z$ fix a vector $n_0\notin T$ and normalize $\eta$ by
$\eta[n_0]=1$. Then $DC(x_m)/c_m=\eta$ for $m=1,2,3$ along $Z$. Differentiate this along a tangent
vector $(a_1v,a_2v,a_3v)$ of $Z$, $a_1+a_2+a_3=0$, and evaluate at $v$. Since $DC(x_m)[v]=0$, the
result is $a_m\,D^2C(x_m)[v,v]/c_m=a_mh_m$. Thus $a_1h_1=a_2h_2=a_3h_3$. If $h_2=-h_1$, then
$(a_1+a_2)h_1=0$, that is, $a_3h_1=0$. If $h_3=-h_1$, then $a_2h_1=0$. Since $a_2a_3\neq0$, in
both cases $h_1=0$. Thus the second fundamental form of $V$ vanishes at the general point $x_1$ of $V$.
This is impossible for a curve which is not a line \cite[Lemma~2.2(b)]{II}.
\end{proof}

\subsubsection{The lattice argument in a cone}
\begin{lemma}\label{c:lem:lattice}
On a principal component of $\cZ$ none of $\delta_1,\delta_2,\delta_3$ vanishes identically, and no
principal component is flat.
\end{lemma}
\begin{proof}
Let $Z$ be a principal component on which some $\delta$ vanishes identically. By
Lemma~\ref{c:lem:tri}(ii) all three do. Write $(a,b):=(x_1,x_2)$. For
$m=(m_1,m_2)\in\Z^2\setminus\{0\}$ the map
$\varphi_m:=m_1a+m_2b$ on $Z$ is nonconstant by Lemma~\ref{c:lem:Z}(b).
If $P(\varphi_m)\equiv0$ on $Z$, then $\varphi_m(Z)$ lies in exactly one of
$V$ and $L$, since $Z$ is irreducible and $V\cap L$ is finite.
We call $m$ a vector of type $V$ or of type $L$, respectively.
Type $L$ means $m_1\ell(a)+m_2\ell(b)\equiv0$ on $Z$.
Since neither $\ell(a)$ nor $\ell(b)$ vanishes identically, at most one
pair of opposite primitive vectors has type $L$. The vectors $e_1,e_2$
and $e_1+e_2$ and their negatives all have type $V$.

\emph{Claim 1.} Let $(m,n)$ be a basis of $\Z^2$ such that $m$, $n$, $m+n$ are of type $V$ and
$P(\varphi_{m-n})\equiv0$. Then $P(\varphi_{2m+n})\equiv0$ and $P(\varphi_{m+2n})\equiv0$ on $Z$.
Indeed, the closure $Z_{m,n}$ of $\{(\varphi_m,\varphi_n,-\varphi_{m+n})\}$ is an irreducible curve
in $\cZ$ none of whose coordinates is constant, so it is a principal component. Its functions
$\delta_3,\delta_2,\delta_1$ are $P(\varphi_{m-n})$, $P(\varphi_{2m+n})$, $P(\varphi_{m+2n})$, and
Lemma~\ref{c:lem:tri}(ii) applies.

\emph{Choice of a cone.} For a basis $(m,n)$ let $\cK(m,n):=\{\alpha m+\beta n:\alpha,\beta>0\}$.
For the three bases $(e_1,e_1+e_2)$, $(e_1+e_2,e_2)$, $(e_1,-e_2)$ the sets
$\cK(m,n)\cup(-\cK(m,n))$ are pairwise disjoint. We can therefore choose
a basis $(m,n)$ from this list whose open cone contains no primitive vector
of type $L$. Both basis vectors and
$m-n\in\{-e_2,e_1,e_1+e_2\}$ have type $V$. The three possible sums
$m+n$ are $2e_1+e_2$, $e_1+2e_2$ and $e_1-e_2$, so
$P(\varphi_{m+n})$ is one of the three identically vanishing functions
$\delta_i$ on $Z$. Since $m+n$ is primitive and lies in $\cK(m,n)$,
it has type $V$.

\emph{Claim 2.} Every primitive vector in $\cK(m,n)$ is of type $V$. Every such vector is $m'+n'$
for a basis $(m',n')$ obtained from $(m,n)$ by finitely many steps
$(m',n')\mapsto(m',m'+n')$ or $(m',n')\mapsto(m'+n',n')$ (the Stern--Brocot tree). We show by
induction that for all these bases $m'$, $n'$, $m'+n'$ are of type $V$ and
$P(\varphi_{m'-n'})\equiv0$. For $(m,n)$ this was shown above. If it holds for $(m',n')$, then by
Claim~1 the vectors $2m'+n'$, $m'+2n'$ satisfy $P(\varphi)\equiv0$. They lie in $\cK(m,n)$, so they
are of type $V$. For the basis $(m',m'+n')$ the sum is $2m'+n'$ and the difference is $-n'$. For
$(m'+n',n')$ the sum is $m'+2n'$ and the difference is $m'$. This proves the claim.

\emph{Conclusion.} For integers $j,k\ge1$ the vector $(1+jk)m+jn$ is primitive and lies in
$\cK(m,n)$. Hence $\varphi_m+j\,\varphi_{km+n}\in V$ on $Z$ for all $j\ge1$. At a general point of
$Z$ we have $\varphi_{km+n}\neq0$, so the line $\varphi_m+\C\varphi_{km+n}$ contains infinitely many
points of $V$ and is contained in $V$, a contradiction.

Finally, a flat principal component would carry two identically vanishing $\delta$ by
Lemma~\ref{c:lem:tri}(iii).
\end{proof}
This proves Theorem~\ref{c:thm:res}(b).

\subsubsection{The curve \texorpdfstring{$R$}{R}}
\begin{lemma}\label{c:lem:R}
Let $Y$ be an irreducible component of $R^\nt$, with the functions $q$, $p$, $r=q-p$.
\begin{enumerate}
\item[\textup{(a)}] None of $q$, $p$, $r$ is constant on $Y$, and $\{(p,q):(q,p)\in Y\}$ is a
component of $R^\nt$, with $-r$ in place of $r$.
\item[\textup{(b)}] $C(q+p)\not\equiv0$ on $Y$. Hence $P(q+p)=2\ell(p)C(q+p)\not\equiv0$.
\item[\textup{(c)}] At the general points of $Y$, \eqref{c:eq:star} and \eqref{c:eq:id} hold.
\item[\textup{(d)}] $C(q+r)\not\equiv0$ and $C(p-r)\not\equiv0$ on $Y$.
\end{enumerate}
\end{lemma}
\begin{proof}
(a) If $q\equiv q_0$, then $p$ lies in the finite set $V\cap\{\ell=\ell(q_0)\}$. Thus $q$ and $p$ are
not constant. If $r\equiv r_0$, then $V\cap(V+r_0)$ is infinite, so $r_0=0$ and $Y$ is the diagonal.

(b) If $C(q+p)\equiv0$ on $Y$, the closure of $\{(q,p,-q-p)\}$ is an irreducible curve in $\cZ$.
It is nontrivial, since $q+p\equiv0$ would give $\ell(q)=\ell(p)=-\ell(q)$, so $\ell(q)\equiv0$. On this
principal component $P(x_1-x_2)=P(r)=0$, which contradicts Lemma~\ref{c:lem:lattice}.

(c) Since $P(q-p)=P(r)=0$, Lemma~\ref{p:lem:fusion}(i) gives
$S_3[P](q,p,x)=2P(q+p)\,\beta_{(r,p,-q)}(x)$, and \eqref{c:eq:star} follows from $A_3$ and (b). For
\eqref{c:eq:id} let $x(t)=-q+tv+O(t^2)$ be an arc in $V$ with $v\in T_qV$. In
\[
\beta_{(r,p,-q)}(x)=P(x+r)P(x+p)P(x-q)+P(x-r)P(x-p)P(x+q)
\]
we have $P(x+q)=Q(v)t^2+O(t^3)$, $P(x-p)=P(q+p)+O(t)$, $P(x-r)=P(q+r)+O(t)$,
$P(x-q)=P(2q)+O(t)$, $P(x+p)=P(r-tv-\cdots)=-t\,DP(r)[v]+O(t^2)=-t\,C(r)\,\ell(v)+O(t^2)$ because
$\ell(r)=0$, and $P(x+r)=P(p-tv-\cdots)=-t\,DP(p)[v]+O(t^2)$. The coefficient of $t^2$ is
$\ell(v)\,[P(q+p)P(q+r)C_1(v)+P(2q)C(r)DP(p)[v]]$. It vanishes by
\eqref{c:eq:star}. For general $q$ and nonzero $v\in T_qV$ we have $\ell(v)\ne0$,
so \eqref{c:eq:id} follows. For $v=0$ it is immediate.

(d) Suppose that $C(q+r)\equiv0$ on $Y$. On $Y$ the function $C(r)$ is not identically zero ($r$
is not constant and $V\cap L$ is finite), and $P(2q)\not\equiv0$. By \eqref{c:eq:id}, $DP(p)[v]=0$ for
$v\in T_qV$, so $T_pV=T_qV$ at the general points of $Y$. Apply \eqref{c:eq:id} to the component
$\{(p,q)\}$ of (a). For $v\in T_pV$ this gives
\[
P(p+q)\,P(p-r)\,C_1(v)+P(2p)\,C(-r)\,DP(q)[v]=0 .
\]
The second term vanishes because $T_pV=T_qV$. By (b) and \eqref{c:eq:Qv}, $P(p-r)\equiv0$, that is,
$C(p-r)\equiv0$ on $Y$ (note $\ell(p-r)=\ell(p)$). By symmetry, $C(p-r)\equiv0$ implies
$C(q+r)\equiv0$. Now let $Y_1$ be the closure of $\{(q+r,q):(q,p)\in Y\}$. It is an irreducible
curve in $V\times V$ on which $\ell(q+r)=\ell(q)$, and it is not the diagonal. Thus it is a component
of $R^\nt$, with the functions $q_1=q+r$, $p_1=q$, $r_1=r$. On $Y_1$ we have
$C(p_1-r_1)=C(p)\equiv0$, hence $C(q_1+r_1)=C(q+2r)\equiv0$ by what was shown. Repeating this with
$Y_1$ in place of $Y$ we obtain $C(q+kr)\equiv0$ on $Y$ for all $k\ge1$. At a general point of $Y$
the line $q+\C r$ then lies in $V$, a contradiction.
\end{proof}
This proves Theorem~\ref{c:thm:res}(c).

\begin{lemma}\label{c:lem:good}
Let $p'\in V$ be general, and let $x_0$ be a good zero of $P(p-p')$ on $V$
\textup{(Lemma~\ref{c:lem:special})}, $s:=p(x_0)-p'$. Then $P(p+p')\neq0$ at $x_0$,
$\ell(p(x_0))\neq0$, and either $s\in V$, $\ell(s)\neq0$, or $s\in L$, $C(s)\neq0$. The good zeros
of $P(p+p')$ are the negatives of those of $P(p-p')$, and the two sets are disjoint.
\end{lemma}
\begin{proof}
There are only finitely many components of $\cZ$ and $R^\nt$. On each principal
component of $\cZ$ and each component of $R^\nt$, the exceptional points in
Lemmas~\ref{c:lem:lattice} and~\ref{c:lem:R} form a finite set. Their projections
can be avoided simultaneously when choosing $p'$.
If $s\in V$, then $(p',s,-p(x_0))$ lies on a principal component of $\cZ$. Hence
$P(x_1-x_3)=P(p'+p)\neq0$ by Lemma~\ref{c:lem:lattice}. We can also take
$\ell(x_2)\ell(x_3)\ne0$ since $x_2$ and $x_3$ are nonconstant. Otherwise
$\ell(s)=0$, $s\ne0$, and
$(p(x_0),p')$ is a general point of a component of $R^\nt$. Then $C(p+p')\neq0$ by
Lemma~\ref{c:lem:R}(b), $\ell(p+p')=2\ell(p')\neq0$, and $C(s)\neq0$, since $p'+s\in V$ with
$s\in(V\cap L)\setminus\{0\}$ is impossible for general $p'$ (Lemma~\ref{c:lem:Z}(a)). The last
statement follows from $V=-V$ and the first.
\end{proof}

\subsection{The mixed three-soliton condition}\label{c:sec:B3}
\begin{proposition}\label{c:prop:B3}
In the setting \eqref{c:eq:setting} suppose that $A_3$ holds and that $\lambda\ge2$. Then $B_3$ holds.
\end{proposition}
\begin{proof}
Fix a general $p'\in V$ and then choose $r\in L$ general relative to $p'$. Put
$G(p):=S_3[P](r,p,p')$ on $V$ and suppose $G\not\equiv0$. Each summand is, up to sign,
$P(\sg_1r+\sg_2p+\sg_3p')\,P(p-\sg_1\sg_2r)\,P(\sg_1r-\sg_3p')\,P(p-\sg_2\sg_3p')$. By
Lemma~\ref{c:lem:orders} the first and last factors have order at least $-D_\nu$ at each place $\nu$
at infinity, and $P(p\mp r)=\ell(p)C(p\mp r)$ has order $\ord_\nu\ell+o_\nu$. By \eqref{c:eq:Z},
\begin{equation}\label{c:eq:B3poles}
Z(G)\le2D+\lambda_0+\pi' .
\end{equation}
We now list zeros of $G$.

\emph{(1) Good zeros of $P(p\mp p')$.} Let $x_0$ be a good zero of $g:=P(p-p')$ and $s:=p-p'$. By
Lemma~\ref{p:lem:fusion}(i) and the symmetry of $S_3$,
\[
G=2P(p+p')\,\beta(r)+2g\,\beta'(r),\qquad
\beta(r)=P(s+r)P(p-r)P(p'+r)+P(s-r)P(p+r)P(p'-r).
\]
We claim that $\beta(r)\in g\,\cO_{X,x_0}$. If $s(x_0)\in L$, then $g=\ell(s)C(s)$ with
$C(s)\neq0$ at $x_0$ (Lemma~\ref{c:lem:good}), and $P(s\pm r)=\ell(s)C(s\pm r)$ because $\ell(r)=0$.
So $\beta(r)\in\ell(s)\cO_{X,x_0}=g\,\cO_{X,x_0}$.

Suppose now that $s(x_0)\in V$. Then $g\,\cO_{X,x_0}=C(s)\,\cO_{X,x_0}$.
We first justify the divisions below. For our fixed $p'$ the points
$x\in\{p(x_0),p',s(x_0)\}$ arising from all such $x_0$ form a finite set, and
$\ell(x)\ne0$ at each of them by Lemma~\ref{c:lem:good}. Fix a component of
$R^\nt$, which exists since $\lambda\ge2$. Its maps $(q_0,p_0)\mapsto p_0,q_0,r=q_0-p_0$
are dominant onto $V,V,L$, respectively, by Lemma~\ref{c:lem:R}(a).
The factors $P(x\pm p_0),P(x\pm q_0)$ are generically nonzero by
Lemma~\ref{c:lem:Z}(a), and $P(x\pm r)=\ell(x)C(x\pm r)$ is generically nonzero
since $x+L\not\subset V$. We may therefore write general $r$ as $q_0-p_0$ with
\eqref{c:eq:star} valid and all these factors nonzero simultaneously.

By \eqref{c:eq:star} the polynomial $x\mapsto\beta_{(r,p_0,-q_0)}(x)$ vanishes on $V$,
so it equals $C(x)E(x)$ for a polynomial $E$. Introduce the rational functions
\[
B(x):=\frac{P(x+r)}{P(x-r)},\qquad\psi_z(x):=\frac{P(x-z)}{P(x+z)} .
\]
Dividing $\beta_{(r,p_0,-q_0)}(x)=P(x+r)P(x+p_0)P(x-q_0)+P(x-r)P(x-p_0)P(x+q_0)$ by
$P(x-r)P(x+p_0)P(x-q_0)$ we get
\begin{equation}\label{c:eq:B}
B(x)+\frac{\psi_{p_0}(x)}{\psi_{q_0}(x)}=\frac{C(x)\,E(x)}{P(x-r)P(x+p_0)P(x-q_0)} .
\end{equation}
For $z=p_0,q_0$, Lemma~\ref{p:lem:fusion}(i) and $A_3$ give
$P(p+p')\,\beta_{(s,p',-p)}(z)=-g\,\beta'(z)$ on $V$. Since $P(p+p')$ is a unit
at $x_0$, dividing $\beta_{(s,p',-p)}(z)$ by its first term $P(z+s)P(z+p')P(z-p)$ gives
\begin{equation}\label{c:eq:psi}
1+\frac{\psi_z(s)\,\psi_z(p')}{\psi_z(p)}\in g\,\cO_{X,x_0}\qquad(z=p_0,\ z=q_0),
\end{equation}
and similarly $\beta(r)=P(r-s)P(r-p')P(r+p)\,\bigl[1+B(s)B(p')/B(p)\bigr]$.
Now $C(p')=C(p)=0$ and $C(s)\in g\,\cO_{X,x_0}$. Applying \eqref{c:eq:B} at $s,p',p$,
we obtain, modulo $g\,\cO_{X,x_0}$,
\[
\frac{B(s)B(p')}{B(p)}\equiv-\,\frac{\psi_{p_0}(s)\psi_{p_0}(p')/\psi_{p_0}(p)}
{\psi_{q_0}(s)\psi_{q_0}(p')/\psi_{q_0}(p)}\equiv-\,\frac{-1}{-1}=-1
\]
by \eqref{c:eq:psi}. This proves the claim. Since $P(p+p')\neq0$ at $x_0$, it follows that
$\ord_{x_0}G\ge\ord_{x_0}g$. Thus the good zeros of $P(p-p')$ contribute at least $D-3$ to $Z(G)$.
Since $G(-p)=G(p)$ (a change of sign of one momentum multiplies $S_N$ by $(-1)^{N-1}$), the good
zeros of $P(p+p')$ contribute another $D-3$ (Lemma~\ref{c:lem:good}).

\emph{(2) The points $p=\pm p'$.} The function $(p,p')\mapsto S_3[P](r,p,p')$ is symmetric and
vanishes for $p=p'$. Indeed, Lemma~\ref{p:lem:fusion}(iii) gives
$S_3[P](p,p,r)=2P(2p)P(p-r)P(p+r)\cdot2P(r)=0$. By Lemma~\ref{c:lem:special}(b), $G$ vanishes to order
at least two at $p=p'$, and at $p=-p'$ by evenness.

\emph{(3) The zeros of $C(p\mp r)$.} Let $x_0$ be a zero of $C(p-r)$ on $V$. At this
point $(p,p-r)$ is general on a component of $R^\nt$ because $r$ is general in $L$
and the difference map is nonconstant on each component. By Lemma~\ref{p:lem:fusion}(i),
\[
G=2P(r+p)\,\beta_1(p')+2P(r-p)\,\beta_1'(p'),\qquad\beta_1=\beta_{(r-p,\,p,\,-r)},
\]
and, since $P(r)=0$, $S_3[P](p,p-r,p')=2P(2p-r)\,\beta_{(r,\,p-r,\,-p)}(p')=2P(2p-r)\,\beta_1(p')$. By
$A_3$ the polynomial $y\mapsto S_3[P](p,y,p')$ vanishes on $V$ for $p,p'\in V$. Hence it is
divisible by $C(y)$ in the ring of polynomials in $y$ over the coordinate ring of $V\times V$, and
$S_3[P](p,p-r,p')\in C(p-r)\,\cO_{X,x_0}$. At $x_0$ we have $P(2p-r)=2\ell(p)C(2p-r)\neq0$ by
Lemma~\ref{c:lem:R}(b). Therefore $\beta_1(p')\in C(p-r)\cO_{X,x_0}$, and so is
$P(r-p)=\ell(p)C(p-r)$. Thus $\ord_{x_0}G\ge\ord_{x_0}C(p-r)$. These zeros contribute $\pi'$. The
zeros of $C(p+r)$ are their negatives and contribute another $\pi'$. The two sets are disjoint,
because a common point would give a general point of a component of $R^\nt$ with $C(q+r)=0$,
contrary to Lemma~\ref{c:lem:R}(d).

\emph{(4) The zeros of $\ell$.} Every summand of $G$ contains the factor $P(p\mp r)=\ell(p)C(p\mp
r)$, so $G=\ell\,G_1$ with a polynomial function $G_1$, and the zeros of $\ell$ contribute
$\lambda_0$. At $p=0$ every summand of $G_1$ contains moreover a factor $P(p\mp p')$, which vanishes
at $p=0$. This gives one more.

The points in (1), (2) depend only on $p'$ and are not zeros of $\ell$. Those in (3) are general
points of $V$ for general $r$. Those in (4) are fixed. Thus the four groups are disjoint, and
\[
Z(G)\ge2(D-3)+4+2\pi'+\lambda_0+1=2D+2\pi'+\lambda_0-1 .
\]
This exceeds the upper bound \eqref{c:eq:B3poles} by $\pi'-1>0$
(Lemma~\ref{c:lem:orders}(c)). Thus $G$ vanishes identically for general $r$ and $p'$.
The polynomial identity extends to $L\times V\times V$, proving $B_3$.
\end{proof}

\subsection{The induction}\label{c:sec:induction}
\begin{proposition}\label{c:prop:A}
In the setting \eqref{c:eq:setting} let $N\ge4$ and suppose that $A_3$ and $A_{N-1}$ hold, that
$A_{N-2}$ holds if $N\ge5$, and that $B_{N-1}$ holds if $\lambda\ge2$. Then $A_N$ holds.
\end{proposition}
\begin{proof}
Fix general $p_2,\dots,p_N\in V$, let $F(q):=S_N[P](q,p_2,\dots,p_N)$ on $V$, and suppose that
$F\neq0$. Every summand of $F$ contains $N$ factors depending on $q$, each of the form
$P(\pm q+w)$. By Lemma~\ref{c:lem:orders}(d) and \eqref{c:eq:Z}, $Z(F)\le ND$.

\emph{(1) Good zeros.} Let $2\le j\le N$ and let $x_0$ be a good zero of $g:=P(q-p_j)$,
$s:=q-p_j$. We apply Lemma~\ref{p:lem:local} with $\Gamma=V$ and $p_j$ in the role of $p_2$.
Condition (a) is $A_3$. To check (c), note that $P(q+p_j)\neq0$ at $x_0$ by
Lemma~\ref{c:lem:good}. Since $s(x_0)\neq0$ depends only on $p_j$,
Lemma~\ref{c:lem:Z}(a) gives $P(s(x_0)-p_k)\ne0$ for general $p_k$.
For (b), the polynomial $x\mapsto S_{N-1}[P](x,(p_k)_{k\neq j})$ vanishes on $V$
by $A_{N-1}$, so it is divisible by $C(x)$. If
$s(x_0)\in V$, then $g$ and $C(q-p_j)$ generate the same ideal of $\cO_{X,x_0}$
(Lemma~\ref{c:lem:good}). If $s(x_0)\in L$, then $\lambda\ge2$, and by $B_{N-1}$ the polynomial
vanishes on $L$ as well, so it is divisible by $\ell(x)C(x)=P(x)$. Hence $\ord_{x_0}F\ge\ord_{x_0}g$,
so the good zeros of $P(q-p_j)$ contribute at least $D-3$ to $Z(F)$. The same
argument applies to $P(q+p_j)$ after replacing $p_j$ by $-p_j$. The two sets of
good zeros are disjoint by Lemma~\ref{c:lem:good}. For each fixed general $p_j$
there are only finitely many such zeros, and none lies over $q=0$. At all their
images $q$, the factors $P(q\pm p_k)$ are nonzero for general $p_k$ by
Lemma~\ref{c:lem:Z}(a). This separates the sets for distinct indices and also
excludes the points $\pm p_k$ for $k\ne j$. The points $\pm p_j$ are
excluded by definition and by $P(2p_j)\ne0$.

\emph{(2) The points $q=\pm p_j$.} $S_N[P]$ is symmetric, and for $q=p_j$ it is a multiple of
$S_{N-2}[P]$ at the remaining momenta by Lemma~\ref{p:lem:fusion}(iii). This factor
vanishes by $A_{N-2}$ if $N\ge5$ and by $S_2[P]\equiv0$ if $N=4$. By Lemma~\ref{c:lem:special}(b) and
$F(-q)=(-1)^{N-1}F(q)$, $F$ vanishes to order at least two at $q=p_j$ and at $q=-p_j$.

\emph{(3) The origin.} Every summand contains the $N-1$ factors $P(\sg_1q-\sg_jp_j)$, which vanish
at $q=0$. Thus $\ord_0F\ge N-1$.

Altogether $Z(F)\ge(N-1)\bigl(2(D-3)+4\bigr)+(N-1)=(N-1)(2D-1)$, and
$(N-1)(2D-1)-ND=(N-2)(D-1)-1>0$ because $N\ge4$ and $D\ge\pi+1\ge3$. This contradiction shows $F=0$.
\end{proof}

\begin{proposition}\label{c:prop:B}
In the setting \eqref{c:eq:setting} let $N\ge4$ and $\lambda\ge2$, and suppose that $A_3$, $B_3$ and
$A_{N-1}$ hold. Then $B_N$ holds.
\end{proposition}
\begin{proof}
Fix general $p_2,\dots,p_N\in V$ and let $H(\rho):=S_N[P](\rho e,p_2,\dots,p_N)$, a polynomial in
$\rho$. For $w\in\C^2$ the polynomial $P(\rho e+w)=\ell(w)\,C(w+\rho e)$ has degree at most
$\lambda$ (Lemma~\ref{c:lem:orders}(b)), and every summand of $H$ contains $N$ such factors. So
$\deg H\le N\lambda$. Suppose that $H\neq0$.

Let $2\le j\le N$. The polynomial $C(\rho e-p_j)$ has degree $\lambda$. Its roots correspond to the
$\lambda$ points of $V$ on the line $-p_j+L$, which are distinct for general $p_j$. One of them is
$\rho=0$. Let $\rho_0$ be another one, $r_0:=\rho_0e$, and $x:=r_0-p_j\in V$. Then $(x,-p_j)$ is a
general point of a component of $R^\nt$, with $q-p=r_0$. We apply Lemma~\ref{p:lem:local} to the
curve $\Gamma=L$, the point $r_0$, and the momenta $(r,p_j,(p_k)_{k\neq j})$. Here
$g(r)=P(r-p_j)=-\ell(p_j)C(r-p_j)$. Condition (a) is $B_3$. Condition (b) holds because
$A_{N-1}$ implies that $x\mapsto S_{N-1}[P](x,(p_k)_{k\neq j})$ is divisible by
$C(x)$. For (c), at $(q,p)=(x,-p_j)$ on $R^\nt$ we have
$C(x+2p_j)=-C(p-r)\ne0$ by Lemma~\ref{c:lem:R}(d).
Thus $P(r_0+p_j)=\ell(p_j)\,C(x+2p_j)\ne0$. Also, $x\ne0$ because
$\ell(x)=-\ell(p_j)\ne0$, so $P(x-p_k)\ne0$ for general $p_k$ by
Lemma~\ref{c:lem:Z}(a). Hence
$H(\rho_0)=0$. The same holds for the roots $\rho_0\neq0$ of $C(\rho e+p_j)$. A common nonzero root
of $C(\rho e-p_j)$ and $C(\rho e+p_j)$ is excluded by (c). For a fixed nonzero root
$\rho_0$ associated with $j$, Lemma~\ref{c:lem:Z}(a) ensures $P(\rho_0e\pm p_k)\ne0$
for general $p_k$ with $k\ne j$. Thus roots for distinct indices are disjoint away
from zero. This gives $2(N-1)(\lambda-1)$ zeros of $H$ different from
$\rho=0$. At $\rho=0$ every summand of $H$ contains the $N-1$ factors $P(\sg_1\rho e-\sg_jp_j)$,
which vanish there. Thus $H$ has at least $(N-1)(2\lambda-1)$ zeros, and
$(N-1)(2\lambda-1)-N\lambda=(N-2)(\lambda-1)-1>0$. Thus $H=0$.
\end{proof}

\begin{proof}[Proof of Theorem~\textup{\ref{c:thm:main}}]
Since $\ell$ is nonconstant on $V$, we have $\lambda\ge1$.
For $\lambda\ge2$, Proposition~\ref{c:prop:B3} gives $B_3$. Assume inductively
that $A_M$ and $B_M$ hold for $3\le M<N$. Propositions~\ref{c:prop:A}
and~\ref{c:prop:B} give $A_N$ and $B_N$, respectively.

For $\lambda=1$, Proposition~\ref{c:prop:A} alone gives $A_N$ by induction. For
$r=\rho e\in L$ and $p_2,\dots,p_N\in V$ we claim that
\begin{equation}\label{c:eq:reduction}
 S_N[P](r,p_2,\dots,p_N)
 =2(-\rho)^{N-1}\Bigl(\prod_{j=2}^N D_eP(p_j)\Bigr)
 S_{N-1}[P](p_2,\dots,p_N).
\end{equation}
Indeed, for any $x\in\C^2$ the polynomial $C(x+te)$ has degree at most one in $t$
by Lemma~\ref{c:lem:orders}(b). Since $\ell(e)=0$, we have
$P(x+te)=P(x)+tD_eP(x)$. By evenness and $P(p_j)=0$, each pair involving $r$
contributes the factor
\[
 \sg_1\sg_jP(\sg_1r-\sg_jp_j)
 =\sg_1\sg_jP(p_j-\sg_1\sg_j\rho e)
 =-\rho D_eP(p_j),
\]
independent of the signs. With $x=\sum_{j=2}^N\sg_jp_j$, summing over $\sg_1$
replaces the total momentum factor by $P(x+r)+P(x-r)=2P(x)$. This proves
\eqref{c:eq:reduction}. It gives $B_3$ by $S_2[P]\equiv0$ and $B_N$ for $N\ge4$
by $A_{N-1}$.
\end{proof}

\subsection{Linear cofactors in arbitrary dimension}\label{c:sec:general}
We first consider the case in which the linear cofactor is an independent coordinate.
The freedom to choose its values separately at the three momenta imposes a strong
restriction on the plane curve.

\begin{proposition}\label{c:prop:independent}
Let $C$ be an irreducible nonlinear odd polynomial on $\C^2$, let $V=V(C)$ and
set $P(x,z)=zC(x)$ on $\C^2\times\C$. If $P$ satisfies the \textup{3SC} on
$V\times\C$, then $C=u^3-v$ in suitable linear coordinates $u,v$ on $\C^2$.
Conversely, in this case $P$ satisfies the $N$\textup{SC} on $V(P)$ for every $N\ge3$.
\end{proposition}
\begin{proof}
\emph{A three-point identity.} Take $a,b,c\in V$ and use the three momenta
$(a,s),(b,t),(-c,t)$ with $st(s^2-t^2)\ne0$. Only signs with $\sg_3=-\sg_2$
contribute, since the factor for the pair $(2,3)$ vanishes otherwise.
For these signs the product of the four factors from the $z$-coordinates is
$2\sg_1\sg_2st(s^2-t^2)$. Pairing opposite signs and using the oddness of $C$ gives
\[
\begin{aligned}
 0=4st(s^2-t^2)C(b-c)\bigl[&C(a+b+c)C(a-b)C(a-c)\\
 &-C(-a+b+c)C(a+b)C(a+c)\bigr].
\end{aligned}
\]
The difference map $V\times V\to\C^2$ is dominant. Indeed, at a pair of smooth
points with distinct tangent directions its differential is surjective, and such
pairs exist because $V$ is not a line. Thus $C(b-c)$ is nonzero in the coordinate
ring of the irreducible variety $V^3$. Cancelling it there yields
\begin{equation}\label{c:eq:threepoint}
 C(a+b+c)C(a-b)C(a-c)=C(-a+b+c)C(a+b)C(a+c)
\end{equation}
on all of $V^3$.

\emph{Intersection with a general translate.} Choose general $a,d\in V$ and consider
all decompositions $b+c=d-a$ with $b,c\in V$. By Lemma~\ref{c:lem:Z}(a), $V$ meets
each nontrivial translate in a finite set. In particular $C(d-2a)\ne0$ for general
$d$ once $a\ne0$ is fixed. Since $C(a+b+c)=C(d)=0$, \eqref{c:eq:threepoint}
implies $C(a+b)C(a+c)=0$.

For fixed $a\ne0$ there are only finitely many $b\in V$ such that $a+b\in V$.
If also $a+b\ne0$, the condition $c=d-(a+b)\in V$ restricts $d$ to the finite
set $V\cap(V+a+b)$. The same argument applies with $b$ and $c$ interchanged.
The exceptional pairs $(a,d)$ form a constructible set of dimension at most one,
since its fibers over $a\ne0$ are finite. Hence the only ordered pairs $(b,c)$ for
general $(a,d)$ are $(d,-a)$ and $(-a,d)$.

As $V=-V$, the two values of $b$ are precisely the points of $V\cap(V+d-a)$.
Both intersections are transverse, since the tangent lines at $a$ and $d$ have
distinct directions and $T_{-a}V=T_aV$, $T_{-d}V=T_dV$. By dominance we may
take $w=a-d$ in the open set of translations in Lemma~\ref{c:lem:orders}(a).
Thus $b\mapsto C(b+w)$ has exactly two affine zeros, both simple, and $\pi=2$.

\emph{The degree of the curve.} On the smooth projective model $X$ of $V$ put
$\Delta=\sum_{\nu\mid\infty}(-m_\nu)[\nu]$, with $m_\nu$ as in
Lemma~\ref{c:lem:orders}(a). This is an effective divisor of degree two.
Every partial derivative of $C$ of positive order restricts to a rational function
on $X$ with poles bounded by $\Delta$. The space of such functions has dimension at
most three. Indeed, evaluation at three distinct affine points of $X$ is injective,
since a nonzero function in the space has at most two zeros.

Write $n=\deg C$ and choose $w$ with $C_n(w)\ne0$, where $C_n$ is the top
homogeneous part of $C$. The polynomials
\[
 D_w C,\ D_w^2 C,\ \dots,\ D_w^n C
\]
have distinct degrees $n-1,n-2,\dots,0$. Their restrictions to $V$ are linearly
independent, since no nonzero polynomial of degree less than $n$ vanishes on
$V$. Each directional derivative is a linear combination of partial derivatives
of the same order, so all $n$ restrictions lie in the space just considered.
Thus $n\le3$. Oddness and nonlinearity give $n=3$.

All second derivatives of $C$ are homogeneous linear forms. Their span has dimension
at most one, since two independent linear forms together with $1$ and $D_w C$ would
give four independent functions on $V$. As $C_3\ne0$, the span is generated by a
nonzero linear form $u$. For $h\in\ker u$ every second derivative of $D_hC_3$ is
zero. This homogeneous quadratic polynomial therefore vanishes, so $C_3$ is a
nonzero multiple of $u^3$. The linear part of $C$ is independent of $u$, since
otherwise $C$ would be reducible. Rescaling $u$ and taking $v$ to be the negative
of the linear part gives $C=u^3-v$.

Conversely, the symbol $z(u^3-v)$ is covered by \cite[Theorem~7.8]{I}, with the
linear forms $L=z$ and $\Lambda=-v$ in the notation of that theorem. This gives
the $N$SC on the entire zero set, including the mixed conditions.
\end{proof}

\begin{theorem}[Linear cofactors]\label{c:thm:general}
Let $C$ be an irreducible nonlinear odd polynomial on $\C^s$, let $\ell$ be a
nonzero linear form and set $P=\ell C$. If $P$ satisfies the \textup{3SC} on
$V(C)$, then $C$ has exactly two essential variables and $P$ satisfies the
$N$\textup{SC} on $V(P)$ for every $N\ge3$. If $\ell$ is independent of the two
linear forms defining $C$, then in suitable linear coordinates $P=z(u^3-v)$.
\end{theorem}
\begin{proof}
The factor $C$ is simple and $C(0)=0$. If $C$ were homogeneous,
\cite[Theorem~3.1]{II} would give $\deg C=2$, contrary to oddness. Thus
\cite[Corollary~5.2(2)]{II} applies and yields $\ord_0C\in\{1,2\}$. Since $C$ is
odd, $\ord_0C=1$. Theorem~\ref{d:thm:essential} now gives exactly two essential
variables for $C$.

Write $C=C_0(x_1,x_2)$ in linear coordinates. If $\ell$ belongs to the span of
$x_1,x_2$, project onto these two coordinates. Otherwise take $z=\ell$ as a third
coordinate and project onto $x_1,x_2,z$. In either case the projection is
surjective, and the 3SC on $V(C)$ descends to the corresponding component
by the linear map identity of Section~\ref{p:subsec:notation}. In the first case
apply Theorem~\ref{c:thm:main} and in the second Proposition~\ref{c:prop:independent}.
The same identity pulls the $N$SC on the entire zero set back to $V(P)$.
\end{proof}

\section{Unions of components and double resonances}\label{e:sec:statements}

\subsection{Notation}
A set $\cW\subset V(P)$ \emph{carries the $N$\textup{SC}} if $S_N[P]$ vanishes on $\cW^N$.
This includes tuples whose entries lie on different components. By the sign rule
(Lemma~\ref{p:lem:F}(ii)), $\cW$ carries the $N$SC if and only if $\cW\cup(-\cW)$ does.
We first study how the conditions propagate in any dimension. We then count resonances on
unions of plane curves, distinguishing the whole dispersion variety from a union of selected
components. Recall that an irreducible plane curve is a cylinder if and only if it is a line.

\subsection{Propagation along simple resonances}
\begin{definition}\label{e:def:resonant}
Let $P$ be an even polynomial on $\C^s$ and $\cW\subset V(P)$ a closed subset. A \emph{resonant set}
of $\cW$ is an irreducible closed subset $E\subset\cW\times\cW$ such that $P(q-p)=0$ for all
$(q,p)\in E$. Its \emph{difference set} $V_E$ is the closure of $\{q-p:(q,p)\in E\}$, an irreducible
closed subset of $V(P)$. The resonant set $E$ is \emph{simple} if $P(q+p)$ does not vanish
identically on $E$, and \emph{double} otherwise. It is \emph{in general position} with respect to an
irreducible closed set $Y\subset\C^s$ if for general $(q,p)\in E$ neither $x\mapsto P(q-x)$ nor
$x\mapsto P(p+x)$ vanishes identically on $Y$.
\end{definition}
At a general point of a simple resonant set the phase factor $-P(q-p)/P(q+p)$ vanishes,
and $q-p$ is the fused momentum \cite[Section~9.8]{II}. On a double resonant set the numerator
and denominator vanish together. If $Y$ is an irreducible hypersurface that is not a cylinder
and the two projections of $E$ are nonconstant, then $E$ is in general position with respect
to $Y$ (Lemma~\ref{e:lem:position}).

\begin{theorem}[Propagation]\label{e:thm:prop}
Let $P$ be an even polynomial on $\C^s$, and let $\cW\subset V(P)$ be a closed subset which carries
the $M$\textup{SC} for every $M\ge3$. Let $E$ be a simple resonant set of $\cW$ which is in general
position with respect to every irreducible component of $\cW$ and with respect to $V_E$. Then
$\cW\cup V_E$ carries the $M$\textup{SC} for every $M\ge3$.
\end{theorem}
The proof extends the fusion argument of \cite[Theorem~7.8]{I} for $L(D_x^3+\Lambda)$.
Proposition~\ref{a:prop:mixed} treats one fused momentum under the assumptions of
Section~\ref{a:sec:statements}. Here we allow arbitrarily many momenta on $V_E$.
There is no restriction on $P(0)$, the multiplicities of the factors of $P$, or $\dim V_E$.

\begin{corollary}[Simple or double]\label{e:cor:dichotomy}
Let $P$ be an even polynomial and $\cW\subset V(P)$ a closed set carrying the $M$\textup{SC}
for every $M\ge3$. For every irreducible component $V'$ of $V(P)$, at least one of the
following statements holds.
\begin{enumerate}
\item[\textup{(1)}] $\cW\cup V'$ carries the $M$\textup{SC} for every $M\ge3$. In particular,
$V'$ carries the \textup{3SC}.
\item[\textup{(2)}] Every resonant set $E$ of $\cW$ with $V_E=V'$ in general position with
respect to $V'$ and every component of $\cW$ is double.
\end{enumerate}
\end{corollary}
Section~\ref{e:sec:examples} illustrates both possibilities. In case~(2), both $P(q-p)$
and $P(q+p)$ vanish on each resonant set specified there. Thus every summand of
$S_N[P](q,p,\ldots)$ vanishes on that set and the fusion argument gives no information
about $V'$ \cite[Remark~9.27(i)]{II}. This assertion concerns only the specified sets,
which need not exhaust all pairs with $q-p\in V'$.

\subsection{The whole dispersion variety of a plane symbol}
We first prove a counting theorem under two geometric hypotheses. In
Theorem~\ref{e:thm:plane} we return to the whole dispersion variety and remove these hypotheses.
\begin{theorem}[Counting on the whole dispersion variety]\label{e:thm:whole}
Let $P\in\C[u,v]$ be a squarefree even polynomial with $P(0)=0$ and no linear factor.
Write $W:=V(P)=V_1\cup\dots\cup V_m$ for its decomposition into irreducible components.
Assume the following conditions.
\begin{enumerate}
\item[\textup{(T1)}] $V_i+d\neq V_k$ for all $i,k$ and all $d\in\C^2\setminus\{0\}$.
\item[\textup{(T2)}] $2V_i\neq V_k$ for all $i,k$.
\end{enumerate}
If $W$ carries the \textup{3SC}, then $W$ carries the $N$\textup{SC} for every $N\ge3$.
\end{theorem}
Here the 3SC requires $S_3[P]$ to vanish on every triple of zeros of $P$,
as in \cite[Section~III, (33) and the discussion that follows]{HietarintaI}.
The conclusion covers every distribution of momenta among the components.
The proof uses (T1) only for $d\in W\setminus\{0\}$ (Remark~\ref{e:rem:T1}).
For a line through the origin together with an odd curve, see Section~\ref{c:sec:statements}.

\begin{proposition}[The hypotheses \textup{(T1)}, \textup{(T2)}]\label{e:prop:T}
Let $P\in\C[u,v]$ be a squarefree even polynomial with $P(0)=0$ and no linear factor.
Suppose that $W=V(P)$ carries the \textup{3SC}.
\begin{enumerate}
\item[\textup{(a)}] If $V_i$ is a component of $W$ through the origin, then $2V_i$ is not a
component of $W$.
\item[\textup{(b)}] If $P$ is irreducible, then \textup{(T1)} and \textup{(T2)} hold.
\item[\textup{(c)}] If $P=\lambda\,C(x)\,C(-x)$ with $C$ irreducible and $V(C)\neq-V(C)$, then
\textup{(T1)} and \textup{(T2)} hold.
\end{enumerate}
\end{proposition}
Thus Theorem~\ref{e:thm:whole} recovers the plane cases of Theorems~\ref{b:thm:main}
and~\ref{d:thm:reflection}. The proposition gives direct proofs of the required geometric
properties in these cases. The distinction between one component and the whole variety is
essential. For example, the polynomials $P_{10}$ and $P_{12}$ of \cite[Theorem~6.1]{II}
satisfy all $N$SC on the cubic graph $V(u^3-v)$, yet both are divisible by $u^3-4v$,
the equation of its double.

\begin{corollary}\label{e:cor:equiv}
Let $P\in\C[u,v]$ be a nonconstant even polynomial without linear factors and
put $W=V(P)$.
Let $Y_0,\dots,Y_n$ be components of $W$ such that $W=\bigcup_{k=0}^n(Y_k\cup(-Y_k))$.
Put $\cW_k:=\bigcup_{j=0}^k(Y_j\cup(-Y_j))$. Suppose that for each $k=1,\ldots,n$ there
is a simple resonant set $E_k$ of $\cW_{k-1}$ with $V_{E_k}=Y_k$ and two nonconstant projections.
Then the following conditions are equivalent.
\begin{enumerate}
\item[\textup{(i)}] $Y_0$ carries the $N$\textup{SC} for every $N\ge3$.
\item[\textup{(ii)}] $W$ carries the \textup{3SC}.
\item[\textup{(iii)}] $W$ carries the $N$\textup{SC} for every $N\ge3$.
\end{enumerate}
In particular, if $P(0)=0$ and $Y_0$ is simple, Conjecture~\textup{\ref{conj:main}} for $Y_0$ is
equivalent to the statement that the \textup{3SC} on $Y_0$ implies the \textup{3SC} on $W$.
\end{corollary}
\begin{proof}
Suppose (i) holds. The sign rule gives all $N$SC on $\cW_0$.
By Lemma~\ref{e:lem:position}, $E_k$ is in general position with respect to every component of
$W$, since none of these curves is a line. Theorem~\ref{e:thm:prop} and the sign rule therefore
extend all $N$SC from $\cW_{k-1}$ to $\cW_k$. This proves (iii), which implies (i) and (ii).
Theorem~\ref{e:thm:plane}, proved independently in Section~\ref{e:sec:full},
gives (iii) from (ii).
\end{proof}

\subsection{Relation to earlier results}
The proof of \cite[Theorem~7.8]{I} uses a single fusion to reach a
hyperplane. Theorem~\ref{e:thm:prop} allows successive fusions on more general
sets. The count in Theorem~\ref{e:thm:whole} extends the plane cases of
Theorems~\ref{a:thm:A}, \ref{b:thm:main} and~\ref{d:thm:reflection}
to any number of components. Lemma~\ref{p:lem:exceptional}
controls the orders at infinity, and local divisibility (Lemma~\ref{p:lem:local}) preserves
multiplicities at finite points. For the examples of Section~\ref{e:sec:examples},
the $N$SC under discussion were already established in \cite{I,II}. The remaining difficulty
for a general cofactor is to deduce the mixed conditions from the 3SC on a single component
when a simple resonance reaches a second, curved component. We discuss this issue in
Section~\ref{f:sec:simple}.

\subsection{Proofs of Theorem~\ref{e:thm:prop} and Corollary~\ref{e:cor:dichotomy}}\label{e:sec:prop}
\begin{lemma}\label{e:lem:position}
Let $P$ be an even polynomial on $\C^s$, $E$ a resonant set of a closed set $\cW\subset V(P)$ on
which neither $q$ nor $p$ is constant, and $Y\subset\C^s$ an irreducible hypersurface which is not a
cylinder. Then $E$ is in general position with respect to $Y$.
\end{lemma}
\begin{proof}
The set of $(q,p)\in E$ such that $q-Y\subset V(P)$ is closed. For each such pair, $q-Y$
is an irreducible component of $V(P)$. If the condition held throughout $E$, the infinitely
many values of $q$ would give two distinct values $q,q'$ with $q-Y=q'-Y$. This would make
$Y$ invariant under a nonzero translation, contrary to the hypothesis
(Lemma~\ref{a:lem:translations}(i)). The same argument applies to $p+Y\subset V(P)$.
The complements of the two proper closed subsets intersect in a dense open subset of $E$.
\end{proof}

\begin{proof}[Proof of Theorem~\textup{\ref{e:thm:prop}}]
Write $V'=V_E$. If $V'\subset\cW$, there is nothing to prove. Otherwise, for each $m\ge0$
let $\cA_m$ assert that $S_M[P]$ vanishes for every $M\ge3$ on every tuple in
$(\cW\cup V')^M$ with at most $m$ entries in $V'\setminus\cW$. The hypothesis gives
$\cA_0$. Suppose that $m\ge1$ and $\cA_{m-1}$ holds.

Let $E^\circ$ consist of those $(q,p)\in E$ for which $P(q+p)\neq0$ and neither $P(q-\cdot)$
nor $P(p+\cdot)$ vanishes identically on $V'$ or on any component of $\cW$.
Simplicity and general position make $E^\circ$ dense and open in $E$. In particular, its
differences are dense in $V'$.

Fix $M\ge3$. Choose each $Z_k$, $3\le k\le M+1$, from the components of $\cW$ and the
set $V'$, using $V'$ at most $m-1$ times. For $(q,p)\in E^\circ$ put $r=q-p$ and take
$x_k\in Z_k$. At most $m-1$ of $q,p,x_3,\ldots,x_{M+1}$ lie in $V'\setminus\cW$. Thus
$\cA_{m-1}$ gives both $S_{M+1}[P](q,p,x_3,\ldots,x_{M+1})=0$ and
$S_3[P](q,p,x_k)=0$ for every $k$. Since $P(q-p)=0$, Lemma~\ref{p:lem:fusion}(i)
gives $2P(q+p)\beta(x_k)=0$, hence $\beta(x_k)=0$. Part (ii) of the same lemma yields
\[
 P(q+p)\Bigl(\prod_{k=3}^{M+1}P(q-x_k)P(p+x_k)\Bigr)
 S_M[P](r,x_3,\dots,x_{M+1})=0.
\]
For fixed $(q,p)\in E^\circ$ the multiplier of $S_M[P]$ is nonzero on a dense open
subset of the irreducible product $\prod_{k=3}^{M+1} Z_k$. Hence $S_M[P](r,\cdot)$
vanishes on the entire product. Density in $r$ gives the same conclusion for every
$r\in V'$. By symmetry, any one of the entries in $V'\setminus\cW$ can occupy this
first position. This proves $\cA_m$ and completes the induction.
\end{proof}

\begin{proof}[Proof of Corollary~\textup{\ref{e:cor:dichotomy}}]
If (2) fails, there is a simple resonant set $E$ of $\cW$ with $V_E=V'$ which is in general position
with respect to $V'$ and to the components of $\cW$, and Theorem~\ref{e:thm:prop} gives (1).
\end{proof}

\begin{remark}\label{e:rem:closure}
To iterate Theorem~\ref{e:thm:prop}, at each step one must check general position with
respect to every component of the current set and the new difference set. To adjoin a whole
component $V'$ by a single fusion, the differences must be dense in $V'$. For example,
in the plane setting of Section~\ref{c:sec:statements} with $\lambda\ge2$ and $A_3$,
a non-diagonal component of the correspondence $\ell(q)=\ell(p)$ on $V(C)^2$ gives
a simple resonant set with difference set $\ker\ell$ (see the proof of
Proposition~\ref{c:prop:B3}). Its projections are nonconstant. General position with
respect to $V(C)$ follows from Lemma~\ref{e:lem:position}. For $x\in\ker\ell$ one has
$\ell(q-x)=\ell(q)$ and $\ell(p+x)=\ell(p)$, both nonzero for a general pair, and
no translate of $\ker\ell$ is contained in $V(C)$. Thus general position holds also
with respect to the line.
\end{remark}

\subsection{Zero-sum triples of a union of plane curves}\label{e:sec:triples}
Throughout Sections~\ref{e:sec:triples}--\ref{e:sec:count} we assume
\begin{equation}\label{e:eq:setting}
\begin{gathered}
P\in\C[u,v]\text{ is even and squarefree, }P(0)=0,\ P\text{ has no linear factor},\\
W=V(P)=V_1\cup\dots\cup V_m,\qquad
\textup{(T1)}\text{ and }\textup{(T2)}\text{ hold},\qquad W\text{ carries the 3SC}.
\end{gathered}
\end{equation}
The $V_i$ are the irreducible components of $W$, and $W=-W$. The smooth locus $W_\sm$
consists of the points lying on a single component and smooth on that component.
Its complement in $W$ is finite. For $x\in W_\sm$ the covector $DP(x)$ is nonzero,
and $T_x:=\ker DP(x)$ is the tangent direction, regarded as a line through the origin.
Since $DP$ is odd, $T_{-x}=T_x$. As before, $Q$ denotes the quadratic part of $P$.

\begin{lemma}\label{e:lem:basic}
Under \eqref{e:eq:setting} the following assertions hold.
\begin{enumerate}
\item[\textup{(i)}] Any irreducible curve contained in $W$ is a component of $W$. In particular,
$V_i+d\not\subset W$ for $d\in W\setminus\{0\}$ and $2V_i\not\subset W$.
Thus $P(2x)\neq0$ for general $x\in V_i$.
\item[\textup{(ii)}] Neither $P(x+y)$ nor $P(x-y)$ vanishes identically on $V_i\times V_k$.
\item[\textup{(iii)}] $Q\neq0$, and $Q|_{T_x}\neq0$ for general $x\in V_i$.
\item[\textup{(iv)}] The restriction of $D^2P(x)$ to $T_x$ is nonzero for general $x\in V_i$.
\end{enumerate}
\end{lemma}
\begin{proof}
Part (i) follows from the dimension of $W$ and (T1), (T2). For (ii), fix $0\neq y\in V_k$
and apply (i) to $d=y$ and $d=-y$.

For (iii), $V_1$ is a nonlinear curve of multiplicity one in $P$. It carries the 3SC
and $2V_1\not\subset W$. Thus \cite[Theorem~4.1(a)]{II} gives $\ord_0P=2$. The nonzero
quadratic form $Q$ vanishes on at most two lines through the origin. The tangent direction
of $V_i$ varies. Indeed, if $T_x=\C e$ for general $x\in V_i$, the irreducible equation $C_i$
of $V_i$ divides $D_eC_i$. By degree, $D_eC_i=0$, which would make $V_i$ a line.
This proves (iii).

For (iv), take a regular local parametrization $\gamma(t)$ in $V_i\cap W_\sm$.
Differentiating $P(\gamma(t))=0$ twice gives
\[
 D^2P(\gamma)[\gamma',\gamma']+DP(\gamma)[\gamma'']=0.
\]
If the first term vanished identically, then $\gamma''$ would be proportional to
$\gamma'$ throughout the arc. The tangent direction would be constant, contrary to (iii)
and its proof.
\end{proof}

\begin{definition}\label{e:def:Z}
Let $\cZ:=\{x=(x_1,x_2,x_3)\in W^3:\ x_1+x_2+x_3=0\}$. An irreducible component of $\cZ$ is
\emph{principal} if none of the three coordinates $x_1,x_2,x_3$ is constant on it. For $x\in\cZ$ and
$\{i,j,k\}=\{1,2,3\}$ put $\delta_k(x):=P(x_i-x_j)$, and for $q\in\C^2$
\[
\beta_x(q):=\prod_{m=1}^3P(q+x_m)+\prod_{m=1}^3P(q-x_m).
\]
\end{definition}

\begin{lemma}\label{e:lem:Z}
Under \eqref{e:eq:setting} the following assertions hold.
\begin{enumerate}
\item[\textup{(i)}] $\cZ$ has pure dimension one.
\item[\textup{(ii)}] Up to permutation, every nonprincipal component is of the form $\{(a,-a,0):a\in V_i\}$.
\item[\textup{(iii)}] On a principal component each coordinate maps dominantly to a component
of $W$. At a general point all three coordinates lie in $W_\sm$ and avoid any prescribed finite
set. Coordinate permutations and simultaneous negation permute the principal components.
\end{enumerate}
\end{lemma}
\begin{proof}
For (i), decompose $\cZ$ into the sets of triples $(a,b,-a-b)$ with
$(a,b)\in V_i\times V_j$ and $P(a+b)=0$. By Lemma~\ref{e:lem:basic}(ii), each nonempty
such set is a hypersurface in an irreducible surface, hence of pure dimension one.

For (ii), suppose $x_3=d\in W$ is constant on a component. Its points have the form
$(a,-a-d,d)$, with $a$ ranging over a dense subset of some $V_i$. It follows that
$V_i+d\subset-W=W$, so $d=0$ by Lemma~\ref{e:lem:basic}(i). The component is closed and
therefore contains all $(a,-a,0)$ with $a\in V_i$. For (iii), each nonconstant coordinate
has dense image in one component and finite fibers. The symmetries preserve nonconstancy.
\end{proof}

By Lemma~\ref{p:lem:beta}, $\delta_k(x)\beta_x(q)=0$ for all $x\in\cZ$, $q\in W$
and $k=1,2,3$. In particular, on every principal component $\cZ'$ we have
\begin{equation}\label{e:eq:betazero}
 \text{if some }\delta_k|_{\cZ'}\not\equiv0,\quad
 \beta_x(q)=0\quad\text{for all }x\in\cZ',\ q\in W .
\end{equation}
Indeed, the vanishing holds on a dense open subset of $\cZ'$ and extends by closedness.
For general $x\in\cZ'$ we have $-x_i\in W_\sm$, so every $v\in T_{x_i}$ is the velocity of
an analytic arc on $W$ through $-x_i$.

\begin{lemma}\label{e:lem:parallel}
Let $\cZ'$ be a principal component of $\cZ$. If $T_{x_i}=T_{x_j}$ for some $i\ne j$
at a general point of $\cZ'$, then $T_{x_1}=T_{x_2}=T_{x_3}$ there. In this case we
call $\cZ'$ \emph{flat}.
\end{lemma}
\begin{proof}
At a general point $x$ of $\cZ'$ the tangent line of $\cZ'$ is spanned by a vector
$(\xi_1,\xi_2,\xi_3)$ with $\xi_m\in T_{x_m}$ and $\xi_1+\xi_2+\xi_3=0$. Let $k$ be the third index.
Since $x_k$ is not constant on $\cZ'$, $\xi_k\neq0$ at a general point. If $T_{x_i}=T_{x_j}=:T$, then
$\xi_k=-\xi_i-\xi_j\in T$, so $T_{x_k}=T$.
\end{proof}

\begin{lemma}\label{e:lem:types}
In the setting \eqref{e:eq:setting}, let $\cZ'$ be a principal component of $\cZ$.
\begin{enumerate}
\item[\textup{(a)}] If some $\delta_k$ vanishes identically on $\cZ'$ and another does not,
then $\cZ'$ is flat.
\item[\textup{(b)}] If $\cZ'$ is flat, at least two of the $\delta_k$ vanish identically
on $\cZ'$.
\item[\textup{(c)}] A flat component cannot have exactly two identically vanishing $\delta_k$.
\end{enumerate}
\end{lemma}
\begin{proof}
We adapt the proofs of Lemmas~\ref{b:lem:types}, \ref{b:lem:flat2} and~\ref{b:lem:flat3}
to a union of curves. At a general point $x$ of $\cZ'$, Lemmas~\ref{e:lem:Z}(iii)
and~\ref{e:lem:basic} give, for $m=1,2,3$,
\[
 x_m\in W_\sm,\qquad P(2x_m)\neq0,\qquad Q|_{T_{x_m}}\neq0,\qquad
 D^2P(x_m)|_{T_{x_m}}\neq0.
\]

(a) Suppose $\delta_k=P(x_i-x_j)$ vanishes identically and some other $\delta_\ell$
does not. By \eqref{e:eq:betazero}, $\beta_x$ vanishes on $W$. Expanding along an arc
through $-x_i$ with nonzero velocity $v\in T_{x_i}$ gives
$P(2x_i)DP(x_j)[v]DP(x_k)[v]=0$ by Lemma~\ref{p:lem:expansion}.
Thus $T_{x_i}$ coincides with $T_{x_j}$ or $T_{x_k}$. By irreducibility one of the
equalities holds generically, so Lemma~\ref{e:lem:parallel} gives flatness.

(b) Suppose $\cZ'$ is flat and both $P(x_i-x_k)$ and $P(x_j-x_k)$ are generically
nonzero. Apply \eqref{e:eq:betazero} and Lemma~\ref{p:lem:expansion} at $-x_k$ to obtain
\[
 P(x_i-x_k)P(x_j-x_k)Q(v)+P(2x_k)DP(x_i)[v]DP(x_j)[v]=0,\qquad v\in T_{x_k}.
\]
Flatness makes the second term vanish, contradicting $Q|_{T_{x_k}}\neq0$.

(c) After relabeling, suppose $P(x_1-x_2)$ and $P(x_1-x_3)$ vanish identically,
while $P(x_2-x_3)$ is generically nonzero. By \eqref{e:eq:betazero}, $\beta_x$ vanishes
on $W$. Let $v$ span the common tangent line $T$. Applying Lemma~\ref{p:lem:higher}(a)
at $-x_2$ gives
\[
 P(x_3-x_2)Q(v)DP(x_1-x_2)[v]=0.
\]
Thus $DP(x_1-x_2)[v]=0$. Expansion at $-x_3$ likewise gives $DP(x_1-x_3)[v]=0$.

Take an arc $q(t)=-x_1+tv+t^2w+O(t^3)$ on $W$. By Lemma~\ref{p:lem:higher}(b),
$P(2x_1)\kappa_2\kappa_3=0$. Expanding $P(-q(t))=0$ gives
$DP(x_1)[w]=\tfrac12D^2P(x_1)[v,v]$. Choose $n\notin T$ and write
\[
 h_m:=\frac{D^2P(x_m)[v,v]}{DP(x_m)[n]},\qquad m=1,2,3.
\]
The three differentials are proportional. Hence
$\kappa_m=\tfrac12DP(x_m)[n](h_1+h_m)$ for $m=2,3$, and either $h_2=-h_1$ or $h_3=-h_1$.

Near $x$ in $\cZ'$ the three maps $y\mapsto DP(y_m)/DP(y_m)[n]$ coincide.
Take a nonzero tangent vector $(c_1v,c_2v,c_3v)$ to $\cZ'$ at $x$. The coefficients
sum to zero, and each $c_m\ne0$ at a general point because the coordinate projections
are nonconstant. Differentiating the maps in this direction and evaluating on $v$ gives
$c_1h_1=c_2h_2=c_3h_3$. If $h_2=-h_1$, this implies $c_3h_1=0$. If $h_3=-h_1$,
it implies $c_2h_1=0$. Both contradict $h_1\neq0$.
\end{proof}

\begin{lemma}[Iteration of a shear]\label{e:lem:lattice}
Under \eqref{e:eq:setting} there is no principal component of $\cZ$ on which all
three $\delta_k$ vanish identically.
\end{lemma}
\begin{proof}
Suppose $\cZ'$ is such a component. The linear automorphism of the space of zero-sum triples
\[
 (a,b,-a-b)\longmapsto(a+b,b,-a-2b)
\]
maps $\cZ'$ into $\cZ$, since $P(a+2b)=0$ on $\cZ'$. Its image is a closed irreducible
curve, hence a component by Lemma~\ref{e:lem:Z}(i). The first two coordinates vary.
If the third were constant, it would be zero by Lemma~\ref{e:lem:Z}(ii). Then $a=-2b$
on $\cZ'$, so $2V_i\subset W$ for the component $V_i$ dominated by $b$, contrary to (T2).

The image is therefore principal. The difference of its first two coordinates is $a\in W$.
Lemma~\ref{e:lem:types}(a)--(c) shows that if any $\delta_k$ vanishes identically
on a principal component, all three do. Hence the same construction applies to the image.
Induction gives $a+nb\in W$ for all $n\ge0$. Fixing a triple with $b\neq0$, we conclude
that $P(a+tb)$ vanishes identically in $t$. This would put a line in $W$.
\end{proof}

\begin{proposition}\label{e:prop:R}
In the setting \eqref{e:eq:setting}, let $\cZ'$ be a principal component of $\cZ$. Then none of the
functions $\delta_1,\delta_2,\delta_3$ vanishes identically on $\cZ'$, $\cZ'$ is not flat, and
$\beta_x$ vanishes on $W$ for every $x\in\cZ'$.
\end{proposition}
\begin{proof}
By Lemma~\ref{e:lem:types}(a)--(c), either all three $\delta_k$ vanish identically
or none does. Lemma~\ref{e:lem:lattice} excludes the first case.
Lemma~\ref{e:lem:types}(b) now excludes flatness, and \eqref{e:eq:betazero} applies.
\end{proof}

\begin{corollary}[Resonant points]\label{e:cor:res}
In the setting \eqref{e:eq:setting}, let $V_i$, $V_c$ be components of $W$ and $\Phi\subset V_i$ a finite
set. For general $p\in V_c$, every point $q\in V_i\setminus\{0,p\}$ with $P(q-p)=0$ lies in
$W_\sm\setminus\Phi$ and satisfies $P(q+p)\neq0$.
\end{corollary}
\begin{proof}
The curve $\{(q,p)\in V_i\times V_c:P(q-p)=0\}$ (Lemma~\ref{e:lem:basic}(ii)) has finitely many
irreducible components. Those on which $p$ is constant concern finitely many points $p$. Let $E'$ be
a component on which $p$ is not constant. The triples $(q,-p,p-q)$, $(q,p)\in E'$, form an irreducible
curve in $\cZ$, hence a component of $\cZ$. If it is not principal, then by Lemma~\ref{e:lem:Z}(ii)
$q=0$ on $E'$ or $q=p$ on $E'$. If it is principal, $q$ is not constant on $E'$, and
$\delta_3=P(q+p)$ does not vanish identically on it by Proposition~\ref{e:prop:R}. Thus the points of
$E'$ with $P(q+p)=0$ or $q\notin W_\sm\setminus\Phi$ are finite in number, and we exclude the
corresponding points $p$.
\end{proof}

\subsection{Orders at infinity}\label{e:sec:orders}
The following bounds use only that $P$ is nonzero and the curves $V_i,V_c\subset V(P)$
under consideration are irreducible nonlinear plane curves. In particular, they remain
valid if some other component is a line or occurs with multiplicity.

Let $X_i$ be the smooth projective model of $V_i$ and $X_{i,\infty}$ its set of places at
infinity. For a nonzero regular function $f$ on $V_i$ write $Z(f)$ for the number of zeros on
$X_i\setminus X_{i,\infty}$ counted with multiplicity, so $Z(f)=-\sum_{\nu\in X_{i,\infty}}\ord_\nu f$.
Put
\[
m_\nu:=\min_{\alpha}\ord_\nu\bigl(\partial^\alpha P|_{V_i}\bigr),\qquad
D_i:=-\sum_{\nu\in X_{i,\infty}}m_\nu.
\]
Here the minimum runs over all multi-indices, and $m_\nu\le0$ because some derivative
of order $\deg P$ is a nonzero constant.

\begin{lemma}\phantomsection\label{e:lem:orders}
\begin{enumerate}
\item[\textup{(i)}] For every $w\in\C^2$ and $\nu\in X_{i,\infty}$, $\ord_\nu P(\cdot+w)|_{V_i}\ge m_\nu$.
If $F\neq0$ is a linear combination of products of $N$ functions $P(\cdot+w)|_{V_i}$, $w\in\C^2$,
then $Z(F)\le N\,D_i$.
\item[\textup{(ii)}] For general $p$ on a nonlinear component $V_c$ of $W$, the restriction
$P(\cdot-p)|_{V_i}$ is nonzero and $Z\bigl(P(\cdot-p)|_{V_i}\bigr)=D_i$.
\end{enumerate}
\end{lemma}
\begin{proof}
Let $t$ be a local parameter at $\nu$. Write $q_\nu=t^{-k}(a_\nu+O(t))\in\cK^2$
for the expansions of the two coordinate functions, with $k\ge1$ and $a_\nu\neq0$.
Taylor's formula
\[
 P(q_\nu+w)=\sum_\alpha \frac{1}{\alpha!}\partial^\alpha P(q_\nu) w^\alpha
\]
gives the bound $m_\nu$ for each translate and therefore $Nm_\nu$ for $F$.
Summing the order bounds proves (i).

The coefficient $L_\nu(w)$ of $t^{m_\nu}$ is a nonzero polynomial, and equality in
the order bound for $P(q_\nu+w)$ holds precisely when $L_\nu(w)\neq0$. By
Lemma~\ref{p:lem:exceptional}, the zero set of $L_\nu$ is a finite union of lines.
Thus $L_\nu(-p)\ne0$ simultaneously at all places at infinity for general $p\in V_c$.
This proves (ii). The same argument gives $D_i$ zeros for a general translate by
$w\in\C^2$.
\end{proof}

\subsection{Proof of Theorem~\ref{e:thm:whole}}\label{e:sec:count}
We keep the setting \eqref{e:eq:setting}. For a component $V_i$ let $e_i\ge0$ be the multiplicity of
the origin on $V_i$, let $\xi_1,\dots,\xi_n\in X_i$ be the points over the origin, and $\mu_l\ge1$ the
multiplicity of the branch of $V_i$ at $\xi_l$ (the minimum of the orders at $\xi_l$ of the two
coordinate functions). Then $\sum_l\mu_l=e_i$.

\begin{lemma}[The zeros of $P(\cdot-p)$ on $V_i$]\label{e:lem:zeros}
Let $V_i$, $V_c$ be components of $W$, and $g_p:=P(\cdot-p)|_{V_i}$.
\begin{enumerate}
\item[\textup{(a)}] For every $p\in W$ and every $l$, $\ord_{\xi_l}g_p\ge\mu_l$.
\item[\textup{(b)}] For general $p\in V_c$ one has $\ord_{\xi_l}g_p=\mu_l$ for every $l$.
If $V_c=V_i$, the zero at $q=p$ has order exactly two. The remaining zeros have total
multiplicity
\[
 D_i-e_i-2\,[V_c=V_i].
\]
They lie at points $q\in V_i\cap W_\sm$, $q\notin\{0,p\}$, with $P(q+p)\neq0$.
Here $[V_c=V_i]$ equals $1$ for $V_c=V_i$ and $0$ otherwise.
\item[\textup{(c)}] $D_i\ge e_i+2$.
\end{enumerate}
\end{lemma}
\begin{proof}
For (a), $P(q-p)=P(p-q)$ has zero constant term as a polynomial in $q$. For (b), take
$p\in V_c\cap W_\sm$. The linear term $-DP(p)[q]$ gives order $\mu_l$ unless $DP(p)$
annihilates the tangent direction of the branch at $\xi_l$. This excludes only finitely
many $p$ because the tangent direction on $V_c$ varies. If $V_c=V_i$, choose a local
coordinate $z$ at $p$ with $q-p=z\tau+O(z^2)$, $\tau\ne0$. Then
$P(q-p)=Q(\tau)z^2+O(z^3)$ with $Q(\tau)\neq0$ for general $p$ by
Lemma~\ref{e:lem:basic}(iii). If $V_c\ne V_i$, a general $p\in V_c$ does not belong to $V_i$.
Lemma~\ref{e:lem:orders}(ii) gives the total $D_i$, and Corollary~\ref{e:cor:res}
describes the remaining zeros. Taking $V_c=V_i$ gives (c).
\end{proof}

\begin{lemma}[Two momenta]\label{e:lem:two}
Let $V_i,V_c,V_{c'}$ be components of $W$. On a dense open subset of $V_c\times V_{c'}$
the pair $(p,p')$ has the following properties.
\begin{enumerate}
\item[\textup{(i)}] There is no $q\in V_i\setminus\{0\}$ with $P(q-p)=0$ and $P(q-p')P(q+p')=0$.
\item[\textup{(ii)}] $P(q-p-p')\neq0$ for every $q\in V_i\setminus\{p\}$ with $P(q-p)=0$.
\end{enumerate}
\end{lemma}
\begin{proof}
The locus of $(q,p)\in V_i\times V_c$ with $P(q-p)=0$ has dimension at most one by
Lemma~\ref{e:lem:basic}(ii). For any $d\in W\setminus\{0\}$, only finitely many
$p'\in V_{c'}$ satisfy $P(d-p')P(d+p')=0$. Otherwise $d+V_{c'}$ or $d-V_{c'}$ would
be contained in $W$, contrary to Lemma~\ref{e:lem:basic}(i). Take $d=q$ for (i)
and $d=q-p$ for (ii). In either case the exceptional triples $(q,p,p')$ form a
constructible set of dimension at most one, whose projection cannot be dense in
the surface $V_c\times V_{c'}$.
\end{proof}

\begin{lemma}[Coincidences]\label{e:lem:coincidence}
Let $N\ge4$, suppose that $W$ carries the $(N-2)$\textup{SC}, and let $p_2,\dots,p_N\in W$. If
$\eps\in\{\pm1\}$ and $\eps p_j\in V_i\cap W_\sm$, then $S_N[P](\cdot,p_2,\dots,p_N)|_{V_i}$ vanishes
to order at least two at $\eps p_j$.
\end{lemma}
\begin{proof}
By symmetry and the sign rule we may take $\eps=1$, $j=2$.
The function $G(q,p):=S_N[P](q,p,p_3,\dots,p_N)$ on $V_i\times V_i$ is symmetric and
vanishes on the diagonal by Lemma~\ref{p:lem:fusion}(iii). In a local coordinate at
$p_2$, write $G(q(z_1),q(z_2))=(z_1-z_2)h(z_1,z_2)$. The function $h$ is antisymmetric
and thus vanishes on the diagonal as well.
\end{proof}

\begin{proof}[Proof of Theorem~\textup{\ref{e:thm:whole}}]
The case $N=3$ is the hypothesis. Let $N\ge4$ and assume that $W$ carries the $M$SC
for $2\le M<N$, using $S_2[P]\equiv0$. Fix components $V_i,V_{c_2},\ldots,V_{c_N}$ of $W$.
Choose $(p_2,\ldots,p_N)$ in a dense open subset $\cO$ of $\prod_{j=2}^N V_{c_j}$ on which
the following conditions hold.
\begin{enumerate}
\item[(1)] For each $j$, $p_j\in W_\sm\setminus\{0\}$ and $P(2p_j)\ne0$. Both signed
points $\eps p_j$ satisfy Lemma~\ref{e:lem:zeros}(b) for $(V_i,\eps V_{c_j})$.
\item[(2)] For $j\neq k$, $P(p_j\pm p_k)\neq0$ and all four pairs $(\eps p_j,\eps' p_k)$
satisfy Lemma~\ref{e:lem:two}.
\end{enumerate}
Such an open subset exists by Lemmas~\ref{e:lem:basic}, \ref{e:lem:zeros} and~\ref{e:lem:two}.
Write
$F:=S_N[P](\cdot,p_2,\dots,p_N)|_{V_i}$, and suppose $F\neq0$. For $2\le j\le N$ and $\eps=\pm1$ let
$g_{j,\eps}:=P(\cdot-\eps p_j)|_{V_i}$, and let $Z_{j,\eps}\subset V_i\cap W_\sm$ be the set of its zeros
other than $0$ and $\eps p_j$.

\emph{Step 1. Local divisibility.} Fix $x\in Z_{j,\eps}$ and put $p'=\eps p_j$.
The sign rule allows us to replace $p_j$ by $p'$ without affecting the order of $F$. We apply
Lemma~\ref{p:lem:local} at $x$ on $V_i$. Hypothesis (a) is the 3SC on $W$.
For (b), the induction hypothesis gives the vanishing of
$r\mapsto S_{N-1}[P](r,(p_k)_{k\neq j})$ on $W=V(P)$. Since $P$ is squarefree,
it divides this polynomial. Substituting $r=q-p'$ gives divisibility by $g_{j,\eps}$.
For (c), $P(x+p')\neq0$ by Lemma~\ref{e:lem:zeros}(b), and $P(x-p'-p_k)\neq0$
for $k\neq j$ by (2) and Lemma~\ref{e:lem:two}(ii). Hence $\ord_x F\ge\ord_x g_{j,\eps}$.

\emph{Step 2. Disjointness.} The sets $Z_{j,+}$ and $Z_{j,-}$ are disjoint since
$P(x+p_j)\ne0$ on $Z_{j,+}$. Sets with different indices are disjoint by
Lemma~\ref{e:lem:two}(i). None contains a point $\pm p_k$, by the definition of
$Z_{j,\eps}$ and the nonvanishing of $P(p_k\pm p_j)$ for $k\ne j$ and of $P(2p_j)$.

\emph{Step 3. The origin.} By Lemma~\ref{p:lem:F}(i) every summand of $F$ contains the $N-1$
factors $P(\cdot-\sg_1\sg_jp_j)$, $j\ge2$. Thus $\ord_{\xi_l}F\ge(N-1)\mu_l$ by Lemma~\ref{e:lem:zeros}(a),
and the points over the origin contribute at least $(N-1)e_i$ to $Z(F)$.

\emph{Step 4. Coincidences.} If $\eps p_j\in V_i$, then $F$ vanishes to order at least two at
$\eps p_j$ by Lemma~\ref{e:lem:coincidence}. By (1) and (2) the points $\eps p_j$ are pairwise
distinct and different from the origin.

\emph{The count.} Since the $p_j$ are smooth on $W$, $\eps p_j\in V_i$ precisely
when $\eps V_{c_j}=V_i$. For each sign the contribution $2[\eps V_{c_j}=V_i]$
from coincidences restores exactly the term subtracted in Lemma~\ref{e:lem:zeros}(b).
Steps 1--4 and Lemmas~\ref{p:lem:F}(i) and~\ref{e:lem:orders}(i) therefore give
\[
 N D_i\ge Z(F)\ge (N-1)e_i+2(N-1)(D_i-e_i)=(N-1)(2D_i-e_i).
\]
Thus $(N-2)(D_i-e_i)\le e_i$. Since $D_i\ge e_i+2$ by Lemma~\ref{e:lem:zeros}(c),
we obtain $e_i\ge2(N-2)\ge4$. This contradicts $e_i\le\ord_0P=2$ by the proof of
Lemma~\ref{e:lem:basic}(iii). Hence $F=0$ for every tuple in $\cO$, and density gives
$S_N[P]=0$ on $V_i\times V_{c_2}\times\dots\times V_{c_N}$. The components were
arbitrary, completing the induction.
\end{proof}
For an irreducible $P$ with a double point at the origin the count is that of
Section~\ref{a:sec:proof2}. Here $e_i=2$, giving $(N-1)(2D_i-2)$ zeros against a pole bound of $N D_i$.

\begin{remark}\label{e:rem:T1}
Theorem~\ref{e:thm:whole} still holds if (T1) is imposed only for $d\in W\setminus\{0\}$.
Indeed, this is the restriction used in Lemma~\ref{e:lem:basic}(i). In
Lemma~\ref{e:lem:basic}(ii) the shifts are $\pm y$, in Lemma~\ref{e:lem:Z}(ii) the
constant coordinate $x_3$, and in Lemma~\ref{e:lem:two} the vectors $q$ and $q-p$.
All belong to $W$ whenever they are used.
\end{remark}

\subsection{Proof of Proposition~\ref{e:prop:T}}\label{e:sec:T}
\begin{proof}
(a) Let $V$ be a component through the origin and let $\nu_2(V)$ be the multiplicity
of $2V$ in $P$, taken to be zero if $2V$ is not a component. Since $V$ is a nonlinear
plane curve, it is not a cone. It is simple and carries the 3SC, so
\cite[Corollary~5.2(1)]{II} gives $\ord_0P=2+2\nu_2(V)$.
If $2V_i$ were a component for some $V_i$ through the origin, we would have
$\ord_0P=4$. Applying the formula successively to $2V_i,4V_i,\ldots$ would make
every $2^nV_i$ a component. These curves are pairwise distinct, since
$2^kV_i=V_i$ for $k\ge1$ would give $C_i(2^kx)=cC_i(x)$ for an irreducible equation
$C_i$ and a nonzero constant $c$, forcing $C_i$ to be homogeneous. This contradicts
the finiteness of the set of components.

(b) An irreducible plane curve invariant under a nonzero translation contains a line,
and invariance under doubling would force homogeneity as in (a).

(c) In the reflection case $C(0)=0$ follows from $P(0)=0$. Thus
Lemma~\ref{d:lem:refl-reduction}(i) excludes $\pm2V(C)$ as components and
Lemma~\ref{d:lem:refl-basic}(i) excludes all nonzero translates.
\end{proof}

\subsection{Double resonances}\label{f:sec:statements}
\subsubsection{Setting}
In Sections~\ref{f:sec:statements}--\ref{f:sec:simple} let $P\in\C[u,v]$ be even with
$P(0)=0$, put $W:=V(P)$, and let $\cW=-\cW$ be a nonempty union of irreducible
components of $W$. We assume the following.
\begin{enumerate}
\item[(W1)] Each component of $\cW$ is nonlinear and occurs in $P$ with multiplicity one.
\item[(W2)] For every component $V$ of $\cW$, neither $2V$ nor any translate $V+d$ with
$d\ne0$ is a component of $W$.
\end{enumerate}
For $\cW=W$ these are the polynomial and geometric hypotheses of
Theorem~\ref{e:thm:whole}. Components outside $\cW$ may be lines or occur with multiplicity.

For a component $V_i$ of $\cW$, let $e_i$ be its multiplicity at the origin, taken to be zero
if $0\notin V_i$, and let $D_i$ be the number of zeros of a general translate of $P$
on $V_i$ as in Lemma~\ref{e:lem:orders}. Write $g_p:=P(\cdot-p)|_{V_i}$.
For $p\in V_c$ with $V_c$ a component of $\cW$, we classify the zeros $q$ of $g_p$
\emph{other than $0$ and $p$} according to the following three types of resonance.
\begin{itemize}
\item \emph{internal simple} if $q-p\in\cW$ and $P(q+p)\neq0$,
\item \emph{double} if $P(q+p)=0$,
\item \emph{external simple} if $q-p\notin\cW$ and $P(q+p)\neq0$.
\end{itemize}
Here simplicity refers to the resonance. A zero of any of these types may have order
greater than one. For general $p\in V_c$, let $s_{i,c},d_{i,c},u_{i,c}$ be the respective
counts, with multiplicities as zeros of $g_p$ on the normalization, and put
\[
 \delta_{i,c}:=\sum_{q}\min\{\ord_q g_p,\ord_q g_{-p}\}.
\]
The sum runs over the double resonances in this list, with each branch counted separately.
The proof of Lemma~\ref{f:lem:types}(b) shows that these counts are constant
on a dense open subset of $V_c$. This constancy does not require the 3SC.
With $-c$ denoting the index of $-V_c$ and brackets denoting indicators, define
\[
 \kappa_{i,c}:=2[V_c=V_i]+2[-V_c=V_i]+s_{i,c}+s_{i,-c}+\delta_{i,c}.
\]

\subsubsection{Results}
\begin{theorem}[Count with double resonances]\label{f:thm:double}
Let $P$ and $\cW$ be as above, and suppose that $\cW$ carries the \textup{3SC}. If
\begin{equation}\label{f:eq:ineq}
3\,(e_i+\kappa_{i,c})>4\,D_i
\end{equation}
for all components $V_i$, $V_c$ of $\cW$, then $\cW$ carries the $N$\textup{SC} for every $N\ge3$.
\end{theorem}
The first two terms of $\kappa_{i,c}$ count coincidences, and the next two count
internal simple resonances for both signs. At a double resonance the two translated
factors share a zero, and we can count the smaller order once. External simple
resonances contribute nothing to this lower bound. All three types contribute to $D_i$.

\begin{remark}\label{f:rem:whole}
When $\cW=W$ carries the 3SC, there are no external resonances and, by
Corollary~\ref{e:cor:res}, no nontrivial double resonances for general $p$.
Hence $\kappa_{i,c}=2(D_i-e_i)$, and \eqref{f:eq:ineq} becomes $2D_i>3e_i$.
This follows from $D_i\ge e_i+2$ and $e_i\le2$ as in Theorem~\ref{e:thm:whole}.
Thus the count recovers the earlier theorem.
\end{remark}

For a single component $V_0=-V_0$, that is, for $\cW=V_0$, we write $s_0$, $d_0$, $u_0$, $\delta_0$,
$\kappa_0$ for $s_{0,0}$, $d_{0,0}$, $u_{0,0}$, $\delta_{0,0}$, $\kappa_{0,0}$. The numbers $e_0$ and $D_0$
are those defined above for $V_i=V_0$.

\begin{corollary}[One component with double cofactor resonances]\label{f:cor:one}
Let $\cW=V_0=-V_0$ be a single component satisfying \textup{(W1)} and \textup{(W2)}
and carrying the \textup{3SC}. For general $p\in V_0$, consider only zeros
$q\in V_0\setminus\{0,p\}$ of $g_p$. Assume that all such zeros with $q-p\notin V_0$
are double resonances and that at every double resonance the orders of $g_p$ and
$g_{-p}$ agree. If
\begin{equation}\label{f:eq:one}
4+2s_0>e_0+d_0,
\end{equation}
where $s_0$ and $d_0$ count the internal simple and double resonances, respectively,
with the orders of the indicated zeros of $g_p$, then $V_0$ carries the $N$\textup{SC}
for every $N\ge3$.
\end{corollary}
\begin{proof}
Here $u_0=0$, $\delta_0=d_0$, $\kappa_0=4+2s_0+d_0$ and $D_0=e_0+2+s_0+d_0$
(Lemma~\ref{f:lem:types}(a)). For $V_i=V_c=V_0$ the inequality \eqref{f:eq:ineq} is
$3(e_0+4+2s_0+d_0)>4(e_0+2+s_0+d_0)$, which is \eqref{f:eq:one}.
\end{proof}

\begin{example}\label{f:ex:main}
(a) Let $C=u^2v+u+v$, $V_0=V(C)$ and
$P=C[\alpha u+\beta v(uv+2)]$ with $(\alpha,\beta)\neq(0,0)$ as in
\cite[Proposition~9.25]{II}. In the parametrization $r(s)=(s,-s/(1+s^2))$, put
$q=r(s)$ and $p=r(t)$. By \cite[(9.15)--(9.16)]{II},
\[
 P(q-p)=
 \frac{st(s-t)^2h(s,t)E(s^2,t^2)}{(1+s^2)^3(1+t^2)^3},
 \qquad h(s,t)=s^2-st+t^2+3,
\]
where $E(x,y)=\alpha(1+x)^2(1+y)^2+\beta(xy-1)(x+y+2)$.
The two roots of $h$ give $s_0=2$ for general $t$. Indeed, on $h=0$, writing
$z=s^2+t^2$ gives $s^2t^2=(z+3)^2$ and
$E(s^2,t^2)=(z+2)^2[\alpha(z+5)^2+\beta(z+4)]$, generically nonzero.
Also $h(s,-t)-h(s,t)=2st$.

If $\beta\ne0$, $E(s^2,t^2)$ has degree four in $s$ for general $t$, and
$E(-1,t^2)=-\beta(1+t^2)^2\ne0$. Its roots are away from $s=0,\pm t$ for general $t$
and give double resonances with equal orders, since $E(s^2,t^2)$ is even in $t$.
Thus $(e_0,s_0,d_0,D_0)=(1,2,4,9)$ and \eqref{f:eq:one} reads $8>5$.
If $\beta=0$, the factors $(1+s^2)^2(1+t^2)^2$ cancel. The values $s=\pm i$ are
not affine points, and the cofactor $\alpha u$ gives no off-diagonal zeros.
Now $(e_0,s_0,d_0,D_0)=(1,2,0,5)$ and \eqref{f:eq:one} reads $8>1$.
In both cases the corollary recovers the $N$-soliton conditions of
\cite[Proposition~9.25]{II} by counting on the normalization as suggested
in \cite[Remark~9.27(ii)]{II}.

A double resonance can consist of two simple zeros. For example, take
$(\alpha,\beta)=(0,1)$ and set $F_\pm(s)=P(r(s)\pm r(1/2))$. The
factorization above gives
\[
 F_-(2)=F_+(2)=0,\qquad F_-'(2)=\frac{9}{25},\qquad
 F_+'(2)=-\frac{33}{25}.
\]
Thus the local contribution
$\min\{\operatorname{ord}_2 F_-,\operatorname{ord}_2 F_+\}$ is one.

(b) For the next examples take $V_0=V(u^3-v)$, $q=(s,s^3)$ and $p=(t,t^3)$.
For $P_6=(u^3-v)(u^3+2v)$ of \cite[Theorem~6.1]{II},
\[
 P_6(q-p)=-9st(s-t)^2(s^2+t^2),\qquad
 P_6(q+p)=9st(s+t)^2(s^2+t^2).
\]
Thus $e_0=1$, $s_0=0$, $d_0=2$, and \eqref{f:eq:one} reads $4>3$.
The 3SC fails on the second component \cite[Remark~6.4(iv)]{II}.

(c) For $(u^3-v)(H_4+H_6+H_8)$ in family (a) of \cite[Theorem~6.1]{II},
the factorizations in Section~\ref{e:sec:examples} give $e_0=1$, $s_0=0$, $d_0=4$.
Thus \eqref{f:eq:one} fails ($4\not>5$), although all $N$SC hold on $V_0$
\cite{II}. In particular, \eqref{f:eq:ineq} is not necessary.

(d) For family (c) of \cite[Theorem~6.1]{II}, take
$P=(u^3-v)[\alpha u+\beta(u^3+rv)]$ with $\beta\ne0$ and $r^2-7r+1=0$.
Here $e_0=1$, $s_0=d_0=0$, and $u_0=2$ from the two roots of $B_-$ in
Section~\ref{e:sec:examples}. Thus $D_0=5$, $\kappa_0=4$, and
$3(e_0+\kappa_0)=15<20=4D_0$. The cofactor resonances are external simple
resonances, as discussed in Section~\ref{f:sec:simple}.
\end{example}

In these examples $V_0$ is simple and satisfies (W2). In (a), the cofactor has
degree one or has leading form $\beta uv^2$, excluding any translate or double of
the curve with leading form $u^2v$. In (b)--(d), substitution of $v=(u-a)^3+b$
or $v=u^3/4$ into the cofactor gives a nonzero polynomial for every $a,b$.
No nonlinear irreducible plane curve is its own nontrivial translate or double.
Theorem~\ref{a:thm:B}(b) omits the cofactor zeros. For $P_6$ its inequality
would require $16>21$, whereas the double resonances suffice here.

\subsection{Proof of Theorem~\ref{f:thm:double}}\label{f:sec:proof}
Assume (W1), (W2) and the 3SC on $\cW$. We record precisely which parts of the
whole-variety argument apply. Let $W_\sm$ denote the smooth locus of the reduced
curve $W$. At points of $\cW\cap W_\sm$, (W1) gives $DP\ne0$. By (W2), for every
component $V_i$ of $\cW$ one has $2V_i\not\subset W$ and $V_i+d\not\subset W$
for all $d\ne0$. As in Lemma~\ref{e:lem:basic}, $P(x\pm y)$ is generically nonzero
on each $V_i\times V_c$, and \cite[Theorem~4.1(a)]{II} on $V_i$ gives
$\ord_0 P=2$. Thus $Q$ is nonzero on a general tangent direction of $V_i$.

Lemma~\ref{e:lem:orders} applies to the chosen nonlinear components.
Lemma~\ref{e:lem:two} also applies, since only the curves $\pm V_{c'}$ are translated
in its proof, and (W2) excludes their translates in $W$ even when the shift $q-p$
lies outside $\cW$. The proof of Lemma~\ref{e:lem:coincidence} works with all
momenta in $\cW$ and the $(N-2)$SC on $\cW$. We now determine the types
and orders of the zeros without any restriction on double resonances.

\begin{lemma}\label{f:lem:types}
Assume \textup{(W1)}, \textup{(W2)} and the \textup{3SC} on $\cW$.
Let $V_i,V_c$ be components of $\cW$. For all $p$ in a dense open subset
of $V_c$ the following statements hold.
\begin{enumerate}
\item[\textup{(a)}] The function $g_p$ has $D_i$ zeros with multiplicity.
The branches $\xi_l$ over the origin contribute $\mu_l$ each, with sum $e_i$.
If $V_c=V_i$, the zero $q=p$ has order two. The remaining zeros give
\[
 D_i=e_i+2[V_c=V_i]+s_{i,c}+d_{i,c}+u_{i,c}.
\]
\item[\textup{(b)}] The numbers $s_{i,c},d_{i,c},u_{i,c},\delta_{i,c}$ are independent of $p$.
\item[\textup{(c)}] At every internal simple resonance, both $q$ and $q-p$ lie in $W_\sm$.
\end{enumerate}
\end{lemma}
\begin{proof}
The total is given by Lemma~\ref{e:lem:orders}(ii). The expansion
$P(p-q)=-DP(p)[q]+O(|q|^2)$ gives order $\mu_l$ over the origin, since the tangent
direction at a general $p\in V_c$ avoids the finitely many branch directions there.
If $V_c=V_i$, the quadratic term $Q$ gives order two at $q=p$ by its nonvanishing
on a general tangent direction. Otherwise a general $p$ does not lie on $V_i$.
The three types exhaust the remaining zeros, proving (a).

Consider the curve $R=\{(q,p)\in V_i\times V_c:P(q-p)=0\}$. Components on which $p$
is constant affect only finitely many fibers. On a component $E'$ dominating $V_c$
discard the cases $q\equiv0$ and $q\equiv p$, already counted in (a). Both $q$ and
$q-p$ then vary on $E'$. Indeed, $q\equiv a\ne0$ would imply $-V_c+a\subset W$,
and $q-p\equiv d\ne0$ would imply $V_c+d\subset W$, each contradicting (W2).
In particular both coordinates $q,q-p$ avoid the finite set $W\setminus W_\sm$
at a general point. For each $E'$ the conditions $P(q+p)=0$ and $q-p\in\cW$
are each either identically true or confined to finitely many points.
Excluding the projections of these exceptional points proves (c) and makes
the type constant along each remaining family.

For the orders, work on $X_i\times X_c$, the product of the smooth projective models.
Use the closures of the lifts of these curves from the smooth affine loci.
For each such curve exclude the images in $X_c$ of its singular points, its points
at infinity, its intersections with other components of the zero or pole divisors
of $P(q\pm p)$, and the branch values of the projection from its normalization.
These exclusions are finite, since the projections are nonconstant maps of projective
curves in characteristic zero. The remaining fibers meet the curve transversely
in a fixed number of points, the degree of the projection. At each intersection,
with $z$ a local equation for the curve, we have
\[
 P(q-p)=u_+z^{m_+},\qquad P(q+p)=u_-z^{m_-},
\]
where $u_\pm$ are units and $m_\pm$ are the orders along the curve, allowing $m_-=0$.
The restriction of $z$ to the fiber is a local parameter. Hence each point contributes
$m_+$ to the count for its type and, for a double resonance, $\min(m_+,m_-)$ to
$\delta_{i,c}$. Summing these contributions proves (b).
\end{proof}

\begin{lemma}[Double resonances]\label{f:lem:dz}
For $N\ge2$ and $p_2,\dots,p_N\in\C^2$, consider the function
$F:=S_N[P](\cdot,p_2,\dots,p_N)|_{V_i}$.
For $2\le j\le N$ there are regular functions $A,B$ on $V_i$ with
$F=A g_{p_j}+B g_{-p_j}$. Hence at every affine place $\xi$ of $X_i$,
\[
 \ord_\xi F\ge\min\{\ord_\xi g_{p_j},\ord_\xi g_{-p_j}\}.
\]
\end{lemma}
\begin{proof}
Group the summands of $S_N[P](q,p_2,\dots,p_N)$ according to the sign of $\sg_1\sg_j$.
Each contains $P(\sg_1q-\sg_jp_j)=P(q-\sg_1\sg_jp_j)$.
\end{proof}

\begin{proof}[Proof of Theorem~\textup{\ref{f:thm:double}}]
Let $N\ge4$ and suppose that $\cW$ carries the $M$SC for $2\le M<N$. This induction
starts with the identity $S_2[P]\equiv0$ and the assumed 3SC. Fix components
$V_i,V_{c_2},\ldots,V_{c_N}$ of $\cW$. Choose $(p_2,\ldots,p_N)$ in a dense open
subset $\cO$ of $\prod_{j=2}^N V_{c_j}$ with the following properties.
\begin{enumerate}
\item[(1)] For each $j$, $p_j\in W_\sm\setminus\{0\}$ and $P(2p_j)\ne0$. For both
signs $\eps$, the point $\eps p_j$ belongs to the open subset of $\eps V_{c_j}$
given by Lemma~\ref{f:lem:types} for the pair $(V_i,\eps V_{c_j})$.
\item[(2)] For all $j\ne k$, $P(p_j\pm p_k)\ne0$, and each signed pair
$(\eps p_j,\eps' p_k)$ satisfies Lemma~\ref{e:lem:two}.
\end{enumerate}
Such a set exists by Lemma~\ref{f:lem:types} and the observations at the start of
this subsection. In particular, condition (1) allows double resonances.

Put $F:=S_N[P](\cdot,p_2,\ldots,p_N)|_{V_i}$ and suppose $F\ne0$.
For $\eps=\pm1$ let $Z_{j,\eps}$ be the set of internal simple resonances for
$g_{j,\eps}:=g_{\eps p_j}$. Write $\mathcal D_j$ for the set of nontrivial double resonances
for $g_{j,+}$. This is also the corresponding set for $g_{j,-}$, since
$P(2p_j)\ne0$ excludes $\pm p_j$ from their common zero set.

\emph{Step 1. Internal simple resonances.} Fix $x\in Z_{j,\eps}$ and put $p'=\eps p_j$.
Apply Lemma~\ref{p:lem:local} after changing the sign of $p_j$ if necessary.
Hypothesis (a) is the 3SC on $\cW$. For (c), $P(x+p')\ne0$ by simplicity and
$P(x-p'-p_k)\ne0$ for $k\ne j$ by (2) and Lemma~\ref{e:lem:two}(ii).

For (b), let $C_\cW$ be the product of the distinct irreducible equations of the
components of $\cW$. The induction hypothesis implies that $C_\cW$ divides
$r\mapsto S_{N-1}[P](r,(p_k)_{k\ne j})$. Write $P=C_\cW K_\cW$.
Since $x-p'\in\cW\cap W_\sm$ by Lemma~\ref{f:lem:types}(c), (W1) gives
$K_\cW(x-p')\ne0$. Thus $g_{j,\eps}$ and $C_\cW(\cdot-p')$ generate the same
ideal locally at $x$. This verifies (b), so $\ord_x F\ge\ord_x g_{j,\eps}$.

\emph{Step 2. Double resonances.} By Lemma~\ref{f:lem:dz} the zeros in $\mathcal D_j$
contribute at least $\delta_{i,c_j}$, counting the smaller of the two orders
on each branch.

\emph{Step 3. Disjointness.} For fixed $j$, the three sets $Z_{j,+},Z_{j,-},\mathcal D_j$
are disjoint by definition. Sets for different indices are disjoint by
Lemma~\ref{e:lem:two}(i). The conditions $P(p_k\pm p_j)\ne0$ for $k\ne j$
and $P(2p_j)\ne0$ exclude points $\pm p_k$ from all these sets.

\emph{Step 4. The origin and coincidences.} At each branch over the origin every
summand of $F$ contains $N-1$ translated factors, each of order at least $\mu_l$.
This gives at least $(N-1)e_i$ zeros. At each $\eps p_j\in V_i$ the order is at
least two by Lemma~\ref{e:lem:coincidence} applied on $\cW$. These points are
distinct and nonzero by (1), (2) and $P(0)=0$.

\emph{The count.} Set $\kappa_i:=\min_c\kappa_{i,c}$. Combining the four steps
with Lemmas~\ref{f:lem:types} and~\ref{e:lem:orders}(i) gives
\[
 N D_i\ge Z(F)\ge (N-1)e_i+\sum_{j=2}^N\kappa_{i,c_j}
 \ge (N-1)(e_i+\kappa_i).
\]
This contradicts \eqref{f:eq:ineq}, since $N/(N-1)\le4/3$ for $N\ge4$.
Therefore $F=0$ throughout $\cO$, and by density $S_N[P]$ vanishes on
$V_i\times V_{c_2}\times\cdots\times V_{c_N}$. Varying the components proves the claim.
\end{proof}

\subsection{Simple resonances into a curved component}\label{f:sec:simple}
Let $E$ be a simple resonant set of $\cW$ in general position with respect to the
components of $\cW$ and its difference set $V'$. Suppose $V'$ is a nonlinear component
of $W$ outside $\cW$. If $\cW$ carries all $N$SC, Theorem~\ref{e:thm:prop} extends them
to $\cW\cup V'$. Starting with the 3SC alone presents a difficulty. At an external simple
resonance $(q,p_j)$ with $q-p_j\in V'$, Lemma~\ref{p:lem:fusion}(ii) relates $F(q)$
to a mixed $(N-1)$-soliton condition with momentum $q-p_j$. The two vanishings are
equivalent wherever the multipliers on both sides are nonzero. In particular, counting
zeros to prove the mixed 3SC can lead back to the very same condition.

\begin{lemma}[Exchange]\label{f:lem:exchange}
Let $P$ be an even polynomial on $\C^s$ and $\cW\subset V(P)$ a set carrying the \textup{3SC}.
Take $q_0,p_0,q_1,p_1\in\cW$ with $P(q_0-p_0)=P(q_1-p_1)=0$ and
$P(q_0+p_0)P(q_1+p_1)\ne0$. Write $r=q_0-p_0$ and $s=q_1-p_1$. Then
\begin{multline*}
 P(r-q_1)P(r-p_1)S_4[P](q_0,p_0,q_1,p_1)\\
 =-P(q_0+p_0)P(q_0-q_1)P(p_0+q_1)P(q_0-p_1)P(p_0+p_1)
 S_3[P](r,q_1,p_1).
\end{multline*}
The corresponding identity holds with $(q_0,p_0,r)$ and $(q_1,p_1,s)$ interchanged.
Whenever all multipliers in both identities are nonzero,
\[
 S_3[P](r,q_1,p_1)=0\ \Longleftrightarrow\
 S_4[P](q_0,p_0,q_1,p_1)=0\ \Longleftrightarrow\ S_3[P](s,q_0,p_0)=0 .
\]
\end{lemma}
\begin{proof}
Apply Lemma~\ref{p:lem:fusion}(ii) to $(q_0,p_0,q_1,p_1)$. Its ideal generators
vanish since $P(q_0-p_0)=0$ and $2P(q_0+p_0)\beta(x)=S_3[P](q_0,p_0,x)=0$
for $x=q_1,p_1$ by part (i) and the 3SC on $\cW$. The second identity follows by symmetry.
\end{proof}

\begin{remark}\label{f:rem:limits}
(i) \emph{The mixed condition.} Let $\cW=V_0=-V_0$ and take a general pair
$(q_0,p_0)\in E$, $r=q_0-p_0$, and a general $p'\in V_0$. Consider
$G(p)=S_3[P](r,p,p')$ on $V_0$. At $p=\pm p'$ this function has order at least
two by symmetry and Lemma~\ref{p:lem:fusion}(iii), since $P(r)=0$.
At the origin, if present, each summand has at least two vanishing factors.

If $p-r\in V_0$ and $P(2p-r)\ne0$, then $G(p)=0$. Indeed,
by Lemma~\ref{p:lem:fusion}(i),
\[
 0=S_3[P](p,p-r,p')=2P(2p-r)\beta_{(r,p-r,-p)}(p').
\]
Applying the same lemma to $(p,r,p')$ gives the claim since $P(p-r)=0$
and $\beta_{(p-r,r,-p)}=\beta_{(r,p-r,-p)}$. The sign rule treats $p+r$.
For a simple resonance $(p,p')$, Lemma~\ref{f:lem:exchange}
relates $G(p)=0$ to the condition at $(p-p',q_0,p_0)$ whenever the multipliers
there are nonzero. If $p-p'\in V_0$, the 3SC on $V_0$ gives this condition.
If $p-p'\in V'$, the condition is itself mixed. For the line $V'=\ker\ell$ in
Proposition~\ref{c:prop:B3}, one can use that $\ell(p)$ divides $G(p)$.
That argument uses the linearity of $\ell$.

(ii) \emph{Two cubic graphs.} For family (c) of \cite[Theorem~6.1]{II},
$V_0$ and $V'$ are cubic graphs (Section~\ref{e:sec:examples}).
Here $s_0=0$, $u_0=2$ and $D_0=5$. For $N=4$ the count on $V_0$ gives
$3(e_0+\kappa_0)=15$ zeros against a pole bound of $4D_0=20$.
For $G$ in (i), the coincidences and the origin contribute at least six zeros.
There are four more from $p\mp r\in V_0$. Indeed, with $r=(a,b)$ and $p=(t,t^3)$,
the condition $p-r\in V_0$ is
\[
 3at^2-3a^2t+a^3-b=0.
\]
For general $r$ on the second cubic, $a\ne0$ and $b\ne a^3,a^3/4$.
The two roots are distinct, nonzero and disjoint from their negatives.
They give simple resonances $(p,p-r)$ by the formulas for $B_\mp$ in
Section~\ref{e:sec:examples}, so $P(2p-r)\ne0$. These ten zeros fall short
of the bound $3D_0=15$ from Lemma~\ref{e:lem:orders}(i). The mixed conditions
are known here by \cite[Remark~6.4(iv) and Proposition~9.14]{II}.

(iii) \emph{Absence of internal simple resonances.} If $s_0=0$, every remaining
nontrivial zero of the translated factors used in the count, after removing double
resonances, is external for general momenta. The count gives no description of
other zeros of $F$. To use external simple resonances as additional zeros by fusion
one needs mixed conditions, and Lemma~\ref{f:lem:exchange} may merely transfer
the same problem to another pair. For the cubic graph, \cite{II} resolves this
difficulty by classifying the solutions and treating each family separately.
\end{remark}

\subsection{Plane symbols without linear factors}\label{e:sec:full}
We now remove the auxiliary hypotheses used in the count on the full
dispersion variety. Throughout this subsection $P\in\C[x,y]$ is a
nonconstant even polynomial without linear factors, $W=V(P)$, and the
3SC holds on $W$, including triples drawn from different components.
By Corollary~\ref{b:cor:hyperplane}, under this 3SC the absence of
linear factors is equivalent to the absence of a line component through
the origin. We call a component $V(C)$ of $W$ \emph{repeated} if $C$
is irreducible and $C^2$ divides $P$. Tangent lines and branches refer
to the reduced curves.

\begin{theorem}[Plane symbols without linear factors]\label{e:thm:plane}
Under these assumptions $P$ is squarefree, $\ord_0P=2$, and no component of $W$
is a nonzero translate or the double of a component. Moreover, $W$ carries the
$N$\textup{SC} for every $N\ge3$.
\end{theorem}

The last assertion follows from Theorem~\ref{e:thm:whole} once we have
proved the other assertions. We first work at the origin and at zero-sum
triples. Lemma~\ref{e:lem:noadd} supplies the translation condition needed
for the count (Remark~\ref{e:rem:T1}). We then use the 3SC at infinity
to exclude all nonzero translations. Finally, a collision of two momenta
gives an identity that rules out repeated components.

\begin{lemma}\label{e:lem:fullord}
We have $\ord_0P=2$, and every component through the origin occurs with multiplicity one.
\end{lemma}
\begin{proof}
By Theorem~\ref{b:thm:constant}, $P(0)=0$. Put $d=\ord_0P$, an even integer at least two.
For each component $U$ through zero, let $\mu_U$ be its multiplicity in $P$ and let
$\nu_2(U)$ be the multiplicity of $2U$ (zero if it is absent). An irreducible plane
curve of degree greater than one cannot be a cone. Thus \cite[Corollary~5.2(1)]{II}
gives
\[
 d=\mu_U+1+2\nu_2(U),\qquad \nu_2(U)\in\{0,1\}.
\]
If $\nu_2(U)=1$, then $d\ge4$ and $2U$ is simple. Applied to $2U$ the same equality
gives $d=2+2\nu_2(2U)$, whence $d=4$ and $4U$ is simple. Continuing gives infinitely
many components. Indeed, if two of the curves $2^jU$ coincided, the orbit of a
nonzero point of $U$ under a dilation by a power of two greater than one would
give a line in $U$. This is impossible.

It follows that $\mu_U=d-1$ for every $U$ through zero. Writing $e_U$ for the
multiplicity of the origin on the reduced curve $U$ gives
$d=(d-1)\sum_{U\ni0}e_U$. Thus $d-1$ divides one, proving the lemma.
\end{proof}

\begin{lemma}\label{e:lem:noadd}
For every irreducible component $V$ of $W$ one has
\[
 2V\not\subset W,\qquad V+d\not\subset W\quad\text{for every }d\in W\setminus\{0\}.
\]
\end{lemma}
\begin{proof}
The quadratic part $Q$ of $P$ is nonzero by Lemma~\ref{e:lem:fullord}.
On any component, a general tangent direction $v$ satisfies $Q(v)\ne0$.
Indeed, the tangent direction of a nonlinear plane curve varies, whereas a
nonzero binary quadratic form has at most two null directions.

Consider the maps
\[
 \mathcal A_V=\{ f(y)=n_f y+c_f:\ n_f\in\Z_{>0},\
                      c_f\in\C^2,\ f(V)\subset W\}.
\]
The image of each map is a component. Distinct maps have distinct images.
Otherwise $V$ would be invariant under a nonzero translation or a homothety
with positive rational ratio different from one. The orbit of a general point
would give infinitely many points of $V$ on a line, a contradiction. In
particular $\mathcal A_V$ is finite.

We claim that $f,g,h\in\mathcal A_V$ cannot satisfy $h=f+g$. If they did,
choose such a relation with $n_h$ maximal. Neither $f+h$ nor $g+h$ belongs to
$\mathcal A_V$, since either would give a relation with a larger coefficient.
For general $y\in V$ the triple
\[
 x=(f(y),g(y),-h(y))
\]
has sum zero, lies in $W^3$ by evenness, and satisfies
$P(x_1-x_3)P(x_2-x_3)\ne0$. By Lemma~\ref{p:lem:beta}, $\beta_x$ vanishes on $W$.
Take an arc of $h(V)$ at $-x_3$ with velocity $v\in T_yV$ such that $Q(v)\ne0$.
The tangent directions to $f(V),g(V),h(V)$ at the corresponding points all
coincide. Thus $DP(x_1)[v]=DP(x_2)[v]=0$, even if one of the components is
repeated. The quadratic term in Lemma~\ref{p:lem:expansion} gives
\[
 0=P(x_1-x_3)P(x_2-x_3)Q(v),
\]
a contradiction. Taking $f=g=\mathrm{id}$ gives $2V\not\subset W$.

Suppose now that $V+d\subset W$ for $0\ne d\in W$. Among the consecutive
translates $V,V+d,\dots$ contained in $W$, let $U,U+d$ be the last two.
There are only finitely many by the preceding argument. Thus $U+2d\not\subset W$,
and the claim applied to the maps $y\mapsto y$ and $y\mapsto y+d$ on $U$ gives
$2U+d\not\subset W$. For general $y\in U$ use the triple $x=(y,d,-y-d)$.
Now $P(2y+d)P(y+2d)\ne0$. Expanding $\beta_x$ along $U+d$ at $y+d$, we
need only $DP(y)[v]=0$ to obtain $P(2y+d)P(y+2d)Q(v)=0$. This is again impossible.
\end{proof}

\subsubsection{Leading terms at infinity}
For a branch $q(t)$ of $W$ at infinity, write
\begin{equation}\label{e:eq:leading}
 H_t(w)=t^M P(q(t)+w)=\lambda(n(w))+O(t).
\end{equation}
Here $t$ is a local parameter, $M$ is chosen so that there are no negative powers of $t$ and the coefficient
of $t^0$ is a nonzero polynomial in $w$, and $n$ is a nonzero linear form annihilating the
leading direction of $q(t)$. This form of the expansion follows from
Lemma~\ref{p:lem:exceptional}. All expansions in $t$ are coefficientwise in $w$.
In particular $\lambda(0)=0$ because $P(q(t))=0$.

\begin{lemma}\label{e:lem:oddlead}
If $W$ has at least two components, then $\lambda$ is odd at every branch at infinity.
\end{lemma}
\begin{proof}
For $p,r\in W$ and a polynomial $H$ in two variables put
\begin{align*}
 \Phi(H)={}&P(p+r)\big[H(p-r)H(-p)H(r)+H(r-p)H(p)H(-r)\big]\\
 &+P(p-r)\big[H(p+r)H(-p)H(-r)+H(-p-r)H(p)H(r)\big].
\end{align*}
Lemma~\ref{p:lem:fusion}(i) gives
$\Phi(H_t)=t^{3M}S_3[P](p,r,q(t))/2=0$.
Choose $p,r$ on two distinct components with $n(p)=n(r)=s$.
Both projections onto the $s$-line are dominant because neither component is
a line. The constant coefficient in $t$ gives
\[
 P(p-r)\big[\lambda(2s)\lambda(-s)^2+\lambda(-2s)\lambda(s)^2\big]=0.
\]
If the bracket were generically nonzero, $p-r$ would belong to the finite set
$W\cap\ker n$ for general $s$. Since two distinct components meet in only
finitely many points, some nonzero difference would occur infinitely often.
One component would then be a translate of the other by a vector in $W$,
contrary to Lemma~\ref{e:lem:noadd}. Hence $R(s)=-\lambda(s)/\lambda(-s)$
satisfies $R(2s)=R(s)^2$. If $R$ had positive degree as a rational map, the
two sides would have degrees $\deg R$ and $2\deg R$. Thus $R$ is constant,
necessarily one, as claimed.
\end{proof}

\begin{lemma}\label{e:lem:allshifts}
No component of $W$ is a nonzero translate of a component.
\end{lemma}
\begin{proof}
Suppose $V,V+d\subset W$ for a component $V$ and a nonzero $d$. These components
are distinct by the orbit argument in Lemma~\ref{e:lem:noadd}. Take $d=(0,1)$ in
linear coordinates. The first coordinate is nonconstant on $V$, so it has a pole
on the smooth projective model of $V$. Use this pole for $q=(x,y)$ in
\eqref{e:eq:leading}. Translation induces an isomorphism of the smooth
projective models of $V$ and $V+d$, so we can use the same local parameter
for $q$ and $q+d$. The leading polynomial for $q+d$ is
$\lambda(n(w)+n(d))$, which is nonzero and, by Lemma~\ref{e:lem:oddlead},
odd in $w$.
A polynomial odd about two distinct centers is periodic, hence constant. Thus
$n(d)=0$. Normalize $n(w)=w_1$. The leading direction is vertical, so
$x\sim at^{-h}$ and $y\sim bt^{-k}$, where $ab\ne0$ and $k>h>0$.

Differentiating \eqref{e:eq:leading} gives
\[
 y'\partial_{w_2} H_t=\partial_t H_t-MH_t/t-x'\partial_{w_1}H_t.
\]
Since $h>0$, the last term on the right determines the leading term. Thus
\[
 \partial_{w_2}H_t=c\,t^{k-h}\lambda'(w_1)+O(t^{k-h+1}),
 \qquad c=-ha/(kb)\ne0.
\]
The same expansion holds for $H_t(w+d)-H_t(w)$, since the displayed coefficient
is independent of $w_2$. At $w=0$ both values of $H_t$ are zero, so $\lambda'(0)=0$.

In the proof of Lemma~\ref{e:lem:oddlead} take general $p\in V$, $r=p+d$ and
$s=p_1$. Both $\Phi(H_t(\cdot+d))$ and $\Phi(H_t)$ vanish. In their difference the
coefficient of $t^{k-h}$ is obtained by replacing one factor at a time by
$c\lambda'$ and using $\lambda$ in the other two. The terms containing $P(p+r)$
drop out since $\lambda(0)=\lambda'(0)=0$. Oddness of $\lambda$ gives
\[
 0=2cP(d)\big[\lambda'(2s)\lambda(s)^2-2\lambda(2s)\lambda(s)\lambda'(s)\big].
\]
If $\lambda$ has leading term $As^m$, the bracket has leading term
$-3m2^{m-1}A^3s^{3m-1}$. Since $s$ varies, $P(d)=0$, contradicting
Lemma~\ref{e:lem:noadd}.
\end{proof}

\subsubsection{A collision with a repeated component}
\begin{lemma}\label{e:lem:doubling}
If $V=V(C)$ is a repeated component of $W$, then $0\notin V$ and
\begin{equation}\label{e:eq:doubling}
 P(2p+r)P(p-r)^2+P(2p-r)P(p+r)^2=0
 \qquad(p\in W,\ r\in V).
\end{equation}
\end{lemma}
\begin{proof}
Write $P=C^\mu K$ with $C$ irreducible, $C\nmid K$ and $\mu\ge2$.
Lemma~\ref{e:lem:fullord} excludes $0\in V$. First we show that $\mu$ is odd.
Choose a nonconstant arc $q(t)=t^k e+O(t^{k+1})$ on $W$ at zero, with $e\ne0$.
For general $p,r\in V$,
\[
 P(p+r)P(p-r)K(p)K(r)D_eC(p)D_eC(r)\ne0.
\]
Indeed, the sum and difference maps on $V^2$ are dominant since their
differentials are surjective at pairs with distinct tangent directions. Also
$D_eC$ cannot vanish identically on $V$, since its degree is smaller than $\deg C$ and
$C$ is not a cylinder. The leading coefficients of $P(p\pm q(t))$ at order
$k\mu$ are $(\pm1)^\mu D_eC(p)^\mu K(p)$, and similarly for $r$.
If $\mu$ were even, the eight terms of $S_3[P](p,r,q(t))$ would contribute
equally at order $2k\mu$, with sum
\[
 8P(p+r)P(p-r)K(p)K(r)\big(D_eC(p)D_eC(r)\big)^\mu\ne0.
\]
Thus $\mu\ge3$.

Fix any $r\in V$. Let $p$ be general on any component of $W$ and take an arc
$p(t)=p+tv+O(t^2)$ on that component with $Q(v)\ne0$.
In Lemma~\ref{p:lem:fusion}(i) for $(p,p(t),r)$ the terms multiplied by
$P(p+p(t))$ contain $P(p-p(t)\pm r)=O(t^\mu)$. In the other terms we have
$P(p-p(t))=t^2Q(v)+O(t^3)$. Equating the coefficient of $t^2$ to zero
and dividing by $2Q(v)$ gives \eqref{e:eq:doubling}. It extends to all
$p\in W$ by polynomiality.
\end{proof}

\begin{lemma}\label{e:lem:transverse}
Suppose $W$ has a repeated component $V$. Choose any direction at infinity of
$W$ as the $y$-axis. Along every branch in this direction $x$ tends to zero.
Moreover, the projection $(x,y)\mapsto x$ has degree one on $V$.
\end{lemma}
\begin{proof}
Write $q=(x(t),y(t))$ for one of these branches. Then $y$ has a pole and
$x/y\to0$. By Lemma~\ref{p:lem:exceptional} applied to $q$ and $2q$, the leading
coefficients of $P(q+w)$ and $P(2q+w)$ in the local parameter are nonzero
polynomials $\lambda(w_1)$ and $B(w_1)$, respectively. Substituting $p=q$ and
$r=(a,b)\in V$ into \eqref{e:eq:doubling} and taking the coefficients at the
sum of the respective leading orders gives
\[
 B(a)\lambda(-a)^2+B(-a)\lambda(a)^2=0.
\]
This holds identically in $a$ since $V$ is not a line. Write
$\lambda(a)=a^jL(a)$ with $L(0)\ne0$. Dividing by $a^{2j}$ and setting $a=0$
gives $B(0)=0$.

At every pole of $y$ on the smooth projective models of the components take
a local parameter with $y=t^{-k}$, $k>0$. For large positive real $y$ there
are only finitely many determinations of $x(y)$, one for each choice of the
pole and of a $k$th root of $1/y$. If $x$ fails to tend to zero in the chosen
direction, some determination has $x(y)\sim A y^\alpha$ with $A\ne0$ and
$0\le\alpha<1$. Fix such an exponent and maximize $|A|$ among these determinations.
Use this choice of $q$ in the preceding paragraph.

After scaling by a suitable power of $t$, the polynomials in $z$ given by
$P(2x(y)+z,2y)$ converge coefficientwise to $B(z)$. They have roots tending
to zero. Indeed, if polynomials $g_i$ of degree at most $D$ converge to
$B\ne0$ with $B(0)=0$ and all their roots have modulus at least
$\delta>0$, factorization gives
$|g_i(z)|\le |g_i(0)|(1+|z|/\delta)^D$, a contradiction at any $z$ with
$B(z)\ne0$. Choose a sequence $y_j\to+\infty$ and roots $z_j\to0$.
After passing to a subsequence, the points $(2x(y_j)+z_j,2y_j)$ lie
on a single determination $\widetilde x$ of the first coordinate. Then
\[
 \widetilde x(2y_j)=2x(y_j)+o(1)\sim 2^{1-\alpha}A(2y_j)^\alpha .
\]
The leading term of this determination has the same exponent $\alpha$
and the same direction at infinity, but its coefficient has modulus
$2^{1-\alpha}|A|>|A|$. This contradicts maximality and proves $x\to0$.

For the projection assertion put $m=\deg_y P\ge1$, and write $A_m(x)$ for
the coefficient of $y^m$. Choose general $a$ with $A_m(a)A_m(-a)\ne0$.
Suppose $r_i=(a,b_i)\in V$ for $i=1,2$. Set
\[
 F_r(p)=-\frac{P(p+r)}{P(p-r)},\qquad R(p)=\frac{F_{r_1}(p)}{F_{r_2}(p)}.
\]
Since $x\to0$ and $A_m(\pm a)\ne0$, the values $P(q\pm r_i)$ and
$P(2q\pm r_i)$ are nonzero for $i=1,2$ once $y$ is sufficiently large.
Equation~\eqref{e:eq:doubling} gives $F_{r_i}(2q)=F_{r_i}(q)^2$ and hence
$R(2q)=R(q)^2$. On the other hand, division in descending powers of $y$
gives, uniformly for $x$ near zero,
\[
 \frac{P(x\pm a,y\pm b_1)}{P(x\pm a,y\pm b_2)}
 =1\pm\frac{m(b_1-b_2)}{y}+O(y^{-2}).
\]
Consequently, with $\Delta b=b_1-b_2$,
\[
 R(2q)=1+\frac{m\Delta b}{y}+O(y^{-2}),\qquad
 R(q)^2=1+\frac{4m\Delta b}{y}+O(y^{-2}).
\]
Equality forces $m\Delta b=4m\Delta b$, so $b_1=b_2$.
The irreducible equation of $V$ has distinct roots in $y$ for general $x$
in characteristic zero. It therefore has degree one in $y$.
\end{proof}

\begin{proof}[Proof of Theorem~\textup{\ref{e:thm:plane}}]
Suppose that $V$ is a repeated component. There are at least two directions
at infinity of $W$. Otherwise the coordinate transverse to the sole direction
would have no poles on any smooth projective model by Lemma~\ref{e:lem:transverse}.
It would be constant on each component, contrary to the absence of lines.
Choose two directions as coordinate axes. Applying Lemma~\ref{e:lem:transverse}
to each shows that the equation of $V$ has degree one in each variable, hence
has the form
\[
 Axy+Bx+Cy+D=0,\qquad A\ne0.
\]
As $y$ and $x$ tend to infinity along the respective branches, the transverse
limits are $-C/A$ and $-B/A$. Both vanish by the same lemma. Irreducibility
gives $D\ne0$, so we may scale the coordinates to obtain $V=\{xy=1\}$.

It remains to exclude this hyperbola. In \eqref{e:eq:doubling} take
$p=(\rho t,1/(\rho t))$ and $r=(\rho,1/\rho)$. Give $x$ and $y$ weights $1$
and $-1$. For either the largest or the smallest weight $h$ occurring in $P$,
the corresponding part is $x^hG(xy)$ on the torus, with $G\ne0$ a polynomial.
We work in the Laurent polynomial ring $\C(t)[\rho,\rho^{-1}]$, allowing
either sign of $h$. To contribute to the coefficient of $\rho^{3h}$, each
of the three factors in a product must contribute its term of weight $h$.
Writing $s=t+1/t$ gives
\begin{align*}
 0={}&(2t+1)^h(t-1)^{2h}G(5+2s)G(2-s)^2\\
    &+(2t-1)^h(t+1)^{2h}G(5-2s)G(2+s)^2 .
\end{align*}
All four arguments of $G$ are nonconstant. Dividing in $\C(t)$ gives
\[
 \left(\frac{2t+1}{2t-1}\right)^h
 \left(\frac{t-1}{t+1}\right)^{2h}
 =-\frac{G(5-2s)G(2+s)^2}{G(5+2s)G(2-s)^2}.
\]
The right side is invariant under $t\mapsto1/t$. For $h\ne0$ the left side
has a zero or pole at $1/2$ and is finite and nonzero at $2$. Thus both
extremal weights are zero. It follows that $P$ is a polynomial in $xy$.
As $P(0)=0$, it has the linear factors $x,y$, a contradiction.

We have proved that $P$ is squarefree. Lemmas~\ref{e:lem:fullord},
\ref{e:lem:noadd} and~\ref{e:lem:allshifts} give the remaining hypotheses
of Theorem~\ref{e:thm:whole}, which proves the assertion for every $N$.
\end{proof}

\section{Examples}\label{sec:examples}
We illustrate the counts on three surfaces and several curves. We then compare
the behavior of simple and double resonances for explicit cofactors.
\subsection{The count at resonant points}\label{a:sec:examples}
\subsubsection{Three surfaces}\label{a:subsec:surfaces}
\emph{The Kadomtsev--Petviashvili surface.} Let $C=X^4-4XT+3Y^2$ in the coordinates $(X,Y,T)$, and
$\kappa(a,b):=(a-b,\,a^2-b^2,\,a^3-b^3)$. We have $C(\kappa(a,b))=0$, and
$\kappa$ maps $\{a\neq b\}$ bijectively onto $V(C)\cap\{X\neq0\}$.
Its inverse is given by $a-b=X$, $a+b=Y/X$. Direct substitution gives
\begin{equation}\label{a:eq:KP}
\begin{aligned}
C\bigl(\kappa(a,b)+\kappa(c,d)\bigr)&=-12\,(a-b)(c-d)(a-d)(b-c),\\
C\bigl(\kappa(a,b)-\kappa(c,d)\bigr)&=12\,(a-b)(c-d)(a-c)(b-d),\\
DC(\kappa(a,b))&=2(a-b)\,\bigl(-6ab,\ 3(a+b),\ -2\bigr).
\end{aligned}
\end{equation}
The polynomial $C$ is even and is irreducible because it is primitive and linear
in $T$. Its partial derivatives $4X^3-4T$, $6Y$, $-4X$ are linearly independent,
so it is not a cylinder. A principal component of $\cT$ has a general point of the form
$(\kappa(a,b),\kappa(c,d))$, because both projections are dominant. By \eqref{a:eq:KP} it lies in the
closure of $\cT_1:=\{(\kappa(a,b),\kappa(b,d))\}$ or of $\cT_2:=\{(\kappa(a,b),\kappa(c,a))\}$, which are
irreducible of dimension $3=2s-3$. These two closures are the principal components. Note that
$\kappa(a,b)+\kappa(b,d)=\kappa(a,d)$. On $\cT_1$ the $2\times2$ minors of the covectors at $\kappa(a,b)$
and $\kappa(b,d)$ are $-18b^2(a-d)$, $12b(a-d)$, $-6(a-d)$ up to the factor $4(a-b)(b-d)$, and
$C(\kappa(a,b)-\kappa(b,d))=12(a-b)^2(b-d)^2$. Thus (R1) and (R2) hold on $\cT_1$,
and hence on $\cT_2$ by exchanging the two momenta. In fact the determinant of the covectors
$(-6xy,3(x+y),-2)$ at the three points $\kappa(a,b)$, $\kappa(b,d)$, $\kappa(a,d)$ of a triple is
$-36\,(a-b)(a-d)(b-d)$, so that Proposition~\ref{a:prop:gauss}(a) applies.

\emph{The surfaces of \textup{(I\,D)} and \textup{(I\,B)}.} Following \cite[Section~9.6]{II}, set
\begin{align*}
\mathsf E_6&:=X^6-5X^3T-5T^2+9XZ,&\mathbf k_6(p,q)&:=(p+q,\ p^3+q^3,\ p^5+q^5),\\
\mathsf E_2&:=X^3T-3X^2-TY,&\mathbf k_2(p,q)&:=(p+q,\ p^{-1}+q^{-1},\ p^3+q^3).
\end{align*}
For $\mathbf k_2$ we require $pq\ne0$. We have
$X^6+5X^3T-5T^2+XY=\mathsf E_6(X,-T,\frac19Y)$ and, for $a\ne0$,
$X^3T+aX^2+TY=-\frac a3\mathsf E_2(X,-\frac3aT,-Y)$ \cite[(9.5)]{II}.
The hypotheses of Theorem~\ref{a:thm:A} are invariant under invertible linear
maps and nonzero scalar factors. It therefore suffices to treat $\mathsf E_6$ and
$\mathsf E_2$. Both are even, irreducible \cite[Lemma~9.9, Proposition~9.14]{II}
and depend on three essential variables. For
$(\mathsf E,\mathbf k)=(\mathsf E_6,\mathbf k_6)$ or $(\mathsf E_2,\mathbf k_2)$ the image of
$\mathbf k$ is dense in $V(\mathsf E)$, and
$\mathsf E(\mathbf k(a,b)+\mathbf k(c,d))=\varkappa\,(a+b)(c+d)(a+c)(a+d)(b+c)(b+d)$ with
$\varkappa=45$, respectively $\varkappa=3/(abcd)$ \cite[Lemma~9.13 and the proof of Proposition~9.14]{II}.
As $\mathbf k$ is symmetric and odd, it follows as above that $\cT$ has exactly one principal
component, the closure of $\{(\mathbf k(a,b),\mathbf k(-a,d))\}$, with $\mathbf k(a,b)+\mathbf k(-a,d)=\mathbf k(b,d)$. Moreover
\begin{align*}
D\mathsf E_6(\mathbf k_6(a,b))&=-3(a+b)\bigl(-15a^2b^2,\ 5(a^2+b^2),\ -3\bigr),\\
\mathsf E_6\bigl(\mathbf k_6(a,b)-\mathbf k_6(-a,d)\bigr)&=90\,a\,(a+b)^2(a-d)^2(b-d),\\
D\mathsf E_2(\mathbf k_2(a,b))&=\frac{a+b}{ab}\,\bigl(3(a^2+b^2),\ 3a^2b^2,\ -1\bigr),\\
\mathsf E_2\bigl(\mathbf k_2(a,b)-\mathbf k_2(-a,d)\bigr)&=-\frac{6\,(a+b)^2(a-d)^2(b-d)}{abd}.
\end{align*}
The covectors at $\mathbf k(a,b)$ and $\mathbf k(-a,d)$ are linearly independent
when $(a+b)(a-d)(b^2-d^2)\ne0$, with $abd\ne0$ also required for $\mathsf E_2$.
This proves (R1) and (R2). Proposition~\ref{a:prop:gauss}(a) also applies. The determinant of the three
covectors in brackets at $\mathbf k(a,b)$, $\mathbf k(-a,d)$, $\mathbf k(b,d)$ is
$225\,(a^2-b^2)(a^2-d^2)(b^2-d^2)$ for $\mathsf E_6$ and $9\,(a^2-b^2)(a^2-d^2)(b^2-d^2)$ for
$\mathsf E_2$.

\emph{General position.} The count can fail for special choices of the momenta.
For instance, $\kappa(2,1)$ and $\kappa(3,1)$ on the first surface share a parameter. Since
$\kappa(a,1)-\kappa(b,1)=\kappa(a,b)$, the functions $C(\cdot-\kappa(2,1))$ and $C(\cdot-\kappa(3,1))$
have the common zeros $\kappa(a,1)$, $a\in\C$.

\subsubsection{Curves}\label{a:subsec:cofactor-examples}
Let $C=u^m-v$ with $m\in\{3,5\}$, and let $a=(s,s^m)$, $b=(t,t^m)$. Since
\[
(s+t)^3-s^3-t^3=3st(s+t),\qquad(s+t)^5-s^5-t^5=5st(s+t)(s^2+st+t^2),
\]
the cubic graph has no principal component, and for the quintic graph the principal components are
$t=\omega s$ and $t=\omega^2s$, where $\omega^2+\omega+1=0$. On $t=\omega s$ the covectors
$DC(a)=(5s^4,-1)$ and $DC(b)=(5\omega s^4,-1)$ are linearly independent for $s\neq0$, and
$C(a-b)=10\,(\omega^2-1)\,s^5$, because $(1-\omega)^2=-3\omega$. Exchanging $\omega$
and $\omega^2$ gives the other component. Thus both graphs satisfy (R1) and (R2).
For the hyperbola $C=uv-1$, take $a=(x,x^{-1})$ and $b=(y,y^{-1})$. The condition
$a+b\in V(C)$ reads $x^2+xy+y^2=0$. The principal components are $y=\omega x$ and
$y=\omega^2x$. On each one we have
$\det\bigl(DC(a),DC(b)\bigr)=\pm(\omega-\omega^2)\neq0$ and $C(a-b)=2$, so that (R1) and (R2) hold.

For the cofactor $K=u$ one has $\pi_K(V)=1$ on the two graphs, $e_0=\eps_0=1$, and
\eqref{a:eq:hypB-b} reads $2\pi(V)+12>13$. Thus Theorem~\ref{a:thm:B}(b) applies to $u\,(u^3-v)$ and
$u\,(u^5-v)$, which are the polynomials of the Korteweg--de Vries equation and of the Sawada--Kotera
equation up to linear changes of variables \cite{II}. It does not apply to $v\,(u^3-v)$ (Ito's
equation), where $\pi_K(V)=3$ and \eqref{a:eq:hypB-b} would require $16>21$, nor to
$(uv-1)(au^2+buv+cv^2)$ with $ac\neq0$, where $\pi_K(V)=4$ and \eqref{a:eq:hypB-b} would require
$16>16$. For the latter case see Remark~\ref{a:rem:hyperbola}.
The use of pole orders on the normalization for plane curves was suggested in
\cite[Remark~9.27(ii)]{II}.

\subsubsection{Flat components}\label{a:subsec:flat}
(a) Let $C=x^2+y^2+z^2$ on $\C^3$. If $a$, $b$ and $a+b$ lie on the cone $V(C)$ and $a\neq0$, then $a$
and $b$ are orthogonal. Thus $b$ lies in the tangent plane of the cone along the line $\C a$, which meets the
cone only in this line. Hence $\cT$ is the closure of the set of pairs $(a,\lambda a)$ with $a\in V$
and $\lambda\in\C$. It has dimension $3$, the covectors at $a$ and $b$ are proportional, and $C(a-b)$
vanishes on $\cT$.

(b) The curve $X^6-T^6+1=0$ is invariant under multiplication by a primitive
cube root $\omega$ of unity. Since $a+\omega a=-\omega^2a$, the pairs
$(a,\omega a)$ form a principal component of $\cT$. The tangent lines at
$a$ and $\omega a$ are parallel, so (R1) fails.

\subsection{Resonant triples}\label{b:sec:examples}

\subsubsection{Surfaces}\label{b:subsec:ex-surfaces}
The Kadomtsev--Petviashvili polynomial satisfies the 3SC \cite[Theorem~9.18]{I}, and so do the
polynomials $\mathsf E_6=X^6-5X^3T-5T^2+9XZ$ and $\mathsf E_2=X^3T-3X^2-TY$ of
\cite[Section~9.6]{II}, by \cite[Proposition~9.14]{II}. The factorization in
Theorem~\ref{b:thm:triples}(c) can be seen directly. Use the parametrizations
$\mathbf k_6$, $\mathbf k_2$ of Section~\ref{a:subsec:surfaces} in the coordinates
$(X,T,Z)$ and $(X,T,Y)$, respectively. For general $\alpha,\beta,\delta$, the
tangent planes at $x_2=\mathbf k(-\alpha,\delta)$ have respective equations
$3v_Z=5(\alpha^2+\delta^2)v_T-15\alpha^2\delta^2v_X$ and
$v_Y=3(\alpha^2+\delta^2)v_X+3\alpha^2\delta^2v_T$. On these planes
\[
Q(v)=-5\,(v_T-3\alpha^2v_X)(v_T-3\delta^2v_X)\ \ \text{for }\mathsf E_6,\qquad
Q(v)=-3\,(v_X+\alpha^2v_T)(v_X+\delta^2v_T)\ \ \text{for }\mathsf E_2 .
\]
The two factors are proportional to $DP(x_1)[v]$ and $DP(x_3)[v]$ for $x_1=\mathbf k(\alpha,\beta)$,
$x_3=-\mathbf k(\beta,\delta)$. For the Kadomtsev--Petviashvili surface,
see Example~\ref{b:ex:KP}.

\subsubsection{Four variables and the constant term}\label{b:subsec:ex-four}
The even polynomial $P=X^3Y+2YT-3XZ$ is irreducible and nonhomogeneous, with
four essential variables. The bordered Hessian has rank five at
$(1,2,3,\frac{14}3)\in V(P)$, and $Q=2YT-3XZ$ has rank four.
Since $Q^*(DP)\equiv12X^3Y$ modulo $P$, the dual quadratic form evaluated at
$DP$ does not vanish identically on $V(P)$. The restriction of $Q$ to the
tangent hyperplane at the indicated point has rank three. Thus
Corollary~\ref{b:cor:rank} excludes the 3SC. On each of the three
surfaces above, the restriction to a general tangent plane has rank two.
At special smooth points the rank can drop. For example, at
$(0,0,1)$ on the Kadomtsev--Petviashvili surface the tangent plane is
$v_X=0$, and the restricted form is $3v_Y^2$.

For $X^4-4XT+3Y^2+1$ and $\mathsf E_6+1$ the constant term alone excludes
the 3SC on the full zero set by Theorem~\ref{b:thm:constant}.

\subsection{Linear cofactors}\label{c:sec:examples}
\emph{The cubic graph.} Let $C=u^3-v$, $p(s)=(s,s^3)$, $V=V(C)$ and
$\ell=\alpha u+\beta v$ with $(\alpha,\beta)\ne(0,0)$. The conditions
$A_N,B_N$ hold by \cite[Theorem~7.8]{I}. Theorem~\ref{c:thm:main} derives
both families from $A_3$ alone, including the case $\beta=0$.
Here $\pi=2$. For $\beta\neq0$ we have $\lambda=\lambda_0=3$, $\pi'=2$, $D=5$, and
\[
P(p(s)-p(t))=-3\,s\,t\,(s-t)^2\,\bigl(\beta(s^2+st+t^2)+\alpha\bigr),
\]
which for general $t$ has a double zero at $s=t$, a simple zero at $s=0$
and two good zeros of the second kind ($p-p'\in L$). There is no principal
component of $\cZ$. The counts are $2D+2\pi'+\lambda_0-1=16>15$ in
Proposition~\ref{c:prop:B3}, $27>20$ in Proposition~\ref{c:prop:A} and $15>12$ in
Proposition~\ref{c:prop:B} for $N=4$. For $\ell=v$ the curve $R^\nt$ has
equation $s^2+st+t^2=0$, including the origin. For $\ell=u+v$ it is the
conic $s^2+st+t^2+1=0$. In both cases \eqref{c:eq:star} and \eqref{c:eq:id}
hold on the curve, and none of $P(q+p)$, $P(q+r)$ and $P(p-r)$ vanishes
identically there. For $\ell=u$, take $e=(0,1)$. Then $\lambda=1$ and
$D_eP(p(s))=-s$, so \eqref{c:eq:reduction} becomes
\[
 S_N[P](\rho e,p(s_2),\ldots,p(s_N))
 =2\rho^{N-1}\Bigl(\prod_{j=2}^N s_j\Bigr)
 S_{N-1}[P](p(s_2),\ldots,p(s_N)).
\]

\smallskip
\noindent\emph{Other curves.} The symbols $u\,(u^5-v)=\mathsf E_6(u,0,-\frac19v)$ and
$u\,(u^2v+u+v)=-\frac13\mathsf E_2(u,-3v,-u)$, for which $\lambda=1$, are sections of the surfaces of
Section~\ref{a:subsec:surfaces}. Hence all conditions $A_N$, $B_N$ hold for them
\cite[Lemma~2.1 and Proposition~9.14]{II}. For $a=0,1$, however, the symbol
$G_a=(au+v)(u^5-v)$ fails the 3SC on the quintic graph $V(u^5-v)$
\cite[Theorem~7.3]{II}. For a direct check, let $p_j=(j,j^5)$ for
$j=1,2,3$. Substitution in \eqref{eq:SN-intro} gives
$\bigl(S_3[G_0](p_1,p_2,p_3),S_3[G_1](p_1,p_2,p_3)\bigr)
\equiv(7,1)\pmod{17}$.

\subsection{Unions of components}\label{e:sec:examples}
The following examples from \cite{I,II} illustrate the two alternatives in
Corollary~\ref{e:cor:dichotomy}.

\subsubsection{The cubic graph}
Let $C:=u^3-v$, $\mathbf p(t):=(t,t^3)$ and, following \cite[(1.3)]{II}, set
\begin{gather*}
H_4:=u,\qquad H_6:=u^3+2v,\qquad H_8:=u^2(u^3-4v),\\
H_{10}:=u(u^3-4v)(u^3+2v),\qquad H_{12}:=(u^3-4v)(u^6+28u^3v+16v^2).
\end{gather*}
By \cite[Theorem~6.1]{II}, an even $P\in\C[u,v]$ with $C$ as a simple factor
satisfies the 3SC on $V(C)$ exactly when it belongs to one of the following families.
\begin{enumerate}[label=\textup{(\alph*)}]
\item $P=C\,H$ with $H$ in the span of $H_4,H_6,H_8,H_{10},H_{12}$.
\item $P=C\,(\alpha u+\gamma v)$ with $(\alpha,\gamma)\ne(0,0)$.
\item $P=C\,[\alpha u+\beta(u^3+rv)]$ with $\beta\neq0$, $r^2-7r+1=0$.
\end{enumerate}
All three families satisfy every $N$SC on $V(C)$. We have
$C(\mathbf p(s)-\mathbf p(t))=-3st(s-t)$, so $V(C)$ has no resonant pairs with difference on
$V(C)$ other than those with $q=0$, $p=0$ or $q=p$.

\smallskip
\noindent\emph{Family} (a). For $k\in\{4,6,8,10,12\}$,
\begin{gather*}
H_k\bigl(\mathbf p(s)-\mathbf p(t)\bigr)=(s-t)\,E_k(s,t),\qquad E_4=1,\quad E_6=3(s^2+t^2),\quad
E_8=-3(s^2-t^2)^2,\\
E_{10}=-9(s^2-t^2)^2(s^2+t^2),\qquad E_{12}=-27(s^2-t^2)^2(5s^4+6s^2t^2+5t^4).
\end{gather*}
The polynomials $E_k$ are even in $t$. Since $\mathbf p(s)+\mathbf p(t)=\mathbf p(s)-\mathbf p(-t)$,
every $H=\sum c_kH_k$ satisfies $H(\mathbf p(s)\mp\mathbf p(t))=(s\mp t)E_H(s,t)$ with
$E_H:=\sum c_kE_k$. Away from $s=t$, every zero of the cofactor at
$\mathbf p(s)-\mathbf p(t)$ is therefore a double resonance. Since the
diagonal has difference set $\{0\}$, every resonant set
$E\subset V(C)\times V(C)$ whose difference set is a component of $V(H)$
is double. The phase factor $-P(q-p)/P(q+p)=(s-t)^2/(s+t)^2$ is the
same throughout the family wherever defined. Thus Theorem~\ref{e:thm:prop}
cannot reach a cofactor component by a simple resonance starting from $V(C)$.
For $P_6=C\,H_6$, the polynomial $S_3[P_6]$ is nonzero for some triples on
the second component $v=-\frac12u^3$ and for some mixed triples
\cite[Remark~6.4(iv)]{II}. This is case (2) of Corollary~\ref{e:cor:dichotomy}.

\smallskip
\noindent\emph{Family} (b), $\gamma\neq0$. Here $K:=\alpha u+\gamma v$ and
$K(\mathbf p(s)\mp\mathbf p(t))=(s\mp t)\,(\alpha+\gamma(s^2\pm st+t^2))$. On each irreducible component
$E$ of the curve $\alpha+\gamma(s^2+st+t^2)=0$ the function $P(\mathbf p(s)+\mathbf p(t))=
-6\gamma\,s^2t^2(s+t)^2$ does not vanish identically. Thus $E$ is a simple resonant set of $V(C)$. Its
difference set is the line $\ker K$, and it is in general position with respect to $V(C)$
(Lemma~\ref{e:lem:position}) and to this line (for $x\in\ker K$ we have $K(q-x)=K(q)$, and $V(C)$
contains no line). By Theorem~\ref{e:thm:prop}, $V(P)=V(C)\cup\ker K$ carries all $N$SC. This also follows from
\cite[Theorem~7.8]{I} and Theorem~\ref{c:thm:main}(b).

\smallskip
\noindent\emph{Family} (c). Here $K:=\alpha u+\beta(u^3+rv)$ and
\[
K\bigl(\mathbf p(s)\mp\mathbf p(t)\bigr)=(s\mp t)\,B_\mp(s,t),\qquad
B_\mp:=\alpha+\beta\bigl[(1+r)(s^2+t^2)\pm(r-2)st\bigr].
\]
On the curve $B_-=0$ we have $B_+=-2\beta(r-2)st$, and $r\neq2$. Thus
$P(\mathbf p(s)+\mathbf p(t))=3st(s+t)^2B_+$ does not vanish identically on any component of this
curve. Each component is a simple resonant set. Both projections vary, so
Lemma~\ref{e:lem:position} gives general position with respect to $V(C)$
and $V(K)$. The difference varies as well, since a fixed difference would
make the cubic graph invariant under a nonzero translation or force $s=t$
identically. Hence the difference set is the entire cubic graph $V(K)$.
Theorem~\ref{e:thm:prop} gives all $N$SC on $V(P)=V(C)\cup V(K)$, as in
case (1) of Corollary~\ref{e:cor:dichotomy}. The same conclusion follows
from a linear substitution into the reducible members of family (I\,D2)
in \cite[Section~IV.E]{HietarintaI}. See \cite[Remark~6.4(iv) and Proposition~9.14]{II}.
The hypotheses of Theorem~\ref{e:thm:whole} hold. The two components are the graphs
$v=u^3$ and $v=-(\alpha u+\beta u^3)/(\beta r)$, and (T1), (T2) hold because $r\neq-1$, $-4$,
$-\frac14$. For both components $e_i=1$ and $D_i=5$, and the count of Section~\ref{e:sec:count} is
$9(N-1)$ zeros against at most $5N$ poles. For $\alpha=0$ the second component is the image of the
first one under $x\mapsto\lambda x$ with $\lambda^2=-r$.

\smallskip
Thus for a simple cubic factor the classification yields either double
cofactor resonances off the diagonal, as in family (a), or all conditions on
the whole variety, as in families (b) and (c). The alternatives overlap for $P=uC$.

\subsubsection{Two further examples}
(1) Take $P=W\,[\alpha u+\beta v(uv+2)]$, $W=u^2v+u+v$ and
$(\alpha,\beta)\ne(0,0)$. Away from the diagonal, every cofactor zero
of $P(q-p)$ on $V(W)^2$ is a zero of $P(q+p)$
\cite[(9.16) and Remark~9.27(i)]{II}. All the $N$-soliton conditions hold on $V(W)$
\cite[Proposition~9.25]{II}. For $(\alpha,\beta)=(1,1)$ the 3SC fails
on the other component, and for $(0,1)$ it fails on the other nonlinear
component $uv=-2$ \cite[Remark~9.26(i)]{II}. These illustrate case (2).
In the proof of \cite[Proposition~9.25]{II}, the common factor arising
from these double resonances is removed from the summands before the
zeros are counted. Example~\ref{f:ex:main}(a) illustrates why the two
orders must be distinguished from the number of vanishing factors.

(2) For $P=u^4-v^2=C(x)C(-x)$ with $C=v-u^2$ (Section~\ref{d:sec:reflection}), the two components are the
parabolas $v=\pm u^2$, $e_i=1$, $D_i=3$, and $P(\mathbf q(t)\mp\mathbf q(s))$ equals $-4st(t-s)^2$,
respectively $4st(t^2+ts+s^2)$, for $\mathbf q(t)=(t,t^2)$. The count is $5(N-1)$ zeros against $3N$
poles. All $N$SC on the whole variety are known \cite[Theorem~9.10]{I}.

\section{Open questions}\label{sec:remains}
\subsection{From one component to a union}
Let $P=CK$, with $C$ a simple factor defining a plane curve or a cylinder
over one. Theorem~\ref{e:thm:plane} resolves the whole-variety problem for
plane symbols without linear factors. The componentwise problem starts
with less information. The example $P_6$ in Section~\ref{e:sec:examples}
shows that even all the $N$SC on $V(C)$ can coexist with failure of the
3SC on another component.

For a simple resonant set $E$ of $V(C)$, assume that $V_E$ is an entire
component $V'$ of $V(K)$ and that the general position hypotheses of
Theorem~\ref{e:thm:prop} hold. In this case all the conditions on $V(C)$
would propagate to $V(C)\cup V'$. Can one obtain the mixed 3SC directly
from the 3SC on $V(C)$? Theorem~\ref{c:thm:general} answers this for a
linear cofactor. The problem remains for a general curved component $V'$.

One difficulty is that the expected zeros of the counting argument can
encode the very identities one wants to prove. At a simple resonance
$(q,p)$ of $V(C)$, assuming the 3SC on $V(C)$ and nonvanishing of the
multipliers in Lemma~\ref{p:lem:fusion}(ii), the identity
$S_3[P](q-p,x,y)=0$ for $x,y\in V(C)$ is equivalent to
$S_4[P](q,p,x,y)=0$. For three such pairs $(q_i,p_i)$, suppose in addition that
$S_3[P](q_i,p_i,q_j-p_j)=0$ for $j<i$ and that all the successive
fusion multipliers are nonzero. Then three applications of the same
lemma identify the vanishing of $S_6[P]$ on the original six momenta
with that of $S_3[P]$ on their three differences. See Lemma~\ref{f:lem:exchange} and
Remark~\ref{f:rem:limits}.

\subsection{Sharper counts on curves}
The inequality in Theorem~\ref{f:thm:double} is sufficient but can fail
even when all higher conditions hold (Example~\ref{f:ex:main}(c)).
An improvement could come from bounds on the poles that exploit
cancellation, as in Lemma~\ref{a:lem:parity}. A related question is how
to count zeros on sections when \textup{(R1)} holds but some principal
components fail \textup{(R2)}. A common zero of the two translated
factors must be counted with care because the orders of vanishing
can differ.

\subsection{Components away from the origin}
By Theorem~\ref{b:thm:constant}, a nonempty dispersion variety carrying
the 3SC contains the origin. Individual components can still miss the
origin, and the componentwise conjecture remains open for such components
in general. For centered hyperbolas see \cite[Theorems~9.14 and~9.15]{I}.
Partial results for translated hyperbolas appear in \cite[Section~8]{II}.
For $u^av^b=c$, with $c\ne0$ and $a,b$ coprime positive integers,
\cite[Theorem~9.18]{II} shows that the hypotheses of
Conjecture~\ref{conj:main} force $a=b=1$.

\subsection{Higher dimensions and linear components}
Theorems~\ref{d:thm:essential}, \ref{c:thm:general} and~\ref{e:thm:prop}
apply in arbitrary dimension. Can the full-variety result of
Theorem~\ref{e:thm:plane} be extended to higher dimensions? The counting
argument on plane sections in Section~\ref{a:sec:proof3} suggests one
approach. It would require control of the types and multiplicities of
the resonances on those sections. In the plane, under the 3SC on the
entire zero set, Corollary~\ref{b:cor:hyperplane} forces each line component away from
the origin to have a parallel component through the origin. How do
several line components affect the higher conditions?
The proof of Lemma~\ref{e:lem:noadd} uses variation of the tangent
direction, which fails on a line.

\end{document}